\documentclass[aps,pra,onecolumn,10pt,superscriptaddress,amsmath,amssymb,longbibliography,secnumarabic]{revtex4-2}
\usepackage{array}[=2016-10-06]
\usepackage[margin=25mm]{geometry}
\usepackage[T1]{fontenc}
\usepackage{lmodern}
\usepackage[utf8]{inputenc}
\usepackage{amsmath,amssymb,amsthm,mathtools}
\usepackage{microtype,booktabs,longtable}
\usepackage[colorlinks=true,linkcolor=blue,citecolor=blue,urlcolor=blue]{hyperref}
\usepackage{bookmark}
\usepackage{etoolbox}
\patchcmd{\paragraph}{\itshape}{\bfseries\boldmath}{}{\PackageError{v11}{Unable to set bold paragraph headings}{Check the REVTeX paragraph definition.}}
\usepackage{tikz}
\usetikzlibrary{arrows.meta}
\definecolor{inkblue}{HTML}{174B75}
\definecolor{tealgreen}{HTML}{086B64}
\definecolor{amberbrown}{HTML}{8D4B15}
\hypersetup{linkcolor=inkblue,citecolor=inkblue,urlcolor=inkblue}

\newtheorem{lemma}{Lemma}[section]
\newtheorem{proposition}[lemma]{Proposition}
\newtheorem{theorem}[lemma]{Theorem}

\allowdisplaybreaks[1]
\hypersetup{bookmarksdepth=2,bookmarksnumbered=true}

\newcommand{\op}[1]{\left\lVert#1\right\rVert}
\newcommand{\fr}[1]{\left\lVert#1\right\rVert_{\mathrm F}}
\newcommand{\E}{\mathbb E}
\newcommand{\Tr}{\operatorname{Tr}}
\newcommand{\poly}{\operatorname{poly}}
\newcommand{\ket}[1]{| #1 \rangle}
\newcommand{\bra}[1]{\langle #1 |}
\newcommand{\ii}{\mathrm i}
\newcommand{\F}{\mathcal F}
\newcommand{\G}{\mathcal G}
\newcommand{\FF}{\mathbb F}

\newcommand{\ind}{\mathbf 1}
\hypersetup{pdftitle={Unitary synthesis with optimal T and total gate counts},pdfauthor={Dominic W. Berry, Abhishek S. Rawat, Sophia Simon and Guang Hao Low}}
\renewcommand{\thesection}{\arabic{section}}
\renewcommand{\theequation}{\arabic{equation}}
\makeatletter
\let\releaseappendix\appendix
\renewcommand{\appendix}{\releaseappendix
  \renewcommand{\theequation}{\thesection\arabic{equation}}%
  \renewcommand{\thesubsection}{\thesection.\arabic{subsection}}%
  \renewcommand{\thesubsubsection}{\thesubsection.\arabic{subsubsection}}}
\renewcommand{\l@section}{\addvspace{2pt}\@dottedtocline{1}{0em}{2em}}
\renewcommand{\l@subsection}[2]{%
  \ifnum\value{proofintro}=1\relax
    \begingroup\c@tocdepth=2\relax\@dottedtocline{2}{2em}{3em}{#1}{#2}\endgroup
  \fi}
\newcounter{proofintro}
\renewcommand{\l@subsubsection}{\@dottedtocline{3}{5em}{4em}}
\makeatother
\newcommand{\MQ}{\affiliation{School of Mathematical and Physical Sciences, Macquarie University, Sydney, NSW 2109, Australia}}
\newcommand{\UQ}{\affiliation{School of Electrical Engineering and Computer Science, University of Queensland, Brisbane, QLD 4072, Australia}}
\newcommand{\google}{\affiliation{Google Quantum AI, Venice, CA 90291, United States}}

\begin{document}
\title{Unitary synthesis with optimal $T$ and total gate counts}
\author{Dominic W. Berry}\email{dominic.berry@uq.edu.au}
\MQ\UQ
\author{Abhishek S. Rawat}\MQ
\author{Sophia Simon}\UQ
\author{Guang Hao Low}\google

\begin{abstract}
We show that an arbitrary unitary of dimension $N=2^n$ can be implemented to fixed accuracy using only $\mathcal{O}(N)$ $T$ gates. This closes the gap between the $\widetilde{\mathcal{O}}(N^{8/7})$ upper bound of Liu \emph{et al.}\ and the $\Omega(N)$ lower bound of Gosset, Kothari and Wu. Our adaptive Clifford+$T$ circuits use $\mathcal{O}(N^2/\log N)$ elementary operations in total and $\mathcal{O}(N)$ qubits. We also show that achieving a $T$ count of $\mathcal{O}(N)$ at fixed accuracy requires $\Omega(N)$ qubits in the worst case.
More generally, we show that the worst-case $T$ count for unitary synthesis to diamond-norm error $\epsilon\le1/2$ is
$\Theta\big(N\sqrt{\log(1/\epsilon)}+\log(1/\epsilon)\big).$
We achieve this bound and the asymptotically optimal total gate count simultaneously using $\mathcal{O}\big(N\sqrt{\log(1/\epsilon)}\big)$ qubits. Given the matrix elements of the unitary rounded to sufficient precision using $\mathcal{O}(\log(N/\epsilon))$ bits each, our classical algorithm constructs the circuit in expected time polynomial in $N$ and $\log(1/\epsilon)$.
\end{abstract}
\maketitle

{\small\let\releasenumberline\numberline\renewcommand{\numberline}[1]{\if\relax\detokenize{#1}\relax\else\releasenumberline{#1}\fi}%
\tableofcontents}

\section{Introduction}\label{sec:intro}

To implement a quantum algorithm we need to decompose the unitary operations it requires into elementary gates.
In many cases we can exploit the structure of a unitary operation to implement it with a number of gates polynomial in the number of qubits.
In some subroutines, however, we are given the matrix elements of a unitary $U$ classically and have no particular structure to exploit.
How many elementary gates do we need to apply $U$ to an arbitrary input state?

Let $n$ be the number of qubits on which $U$ acts, so its dimension is $N:=2^n$. Early work on unitary synthesis showed that we can implement $U$ exactly, up to an overall phase, using $\mathcal{O}(N^2)$ elementary gates if we allow arbitrary single-qubit rotations and CNOTs~\cite{mottonen2004,shende2006}. This scaling is to be expected, since $U$ has $N^2-1$ independent real parameters apart from the overall phase and each single-qubit rotation specifies at most three.

Two circuits with the same number of elementary gates can have very different costs on a fault-tolerant quantum computer. For example, in a surface-code implementation, non-Clifford gates such as $T$ and Toffoli gates are typically much more costly than Clifford gates. Each $T$ or Toffoli gate can be performed by consuming a specially prepared auxiliary state, called a magic state~\cite{bravyi2005,gidney2019}. Distilling these states to the required accuracy can account for a large fraction of the qubits and computation time~\cite{litinski2019,gidney2019}. Much work has therefore been devoted to minimising the number of non-Clifford gates.

Here we consider synthesis using Clifford and $T$ gates. With this finite gate set we generally have to approximate $U$~\cite{knill1995,harrow2002}.
Low, Kliuchnikov and Schaeffer~\cite{lowqrom} showed that $\widetilde{\mathcal{O}}(N^{3/2})$ $T$ gates suffice at fixed accuracy. They reduced the implementation of $U$ to a sequence of $\mathcal{O}(N)$ Householder reflections on $n+1$ qubits and implemented each reflection using state preparation and its inverse.
Here and throughout, $\widetilde{\mathcal{O}}$ suppresses only subdominant polylogarithmic factors.
In the context of matrix product state preparation, Berry \emph{et al.}~\cite{berry2025} subsequently decomposed $U$ into layers of block-diagonal unitaries with $2\times2$ blocks. They found numerically that this reduced the Toffoli count by a factor of about seven compared with the reflection approach.

Subsequent work improved the exponent of $N$ in the $T$ count. At fixed accuracy, Tan~\cite{tan} obtained a $T$ count of $\widetilde{\mathcal{O}}(N^{4/3})$ by recursively applying the cosine--sine decomposition. Yuan, Zhang and Zi~\cite{yuan} reduced this bound to $\widetilde{\mathcal{O}}(N^{5/4})$ by changing bases to reduce the norms of the blocks of $U$ before combining them in a block encoding. For unitaries close to a Clifford operation, Fang, Heunen and Wang~\cite{fang2026} obtained a bound that depends on the Frobenius distance to the Clifford group.

The work most closely related to ours is that of Liu \emph{et al.}~\cite{liu}, who write $U=e^{\mathrm iK}$ and decompose the Hermitian matrix $K$ into a sum of block-sparse matrices, each with few nonzero blocks in every block row and column. They obtain their $\widetilde{\mathcal{O}}(N^{8/7})$ bound by approximating $U$ to constant operator-norm error with a sequence of evolutions under these matrices. For sufficiently small constant operator-norm error, they also show that the exponent $8/7$ is optimal in their sequential block-SELECT model, subject to a bound on the number of bits specifying the unitaries between successive evolutions.

On the other hand, Gosset, Kothari and Wu~\cite{gkw} obtained a lower bound of $\Omega(N)$ on the worst-case $T$ count for unitary synthesis at fixed accuracy, even allowing an arbitrary number of auxiliary qubits and intermediate measurements.
We close this gap by showing that $\mathcal{O}(N)$ $T$ gates suffice. Our adaptive Clifford+$T$ circuits achieve this scaling using $\mathcal{O}(N)$ qubits and $\mathcal{O}(N^2/\log N)$ elementary operations in total. More generally, we obtain matching upper and lower bounds on both the $T$ count and the total gate count as functions of $N$ and the allowable error.

Why might we expect a $T$ count linear in $N$ to be possible? An indication comes from the related problem of quantum state preparation. In work first circulated in 2018, Low, Kliuchnikov and Schaeffer~\cite{lowqrom} showed how to prepare an arbitrary state of dimension $N$ to fixed accuracy using $\widetilde{\mathcal{O}}(\sqrt N)$ $T$ gates. Their counting argument gives a lower bound of $\Omega(\sqrt N)$ $T$ gates in the worst case. Gosset, Kothari and Wu~\cite{gkw} extended this lower bound to the expected $T$ count of adaptive circuits and gave a matching construction using $\mathcal{O}(\sqrt N)$ $T$ gates. Since $U$ has $N^2$ matrix elements, we can use this result in dimension $N^2$ to encode them all in the amplitudes of a state of $2n$ qubits. That is, with $\mathcal{O}(N)$ $T$ gates we can prepare
\begin{equation}\label{eq:intro-choi}
 |\Phi_U\rangle:=
 \frac{1}{\sqrt N}\sum_{i,j=0}^{N-1}
 U_{ij}|i\rangle|j\rangle .
\end{equation}

If we can implement $U$, there is a simple way to prepare $|\Phi_U\rangle$. We prepare $n$ Bell pairs using only Clifford gates, then apply $U$ to the register formed by one qubit from each pair. Can we reverse this argument and use a circuit for preparing $|\Phi_U\rangle$ to apply $U$ to an arbitrary input?

To see the difficulty, suppose we have the additional ability to prepare any column $U|j\rangle$ exactly, controlled by a register containing $j$. For an input state $|\psi\rangle=\sum_j x_j|j\rangle$ we would then obtain
\begin{equation}\label{eq:columns}
 \sum_j x_j|j\rangle|0\rangle
 \longmapsto
 \sum_j x_j|j\rangle\otimes U|j\rangle .
\end{equation}

For $x_j=1/\sqrt N$ this gives precisely the state in Eq.~\eqref{eq:intro-choi}, up to the order of the registers. For a general input, however, we would like the columns to interfere with amplitudes $x_j$. If we were to simply discard the first register, we would obtain a mixture of the columns, losing all information about the relative phases of the $x_j$.

We could instead project the first register onto the uniform superposition $|+_N\rangle:=N^{-1/2}\sum_j|j\rangle$. The corresponding component of the output is then
\begin{equation}\label{eq:column-loss}
\begin{aligned}
 (\langle+_N|\otimes I)
 \sum_j x_j|j\rangle\otimes U|j\rangle
 &=\frac{1}{\sqrt N}\sum_j x_j U|j\rangle\\
 &=\frac{1}{\sqrt N}U|\psi\rangle .
\end{aligned}
\end{equation}

Thus we obtain the desired state with probability only $1/N$. Even if we could perform the controlled state preparation with $\mathcal{O}(N)$ $T$ gates, the $\Theta(\sqrt N)$ calls to the preparation circuit and its inverse required for oblivious amplitude amplification~\cite{bccks,berry2015} would again give us an upper bound of $\mathcal{O}(N^{3/2})$ $T$ gates~\cite{gkw,rosenthal2026}.

To avoid the factor of $1/\sqrt N$ in Eq.~\eqref{eq:column-loss}, we divide $U$ into blocks and group them into block-sparse matrices. This reduces the number of indices we need to put in superposition and subsequently erase. As in the work of Liu \emph{et al.}~\cite{liu}, we use a product to combine the contributions of the block-sparse matrices. In our case we decompose $U$ itself and recover a multiple of the sum of these matrices as the linear term in the product. This enables us to apply the same construction recursively to the individual blocks.

As we will see in Sec.~\ref{sec:outline}, each block-sparse matrix requires three successive calls to the circuits for its constituent blocks. An important ingredient in obtaining a $T$ count linear in $N$ at fixed accuracy is that we can share the cost of accessing the classical data required for these three calls.

In Sec.~\ref{sec:summary} we state our main results and outline the proof. Section~\ref{sec:fixed} reduces unitary synthesis at arbitrary precision to block encoding at fixed accuracy. In Secs.~\ref{sec:local} and~\ref{sec:round} we give the recursive construction and bound its error. Sections~\ref{sec:batch} and~\ref{sec:cost} describe how we access the classical data and derive the gate and qubit counts. In Secs.~\ref{sec:compiler} and~\ref{sec:uniform} we give the classical compilation algorithm and complete the proof of the upper bounds. We prove the lower bounds in Sec.~\ref{sec:lower} and discuss open questions in Sec.~\ref{sec:conclusion}.

\section{Summary of results}\label{sec:summary}
\addtocontents{toc}{\protect\setcounter{proofintro}{1}}

\subsection{Circuit model and main results}\label{sec:mainresults}

Our classical algorithm constructs an adaptive Clifford+$T$ circuit from a description of $U$. We include the cost of accessing these data in our gate counts, with no oracle for the matrix elements of $U$ available to the quantum computer. The elementary operations we allow are single-qubit Clifford gates, CNOTs, $T$ and $T^\dagger$ gates, as well as single-qubit preparations in $\ket0$, computational basis measurements and resets. The measurement outcomes may be used to determine which operations to apply subsequently.

We denote the total number of $T$ and $T^\dagger$ gates by $G_T$ and the total number of elementary operations by $G$. Furthermore, we use $W$ to denote the width of the circuit, i.e., the maximum number of qubits in use at any one time, including those storing states prepared in advance. We take the maximum of each of these quantities over all possible sequences of measurement outcomes and account for the classical computation separately.

In our construction we use $T$ and $T^\dagger$ gates only to implement Toffoli gates. For convenience, our classical algorithm may therefore specify a Toffoli gate by a single instruction. We use an exact decomposition into seven $T$ or $T^\dagger$ gates, six CNOTs and two Hadamard gates~\cite{amy2013}, so each such instruction contributes seven to $G_T$ and fifteen to $G$ without requiring any additional qubits.

Our results apply to any integer $N\ge2$, with the data encoded in the first $N$ computational basis states of $\lceil\log N\rceil$ qubits. Throughout, $\log$ denotes the base-two logarithm and $\ln$ the natural logarithm.

Since we may wish to reuse the work qubits after applying $U$, we include in the output any qubits returned to $|0\rangle$ only approximately. We refer to the work qubits retained in the output as \emph{persistent}. We can omit temporary work qubits that we uncompute exactly or measure and reset.

Let $J_N$ embed the data in the first $N$ computational basis states and append the persistent work qubits in state $|0\rangle$. If $\mathcal E$ is the channel implemented by our circuit, we require
\begin{equation}\label{eq:diamond}
 \|\mathcal E-\mathcal U_N\|_\diamond\le\epsilon,
 \qquad
 \mathcal U_N(\sigma):=J_NU\sigma U^\dagger J_N^\dagger .
\end{equation}
We measure the error in the diamond norm~\cite{aharonov1998} so that our bound also applies when the input is entangled with an arbitrary reference system. Note that we omit the factor of $1/2$ sometimes included in the definition of the diamond distance.

To see how the two gate counts can differ, consider looking up a bit in a $w$-by-$w$ binary matrix $F$~\cite{lowqrom,gkw}. To apply the phase $(-1)^{F_{ir}}$ to $\ket{i,r}$, we compute two $w$-bit strings with a single one in positions $i$ and $r$, respectively. For each $F_{uv}=1$ we apply a controlled $Z$ gate between qubit $u$ of the first string and qubit $v$ of the second. Only the pair $(i,r)$ can contribute a minus sign. We then uncompute the strings.

As we show in Sec.~\ref{sec:qrom}, computing and uncomputing the strings requires only $\mathcal{O}(w)$ $T$ gates. We may, however, use as many as $w^2$ controlled $Z$ gates, all of which are Clifford gates. One might therefore expect that minimising the $T$ count would increase the total gate count. Our main result, given in the following theorem, is that we can achieve the optimal scaling of both gate counts simultaneously.

\begin{theorem}[Unitary synthesis]\label{thm:main}
Let $N\ge2$ and $0<\epsilon\le1/2$. The worst-case $T$ count and total gate count required to approximate an arbitrary unitary of dimension $N$ to diamond-norm error at most $\epsilon$ are, respectively,
\begin{equation}\label{eq:main}
 G_T=
 \Theta\!\left(
 N\sqrt{\log(1/\epsilon)}+\log(1/\epsilon)
 \right)
\end{equation}
and
\begin{equation}\label{eq:main-total}
 G=\Theta\!\left(
 \frac{N^2\log(1/\epsilon)}
 {\log\!\big(2+N\log(1/\epsilon)\big)}
 +\log(1/\epsilon)
 \right).
\end{equation}
Both bounds can be achieved simultaneously using
\begin{equation}\label{eq:main-width}
 W=\mathcal{O}\!\left(N\sqrt{\log(1/\epsilon)}\right)
\end{equation}
qubits. For $\log(1/\epsilon)\le N^2$, this qubit count is also asymptotically optimal among circuits achieving the $T$ count in Eq.~\eqref{eq:main}.
\end{theorem}

For $N=2^n$, Gosset, Kothari and Wu~\cite[Theorem~4.3]{gkw} obtained a lower bound on the expected $T$ count with precisely the dependence on $N$ and $\epsilon$ in Eq.~\eqref{eq:main}. Here the expectation is over the measurement outcomes for the worst-case input state. We achieve this scaling even for the most costly sequence of measurement outcomes.

The comparison with state preparation in Sec.~\ref{sec:intro} therefore extends to arbitrary accuracy. Implementing an arbitrary unitary on $n$ qubits to diamond-norm error $\epsilon$ and preparing an arbitrary pure state of $2n$ qubits to within trace distance $\epsilon$ have the same asymptotic worst-case $T$ count~\cite{gkw}.

The optimality of the qubit count follows from a more general tradeoff between the number of qubits and the $T$ count, as considered previously~\cite{lowqrom,tan}. In Sec.~\ref{sec:lower} we show that the worst-case costs satisfy
\begin{equation}\label{eq:intro-width-tradeoff}
 WG_T=\Omega\!\left(N^2\log(1/\epsilon)\right),
\end{equation}
even if we discard all the work qubits at the end of the computation. In particular, achieving a $T$ count of $\mathcal{O}(N)$ at fixed accuracy requires $\Omega(N)$ qubits, even though the data occupy only $\lceil\log N\rceil$ qubits. When $\log(1/\epsilon)$ is much larger than $N^2$, we can reduce the width while retaining the optimal $T$ count, at the expense of a possible increase in the total gate count (Appendix~\ref{app:trade}).

We next consider how accurately we need to specify $U$ to construct the circuit. Since rounding the entries of a unitary matrix generally destroys unitarity, we do not require the matrix $\widetilde U$ supplied to our classical algorithm to be unitary. We take $\widetilde U$ to be a \emph{complex dyadic matrix}, i.e., the real and imaginary parts of its entries are integers divided by powers of two.

Our next theorem shows that to achieve a diamond-norm error of $2^{-p}$ it suffices to specify $U$ to an error of the same order in operator norm. Moreover, we can construct a single circuit that achieves the desired accuracy for every unitary consistent with the given approximation. Here and throughout, $\|\cdot\|$ and $\|\cdot\|_{\mathrm F}$ denote the operator and Frobenius norms, respectively.

\begin{theorem}[Classical compilation]\label{thm:compile}
Let $N\ge2$ and $p\ge1$ be integers. Given an $N$-by-$N$ complex dyadic matrix $\widetilde U$ satisfying
\begin{equation}\label{eq:promise}
 \|\widetilde U-U\|\le\epsilon_{\rm in},
 \qquad \epsilon_{\rm in}:=2^{-p-6},
\end{equation}
for some unitary $U$, our classical algorithm constructs a circuit achieving the upper bounds in Eqs.~\eqref{eq:main}--\eqref{eq:main-width} simultaneously for $\epsilon=2^{-p}$. Every circuit returned satisfies Eq.~\eqref{eq:diamond} for every unitary $U$ satisfying Eq.~\eqref{eq:promise}.

The expected number of bit operations required to construct the circuit is polynomial in $N$, $p$ and the maximum bit length of the input numerators and denominators. For every sequence of measurement outcomes, the total classical computation during one execution of the circuit takes time polynomial in $N$ and $p$.
\end{theorem}

Our classical algorithm is of Las Vegas type, meaning that although the time required to construct the circuit depends on the random choices we make, every circuit we return is guaranteed to achieve the desired accuracy.

Since the operator norm is bounded by the Frobenius norm, we can satisfy Eq.~\eqref{eq:promise} by rounding each real and imaginary part to within $\epsilon_{\rm in}/(2N)$. Thus, taking $p=\lceil\log(1/\epsilon)\rceil$, it suffices to specify each matrix element using $\mathcal{O}(\log N+p)$ bits, in which case the expected running time of our classical algorithm is polynomial in $N$ and $p$.

We note that the optimality of the gate counts in Theorem~\ref{thm:main} is an asymptotic result. For example, to satisfy the estimates in our proof we pad the dimension of the unitary to at least $2^{4095}$, which makes a direct implementation of our construction rather impractical.

\subsection{Outline of the proof}\label{sec:outline}

\begin{figure}[!htbp]
\centering
\begin{tikzpicture}[x=1mm,y=1mm,
 every node/.style={font=\sffamily\small,text=inkblue},
 part/.style={rounded corners=1.1mm,minimum width=49mm,minimum height=11mm,
              inner sep=1.4pt,align=center,draw=inkblue!75,fill=inkblue!3,line width=.5pt},
 result/.style={part,fill=tealgreen!6,draw=tealgreen!84,minimum height=8mm},
 dep/.style={->,>=Stealth,draw=inkblue!90,line width=.65pt,shorten >=.6pt}]
 \node[part] (a) at (-54,0) {\hyperref[prop:recursive-accuracy]{\shortstack{\textbf{Proposition \ref*{prop:recursive-accuracy}}\enspace \S\S\ref*{sec:local}--\ref*{sec:round}\\[1.4pt]Accuracy of the recursion}}};
 \node[part] (b) at (0,0) {\hyperref[prop:coherent-selection]{\shortstack{\textbf{Proposition \ref*{prop:coherent-selection}}\enspace \S\S\ref*{sec:batch}--\ref*{sec:cost}\\[1.4pt]Coherent selection}}};
 \node[part] (c) at (54,0) {\hyperref[prop:successive-compilation]{\shortstack{\textbf{Proposition \ref*{prop:successive-compilation}}\enspace \S\ref*{sec:compiler}\\[1.4pt]Classical compilation}}};
 \node[result,minimum width=157mm] (f) at (0,-15.5)
 {\hyperref[prop:fixed]{\strut\textbf{Proposition \ref*{prop:fixed}}\enspace Fixed-accuracy programs}\qquad
 \hyperref[sec:fixed]{Statement in \S\ref*{sec:fixed}}\enspace$\cdot$\enspace\hyperlink{proof.fixed}{Proof in \S\ref*{sec:compiler}}};
 \node[part,minimum width=76mm] (u) at (-40.5,-31) {\hyperref[thm:compile]{\shortstack{\textbf{Theorem \ref*{thm:compile}}\enspace \S\S\ref*{sec:fixed} and \ref*{sec:uniform}\\[1.4pt]Upper bounds at arbitrary precision}}};
 \node[part,minimum width=76mm] (l) at (40.5,-31) {\hyperref[prop:lower]{\shortstack{\textbf{Proposition \ref*{prop:lower}}\enspace \S\ref*{sec:lower}\\[1.4pt]Lower bounds and the width tradeoff}}};
 \node[result,minimum width=157mm] (m) at (0,-46.5) {\hyperref[thm:main]{\strut\textbf{Theorem \ref*{thm:main}}\enspace Optimal $T$ and total gate counts for unitary synthesis}};
 \foreach \k in {a,b,c} \draw[dep] (\k.south)--(\k.south|-f.north);
 \draw[dep] (u.north|-f.south)--(u.north);
 \foreach \k in {u,l} \draw[dep] (\k.south)--(\k.south|-m.north);
\end{tikzpicture}
\caption{\label{fig:ov-proof}Main steps in the proof of Theorem~\ref{thm:main}. Propositions~\ref{prop:recursive-accuracy}, \ref{prop:coherent-selection} and~\ref{prop:successive-compilation} establish the three properties of the fixed-accuracy construction required in Proposition~\ref{prop:fixed}. The proof of Theorem~\ref{thm:compile} also uses Proposition~\ref{prop:successive-compilation} directly. The upper bounds at arbitrary accuracy and the matching lower bounds are proved in Secs.~\ref{sec:uniform} and~\ref{sec:lower}, respectively.}
\end{figure}
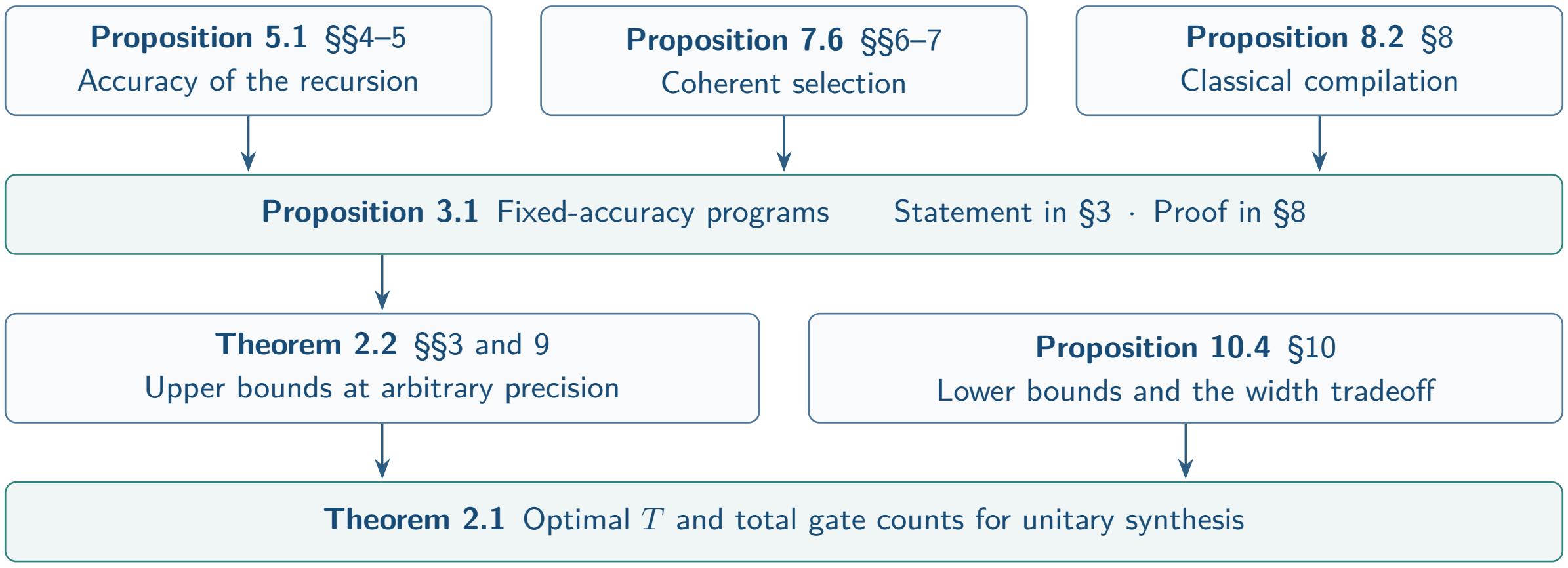

Figure~\ref{fig:ov-proof} summarises the proof. In Eq.~\eqref{eq:column-loss} we obtained $U\ket{\psi}$ with probability only $1/N$ because we had to erase a column index taking $N$ possible values. Suppose we divide $U$ into blocks and apply a whole block at a time. The index we have to erase then specifies just the block column, but we still have to construct the circuits for the individual blocks. Can we repeat this subdivision and apply $U$ with constant probability using only $\mathcal{O}(N)$ $T$ gates?

\paragraph{Combining the blocks.}
To apply $U$ with constant probability it suffices to block encode $\eta U$ for some constant $0<\eta<1$. With a suitable choice of $\eta$, we can then use a constant number of steps of oblivious amplitude amplification~\cite{bccks,berry2015} to increase the success probability from $\eta^2$ to one, assuming for the moment that our block encoding is exact.

We would now like to construct this block encoding recursively by applying the same procedure to the individual blocks of $\eta U$. However, these blocks need not themselves be proportional to unitaries. We therefore consider the more general problem of block encoding a matrix $A$ of sufficiently small operator norm~\cite{low2019,gilyen2019}. Suppose we divide $A$ into a $D$-by-$D$ array of blocks $A_{ij}$, each of which we can block encode exactly. Given the input block index $j$, we could prepare a uniform superposition of output block indices $i$, apply the block encoding selected by $(i,j)$ and erase $j$ by projecting onto the uniform superposition. Preparing $i$ and erasing $j$ each contribute a factor of $1/\sqrt D$ in amplitude, so we obtain a block encoding of
\begin{equation}\label{eq:outline-direct}
 \frac{1}{D}\sum_{i,j}\ket i\bra j\otimes A_{ij}
 =\frac{A}{D}.
\end{equation}

At first sight the factor of $1/D$ might seem innocuous since we could take $D$ to be a constant. However, if we used the same procedure to block encode each $A_{ij}$, we would obtain $A/D^2$, and each further subdivision would reduce the success probability by another factor of $D^2$. Thus, we could no longer use a constant number of steps of oblivious amplitude amplification to increase the success probability to close to one.

To avoid this accumulation of normalisation factors, we could try to compensate for the factor of $1/D$ in Eq.~\eqref{eq:outline-direct} by block encoding $DA_{ij}$ at the next level of the recursion. To see what limits this rescaling, recall that the matrix we block encode with a unitary $V$ is its \emph{clean block}
\begin{equation}\label{eq:clean}
 B:=(\bra0\otimes I)V(\ket0\otimes I),
\end{equation}
where $\ket0$ denotes the all-zero state of the work register. Thus $\op B\le1$. If $A$ is proportional to the identity, for example, every diagonal block has norm $\op A$, so the norm of the target would increase by a factor of $D$ at each subdivision along the diagonal and would soon exceed one.

We can make the blocks smaller in norm by changing the input and output bases before subdividing $A$ and undoing the changes afterwards~\cite{yuan}. In Sec.~\ref{sec:balance-choice} we show how to choose these bases so that every block of the transformed matrix $\widetilde A$ satisfies
\begin{equation}\label{eq:outline-basis}
 \op{\widetilde A_{ij}}=\mathcal{O}\!\left(\frac{\op A}{\sqrt D}\right).
\end{equation}
However, even if every block had norm exactly $\op A/\sqrt D$, the matrices $D\widetilde A_{ij}$ would still be larger in norm than $A$ by a factor of $\sqrt D$. To make the norms decrease as we proceed down the recursion, we would therefore like to reduce the normalisation in Eq.~\eqref{eq:outline-direct} from $D$ to substantially less than $\sqrt D$.

\paragraph{Block-sparse matrices.}
The factor of $D$ arose because, for each input block index, we had to allow for all $D$ output block indices and vice versa. Consider, however, the decomposition
\begin{equation}\label{eq:outline-two-colours}
 A=
 \underbrace{\begin{pmatrix}A_{00}&0\\0&A_{11}\end{pmatrix}}_{A_0}
 +
 \underbrace{\begin{pmatrix}0&A_{01}\\A_{10}&0\end{pmatrix}}_{A_1}.
\end{equation}
For $A_0$ the output block index is the same as the input block index, and for $A_1$ we simply flip the index qubit. Thus, for either matrix we can dispense with both the preparation and the projection in Eq.~\eqref{eq:outline-direct}.

We can use the same idea for larger $D$ by dividing the block rows and columns into $s$ groups of $\kappa:=D/s$ each, where $D$ and $s\le D$ are powers of two. We assign each block one of $s$ colours so that, for a given colour $t$, the column group determines the row group and vice versa. For example, in Fig.~\ref{fig:cell-colours} we have $D=8$ and $s=4$, so knowing the input block index leaves just two possible output indices for each colour. If we retain only the blocks of colour $t$ and set the others to zero, we obtain a block-sparse matrix $A_t$ for which we need only prepare and erase a superposition over the $\kappa$ positions within a group. This gives us a block encoding of $A_t/\kappa$.

Since the $A_t$ sum to $A$, we would now like to add their contributions without dividing by the number of colours. Indeed, simply averaging the block encodings by the method of linear combinations of unitaries (LCU)~\cite{childswiebe2012} would undo the entire saving, since
\begin{equation}\label{eq:outline-average}
 \frac1s\sum_{t=0}^{s-1}\frac{A_t}{\kappa}
 =\frac{A}{s\kappa}=\frac{A}{D}.
\end{equation}
To avoid this division we use an ordered product, as in the work of Liu \emph{et al.}~\cite{liu}. The observation we use is that
\begin{equation}\label{eq:outline-sum}
 (I+X)(I+Y)-I
 =\underbrace{X+Y}_{\text{desired sum}}+\underbrace{XY}_{\text{quadratic error}}.
\end{equation}
Thus, if $\op X,\op Y\le\delta$, we recover the sum to within an error of at most $\delta^2$, even when $X$ and $Y$ do not commute. Similarly, the linear term in a product of $s$ such factors is the sum we want, with no factor of $1/s$.

We can eliminate the quadratic terms by exploiting a simple property of matrices with the same $2\times2$ block partition. If both matrices have zero diagonal blocks, their product is block diagonal. We therefore use the circuit for $A_t/\kappa$ and its adjoint to block encode the Hermitian dilation $2Y_t$, where
\begin{equation}\label{eq:outline-group}
 Y_t:=\frac{1}{2\kappa}
 \begin{pmatrix}0&A_t\\ A_t^\dagger&0\end{pmatrix}.
\end{equation}
Using LCU we can readily block encode $(I+\ii Y_t)/2$, but multiplying these matrices for all $s$ colours would introduce an overall factor of $2^{-s}$. Fortunately, a single step of oblivious amplitude amplification takes an amplitude of $1/2$ to one. We choose the phase $\ii$ so that this step also preserves the linear term in $I+\ii Y_t$ (Sec.~\ref{sec:product-encodings}), giving
\begin{equation}\label{eq:outline-amplify}
 \underbrace{\frac{I+\ii Y_t}{2}}_{\text{one call}}
 \quad\xrightarrow{\ \text{one amplification step}\ }\quad
 \underbrace{\mathcal P_t:=(I+\ii Y_t)(I-Y_t^2/2)}_{\text{three calls}},
\end{equation}
where each call selects among the smaller circuits for colour $t$, their adjoints and the identity.

\paragraph{Cancellation of the cubic terms.}
Every product of an even number of the $Y_t$ is block diagonal, so only terms of odd degree contribute to the upper right block of the product of the $\mathcal P_t$. Let $M(\lambda)$ denote this block, with the phase $\ii$ removed, when we rescale $A$ by a factor of $\lambda$. Writing $C_3$ for the sum of all the cubic terms at the original scale, we have
\begin{equation}\label{eq:outline-product}
 M(1)=-\ii[\mathcal P_{s-1}\cdots\mathcal P_0]_{01}
 =\frac{A}{2\kappa}+C_3+\text{terms of degree five and higher}.
\end{equation}
Even a small cubic error can be troublesome since the matrix we have just block encoded may itself be one of many blocks whose errors add constructively. To see how we can cancel all the cubic terms at once, suppose we double $A$. The linear term doubles, whereas every cubic term is multiplied by eight, even if it involves three different colours, as in $A_2A_1^\dagger A_0$. Using the same idea as in Richardson extrapolation for multiproduct formulas~\cite{childswiebe2012}, we can eliminate $C_3$ by subtracting $M(2)$ from eight times $M(1)$, giving
\begin{equation}\label{eq:outline-cancellation}
 \frac{8M(1)-M(2)}{12}
 =\underbrace{\frac{8-2}{12}}_{1/2}\,\frac{A}{2\kappa}
 +\underbrace{\frac{8-8}{12}}_{0}\,C_3
 +\text{terms of degree five and higher}.
\end{equation}

We have divided by twelve to obtain $A/(4\kappa)$ to first order. Since the coefficients $2/3$ and $-1/12$ are not dyadic rationals, we cannot obtain them exactly by preparing a uniform superposition with Hadamard gates. However, in Sec.~\ref{sec:cubic-cancellation} we show how to achieve the same cancellation by taking a linear combination of four products for which the LCU state preparation requires only Hadamard gates. By selecting among these products in superposition, we still need only three calls per colour.

Returning to the change of basis in Eq.~\eqref{eq:outline-basis}, we now need to multiply each block of $\widetilde A$ by only $4\kappa$ to recover $\widetilde A$ to first order. Thus the targets $T_{ij}$ for the next level satisfy
\begin{equation}\label{eq:overview-scale}
 T_{ij}:=4\kappa\widetilde A_{ij},\qquad
 \op{T_{ij}}=4\frac{D}{s}\op{\widetilde A_{ij}}
 =\mathcal{O}\!\left(\frac{\sqrt D}{s}\op A\right).
\end{equation}
Thus, for $s$ sufficiently large compared with $\sqrt D$, both the dimension and the upper bound on the operator norm decrease at each subdivision. However, each additional colour costs us three more calls to the smaller circuits. How many colours can we afford if we wish to achieve a $T$ count linear in $N$?

\paragraph{\texorpdfstring{$T$}{T} count at fixed accuracy.}
To estimate the cost of a single call, suppose for the moment that we know in advance which matrix we will use and that one bit per matrix element suffices. For a matrix of dimension $z$ we would then have $s$ tables of $z^2/s$ bits each, one for each colour. By the lookup construction of Sec.~\ref{sec:mainresults}, a constant number of lookups per colour would cost us
\begin{equation}\label{eq:outline-lookup}
 \mathcal{O}\!\left(s\sqrt{\frac{z^2}{s}}\right)
 =\mathcal{O}(z\sqrt s)
\end{equation}
$T$ gates. How much do the calls to the smaller circuits contribute at the next level?

Consider again the example in Fig.~\ref{fig:cell-colours}. For each of the four colours we make three calls, each selecting among sixteen blocks. We therefore make twelve calls in all, each for a matrix of dimension $z/8$. More generally, if we make $E$ calls for matrices of dimension $z$ at one level, we make $3sE$ calls for matrices of dimension $z/D$ at the next. Denoting the number of colours at the next level by $s'$, we can now compare the two contributions to the $T$ count. Up to a common constant factor, Eq.~\eqref{eq:outline-lookup} gives
\begin{equation}\label{eq:outline-cost-ratio}
 \underbrace{E z\sqrt{s}}_{\text{current level}}
 \quad\longrightarrow\quad
 \underbrace{(3sE)\frac{z}{D}\sqrt{s'}}_{\text{next level}}
 =\frac{3\sqrt{ss'}}{D}\,E z\sqrt{s}.
\end{equation}
Since we start with a constant number of colours, the first level contributes only $\mathcal{O}(N)$ $T$ gates. If we can make the ratio $3\sqrt{ss'}/D$ in Eq.~\eqref{eq:outline-cost-ratio} less than, say, $1/2$ after a constant number of levels, summing over all levels will then give us the desired linear scaling.

To see how rapidly we can increase the number of colours with $D$, suppose we take $s$ proportional to $D^\zeta$, where $\zeta$ is a constant we are free to choose. In Sec.~\ref{sec:schedule} we roughly double the number $\log D$ of qubits we remove at each subdivision, so that we reach small matrices in only $\mathcal{O}(\log\log N)$ steps. If we doubled it exactly, we would replace $D$ by $D^2$ and hence take $s'$ proportional to $D^{2\zeta}$. The ratio in Eq.~\eqref{eq:outline-cost-ratio} would then scale as $D^{3\zeta/2-1}$, so we would like $\zeta<2/3$.

We can now see why it was important to cancel the cubic terms. Suppose, for example, that each of the $D^2$ smaller block encodings has the same error $eI$, with $e\ge0$. The array of errors then has norm $De$, so even after division by $4\kappa$ the error in the linear term is $se/4$. To compensate for this increase we rely on the decreasing upper bound on the operator norms of the targets in Eq.~\eqref{eq:overview-scale}. For a cubic error we gain three powers of $\sqrt D/s$, whereas for a fifth-order error we gain five.

\begin{table}[!htbp]
\caption{\label{tab:outline-exponents}Ratios of successive contributions to the $T$ count and the error bound when $s\propto D^\zeta$ and we replace $D$ by $D^2$ at each subdivision. We retain only powers of $D$.}
\renewcommand{\arraystretch}{1.2}
\begin{ruledtabular}
\begin{tabular}{lcc}
Quantity & Ratio at successive levels & Condition for decay \\ \hline
$T$ count & $D^{3\zeta/2-1}$ & $\zeta<2/3$ \\
Error bound with cubic terms & $D^{3/2-2\zeta}$ & $\zeta>3/4$ \\
Error bound after cancelling the cubic terms & $D^{5/2-4\zeta}$ & $\zeta>5/8$
\end{tabular}
\end{ruledtabular}
\end{table}

Multiplying these factors by $s$ gives the powers of $D$ in the last two rows of Table~\ref{tab:outline-exponents}, as we show in detail in Secs.~\ref{sec:propagation} and~\ref{sec:schedule}. The first row follows from Eq.~\eqref{eq:outline-cost-ratio}. If we retained the cubic terms, we would need $\zeta>3/4$ for the error ratio to decrease as a power of $D$, which is incompatible with the condition $\zeta<2/3$ for the $T$ count. Once we cancel the cubic terms, both ratios decrease as powers of $D$ provided
\begin{equation}\label{eq:outline-exponents}
 \frac58<\zeta<\frac23 .
\end{equation}
In Sec.~\ref{sec:schedule} we choose $\zeta=9/14$ to allow for departures from exact doubling of $\log D$.

\paragraph{Repeated lookups in the same table.}
How many bits do we actually need per matrix element in Eq.~\eqref{eq:outline-lookup}? Here the changes of basis in Eq.~\eqref{eq:outline-basis} serve a second purpose. In addition to reducing the operator norms of the blocks, they allow us to bound the mean squared magnitude of their entries. As we show in Sec.~\ref{sec:round}, by rounding the entries at the last level independently and without bias we can then achieve fixed accuracy with a constant number of bits per complex entry on average, or $\mathcal{O}(N^2)$ bits in total.

The difficulty is that we need to access the same data many times. At the last subdivision, for example, we have a table for each colour containing one bit string per block of that colour. Each string specifies the corresponding rounded matrix. In each of the three calls for this colour we look up a string, use it to control the circuit for the selected block and repeat the lookup to erase the string. Although the index in the second call may depend on the result of the first, all six lookups use the same table.

We can take advantage of this by arranging the bits of the table in a $w$-by-$w$ binary matrix $F$ and applying the controlled $Z$ gates of Sec.~\ref{sec:mainresults} to two registers in uniform superposition. This prepares the \emph{phase state}
\begin{equation}\label{eq:outline-phase}
 \ket{\phi_F}:=2^{-w}\sum_{a,b\in\{0,1\}^w}
 (-1)^{a^{\mathsf T}Fb}\ket{a,b}.
\end{equation}
Since $\ket{\phi_F}$ depends only on the table, we can prepare six copies in advance and consume one per lookup by gate teleportation~\cite{gc} as the indices become available (Sec.~\ref{sec:phase-teleportation}).

For a fixed table we could simply repeat the preparation circuit. One level up in the recursion, however, we select in superposition among circuits with the same layout but different classical data. We call the data specifying the changes of basis and the rounded matrices a \emph{program}. If $F_x$ specifies the table for a given colour in program $x$, then for the three lookups used to load the strings we need to implement
\begin{equation}\label{eq:outline-triple}
 \sum_x\alpha_x\ket x\ket0
 \longmapsto
 \sum_x\alpha_x\ket x\ket{\phi_{F_x}}^{\otimes3}.
\end{equation}
We need three more copies to erase the strings. If we specified $F_x$ separately for each copy in Eq.~\eqref{eq:outline-triple}, the number of binary coefficients would triple at every level of the recursion.

Instead, we arrange the matrices for $q^2$ programs in a $q$-by-$q$ array and additionally store the bitwise parity of each row and column~\cite{fazeli2015}. For $q=2$, for example, we can recover the top left matrix in three ways,
\begin{equation}\label{eq:outline-parity}
 \begin{aligned}
 F_{11}
 &=\underbrace{F_{11}}_{\text{stored matrix}}\\
 &=\underbrace{(F_{11}\oplus F_{12})}_{\text{stored row parity}}\oplus F_{12}\\
 &=\underbrace{(F_{11}\oplus F_{21})}_{\text{stored column parity}}\oplus F_{21}.
 \end{aligned}
\end{equation}
These expressions use disjoint sets of stored matrices. Since adding binary matrices modulo two corresponds to multiplying their phases in Eq.~\eqref{eq:outline-phase}, we can prepare all three copies using each stored matrix at most once. For general $q$ we need $q^2+2q$ matrices in place of $3q^2$. By increasing $q$ sufficiently rapidly with depth we can keep the product of the factors $1+2/q$ bounded.

Allocating a separate pair of registers to each of the $q^2$ matrices would, however, require $2q^2w$ qubits, compared with $\mathcal{O}(qw)$ for a single lookup in a table of $q^2w^2$ bits. In Sec.~\ref{sec:graph} we use induced matchings in a bipartite graph~\cite{ams} to combine many such arrays into a larger binary matrix. The arrays can share registers because the rows and columns selected for one array intersect only at its own blocks or at zeros. A single phase state for the larger matrix then suffices to prepare all the phase states needed for one call to the selected program.

In Sec.~\ref{sec:cost} we show that even with the parities and unused positions, a program of dimension $z$ requires only $\mathcal{O}(z^2)$ binary coefficients. Dividing these among $s$ colours gives phase states occupying $\mathcal{O}(z\sqrt s)$ qubits in total. We can consume them at a cost linear in their size, apart from lookups of classical instructions such as the corrections for gate teleportation. These lookups contribute only $\mathcal{O}(N)$ $T$ gates overall. We thus recover the scaling in Eq.~\eqref{eq:outline-lookup} and can implement $U$ to fixed accuracy using $\mathcal{O}(N)$ $T$ gates and $\mathcal{O}(N)$ qubits.

\paragraph{Dependence on the accuracy.}
How accurately do we need to block encode $\eta U$? We choose $\eta:=\sin(\pi/(2r))$ for a sufficiently large fixed odd integer $r$. As we show in Sec.~\ref{sec:amp}, an operator-norm error of at most $\eta\epsilon/4$ then suffices to implement $U$ to diamond-norm error $\epsilon$ by oblivious amplitude amplification using a total of $r$ calls to the block encoding and its inverse.

Given a program for a target matrix $R$, we can calculate its clean block $B$ exactly on a classical computer (Sec.~\ref{sec:compiler}). We can therefore construct a second program for $2(R-B)$. Adding half of its clean block to $B$ halves our error bound even though we construct both programs to the same fixed accuracy. Ideally, we would start with $R=2\eta U$. Repeating this procedure then gives an approximation to $\eta U$ as a linear combination of $m=\mathcal{O}(\log(1/\epsilon))$ clean blocks with weights $1/2,1/4,\ldots,1/2^m$ (Sec.~\ref{sec:fixed}). In the classical algorithm we start with a complex dyadic approximation to $2\eta U$, as described in Sec.~\ref{sec:initial-matrix}.

Although we construct the programs in succession, we can combine their block encodings by LCU with a single coherent selection among the $m$ programs, as in state preparation~\cite{rosenthal2024,gkw}. Since the circuit layout is the same for every program, we need only select which classical data the circuit accesses.

For example, arranging the $m$ possible choices of $F$ in Eq.~\eqref{eq:outline-phase} in a square array gives a binary matrix of dimension $\mathcal{O}(w\sqrt m)$. Starting with a uniform superposition over $a$ and $b$, we copy these strings into the registers for the selected block row and column, respectively, leaving all other row and column registers in state $\ket0$. Thus only the selected block contributes to the phase. Applying the phase and undoing the copies then gives us the desired phase state at a cost of $\mathcal{O}(w\sqrt m)$ $T$ gates and qubits (Sec.~\ref{sec:select-programs}).

Taking into account all the classical data we need to access, as well as the cost of preparing the superposition for the LCU, gives
\begin{equation}\label{eq:outline-cost}
 \begin{aligned}
 G_T&=\mathcal{O}\!\left(
 \underbrace{N\sqrt m}_{\text{selection among programs}}
 +\underbrace{m}_{\text{state preparation}}\right)\\
 &=\mathcal{O}\!\left(N\sqrt{\log(1/\epsilon)}+\log(1/\epsilon)\right).
 \end{aligned}
\end{equation}
Since preparing the superposition requires only $\mathcal{O}(\log m)$ qubits, the qubit count remains $\mathcal{O}(N\sqrt m)$ even when the second term dominates the $T$ count.

\paragraph{Total gate count.}
The lookup in Sec.~\ref{sec:mainresults} may require as many as $w^2$ controlled $Z$ gates. Conjugating by Hadamards on one register turns these gates into CNOTs, so that each output bit is a sum of input bits modulo two. If we divide the input bits into groups of $\lfloor\log w\rfloor$ bits each, there are at most $w$ possible partial sums within each group. Computing each sum once and reusing it for all the output bits that require it~\cite{patel} takes $\mathcal{O}(w)$ CNOTs per group, or $\mathcal{O}(w^2/\log w)$ in total (Sec.~\ref{sec:clifford}). Applying the same idea to the instruction lookups gives Eq.~\eqref{eq:main-total}.

\paragraph{Lower bounds.}
To see why these gate counts are optimal, recall that we can prepare the state $\ket{\Phi_U}$ in Eq.~\eqref{eq:intro-choi} by applying $U$ to one half of a maximally entangled state~\cite{gkw}. In Sec.~\ref{sec:lower} we show that specifying a sufficiently good approximation to this state requires $\Omega(N^2\log(1/\epsilon))$ bits in the worst case. For an adaptive circuit it suffices to describe the output on a single branch, since some sequence of measurement outcomes gives a squared overlap with $\ket{\Phi_U}$ at least as large as the average.

Listing the operations and measurement outcomes on this branch gives a lower bound on the total gate count. To bound the $T$ count, we supply a magic state for each $T$ or $T^\dagger$ gate~\cite{lowqrom,gkw}. For $N=2^n$ a stabiliser state on at most $2n+G_T$ qubits specifies the resulting map up to an overall factor. We need at most $G_T$ additional bits to specify whether each magic state supplies a $T$ or a $T^\dagger$ gate. Thus $\mathcal{O}((2n+G_T)^2)$ bits suffice to specify the branch map up to a nonzero scalar, giving $G_T=\Omega(N\sqrt{\log(1/\epsilon)})$. Applying the same argument to successive portions of the branch with at most $W$ $T$ gates each gives the tradeoff in Eq.~\eqref{eq:intro-width-tradeoff}. To obtain the additional term proportional to $\log(1/\epsilon)$ in both gate counts, we consider a single-qubit rotation and bound how small one nonzero output amplitude can be relative to another~\cite{gkw,beverland2020}.

We begin in Sec.~\ref{sec:fixed} with the reduction to fixed accuracy, since this determines what we require of the recursive construction.

\addtocontents{toc}{\protect\setcounter{proofintro}{0}}

\section{Reduction to fixed-accuracy block encodings}\label{sec:fixed}

We first show how to reduce the problem of implementing a unitary to arbitrary accuracy to that of constructing block encodings to within a constant error. As discussed in Sec.~\ref{sec:outline}, we will do so by successively correcting the error in our approximation. The important point for the complexity of our algorithm is that we can combine all the corrections using a single coherent selection among the corresponding block encodings.

\subsection{Correcting the error in a block encoding}

Suppose that, for any complex $d$-by-$d$ matrix $R_0$ of operator norm at most $c$, we can construct a block encoding of a matrix $B_0$ satisfying
\begin{equation}\label{eq:first-block}
 \op{R_0-B_0}\le \frac{c}{4},
\end{equation}
where $c$ is a small positive constant. A natural way of improving this approximation would be to apply the same procedure to the difference $R_0-B_0$ and add the result to $B_0$. The difficulty is that the error we allow in approximating $R_0-B_0$ is already as large as our bound on its norm. In particular, we could simply obtain the zero matrix as our correction.

On the other hand, since we can approximate any matrix of norm at most $c$, we can just as well approximate twice the difference. Let $B_1$ be the matrix we obtain by applying our procedure to
\begin{equation}\label{eq:first-correction}
 R_1:=2(R_0-B_0).
\end{equation}
If we now add half of $B_1$ to $B_0$, we obtain
\begin{equation}\label{eq:first-improvement}
 \op{R_0-\left(B_0+\tfrac12 B_1\right)}
 =\frac12\op{R_1-B_1}\le\frac{c}{8}.
\end{equation}
Thus, even though we have approximated $R_1$ to the same absolute accuracy as $R_0$, we have halved our bound on the error.

We can continue in this way, taking $B_j$ to be the matrix we block encode when given $R_j$ and setting
\begin{equation}\label{eq:residual}
 R_{j+1}:=2(R_j-B_j).
\end{equation}
Since $\op{R_j-B_j}\le c/4$, each new matrix $R_{j+1}$ has norm at most $c/2$ and hence satisfies the same norm bound we required of $R_0$. After $m$ applications of our procedure, successive substitution of $R_j=B_j+R_{j+1}/2$ gives
\begin{equation}\label{eq:successive-blocks}
 R_0=B_0+\frac12 B_1+\frac14 B_2+\cdots+\frac{1}{2^{m-1}}B_{m-1}
      +\frac{1}{2^m}R_m .
\end{equation}

We would now like to combine the block encodings of the $B_j$ to obtain a block encoding of an approximation to $\eta U$. As we explain in Sec.~\ref{sec:coherent-programs}, this is particularly simple if the coefficients in the linear combination are nonnegative and sum to at most one. Since the coefficients of the $B_j$ in Eq.~\eqref{eq:successive-blocks} sum to less than two, we can satisfy this condition by dividing both sides by two.

We then obtain an approximation to $R_0/2$, so we take $R_0:=2\eta U$, where we pad $U$ by the identity to dimension $d$ and choose $\eta$ as in Sec.~\ref{sec:outline} with $2\eta\le c$. Assuming for the moment that we can specify $2\eta U$ exactly, the matrix we block encode is
\begin{equation}\label{eq:ideal-correction}
 F_m:=\sum_{j=0}^{m-1}2^{-j-1}B_j
     =\eta U-\frac{R_m}{2^{m+1}},
\end{equation}
and hence
\begin{equation}\label{eq:ideal-correction-error}
 \op{F_m-\eta U}\le\frac{c}{2^{m+2}} .
\end{equation}
Thus each additional block encoding gives us one more bit of precision in our approximation to $\eta U$.

Although $R_0$ is proportional to a unitary, the difference $R_0-B_0$ need not be. This is one reason why we require a procedure for block encoding general complex matrices. Note also that the matrices $R_j$ all have the full dimension $d$ of the padded unitary. For each of them we carry out the entire recursive construction described in Sec.~\ref{sec:outline}.

\subsection{Coherent selection of the block encodings}\label{sec:coherent-programs}

We have so far denoted by $B_j$ the matrix we block encode when given $R_j$. Even for the same $R_j$, however, different choices of bases or different outcomes of the rounding at the leaves can give us different matrices $B_j$. It will therefore be useful to distinguish the target matrix from the program we choose for it.

Recall from Sec.~\ref{sec:outline} that a program $\omega$ specifies the changes of basis and the rounded matrices at the leaves. Let $V_\omega$ be the unitary implemented by this program and $B_\omega$ its clean block. Since all our programs of a given dimension $d$ use the same persistent work registers, we can use the same isometry $J_0$ to append these registers in state $\ket0$. Thus, if we choose the program $\omega_j$ for $R_j$, we have
\begin{equation}\label{eq:program-block}
 V_j:=V_{\omega_j},\qquad B_j=B_{\omega_j}=J_0^\dagger V_jJ_0 .
\end{equation}

Our classical algorithm has to construct the programs $\omega_0,\ldots,\omega_{m-1}$ in succession, since we need to know $B_j$ before we can calculate $R_{j+1}$. On the quantum computer, however, we can take advantage of the method of linear combinations of unitaries (LCU)~\cite{childswiebe2012} to block encode $F_m$ with a single coherent selection among the $m$ programs.

Let $\ket{j}_{\rm sel}$ denote the state of the selection register for which we apply $V_j$. We require these states to be orthonormal, but they need not be computational basis states. Thus, for an arbitrary state $\ket{\psi}$ of the data and persistent work qubits, we would like to implement
\begin{equation}\label{eq:program-selection}
 \mathsf{SEL}\ket{j}_{\rm sel}\ket{\psi}
 =\ket{j}_{\rm sel}\otimes V_j\ket{\psi},
 \qquad 0\le j<m .
\end{equation}

To obtain the coefficients in Eq.~\eqref{eq:ideal-correction}, we prepare the selection register in the superposition
\begin{equation}\label{eq:fixed-prep}
 \mathsf{PREP}\ket{0\cdots0}
 =\sum_{j=0}^{m-1}2^{-(j+1)/2}\ket{j}_{\rm sel}
 +2^{-m/2}\ket{\perp}_{\rm sel},
\end{equation}
where $\ket{\perp}_{\rm sel}$ is orthogonal to all the $\ket{j}_{\rm sel}$. We have written $\ket{0\cdots0}$ for the initial state of the register to distinguish it from the state $\ket{0}_{\rm sel}$ that selects $V_0$.

The coefficients of the $B_j$ sum to $1-2^{-m}$. For the remaining term of weight $2^{-m}$, corresponding to $\ket{\perp}_{\rm sel}$, we simply flip a flag qubit initially in state $\ket0$. This term therefore makes no contribution to the clean block.

Let $J$ append the selection register and the flag in addition to the work registers appended by $J_0$, with all the appended qubits initially in state $\ket0$. Undoing the state preparation after applying $\mathsf{SEL}$ then gives
\begin{equation}\label{eq:fixed-lcu}
 \begin{aligned}
 J^\dagger\mathsf{PREP}^\dagger\mathsf{SEL}\,\mathsf{PREP}\,J
 &=\sum_{j=0}^{m-1}
 \big|{}_{\rm sel}\!\bra j\mathsf{PREP}\ket{0\cdots0}\big|^2 B_j\\
 &=\sum_{j=0}^{m-1}2^{-j-1}B_j=F_m .
 \end{aligned}
\end{equation}
In Sec.~\ref{sec:coins} we show how to implement $\mathsf{PREP}$ using $\mathcal{O}(m)$ elementary operations and $\mathcal{O}(\log m)$ qubits when $m\ge4$ is a power of two. Since we are free to choose the number of corrections, we can always satisfy this condition.

Since our circuits use intermediate measurements, some care is needed when implementing $\mathsf{SEL}$. In particular, it is insufficient to show that we can correctly implement each of the $V_j$ individually. To see why, suppose that for a particular sequence of measurement outcomes we implement $-V_1$ in place of $V_1$, leaving all the other $V_j$ unchanged. If we were simply applying $V_1$, the minus sign would be an irrelevant global phase. In Eq.~\eqref{eq:fixed-lcu}, however, it would cause us to subtract the first correction $B_1/4$ instead of adding it.

We therefore need to preserve the relative amplitudes and phases of the terms in the superposition for every possible sequence of measurement outcomes. More generally, let $V$ denote the unitary we wish to implement and let $K_h$ map the input to the unnormalised output after we have applied the corrections for the measurement record $h$. We will show that our implementation satisfies
\begin{equation}\label{eq:record}
 K_h=\gamma_h V,\qquad \gamma_h\ge0,\qquad \sum_h\gamma_h^2=1.
\end{equation}
For example, when implementing $\mathsf{SEL}$ on a superposition of the $m$ program labels, we then have
\begin{equation}\label{eq:record-superposition}
 K_h\left(\sum_{j=0}^{m-1}\ket{j}_{\rm sel}\otimes\psi_j\right)
 =\gamma_h\sum_{j=0}^{m-1}\ket{j}_{\rm sel}\otimes V_j\psi_j ,
\end{equation}
where the vectors $\psi_j$ need not be normalised and may include a reference register. We have omitted the unchanged flag and the identity on the reference register. Since the same factor $\gamma_h$ multiplies every term, the probability $\gamma_h^2$ of obtaining $h$ is independent of the selected program and the relative amplitudes and phases are preserved.

For oblivious amplitude amplification we also need to implement $\mathsf{SEL}^\dagger$. By the time we apply it, the persistent work qubits may no longer be in state $\ket0$. We therefore require Eq.~\eqref{eq:record} to hold on arbitrary inputs to all the registers, both for $\mathsf{SEL}$ and for $\mathsf{SEL}^\dagger$. To implement the adjoint we invert the logical operations in reverse order using freshly prepared auxiliary states, so there is no need to undo any measurements.

In Eq.~\eqref{eq:program-selection} we allowed the states $\ket j_{\rm sel}$ to be any orthonormal states. To construct the selection circuit, we first consider the usual binary encoding of $j$ in a register of $\lceil\log m\rceil$ qubits. In Sec.~\ref{sec:coins} we show how to compute this index from the selection register we use for the LCU.

When we apply the construction recursively, we will also need to choose coherently whether to apply the selected unitary, its adjoint or the identity. We therefore allow a control register of constant size in addition to the program index. For a list of $m$ programs specifying $V_0,\ldots,V_{m-1}$, we write
\begin{equation}\label{eq:binary-selection}
 \mathsf{SEL}_{\rm bin}:=\sum_{j,a}\ket{j,a}\bra{j,a}\otimes V_j^{(a)},
 \qquad V_j^{(a)}\in\{V_j,V_j^\dagger,I\}\quad (j<m),
\end{equation}
where $a$ denotes the control setting. The same program may occur more than once in the list. The sum runs over all basis states of the two registers, with $V_j^{(a)}=I$ for $j\ge m$ or an unused control setting. We can also specify the operation for each $j$ in advance, in which case it is independent of $a$ on the valid settings.

\subsection{Cost of coherent selection}\label{sec:fixed-complexity}

We have seen that a single application of $\mathsf{SEL}$ suffices to block encode $F_m$. To determine the complexity of our algorithm, we therefore need to know how much it costs to select coherently among the $m$ block encodings.

Suppose, for example, that we could apply each $V_j$ controlled by a single qubit using $\mathcal{O}(d)$ $T$ gates. Given the program index in binary, we could compute a string of $m$ bits with a single one in the selected position. We would then apply each $V_j$ controlled by the $j$th bit and uncompute the string. Although computing and uncomputing the string requires only $\mathcal{O}(m)$ $T$ gates (Sec.~\ref{sec:qrom}), applying the $m$ controlled unitaries in succession would give us a $T$ count of $\mathcal{O}(dm)$.

\begin{samepage}
However, since all the programs have the same circuit layout, we can instead use the program index to select which classical data a single circuit accesses. Our main technical result, stated in the following proposition, is that we can construct the individual block encodings to within a constant error and coherently select among $m$ of them using a total of $\mathcal{O}(d\sqrt m)$ $T$ gates. Furthermore, we can achieve this scaling while satisfying the requirements on intermediate measurements and adjoints discussed in Sec.~\ref{sec:coherent-programs}.

\begin{proposition}[Fixed-accuracy programs]
Let $c:=2^{-10}$\label{prop:fixed} and $d_0:=2^{4095}$. For each power of two $d\ge d_0$ there is a family of programs with a common circuit layout and a common isometry $J_0$ that appends the persistent work qubits in state $\ket0$. This family has the following properties.\par\nobreak

\textup{(i) \textbf{Approximation.}} For every complex $d$-by-$d$ matrix $A$ with $\op A\le c$, there is a program $\omega$ in the family such that
\begin{equation}\label{eq:fixed}
 B_\omega=J_0^\dagger V_\omega J_0,\qquad \op{B_\omega-A}\le\frac c4 .
\end{equation}

\textup{(ii) \textbf{Coherent selection.}} For any list of $m\ge1$ programs in the family, we can implement $\mathsf{SEL}_{\rm bin}$ so that Eq.~\eqref{eq:record} holds on arbitrary inputs. For every measurement record the circuit simultaneously achieves
\begin{align}
 G_T,W&=\mathcal{O}(d\sqrt m),\label{eq:select}\\
 G&=\mathcal{O}\!\left(\frac{d^2m}{\log(2+dm)}\right).\label{eq:select-total}
\end{align}

\textup{(iii) \textbf{Classical compilation.}} For a complex dyadic $A$ as in \textup{(i)}, we can find $\omega$ and its exact complex dyadic clean block $B_\omega$ in an expected number of bit operations polynomial in $d$ and the maximum bit length of the input numerators and denominators. Given the programs in \textup{(ii)}, we can construct the circuit in time polynomial in $d$ and $m$. The classical computation during execution also takes polynomial time in $d$ and $m$ for every measurement record.
\end{proposition}
\end{samepage}

Before proceeding with the proof, let us see how Proposition~\ref{prop:fixed} gives us the $T$ count in Theorem~\ref{thm:main}. Given the matrix $\widetilde U$ in Theorem~\ref{thm:compile}, we can calculate a complex dyadic approximation $R_0$ to $2\eta U$ with $\op{R_0}\le c$. Since the blocks we subtract in Eq.~\eqref{eq:residual} are themselves complex dyadic matrices, we can then calculate all subsequent $R_j$ exactly. In Sec.~\ref{sec:uniform} we show that, even allowing for the error in $R_0$ and the effect of amplitude amplification, $m=\mathcal{O}(\log(1/\epsilon))$ programs suffice to achieve the diamond-norm error in Eq.~\eqref{eq:diamond}.

In addition to the $\mathcal{O}(d\sqrt m)$ $T$ gates for the selection, we use $\mathcal{O}(m)$ elementary operations to prepare and unprepare the superposition in Eq.~\eqref{eq:fixed-prep}. For oblivious amplitude amplification we need only a constant number of applications of $\mathsf{PREP}^\dagger\mathsf{SEL}\,\mathsf{PREP}$ and its adjoint, together with a constant number of reflections. Since each reflection can be implemented using a number of elementary operations linear in the width, the reflections add only $\mathcal{O}(d\sqrt m)$ $T$ gates. Thus the overall $T$ count is $\mathcal{O}(d\sqrt m+m)$. Taking $d$ to be the smallest power of two with $d\ge\max\{N,d_0\}$ gives $d=\mathcal{O}(N)$, so we obtain the upper bound in Eq.~\eqref{eq:main}.

We prove the approximation guarantee in part~(i) of Proposition~\ref{prop:fixed} in Secs.~\ref{sec:local} and~\ref{sec:round} and analyse the cost of coherent selection in Secs.~\ref{sec:batch} and~\ref{sec:cost}. In Sec.~\ref{sec:compiler} we give our classical algorithm for constructing the programs. Proposition~\ref{prop:successive-compilation} bounds the cost of finding all $m$ programs in succession. Readers primarily interested in how the complexity depends on the accuracy can proceed directly to Sec.~\ref{sec:uniform}, taking Propositions~\ref{prop:fixed} and~\ref{prop:successive-compilation} for granted.

\section{Recursive construction of the block encoding}\label{sec:local}

In Sec.~\ref{sec:fixed} we showed that to implement $U$ to arbitrary accuracy it suffices to construct block encodings of general complex matrices to within a constant error. We now begin the proof of Proposition~\ref{prop:fixed} by showing how to reduce this problem to that of block encoding matrices of smaller dimension.

Recall from Eq.~\eqref{eq:outline-direct} that if we divide a matrix $A$ into a $D$-by-$D$ array of blocks $A_{ij}$ and can coherently select among block encodings of the $A_{ij}$, we can readily obtain a block encoding of $A/D$. Since we would like to block encode $A$, we could compensate for the factor of $1/D$ by constructing block encodings of $D A_{ij}$ instead.

The difficulty with this approach is that the matrices we need to block encode may increase in norm as we proceed down the recursion. Suppose, for example, that we could distribute the entries of $A$ over the blocks in such a way that all the $A_{ij}$ have norm $\op A/\sqrt D$. Even in this favourable case we would have
\begin{equation}\label{eq:local-direct-norm}
 \op{D A_{ij}}=D\frac{\op A}{\sqrt D}=\sqrt D\,\op A .
\end{equation}
Thus, although we have reduced the dimension of the matrix by a factor of $D$, we have increased its norm by a factor of $\sqrt D$. Clearly, we cannot continue doing this indefinitely, since the norm of a block of a unitary matrix cannot exceed one.

Here we show how to reduce the normalisation from $D$ to $4D/s$ by dividing the blocks into $s$ sets, which we refer to as colours. In the above example the matrices we would need to block encode would then have norm
\begin{equation}\label{eq:local-colour-norm}
 \op{\frac{4D}{s}A_{ij}}=\frac{4\sqrt D}{s}\op A .
\end{equation}
Hence, by choosing $s>4\sqrt D$, we can arrange for both the dimension and the norm of the matrices to decrease at each level of the recursion.

The price we pay for this improvement is that even if we have exact block encodings of the smaller matrices, we generally introduce an error in combining them. This is because we obtain the sum of the contributions from the different colours by multiplying matrices close to the identity. As illustrated in Eq.~\eqref{eq:outline-sum}, the linear terms in such a product give us the desired sum, whereas the higher-order terms contribute to the error. By taking a suitable off-diagonal block of the product we can eliminate all terms of even degree. We will then show how to cancel the cubic terms by taking a linear combination of four such products, so that the remaining error is of fifth order.

To state our result for a single step of the recursion, suppose we are given a $D$-by-$D$ array of programs for unitaries $V_{ij}$, each with a clean block $C_{ij}$ of dimension $b$. We refer to each position $(i,j)$ in this array as a \emph{cell}. Arranging the clean blocks in the corresponding cells gives us a matrix $C_{\rm arr}:=[C_{ij}]$ of dimension $z:=Db$.

In choosing the number of colours we need to take into account that, although increasing $s$ allows us to reduce the normalisation of our block encoding, it also increases the number of calls we need to make to the smaller programs. The following lemma gives the resulting tradeoff, together with a bound on the error introduced in a single step of the recursion.

\begin{lemma}[Recursive block encoding]\label{lem:remainder}
Let $D$, $b$ and $s$ be powers of two with $s\le D$. Suppose that the programs for the $V_{ij}$ use the same work register and that we can coherently select among them, their adjoints and the identity as in Sec.~\ref{sec:coherent-programs}. Define
\begin{equation}\label{eq:local-linear}
 \widehat A:=\frac{s}{4D}C_{\rm arr},\qquad r_s:=1+\log s .
\end{equation}
We can partition the $D^2$ programs into $s$ sets of $D^2/s$ programs each and construct a circuit using three coherent selections from each set. The clean block $K$ of this circuit satisfies
\begin{equation}\label{eq:local-bound}
 \op{K-\widehat A}\le\frac{256}{105}\,r_s^4(2\op{\widehat A})^5,
\end{equation}
provided that
\begin{equation}\label{eq:local-hypothesis}
 4r_s\op{\widehat A}\le\frac12 .
\end{equation}
\end{lemma}

To see how we will use this lemma, suppose for the moment that we can construct the smaller programs such that
\begin{equation}\label{eq:local-ideal}
 C_{ij}=\frac{4D}{s}A_{ij}.
\end{equation}
We then have $\widehat A=A$, so that, provided $4r_s\op A\le1/2$, Lemma~\ref{lem:remainder} gives us a block encoding of $A$ with error
\begin{equation}\label{eq:local-order}
 \mathcal{O}\!\left((1+\log s)^4\op A^5\right).
\end{equation}
In practice, the smaller programs will themselves introduce errors, which we take into account in Sec.~\ref{sec:round}. For now, we are concerned only with the error introduced in combining their block encodings.

\subsection{Block-sparse decomposition}\label{sec:cell-colours}

The first step in proving Lemma~\ref{lem:remainder} is to decompose $C_{\rm arr}$ into a sum of $s$ matrices, each of which has only $D/s$ potentially nonzero blocks in each block row and column. As we will see, this allows us to reduce the normalisation required to block encode each of these matrices from $D$ to $D/s$.

For $s=2$ we can use the decomposition in Eq.~\eqref{eq:outline-two-colours}, where we now take each of the four blocks to be a quadrant of $C_{\rm arr}$ containing $(D/2)^2$ cells. For the diagonal quadrants the first bit of the output block index $i$ is the same as that of the input block index $j$, whereas for the off-diagonal quadrants we simply flip this bit. In either case we need only prepare and erase a uniform superposition over the remaining $\log D-1$ bits, so the normalisation is $D/2$.

More generally, we choose the number of colours $s\le D$ to be a power of two and divide the block rows and columns into $s$ groups of $\kappa=D/s$ each. We specify a row by its group $g$ and its position $u$ within the group. For colour $t$, we take the column group to be the bitwise XOR of $g$ and $t$. The cells of this colour are therefore
\begin{equation}\label{eq:cell}
 (i,j)=\big((g,u),(g\oplus t,v)\big),
 \qquad 0\le g<s,\qquad 0\le u,v<\kappa .
\end{equation}
The choice of the bitwise XOR will also be useful in bounding the error in our approximation. As we show in Sec.~\ref{sec:ordered-error}, it allows us to introduce certain signs in the sum over colours simply by changing the signs of entire block rows and columns.
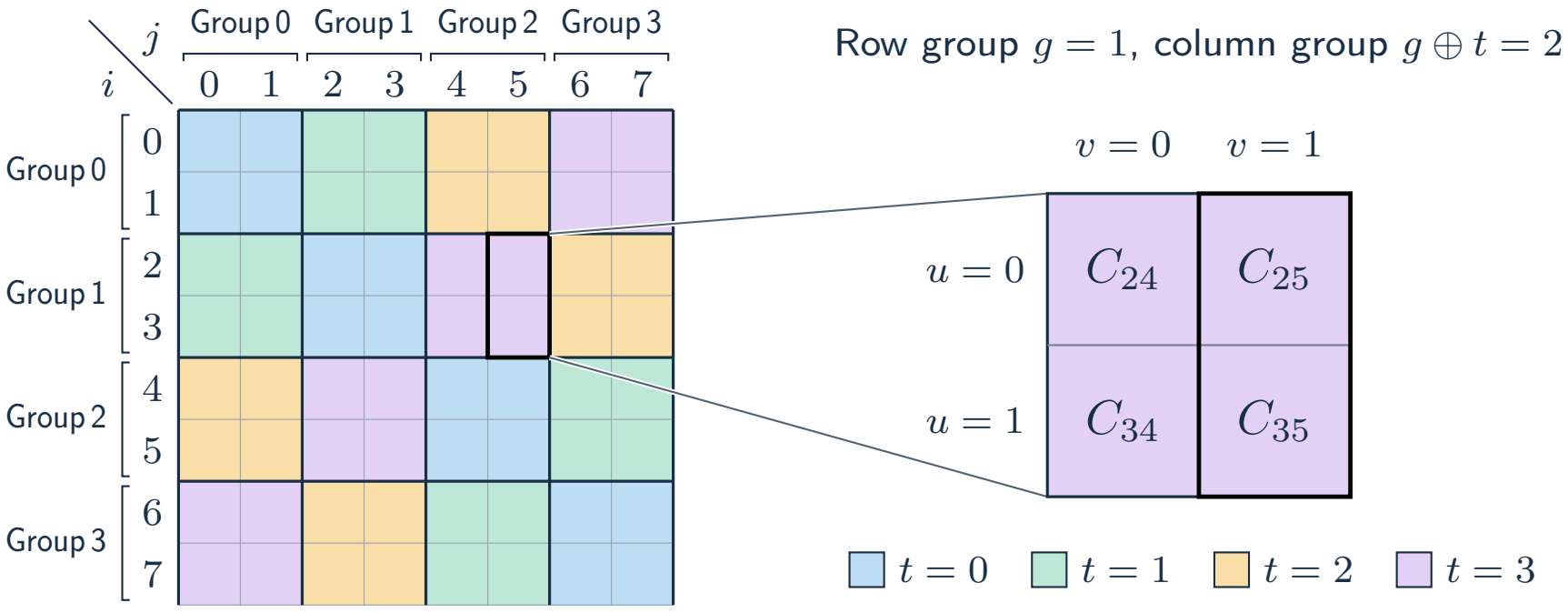
\begin{figure}[!htbp]
\centering
\begin{tikzpicture}[x=4.5mm,y=4.5mm,
  every node/.style={inner sep=0pt,font=\footnotesize,text=navyink},
  grp/.style={xscale=.88,font=\sffamily\scriptsize}]
\definecolor{navyink}{HTML}{182F46}
\definecolor{cell0}{HTML}{BCDDF3}
\definecolor{cell1}{HTML}{BDE7D6}
\definecolor{cell2}{HTML}{F9DEA8}
\definecolor{cell3}{HTML}{E2D1F5}

% Colour of each pair of row and column groups.
\foreach \r/\rowcols in {0/{0,1,2,3},1/{1,0,3,2},
                          2/{2,3,0,1},3/{3,2,1,0}}{
  \foreach \t [count=\c from 0] in \rowcols
    \fill[cell\t] (2*\c,-2*\r) rectangle ++(2,-2);
}

% Matrix grid.
\draw[navyink!45,very thin,step=4.5mm] (0,0) grid (8,-8);
\draw[navyink,semithick,step=9mm] (0,0) grid (8,-8);

% Row and column indices.
\foreach \n in {0,...,7}{
  \node at (\n+.5,.42) {$\n$};
  \node at (-.42,-\n-.5) {$\n$};
}
\draw[navyink,thin] (-1.45,1.45)--(-.1,.1);
\node at (-1.14,.42) {$i$};
\node at (-.42,1.14) {$j$};

% Row and column groups.
\foreach \g in {0,...,3}{
  \draw[navyink,thin]
    (2*\g+.08,.79)--++(0,.12)--++(1.84,0)--++(0,-.12);
  \draw[navyink,thin]
    (-.79,-2*\g-.08)--++(-.12,0)--++(0,-1.84)--++(.12,0);
  \node[grp] at (2*\g+1,1.38) {Group\,\g};
  \node[grp,anchor=east] at (-1.15,-2*\g-1) {Group\,\g};
}

% The two cells of colour 3 in column 5.
\draw[black,line width=.9pt] (5,-2) rectangle (6,-4);

% Enlarge the four cells in row group 1 and column group 2.
\draw[navyink!75,thin,preaction={draw=white,line width=1.1pt}]
  (6,-2)--(14.05,-1.35) (6,-4)--(14.05,-6.25);
\node[font=\sffamily\footnotesize] at (16.5,1.03)
  {Row group $g=1$, column group $g\oplus t=2$};
\filldraw[fill=cell3,draw=navyink,semithick]
  (14.05,-1.35) rectangle (18.95,-6.25);
\draw[navyink!60,thin] (14.05,-3.8)--(18.95,-3.8);
\draw[black,line width=.9pt]
  (16.5,-1.35) rectangle (18.95,-6.25);
\foreach \n in {0,1}{
  \node at (15.275+2.45*\n,-.55) {$v=\n$};
  \node[anchor=east] at (13.7,-2.575-2.45*\n) {$u=\n$};
}
\foreach \u/\i in {0/2,1/3}
  \foreach \v/\j in {0/4,1/5}
    \node[font=\normalsize] at
      (15.275+2.45*\v,-2.575-2.45*\u) {$C_{\i\j}$};

% Legend.
\foreach \t in {0,...,3}{
  \filldraw[fill=cell\t,draw=navyink,thin]
    (10.85+2.95*\t,-7.15) rectangle ++(.56,-.56);
  \node[anchor=west] at (11.63+2.95*\t,-7.43) {$t=\t$};
}
\end{tikzpicture}
\caption{\label{fig:cell-colours}
Colouring of a $D$-by-$D$ array of blocks for $D=8$ and $s=4$. Each square
represents a $b$-by-$b$ matrix $C_{ij}$. We divide the rows and columns into
four groups of two and assign each cell a colour $t$ given by the bitwise
XOR of its row and column groups. Each colour occurs exactly $\kappa=D/s=2$
times in every row and column. The enlargement shows the cells of colour
$t=3$ in row group $1$ and column group $2$. For an input with block index
$j=5$, the input register specifies the column position $v=1$, while the
uniform superposition over $u=0,1$ supplies the two possible output indices
$i=2,3$. The corresponding cells are outlined in black.}
\end{figure}

We denote by $C_t$ the matrix obtained by retaining the cells of colour $t$ and setting all other cells to zero. An example of this colouring for $D=8$ and $s=4$ is shown in Fig.~\ref{fig:cell-colours}. Consider, for example, the action of $C_3$ on an input with block index $j=5$. Since the input belongs to group 2, the output must belong to group $2\oplus3=1$, so the only possible output indices are $i=2$ and $i=3$.

More generally, for each input index we have $\kappa$ possible output indices and vice versa. We can therefore obtain a block encoding of $C_t/\kappa$ by preparing and erasing a uniform superposition over only $\kappa$ indices.

To eliminate the even-order terms when we subsequently combine the different colours, it will be convenient to work with Hermitian dilations. More precisely, we construct a unitary $Q_t$ with clean block
\begin{equation}\label{eq:h}
 \frac{1}{\kappa}\mathcal H(C_t),\qquad
 \mathcal H(X):=\begin{pmatrix}0&X\\X^\dagger&0\end{pmatrix}.
\end{equation}
We refer to the additional qubit used for the Hermitian dilation as the \emph{sector qubit}, with sectors zero and one corresponding to its two computational basis states.

To implement $Q_t$ with a single call to the smaller programs, we would like to use the same label for a cell irrespective of whether we apply $V_{ij}$ or $V_{ij}^\dagger$. We can do so by appending a second position register of $\log\kappa$ qubits. In the following we write the sector qubit first, followed by the group index, the position within the group and the additional position register. Omitting the $b$-dimensional data register and the work qubits of the smaller programs, we perform the preparation
\begin{equation}\label{eq:cell-prep}
 \begin{aligned}
 \ket{0,g,u,0}&\longmapsto
    \frac{1}{\sqrt\kappa}\sum_{v=0}^{\kappa-1}\ket{0,g,u,v},\\
 \ket{1,g\oplus t,v,0}&\longmapsto
    \frac{1}{\sqrt\kappa}\sum_{u=0}^{\kappa-1}\ket{1,g,u,v}.
 \end{aligned}
\end{equation}
That is, we apply Hadamards to the appended register and, in sector one, XOR $t$ into the group register and swap the two position registers. In both cases $(g,u,v)$ now specifies the cell $(i,j)$ in Eq.~\eqref{eq:cell}. Controlled on this label, we apply
\begin{equation}\label{eq:cell-unitary}
 \ket{0}\bra{1}\otimes V_{ij}+\ket{1}\bra{0}\otimes V_{ij}^\dagger
\end{equation}
where $V_{ij}$ acts on the data and work registers omitted in Eq.~\eqref{eq:cell-prep}. We then undo the preparation to obtain $Q_t$. Since the operation in Eq.~\eqref{eq:cell-unitary} is its own inverse, so is $Q_t$.

For a given input $j$ in sector one and output $i$ in sector zero, the two superpositions in Eq.~\eqref{eq:cell-prep} have precisely one label $(g,u,v)$ in common if $(i,j)$ has colour $t$, and none otherwise. In the former case the preparation and its inverse each contribute a factor of $1/\sqrt\kappa$, giving the desired block $C_{ij}/\kappa$. In the reverse direction we obtain $C_{ij}^\dagger/\kappa$, even if the programs for $(i,j)$ and $(j,i)$ are completely unrelated.

Returning to the example in Fig.~\ref{fig:cell-colours}, suppose we apply $Q_3$ to $\ket1\ket5\ket{\psi}$, where $\ket{\psi}$ is the state of the $b$-dimensional data register and the work qubits are initially in state $\ket0$. Since $\kappa=2$, the component in which the additional position register and the work qubits of the smaller programs return to zero is
\begin{equation}\label{eq:colour-example}
 \frac12\ket0\left(
 \ket2\otimes C_{25}\ket{\psi}
 +\ket3\otimes C_{35}\ket{\psi}\right),
\end{equation}
where we have omitted these zero registers. The two terms correspond to the two cells outlined in black in Fig.~\ref{fig:cell-colours}.

For the gate count it will be important that for a given colour there are only $s\kappa^2=D^2/s$ possible labels $(g,u,v)$ for the selected call, irrespective of the initial state of the additional position register.

\subsection{Combining the block-sparse matrices}\label{sec:product-encodings}

If we simply used LCU to average the $s$ matrices $C_t/\kappa$, we would recover the original normalisation $s\kappa=D$, as in Eq.~\eqref{eq:outline-average}. We therefore use the observation in Eq.~\eqref{eq:outline-sum} that we can add the contributions from the different colours to first order by multiplying matrices close to the identity.

It is convenient to write
\begin{equation}\label{eq:assemblyB}
 B:=\frac{C_{\rm arr}}{2\kappa}=2\widehat A,\qquad B_t:=\frac{C_t}{2\kappa},
 \qquad Y_t=\mathcal H(B_t),
\end{equation}
so that the clean block of $Q_t$ is $2Y_t$. Let $\mathsf{LCU}$ denote the unitary obtained by using two Hadamards to prepare a uniform superposition, selecting among $I,I,\ii Q_t$ and $\mathsf{X}_f$, and undoing the Hadamards. Its clean block is
\begin{equation}\label{eq:colour-average}
 F:=\frac{I+I+2\ii Y_t+0}{4}=\frac{I+\ii Y_t}{2}.
\end{equation}
Here $\mathsf{X}_f$ flips a flag qubit $f$ initially in state $\ket0$.

We still have an overall factor of $1/2$ in Eq.~\eqref{eq:colour-average}, which would give us a factor of $2^{-s}$ if we were to multiply the clean blocks for all $s$ colours. Fortunately, for $Y_t=0$ a single step of oblivious amplitude amplification takes the amplitude $1/2$ to one. To see what happens for nonzero $Y_t$, let $\Pi$ project onto the subspace in which the work qubits of $\mathsf{LCU}$ are all zero and let $S:=I-2\Pi$. The sector qubit is part of the data and is therefore excluded from this test. Expanding the two reflections in $-\mathsf{LCU}\,S\,\mathsf{LCU}^\dagger S\,\mathsf{LCU}$ gives the clean block
\begin{equation}\label{eq:three}
 \begin{aligned}
 \mathcal P(Y_t)&:=3F-4FF^\dagger F\\
       &=(I+\ii Y_t)(I-Y_t^2/2).
 \end{aligned}
\end{equation}
To see why we introduced the phase $\ii$ in Eq.~\eqref{eq:colour-average}, suppose we had used $Q_t$ in place of $\ii Q_t$. We would then have obtained $F_0:=(I+Y_t)/2$, so that the amplification step would give
\begin{equation}\label{eq:amplify-real}
 \begin{aligned}
 3F_0-4F_0F_0^\dagger F_0
 &=3F_0-4F_0^3\\
 &=I-\frac32Y_t^2-\frac12Y_t^3.
 \end{aligned}
\end{equation}
Thus we would have cancelled precisely the linear term we wish to retain. With the phase $\ii$, on the other hand, the linear terms in $FF^\dagger$ cancel, giving $FF^\dagger=(I+Y_t^2)/4$ and hence Eq.~\eqref{eq:three}. We thus obtain $I+\ii Y_t$ to first order with three calls to $Q_t$, one for each application of $\mathsf{LCU}$ or $\mathsf{LCU}^\dagger$.

We can now multiply the $\mathcal P(Y_t)$ in order of increasing $t$. Since each occurrence of $Y_t$ changes the sector, only terms of odd degree contribute to the block taking sector one to sector zero, which we denote by the subscript $01$. Removing the phase $\ii$ of the linear term, we obtain
\begin{equation}\label{eq:odd}
 \F(B):=-\ii\,[\mathcal P(Y_{s-1})\cdots \mathcal P(Y_0)]_{01}.
\end{equation}
To first order this gives $\sum_t B_t=B$, since we can take the linear term from any one factor and the identity from all the others. We explain in Sec.~\ref{sec:implement-product} how to obtain the product of the clean blocks while reusing the work qubits for successive colours.

\subsection{Cancellation of the cubic terms}\label{sec:cubic-cancellation}

By taking the product in Eq.~\eqref{eq:odd}, we have obtained a normalisation of $2\kappa$, which is even better than the $4\kappa$ required in Lemma~\ref{lem:remainder}. However, the error in our approximation is in general only third order. We now show how to take advantage of the additional factor of two we can afford in the normalisation to reduce the error to fifth order.

To see the form of the error in Eq.~\eqref{eq:odd}, consider first the case of a single colour. Substituting Eq.~\eqref{eq:three} into Eq.~\eqref{eq:odd} gives
\begin{equation}\label{eq:one-colour}
 \F(B)=B-\frac12 BB^\dagger B .
\end{equation}
With several colours we also obtain cubic terms involving different matrices, such as $B_2B_1^\dagger B_0$.

The cubic error in Eq.~\eqref{eq:one-colour} may appear quite small. Recall, however, that the matrix we have just block encoded may itself form one cell of a larger matrix at the next step. If, for example, all $D^2$ cells had the same error $eI_b$, the array of errors would have norm $De$. We would therefore like to eliminate the cubic error without increasing the number of calls to the smaller circuits.

A simple way of cancelling all the cubic terms is to consider the product in Eq.~\eqref{eq:odd} at two different scales. For example, replacing $B$ by $2B$ doubles the linear term but multiplies every cubic term by eight, irrespective of which colours occur in it. We do not need the matrices for different colours to commute.

Since $B=2\widehat A$, the linear term we now want is $B/2$. The resulting normalisation $4\kappa$ is a power of two, so compensating for it preserves finite binary expansions in the classical computation of Sec.~\ref{sec:compiler}.

Suppose we give $\F(B)$ and $\F(2B)$ weights $w_1$ and $w_2$, respectively. To obtain $B/2$ to first order and cancel the cubic terms we require
\begin{equation}\label{eq:two-scales}
 w_1+2w_2=\frac12,\qquad w_1+8w_2=0 .
\end{equation}
Solving these equations gives $w_1=2/3$ and $w_2=-1/12$. The difficulty with these weights is that we cannot obtain them simply by preparing a uniform superposition with Hadamards and assigning a suitable number of basis states to each term. For this purpose we would like the weights themselves to be dyadic rationals.

To see what other scales are readily available to us, recall that the fourth operation in the LCU construction of Eq.~\eqref{eq:colour-average} merely flips a flag. If we were to use a second copy of $\ii Q_t$ in its place, we would double the term involving $Y_t$, as required to obtain $\F(2B)$. We can also change the relative phase of the two off-diagonal blocks of $Q_t$ by applying a Pauli $\mathsf{Z}$ to the sector qubit after applying $Q_t$. In particular, writing $\mathsf{Z}_{\rm sec}$ for this Pauli operator, we have
\begin{equation}\label{eq:complex-scales}
 \ii \mathcal H(B_t)\mp \mathsf{Z}_{\rm sec}\mathcal H(B_t)
 =\begin{pmatrix}0&(\ii\mp1)B_t\\(\ii\pm1)B_t^\dagger&0\end{pmatrix}
 =\ii \mathcal H((1\pm\ii)B_t).
\end{equation}
Thus we can obtain the clean block $(I+\ii\mathcal H(\lambda B_t))/2$ for four choices of $\lambda$. We keep the first three operations $I,I,\ii Q_t$ fixed and define the fourth operation $R_t(\lambda)$ by
\begin{equation}\label{eq:four}
 R_t(1):=\mathsf{X}_f,\qquad
 R_t(2):=\ii Q_t,\qquad
 R_t(1\pm\ii):=\mp\mathsf{Z}_{\rm sec}Q_t .
\end{equation}

If we use the same $\lambda$ for all the colours, the amplification and multiplication in Eqs.~\eqref{eq:three} and~\eqref{eq:odd} then give us $\F(\lambda B)$. To determine how the cubic terms change for complex $\lambda$, recall that in going from sector one to sector zero we apply $\lambda B_t$, whereas in the opposite direction we apply $\bar\lambda B_t^\dagger$. Thus a typical cubic term transforms as
\begin{equation}\label{eq:scaled-cubic}
 (\lambda B_2)(\lambda B_1)^\dagger(\lambda B_0)
 =\lambda|\lambda|^2 B_2B_1^\dagger B_0 .
\end{equation}
More generally, a term of degree $2\nu+1$ contains $\nu+1$ forward factors and $\nu$ adjoints, so that it acquires a factor of $\lambda|\lambda|^{2\nu}$.

Since the two additional scales are complex conjugates, it is natural to give them equal weights. In fact, if we give all three scales $2,1+\ii,1-\ii$ the same weight $-w$, their contributions to the linear and cubic coefficients are $-4w$ and $-12w$, respectively, since
\begin{equation}
 2+(1+\ii)+(1-\ii)=4,\qquad
 2\cdot 4+(1+\ii)\cdot 2+(1-\ii)\cdot 2=12 .
\end{equation}
With weight $w_1$ for $\lambda=1$, we therefore require
\begin{equation}\label{eq:scale-weights}
 w_1-4w=\frac12,\qquad w_1-12w=0 .
\end{equation}
This gives $w_1=12/16$ and $w=1/16$, so we take
\begin{equation}\label{eq:rich}
 \G(B):=\frac{12\F(B)-\F(2B)-\F((1+\ii)B)-\F((1-\ii)B)}{16}.
\end{equation}
The linear term in this expression is
\begin{equation}\label{eq:alpha}
 \frac B2=\alpha C_{\rm arr}=\widehat A,\qquad
 \alpha:=\frac{1}{4\kappa}=\frac{s}{4D},
\end{equation}
and all remaining terms have degree at least five.

\subsection{Circuit implementation}\label{sec:implement-product}

It remains to show that we can implement the linear combination in Eq.~\eqref{eq:rich} with only three selected calls to the smaller programs per colour. If we were to implement each of the four products separately, we would require twelve such calls per colour. However, the circuits for the four products differ only in the choice of the fourth operation in Eq.~\eqref{eq:four}, which allows us to select among them in superposition.

In Sec.~\ref{sec:compiler} we will need to calculate the clean block of the resulting circuit on a classical computer in order to decide whether the approximation is sufficiently accurate. We therefore give the clean block explicitly in the following lemma, without making any assumption about the size of the error.

\begin{lemma}[Clean block of the recursive circuit]\label{lem:exact-recursive}
Let $D$, $b$ and $s$ be powers of two with $s\le D$. Suppose we can coherently select among the $V_{ij}$, their adjoints and the identity on a common work register as in Lemma~\ref{lem:remainder}. Colour the cells as in Sec.~\ref{sec:cell-colours}. Using three coherent selections among the $D^2/s$ programs of each colour, we can implement a circuit whose clean block is
\begin{equation}\label{eq:local-B}
 K=\G(B)=\G(2\widehat A),\qquad
 B=\frac{C_{\rm arr}}{2\kappa}=2\widehat A .
\end{equation}
In particular, we do not require the bound on $\op{\widehat A}$ in Eq.~\eqref{eq:local-hypothesis}.
\end{lemma}

\begin{proof}
We would like to reuse the same work qubits for successive colours. To see why this requires some care, fix one of the four values of $\lambda$ in Eq.~\eqref{eq:four} and let $M_t$ denote the unitary obtained by applying one step of oblivious amplitude amplification for colour $t$. Thus, writing $\mathsf{LCU}_t$ for $\mathsf{LCU}$ with the fourth operation chosen according to $\lambda$, we have
\begin{equation}\label{eq:amplified-colour}
 M_t:=-\mathsf{LCU}_t S \mathsf{LCU}_t^\dagger S \mathsf{LCU}_t .
\end{equation}
Recall that $S=I-2\Pi$, where $\Pi$ projects onto the subspace in which all the work qubits of $\mathsf{LCU}_t$ are zero. We refer to these qubits as the \emph{signal qubits}. These comprise the two qubits used to select among the four operations in $\mathsf{LCU}_t$, the flag $f$, the additional position register in Eq.~\eqref{eq:cell-prep} and the work qubits of the smaller program. In particular, the reflection $S$ acts on neither the four qubits selecting the scale $\lambda$ nor the flag used to exclude the unused term in the linear combination.

Consider, for example, the first two colours when $s\ge2$. If we simply apply $M_0$ followed by $M_1$ using the same signal qubits, we obtain
\begin{equation}\label{eq:signal-return}
 \Pi M_1M_0\Pi
 =\underbrace{\Pi M_1\Pi M_0\Pi}_{\text{desired product}}
 +\underbrace{\Pi M_1(I-\Pi)M_0\Pi}_{\text{unwanted contribution}} .
\end{equation}
The second term is the contribution from the component on which the signal qubits are nonzero after $M_0$ but return to zero after $M_1$. We could exclude this contribution by using fresh signal qubits for each colour. Adapting the compression technique of Refs.~\cite{lowwiebe2018,fang2023}, we can instead keep track of the first colour $t$ for which the signal qubits fail to return to zero. We record $t+1$, which we call the \emph{failure time}, in a register of $\lceil\log(s+1)\rceil$ qubits, reserving zero for the case in which no failure has occurred.

Our circuit for block encoding $\G(B)$ then consists of the following steps, where all auxiliary qubits are initially in state $\ket{0}$.
\begin{enumerate}
\item Apply Hadamards to a register of four qubits to prepare a uniform superposition over sixteen basis states. We use twelve of these to select $\lambda=1$ and one each to select $\lambda=2,1+\ii,1-\ii$. For the remaining basis state we take $\lambda=1$ and flip a separate flag qubit to ensure that this term makes no contribution to the clean block.

\item Apply $\mathsf{X}$ to the sector qubit and include a phase of $-\ii$, as required to obtain the $01$ block in Eq.~\eqref{eq:odd}.

\item For $t=0,\ldots,s-1$, perform the following two operations in succession.
\begin{enumerate}
\item Apply $M_t$ as in Eq.~\eqref{eq:amplified-colour}, controlling the fourth operation in $\mathsf{LCU}_t$ by the register prepared in step~1 as in Eq.~\eqref{eq:four}.

\item If the signal qubits are not all zero, perform the interchange
\begin{equation}\label{eq:failure-switch}
 \ket{0}\longleftrightarrow\ket{t+1}
\end{equation}
on the failure time register, leaving all other values unchanged.
\end{enumerate}

\item Apply a minus sign to each of the three basis states selecting $\lambda=2,1+\ii,1-\ii$ and undo the four Hadamards in step~1.
\end{enumerate}

Consider again the second term in Eq.~\eqref{eq:signal-return}. After applying $M_0$, step~3(b) sets the failure time to one on this component. Even if the signal qubits return to zero when we apply $M_1$, the failure time remains one, since the interchange for the second colour only acts on the values zero and two. Thus only the first term in Eq.~\eqref{eq:signal-return} contributes to the component with failure time zero. No measurement of the signal qubits is required.

More generally, immediately before the interchange for colour $t$, the failure time register has no amplitude on $t+1$. The interchange therefore removes precisely the component with nonzero signal from the part of the state with failure time zero, leaving all earlier failure times unchanged.

It follows by induction that, for a given $\lambda$, the component with failure time zero after processing colour $t$ has all the signal qubits in state $\ket0$ and has acquired the product
\begin{equation}\label{eq:successful-colours}
 \mathcal P(\mathcal H(\lambda B_t))\cdots \mathcal P(\mathcal H(\lambda B_0)).
\end{equation}
Indeed, the signal qubits are initially in state $\ket0$ and on this component they return to $\ket0$ after each colour. Thus, by Eqs.~\eqref{eq:three} and~\eqref{eq:four}, each successive colour contributes precisely the factor $\mathcal P(\mathcal H(\lambda B_t))$. We can apply step~3(a) irrespective of the failure time, since none of the earlier failures can contribute to the clean block.

Notice that in applying each $M_t$ we regard the sector qubit as part of the data, since we need both off-diagonal blocks of the Hermitian dilation. In taking the clean block of the entire circuit, however, we require the sector qubit to return to $\ket0$. Since we set it to $\ket1$ in step~2, this selects the $01$ block of the product in Eq.~\eqref{eq:successful-colours}. Together with the phase $-\ii$ in step~2, this gives us $\F(\lambda B)$ by Eq.~\eqref{eq:odd}.

The same distinction applies at each level of the recursion. In particular, if a smaller program uses a sector qubit of its own, this qubit is among the work qubits of the smaller program and is therefore tested by the reflection $S$ in the larger circuit.

With the signs in step~4 and the unused basis state excluded by the flag, we therefore obtain precisely the linear combination in Eq.~\eqref{eq:rich}.

To implement the interchange in step~3(b) reversibly, we XOR $t+1$ into the failure time register conditional on the signal being nonzero and the time being either $0$ or $t+1$. Since the interchange preserves this condition, we can uncompute the qubit storing its value.

Finally, to implement $\mathsf{LCU}_t$ for a given colour, we use a single controlled application of $Q_t$, enabling it on the third term for all four scales and on the fourth term whenever $\lambda\ne1$. For $\lambda=1\pm\ii$ we apply the $\mathsf{Z}_{\rm sec}$ in the fourth term after $Q_t$. In $\mathsf{LCU}_t^\dagger$ we reverse the order, so that $\mathsf{Z}_{\rm sec}$ precedes $Q_t$, which is its own inverse. All the scalar phases can be applied by computing the appropriate condition into a qubit and applying a power of the Clifford phase gate to it.

As shown in Sec.~\ref{sec:cell-colours}, each $Q_t$ requires one selection among the $D^2/s$ programs of colour $t$, with the identity selected when the call is disabled. Since step~3(a) uses $\mathsf{LCU}_t$ twice and $\mathsf{LCU}_t^\dagger$ once, we require three such selections per colour.
\end{proof}

The three calls for each colour use the same program for any given cell, although the cell we select can change from one call to the next. This distinction will be important in Sec.~\ref{sec:batch}, where we show how to supply the data for all three calls.

\subsection{Fifth-order error bound}\label{sec:ordered-error}

\begin{proof}[\MakeLinkTarget*{proof.remainder}Proof of Lemma~\ref{lem:remainder}]
By Lemma~\ref{lem:exact-recursive} we can obtain $K=\G(B)$ with the required number of calls to the smaller programs. Since $B=2\widehat A$, it remains to bound the contribution from terms of degree five and higher in Eq.~\eqref{eq:rich} by showing that
\begin{equation}\label{eq:remainder}
 \op{\G(B)-B/2}\le\frac{256}{105}\,r_s^4\op B^5
\end{equation}
whenever $2r_s\op B\le1/2$. In proving this inequality we will only use the decomposition of $B$ into the matrices $B_t$ of the different colours, so the bound holds for any matrix $B$ satisfying the above norm condition.

A difficulty in doing so is that, even at degree five, we can have a contribution from every choice of five distinct colours. Bounding the norm of each of these terms separately would therefore give us a large power of $s$. We can reduce this dependence to a power of $\log s$ by taking advantage of the order in which the colours occur in the product.

Consider first the terms of degree $m$ in Eq.~\eqref{eq:odd}. If we could sum over the colours independently, we would have
\begin{equation}\label{eq:free-colours}
 \sum_{t_1,\ldots,t_m}Y_{t_m}\cdots Y_{t_1}
 =\left(\sum_t Y_t\right)^m=\mathcal H(B)^m,
\end{equation}
which has norm $\op B^m$. However, in expanding the product in Eq.~\eqref{eq:odd} we only obtain terms with $t_1\le\cdots\le t_m$. Moreover, the coefficient of each term depends on which of the colours are equal.

To deal with both restrictions, consider two consecutive colours $t_j$ and $t_{j+1}$. Either they are equal or there is a most significant bit at which they differ. In the latter case the bits at this position must be zero for $t_j$ and one for $t_{j+1}$, and all more significant bits must agree. For example, for two-bit colours the three possibilities for an ordered pair are
\begin{equation}\label{eq:ordered-pair}
 t_j=t_{j+1},\qquad
 (t_j,t_{j+1})=(0a,1b),\qquad
 (t_j,t_{j+1})=(a0,a1),
\end{equation}
where $a$ and $b$ denote arbitrary bits.

In general we have $1+\log s=r_s$ possibilities for each pair. We can therefore partition the ordered sequences of $m$ colours into at most $r_s^{m-1}$ sets. Within each set the lengths of the runs of equal colours are fixed. Each run comes from a single factor $\mathcal P(Y_t)$ in Eq.~\eqref{eq:odd}. By Eq.~\eqref{eq:three} the coefficients for runs of length one, two and three are $\ii,-1/2$ and $-\ii/2$, respectively, and longer runs give zero. Thus all terms in a given set have the same coefficient, of absolute value at most one.

The advantage of specifying the most significant bit at which two colours differ is that all the restrictions defining a set are now linear equations in the bits of the colours. To see how this helps us sum over the colours independently, consider the last case in Eq.~\eqref{eq:ordered-pair}. The two colours $a0$ and $a1$ must have the same first bit. Using $[a=b]=(1+(-1)^{a+b})/2$ to impose this condition gives
\begin{equation}\label{eq:pair-factorisation}
 \begin{aligned}
 \sum_{a=0}^1Y_{a1}Y_{a0}
 &=\sum_{a,b=0}^1\frac{1+(-1)^{a+b}}2\,Y_{b1}Y_{a0}\\
 &=\frac12(Y_{01}+Y_{11})(Y_{00}+Y_{10})\\
 &\quad+\frac12(Y_{01}-Y_{11})(Y_{00}-Y_{10}).
 \end{aligned}
\end{equation}
Thus, by introducing signs we can sum over the first bit of each colour independently.

For the norm bound it will be convenient to apply the same argument to \emph{all} the constraints, including those fixing the last bits to zero and one in this example. Each factor will then be a signed sum over all $s$ colours. To see why we can bound the norm of such a sum, consider the sign $(-1)^{a\cdot t}$ for a binary string $a$ of length $\log s$, where the inner product is taken modulo two. Since the colour of a cell is the XOR of its row and column groups $g$ and $g'$, we have
\begin{equation}
 (-1)^{a\cdot t}=(-1)^{a\cdot g}(-1)^{a\cdot g'} .
\end{equation}
Let $\mathsf{Z}_a$ multiply the states in group $g$ by $(-1)^{a\cdot g}$ in both sectors. Interchanging the two groups leaves their XOR unchanged, so the same sign is applied to a cell and its adjoint. Consequently,
\begin{equation}\label{eq:signed-colours}
 \sum_t(-1)^{a\cdot t}Y_t=\mathsf{Z}_a \mathcal H(B) \mathsf{Z}_a .
\end{equation}
In particular, introducing these signs leaves the norm of the sum unchanged. This will allow us to recover the norm bound $\op B^m$ in Eq.~\eqref{eq:free-colours} for the sum over each set of ordered sequences, even though we can no longer write the sum as a matrix power.

Now write the $q$ binary equations defining a particular set as
\begin{equation}
 \sum_{j=1}^m L_jt_j=v,\qquad v\in\FF_2^q ,
\end{equation}
where the $L_j$ are binary matrices and the colours are regarded as vectors over $\FF_2$. Generalising the expansion in Eq.~\eqref{eq:pair-factorisation}, we can express the indicator of this set of equations, i.e., the function that is one if all the equations are satisfied and zero otherwise, as
\begin{equation}
 \frac{1}{2^q}\sum_{\chi\in\FF_2^q}(-1)^{\chi\cdot v}
 \prod_{j=1}^m(-1)^{(L_j^{\mathsf T}\chi)\cdot t_j}.
\end{equation}
If an equation fails, the terms cancel in pairs on flipping the corresponding bit of $\chi$.

Inserting this indicator in Eq.~\eqref{eq:free-colours} allows us to sum over the colours independently for each $\chi$. For example, summing over $t_j$ gives the factor
\begin{equation}
 \sum_{t_j}(-1)^{(L_j^{\mathsf T}\chi)\cdot t_j}Y_{t_j}
 = \mathsf{Z}_{L_j^{\mathsf T}\chi} \mathcal H(B) \mathsf{Z}_{L_j^{\mathsf T}\chi}
\end{equation}
by Eq.~\eqref{eq:signed-colours}. Each of the $m$ factors thus has norm $\op B$. Taking the average over $\chi$ therefore gives a bound of $\op B^m$ on the norm of the sum for the entire set.

Since taking the $01$ block cannot increase the norm, the degree-$m$ contribution to $\F(B)$ has norm at most $r_s^{m-1}\op B^m$. For $m=2\nu+1$, taking the linear combination in Eq.~\eqref{eq:rich} multiplies this contribution by
\begin{equation}\label{eq:degree-multiplier}
 \frac{12-2\cdot4^\nu-2\cdot2^\nu}{16}.
\end{equation}
This coefficient is $1/2$ for $\nu=0$, zero for $\nu=1$ and negative for all $\nu\ge2$. Writing $x:=r_s^2\op B^2\le1/16$ and extending the sum over the remaining degrees to infinity gives
\begin{equation}
 \begin{aligned}
 \op{\G(B)-B/2}
 &\le r_s^4\op B^5\sum_{\nu=2}^{\infty}
   \frac{2\cdot4^\nu+2\cdot2^\nu-12}{16}x^{\nu-2}\\
 &=r_s^4\op B^5\left(\frac{2}{1-4x}+\frac{1/2}{1-2x}-\frac{3/4}{1-x}\right).
 \end{aligned}
\end{equation}
Since the coefficients in the series are positive, we can upper bound the sum by setting $x=1/16$, which gives $256/105$.
\end{proof}

We used the condition $4r_s\op{\widehat A}\le1/2$ only in bounding the sum over degrees. Thus, even for a choice of the smaller programs which we subsequently reject in Sec.~\ref{sec:compiler}, we can calculate the clean block using Lemma~\ref{lem:exact-recursive}.

\section{Error analysis of the recursive block encoding}\label{sec:round}

We now show how to choose the matrices to be block encoded at each level of the recursion so as to obtain the approximation in Proposition~\ref{prop:fixed}. Recall from Eq.~\eqref{eq:local-ideal} that, on dividing a matrix $A$ into a $D$-by-$D$ array of blocks, we would like to block encode each of the matrices $(4D/s)A_{ij}$. In Sec.~\ref{sec:local} we saw that if all the blocks had norm $\op A/\sqrt D$, we could make the norms of the smaller matrices decrease by choosing $s>4\sqrt D$.

Consider, however, what would happen if we applied this procedure to $A=cI_d$. In this case each diagonal block is itself a multiple of the identity, i.e., $A_{ii}=cI_{d/D}$, and hence has the same norm as $A$. The matrices we would need to block encode at the next level of the recursion would therefore satisfy
\begin{equation}\label{eq:diag-rescaling}
 \op{\frac{4D}{s}A_{ii}}=\frac{4D}{s}c\ge4c,
\end{equation}
where the inequality follows from $s\le D$. Thus, even if we used as many colours as possible, we would increase the norm by a factor of four.

In this example we could easily avoid the problem by applying Hadamards to the $\log D$ qubits specifying the block row. Writing $H_D$ for the corresponding Hadamard transform, we would then have
\begin{equation}\label{eq:identity-example}
 (H_D\otimes I_{d/D})A
 =\frac{c}{\sqrt D}\big[(-1)^{i\cdot j}I_{d/D}\big]_{i,j=0}^{D-1},
\end{equation}
where $i\cdot j$ denotes the binary inner product of the two indices. Each block now has norm $c/\sqrt D$, so that after rescaling we obtain matrices of norm $4c\sqrt D/s$, which is smaller than $c$ for $s>4\sqrt D$. For a general matrix we will obtain a similar bound by changing both the input and the output bases.

There is a second consideration in choosing these bases. Suppose we continue subdividing the matrices until they have dimension $b$. We are then left with $(d/b)^2$ matrices, each with $b^2$ entries, so we have just as many entries to specify as we had in the original matrix. To store all these matrices in $\mathcal{O}(d^2)$ bits we can therefore afford only a constant number of bits per entry on average. We will see that we can achieve this by rounding the entries to a precision determined by a bound on their root mean square magnitude.

In constructing the circuit on a classical computer we first choose the bases and then round the entries at the leaves. If the resulting approximation is insufficiently accurate, we would like to repeat the rounding without having to choose new bases and recalculate the target matrices. The following proposition shows that we can do so provided the matrices satisfy two norm bounds, which we give in Sec.~\ref{sec:balance-choice}.

\begin{proposition}[Accuracy of the recursive block encoding]\label{prop:recursive-accuracy}
Let $c=2^{-10}$ and $d_0=2^{4095}$, and let $d\ge d_0$ be a power of two. For any complex $d$-by-$d$ matrix $A$ with $\op A\le c$, we can choose the bases at each subdivision as in Sec.~\ref{sec:balance-choice} so that every target matrix in the recursion satisfies Eqs.~\eqref{eq:envelopes} and~\eqref{eq:tauEnvelope} at its respective depth.

For every fixed choice of bases satisfying these bounds, independently rounding the real and imaginary parts of the entries at the leaves as in Sec.~\ref{sec:leaf} gives a clean block $B$ at the root satisfying
\begin{equation}\label{eq:recursive-accuracy}
 \Pr\!\left\{\op{B-A}\le c/4\right\}\ge\frac12 .
\end{equation}
The dimensions and numbers of colours depend only on $d$. Each rounded leaf matrix of dimension $b$ can be specified by $21b^2$ bits and block encoded exactly.
\end{proposition}

In proving Proposition~\ref{prop:recursive-accuracy} we will choose the number of colours at each level so that the fifth-order errors of Lemma~\ref{lem:remainder} are sufficiently small even if they all add constructively. For the rounding errors such a bound would be far too large, so we will instead take advantage of the freedom to round the entries at the leaves independently.

\subsection{Choice of basis}\label{sec:balance-choice}

To see what we need of the two changes of basis, suppose we divide a matrix $A$ of dimension $z$ into $D^2$ blocks of dimension $z/D$. Since we would like to control the average squared magnitude of the entries in each block, it is convenient to introduce the normalised Frobenius norm
\begin{equation}\label{eq:normalised-frobenius}
 \tau_z(A):=\frac{\fr A}{\sqrt z}.
\end{equation}
The root mean square magnitude of an entry is then $\tau_z(A)/\sqrt z$. If we could distribute the squared Frobenius norm equally among the blocks, we would have
\begin{equation}\label{eq:equal-frobenius}
 \tau_{z/D}(A_{ij})^2
 =\frac{\fr A^2/D^2}{z/D}
 =\frac{\tau_z(A)^2}{D}.
\end{equation}
Thus the same factor of $1/\sqrt D$ that we would like to obtain for the operator norm also arises naturally for the normalised Frobenius norm.

How closely do we need to approach this factor for each of the two norms? We will use the operator norm to bound the error introduced in combining the blocks and the Frobenius norm to determine the precision to which we need to specify their entries. In bounding the operator norm we can compensate for a constant factor at each subdivision by increasing the number of colours. This is of little help in reducing the number of bits per entry, however, since increasing the number of colours reduces both the size of the entries we need to specify and the rounding error we can tolerate by the same factor. Even a small overestimate of the root mean square magnitude at each subdivision could therefore cause the number of bits per entry to grow with the depth of the recursion. We thus need considerably tighter control of the Frobenius norm.

For the rest of the analysis of the recursion we write $n_d:=1+\log d$, where $d$ is the dimension at the root. We choose two independent real orthogonal matrices $Q_{\rm L}$ and $Q_{\rm R}$ by alternating Walsh--Hadamard transforms with diagonal matrices of random signs~\cite{ailon2009,tropp2011}. The following lemma, proved in Appendix~\ref{app:flat-proof}, shows that with these changes of basis the normalised Frobenius norm of each block is at most $1+1/n_d$ times the value for an equal distribution. For the operator norm we obtain the desired scaling with $D$ up to a constant factor.

\begin{lemma}[Norms of the blocks after a change of basis]\label{lem:flat}
Let $d$ be as in Proposition~\ref{prop:recursive-accuracy} and let $z,D$ be powers of two with $\sqrt d\le z\le d$ and $z/D\ge n_d^5$. For any fixed complex $z$-by-$z$ matrix $A$, let $\widetilde A:=Q_{\rm L}AQ_{\rm R}^\dagger$, where $Q_{\rm L}$ and $Q_{\rm R}$ are sampled independently as in Appendix~\ref{sec:bases}. With probability at least $1/2$ we have, simultaneously for all $D^2$ blocks,
\begin{align}
 \op{\widetilde A_{ij}}&\le\frac{16}{\sqrt D}\op A,\label{eq:flat}\\
 \tau_{z/D}(\widetilde A_{ij})&\le\frac{1+1/n_d}{\sqrt D}\tau_z(A).\label{eq:flatF}
\end{align}
For a given $z$ the circuits for the changes of basis have a common layout. Each consists of $16n_d$ Walsh--Hadamard transforms interleaved with diagonal matrices of signs, so that all entries are integer multiples of $z^{-8n_d}$. Each circuit uses $\mathcal{O}(n_d^4)$ elementary gates, $\mathcal{O}(n_d^3)$ classical random bits and $\poly(n_d)$ clean temporary qubits.
\end{lemma}

We now apply this lemma at each level of the recursion. Starting with $z_0:=d$, we divide each matrix of dimension $z_\ell$ at depth $\ell$ into a $D_\ell$-by-$D_\ell$ array of blocks of dimension $z_{\ell+1}$, where $D_\ell:=z_\ell/z_{\ell+1}$. If we use $s_\ell$ colours, the coefficient of the linear term in Eq.~\eqref{eq:alpha} is
\begin{equation}\label{eq:parameters}
 \alpha_\ell:=\frac{s_\ell}{4D_\ell}.
\end{equation}
For a matrix $A$ at this depth, the targets for the smaller programs are therefore
\begin{equation}\label{eq:child}
 T_{ij}=\frac{\widetilde A_{ij}}{\alpha_\ell}
 =\frac{(Q_{\rm L}AQ_{\rm R}^\dagger)_{ij}}{\alpha_\ell}.
\end{equation}

Since the factor of $\sqrt{D_\ell}$ in Lemma~\ref{lem:flat} cancels part of the rescaling in Eq.~\eqref{eq:child}, the resulting bounds depend on the number of colours through the ratio $\sigma_\ell:=s_\ell/\sqrt{D_\ell}$. In particular, whenever the bounds in the lemma hold, we have
\begin{align}
 \op{T_{ij}}&\le\frac{64}{\sigma_\ell}\op A,\label{eq:child-op}\\
 \tau_{z_{\ell+1}}(T_{ij})&\le
 \left(1+\frac1{n_d}\right)\frac{4}{\sigma_\ell}\tau_{z_\ell}(A).\label{eq:child-frob}
\end{align}
At the root both norms are at most $c$, since $\tau_d(A)\le\op A$. Accordingly, starting with $a_0=\lambda_0=c$, we define
\begin{align}
 a_{\ell+1}&:=\frac{64}{\sigma_\ell}a_\ell,\label{eq:scales}\\
 \lambda_{\ell+1}&:=\frac{4}{\sigma_\ell}\lambda_\ell .\label{eq:lambdaStep}
\end{align}
Here $a_\ell$ bounds the operator norm, whereas in defining the scale $\lambda_\ell$ for the normalised Frobenius norm we have left out the factor of $1+1/n_d$. Including this factor at each step, the bounds we require of every target $A$ at depth $\ell$ are
\begin{align}
 \op A&\le a_\ell,\label{eq:envelopes}\\
 \tau_{z_\ell}(A)&\le(1+1/n_d)^\ell\lambda_\ell .\label{eq:tauEnvelope}
\end{align}

For each such $A$ we draw a pair of bases and test whether all the $T_{ij}$ satisfy Eqs.~\eqref{eq:envelopes} and~\eqref{eq:tauEnvelope} at depth $\ell+1$. If any one of them fails, we draw a new pair for $A$. By Lemma~\ref{lem:flat} we need at most two trials on average, provided we choose the dimensions to satisfy the hypotheses of the lemma.

Notice that we test the norms of the targets at depth $\ell+1$ directly. For example, if $\op A$ is much smaller than $a_\ell$, we may well accept a pair of bases for which Eq.~\eqref{eq:flat} fails. We will therefore use only Eqs.~\eqref{eq:envelopes} and~\eqref{eq:tauEnvelope} in analysing the effect of rounding.

We will use only $\mathcal{O}(\log n_d)$ levels, so the factor of $(1+1/n_d)^\ell$ remains bounded. In contrast, $a_\ell/\lambda_\ell=16^\ell$. Thus, although we could always use the operator norm as an upper bound on the normalised Frobenius norm, we would lose a factor growing with the depth of the recursion in our estimate of the number of bits needed at the leaves.

\subsection{Propagation of errors}\label{sec:propagation}

We have so far considered the norms of the matrices we would like to block encode. To apply Lemma~\ref{lem:remainder}, however, we need a bound on the matrix obtained from the clean blocks we actually implement. Suppose that for each target $T_{ij}$ in Eq.~\eqref{eq:child} we obtain a clean block $C_{ij}$. In the notation of Sec.~\ref{sec:local}, the linear term in our approximation to $\widetilde A$ is
\begin{equation}\label{eq:actual-linear}
 \widehat A=\alpha_\ell C_{\rm arr}=\alpha_\ell[C_{ij}],
\end{equation}
so that
\begin{equation}\label{eq:actual-difference}
 \widehat A-\widetilde A=\alpha_\ell[C_{ij}-T_{ij}].
\end{equation}
By Lemma~\ref{lem:exact-recursive}, combining the smaller programs gives us the clean block
\begin{equation}\label{eq:combined-block}
 K=\G(2\widehat A).
\end{equation}
Undoing the changes of basis then gives
\begin{equation}\label{eq:block}
 C=Q_{\rm L}^\dagger K Q_{\rm R}
  =Q_{\rm L}^\dagger\G(2\widehat A)Q_{\rm R}.
\end{equation}

To see how errors propagate through several subdivisions, let $v$ denote the node of the recursion tree at which we are block encoding $A$. Although the rescaling factor $\alpha_\ell$ is the same at every node of depth $\ell$, we choose the bases separately for each matrix. We therefore write $Q_{{\rm L},v}$ and $Q_{{\rm R},v}$ for the two changes of basis at $v$ and define the linear map
\begin{equation}\label{eq:assembly}
 \mathcal T_v\big((E_{ij})_{ij}\big)
 :=Q_{{\rm L},v}^\dagger\alpha_\ell[E_{ij}]Q_{{\rm R},v}.
\end{equation}
Adding and subtracting $Q_{\rm L}^\dagger\widehat A Q_{\rm R}$ in Eq.~\eqref{eq:block} gives
\begin{equation}\label{eq:exacterror}
 C-A=
 \underbrace{\mathcal T_v\big((C_{ij}-T_{ij})_{ij}\big)}_{\text{error from the smaller block encodings}}
 +\underbrace{Q_{\rm L}^\dagger\big(\G(2\widehat A)-\widehat A\big)Q_{\rm R}}_{\text{error in combining them}} .
\end{equation}
This identity is exact. In particular, the second term includes the effect of the errors in the smaller block encodings on all terms of degree five and higher.

When considering several nodes at once, we write $A_v$ and $C_v$ for the target and clean block at $v$. Let $E_v:=C_v-A_v$ denote the error at $v$ and $\Delta_v$ the second term in Eq.~\eqref{eq:exacterror}. If $v_{ij}$ is the node corresponding to cell $(i,j)$ in the subdivision of $v$, then $A_{v_{ij}}=T_{ij}$ and $C_{v_{ij}}=C_{ij}$. Thus Eq.~\eqref{eq:exacterror} gives us the recursion
\begin{equation}\label{eq:node-error}
 E_v=\mathcal T_v\big((E_{v_{ij}})_{ij}\big)+\Delta_v .
\end{equation}

Suppose, for example, that we have two subdivisions remaining before we reach the leaves. For each $v_{ij}$ let $\varepsilon_{ij}$ denote the array of rounding errors at the leaves obtained by subdividing $v_{ij}$. Applying Eq.~\eqref{eq:node-error} twice gives
\begin{equation}\label{eq:two-subdivisions}
 E_v=
 \underbrace{\Delta_v}_{\substack{\text{error introduced}\\\text{at }v}}
 +\underbrace{\mathcal T_v\big((\Delta_{v_{ij}})_{ij}\big)}_{\substack{\text{errors introduced}\\\text{one level below }v}}
 +\underbrace{\mathcal T_v\big((\mathcal T_{v_{ij}}(\varepsilon_{ij}))_{ij}\big)}_{\substack{\text{rounding errors propagated}\\\text{through both subdivisions}}}.
\end{equation}
The last term is linear in the rounding errors. More generally, we denote the contribution obtained by retaining only the linear maps in Eq.~\eqref{eq:node-error} by $X_v$, i.e.,
\begin{equation}\label{eq:linear-rounding}
 X_v:=
 \begin{cases}
 C_v-A_v,&v\text{ is a leaf},\\[3pt]
 \mathcal T_v\big((X_{v_{ij}})_{ij}\big),&\text{otherwise}.
 \end{cases}
\end{equation}
The first two terms in Eq.~\eqref{eq:two-subdivisions} can depend on the very same rounding errors as $X_v$. In bounding the contribution from the $\Delta_v$ at any given depth, we will allow for the possibility that all these errors add constructively. For $X_v$, on the other hand, we will take advantage of the independence of the rounding errors at the leaves.

To bound the error introduced in combining blocks, recall the example following Eq.~\eqref{eq:one-colour} of an array of identical errors. If $E_{ij}=eI$ for every $i,j$, with $e\ge0$, then $\op{[E_{ij}]}=D_\ell e$. This is also the worst case. Indeed, if $\op{E_{ij}}\le e$, then for an input $y$ with components $y_j$ we have
\begin{equation}\label{eq:row-estimate}
 \left\lVert\sum_j E_{ij}y_j\right\rVert_2
 \le e\sum_j\lVert y_j\rVert_2
 \le e\sqrt{D_\ell}\,\lVert y\rVert_2 .
\end{equation}
Summing the squares over the $D_\ell$ block rows gives $\op{[E_{ij}]}\le D_\ell e$.

We would like the error at the root to be at most $c/4=\lambda_0/4$. More generally, we will aim for an error of at most $\lambda_\ell/4$ at each level at which we combine blocks. To compare errors at successive levels, we therefore measure them in units of $\lambda_\ell$. Since $\alpha_\ell\sqrt{D_\ell}\lambda_{\ell+1}=\lambda_\ell$ by Eq.~\eqref{eq:lambdaStep}, we obtain
\begin{equation}\label{eq:relative-transport}
 \frac{\op{\mathcal T_v\big((E_{ij})_{ij}\big)}}{\lambda_\ell}
 \le\frac{\alpha_\ell D_\ell e}{\lambda_\ell}
 =\sqrt{D_\ell}\,\frac{e}{\lambda_{\ell+1}}.
\end{equation}
Thus, in the worst case we lose a factor of $\sqrt{D_\ell}$ in going from depth $\ell+1$ to depth $\ell$. We would like the bound on the error introduced in combining blocks, measured in these units, to decrease by more than this factor as we go down the tree.

Let $r_\ell:=1+\log s_\ell$ denote the logarithmic factor in Lemma~\ref{lem:remainder} at depth $\ell$. Suppose for the moment that the errors in the smaller block encodings are sufficiently small that $\op{\widehat A}\le5a_\ell/4$. We will verify this assumption in Sec.~\ref{sec:concentration}. Provided $5r_\ell a_\ell\le1/2$, the lemma then bounds $\op{\Delta_v}$ at every such node $v$ of depth $\ell$ by
\begin{equation}\label{eq:delta}
 \delta_\ell:=\frac{256}{105}\left(\frac52\right)^5 r_\ell^4 a_\ell^5 .
\end{equation}
Writing $t_\ell:=\delta_\ell/\lambda_\ell$, we can now compare this bound with the one from the next level, provided we combine blocks at both levels. Including the factor of $\sqrt{D_\ell}$ in Eq.~\eqref{eq:relative-transport}, we obtain from Eqs.~\eqref{eq:scales} and~\eqref{eq:lambdaStep} that
\begin{equation}\label{eq:transport}
 \begin{aligned}
 \sqrt{D_\ell}\frac{t_{\ell+1}}{t_\ell}
 &=\sqrt{D_\ell}
 \left(\frac{r_{\ell+1}}{r_\ell}\right)^4
 \left(\frac{a_{\ell+1}}{a_\ell}\right)^5
 \frac{\lambda_\ell}{\lambda_{\ell+1}}\\
 &=\frac{64^5}{4}
 \left(\frac{r_{\ell+1}}{r_\ell}\right)^4
 \frac{\sqrt{D_\ell}}{\sigma_\ell^4}.
 \end{aligned}
\end{equation}
We can now see the advantage of cancelling the cubic terms in Eq.~\eqref{eq:rich}. We gain five powers of $1/\sigma_\ell$ from the fifth power of the operator norm and lose one on dividing by $\lambda_{\ell+1}$. With a cubic error we would have only two powers of $1/\sigma_\ell$ left to compensate for the factor of $\sqrt{D_\ell}$.

To see the consequence for the number of colours, suppose we take $s_\ell$ proportional to $D_\ell^\zeta$ and keep $r_{\ell+1}/r_\ell$ bounded. Since $\sigma_\ell=s_\ell/\sqrt{D_\ell}$, the last factor in Eq.~\eqref{eq:transport} is then of order
\begin{equation}\label{eq:colour-exponent}
 \frac{\sqrt{D_\ell}}{D_\ell^{4(\zeta-1/2)}}
 =D_\ell^{5/2-4\zeta}.
\end{equation}
Hence we can make this factor decrease with $D_\ell$ by taking $\zeta>5/8$. Had we retained the cubic terms, the corresponding condition would have been $\zeta>3/4$. As we will see next, this difference is crucial to achieving the desired gate counts.

\subsection{Block sizes and number of colours}\label{sec:schedule}

For fixed $D_\ell$, increasing the number of colours $s_\ell$ reduces the factor $\sqrt{D_\ell}/\sigma_\ell^4$ in Eq.~\eqref{eq:transport} but increases the number of calls to the smaller programs. To see how this limits our choice of $\zeta$, suppose for the moment that we associate one classical bit with each entry of a matrix of dimension $z_\ell$. If we put the bits for each colour in a separate table, we have $s_\ell$ tables of $z_\ell^2/s_\ell$ bits each. By the argument in Sec.~\ref{sec:mainresults}, we could look up one bit in each table using a total of
\begin{equation}\label{eq:lookup-estimate}
 \mathcal{O}\!\left(s_\ell\sqrt{\frac{z_\ell^2}{s_\ell}}\right)
 =\mathcal{O}\!\left(z_\ell\sqrt{s_\ell}\right)
\end{equation}
$T$ gates.

Now recall from Lemma~\ref{lem:remainder} that we make three calls to the smaller programs for each colour. If these programs themselves require a further subdivision, we have to allow for $3s_\ell$ calls, each for a matrix of dimension $z_{\ell+1}=z_\ell/D_\ell$. Comparing the corresponding estimates for the two levels gives the factor
\begin{equation}\label{eq:lookup-estimate-ratio}
 \frac{3s_\ell z_{\ell+1}\sqrt{s_{\ell+1}}}{z_\ell\sqrt{s_\ell}}
 =\frac{3\sqrt{s_\ell s_{\ell+1}}}{D_\ell}
 =3\sqrt{\frac{s_{\ell+1}}{D_\ell^2/s_\ell}} .
\end{equation}
Thus, to make the contributions from successive levels decrease sufficiently rapidly, we would like the ratio
\begin{equation}\label{eq:colour-comparison}
 \frac{D_\ell^2/s_\ell}{s_{\ell+1}}
\end{equation}
to grow as a positive power of $D_\ell$.

In making this estimate we have treated the tables for each call as if we knew in advance which smaller program we would apply. In fact, for each colour we select among $D_\ell^2/s_\ell$ programs in superposition. In Secs.~\ref{sec:batch} and~\ref{sec:cost} we show how to retain the scaling in Eq.~\eqref{eq:lookup-estimate} even in this case.

Let $u_\ell:=\log D_\ell$ be the number of qubits by which we reduce the size of the data register at depth $\ell$. Recall that to apply Lemma~\ref{lem:flat} at the last subdivision we still need a matrix of dimension at least $\sqrt d$, whereas we would like the matrices at the leaves to have dimension polynomial in $n_d$. We therefore need to remove roughly half the original data qubits, or more, in the last subdivision. A convenient way of achieving this is to approximately double the number of qubits we remove at each step, so that the last subdivision removes about as many qubits as all the preceding subdivisions combined. This also allows us to reach the leaves in only $\mathcal{O}(\log n_d)$ steps.

Suppose for the moment that we double $u_\ell$ exactly, so that $D_{\ell+1}=D_\ell^2$, and take $s_\ell$ proportional to $D_\ell^\zeta$. Then $s_{\ell+1}$ is proportional to $D_\ell^{2\zeta}$, so the ratio in Eq.~\eqref{eq:colour-comparison} scales as
\begin{equation}\label{eq:colour-conditions}
 \frac{D_\ell^2/s_\ell}{s_{\ell+1}}
 \propto \frac{D_\ell^2}{D_\ell^\zeta D_\ell^{2\zeta}}
 =D_\ell^{2-3\zeta}.
\end{equation}
For this ratio to grow as a positive power of $D_\ell$ we need $\zeta<2/3$. Combining this with the condition $\zeta>5/8$ from the error bound in Eq.~\eqref{eq:colour-exponent} gives the range anticipated in Eq.~\eqref{eq:outline-exponents},
\begin{equation}\label{eq:exponent-window}
 \frac58<\zeta<\frac23 .
\end{equation}
We choose $\zeta$ so that the exponents in Eqs.~\eqref{eq:colour-exponent} and~\eqref{eq:colour-conditions} are equal in magnitude and opposite in sign. Solving
\begin{equation}\label{eq:balance-exponents}
 4\zeta-\frac52=2-3\zeta
\end{equation}
gives $\zeta=9/14$, for which the two powers of $D_\ell$ are $D_\ell^{-1/14}$ and $D_\ell^{1/14}$, respectively. This also allows us some freedom in choosing the dimensions. In particular, even if $u_{\ell+1}$ is as large as $2.09u_\ell$, we still have $2-\zeta>2.09\zeta$.

For the leaves we take $b:=2^{\lceil5\log n_d\rceil}$, the smallest power of two allowed by Lemma~\ref{lem:flat}. At the last level at which we combine blocks, which we denote by $k$, we would like the dimension to be slightly larger than $\sqrt d$. This ensures that we can apply Lemma~\ref{lem:flat} and that the number of matrices at this level is sublinear in $d$. We will use the latter property in Eq.~\eqref{eq:volume} to bound the number of qubits needed to keep track of which programs we have selected.

We therefore remove a total of $L$ qubits in the first $k$ steps, dividing them among the steps in proportion to $1,2,4,\ldots,2^{k-1}$, up to rounding. We choose $k$ as large as possible subject to removing at least $36$ qubits in the first step. Explicitly, we take
\begin{align}
 L&:=\lfloor(49/100)\log d\rfloor,\label{eq:dim}\\
 k&:=\lfloor\log(1+L/36)\rfloor,\label{eq:depth}\\
 z_\ell&:=d\,2^{-\lfloor L(2^\ell-1)/(2^k-1)\rfloor}
 \quad (0\le\ell\le k),\label{eq:dimensions}\\
 z_{k+1}&:=b .\label{eq:leaf-dim}
\end{align}
In particular, $z_k=\Theta(d^{51/100})$, so there are $(d/z_k)^2=\mathcal{O}(d^{98/100})$ matrices at depth $k$. Since there are only $k+1\le1+\log n_d$ steps, we have $(1+1/n_d)^\ell\le2$ throughout the recursion. It follows from Eq.~\eqref{eq:tauEnvelope} that every target at depth $\ell$ satisfies
\begin{equation}\label{eq:frob-bound}
 \tau_{z_\ell}(A)\le2\lambda_\ell .
\end{equation}

In choosing the number of colours we include a factor of $2^8$ to compensate for the constant in Eq.~\eqref{eq:transport}. That is, we take
\begin{equation}\label{eq:colourCounts}
 s_\ell:=2^{8+\lceil(9/14)u_\ell\rceil}\qquad(0\le\ell\le k).
\end{equation}
Since rounding up the exponent in Eq.~\eqref{eq:colourCounts} increases the number of colours by a factor of less than two, we have
\begin{equation}\label{eq:sigma-lower}
 2^8D_\ell^{1/7}\le\sigma_\ell=\frac{s_\ell}{\sqrt{D_\ell}}<2^9D_\ell^{1/7}.
\end{equation}
We will use the lower bound to control the accumulation of errors and the upper bound to determine the precision needed at the leaves.
Since we approximately double $u_\ell$ at each step, the logarithmic factor $r_\ell=1+\log s_\ell$ also increases by approximately a factor of two. More precisely, we show in Appendix~\ref{app:parameters-proof} that $r_{\ell+1}/r_\ell\le2.09$. Substituting these bounds into Eq.~\eqref{eq:transport} gives
\begin{equation}\label{eq:geometric-errors}
 \sqrt{D_\ell}\frac{t_{\ell+1}}{t_\ell}
 \le\frac{2.09^4}{16}D_\ell^{-1/14}
 \le\frac12,
\end{equation}
where in the last inequality we used $D_\ell\ge2^{36}$. Thus, even after accounting for the increase in the error when we combine blocks, the contribution from each successive level is bounded by half the preceding bound.

Consider now a matrix at depth $w$. By Eq.~\eqref{eq:relative-transport}, an error introduced at depth $\ell\ge w$, measured in units of $\lambda_\ell$, can increase by a factor of
\begin{equation}\label{eq:relative-product}
 \prod_{j=w}^{\ell-1}\sqrt{D_j}
 =\sqrt{\frac{z_w}{z_\ell}}
\end{equation}
when expressed in units of $\lambda_w$ at depth $w$. We can therefore bound the total contribution from all the fifth-order errors by summing a geometric series.

The following lemma, proved in Appendix~\ref{app:parameters-proof}, shows that with our choice of parameters this contribution is at most $\lambda_w/8$, leaving us the remaining $\lambda_w/8$ for the rounding errors.

\begin{lemma}[Accumulation of the fifth-order errors]\label{lem:accumulation}
Let $d\ge d_0$ be a power of two. For the dimensions and numbers of colours given above, $36\le u_0<108$. For $0\le\ell\le k$, $s_\ell$ divides $D_\ell$ and $5r_\ell a_\ell\le1/2$. Furthermore,
\begin{equation}\label{eq:ratios}
 1.9\le\frac{u_{\ell+1}}{u_\ell}\le2.09\qquad(0\le\ell<k),
\end{equation}
and, with $t_\ell=\delta_\ell/\lambda_\ell$ as in Sec.~\ref{sec:propagation},
\begin{equation}\label{eq:sum}
 \sum_{\ell=w}^k\sqrt{\frac{z_w}{z_\ell}}\,t_\ell
 \le2t_w\le\frac18\qquad(0\le w\le k).
\end{equation}
\end{lemma}

\subsection{Block encodings at the last level of the recursion}\label{sec:leaf}

It remains to specify how we terminate the recursion. We would like to round the entries of each $b$-by-$b$ matrix so that we can store it in $\mathcal{O}(b^2)$ bits and block encode the rounded matrix exactly. One might expect that we would need more and more bits per entry as we increase $d$, since the rounding errors have to be small enough to allow us to combine $(d/b)^2$ such matrices. However, the bound on the root mean square magnitude of the entries also decreases with $d$.

To see how we can take advantage of this, write $\lambda:=\lambda_{k+1}$. By Eq.~\eqref{eq:frob-bound}, the root mean square magnitude of an entry at a leaf is at most $2\lambda/\sqrt b$. We therefore round the real and imaginary parts of the entries to multiples of $g:=2^{-m}$, where, for $\beta:=1/64$, we choose the integer $m$ such that
\begin{equation}\label{eq:grid}
 \frac{\beta\lambda}{2\sqrt b}<g\le\frac{\beta\lambda}{\sqrt b}.
\end{equation}
The lower bound on $g$ ensures that the integers specifying the rounded entries have average magnitude bounded by a constant. We will use the upper bound in Sec.~\ref{sec:concentration} to show that the resulting error is sufficiently small.

Although $g$ depends on $d$, it is the same for every entry at every leaf. In fact, by Eqs.~\eqref{eq:lambdaStep} and~\eqref{eq:sigma-lower}, at each step we multiply $\lambda_\ell$ by a factor between $2^{-7}D_\ell^{-1/7}$ and $2^{-6}D_\ell^{-1/7}$. Multiplying over the $\mathcal{O}(\log n_d)$ steps and using $\prod_{\ell=0}^k D_\ell=d/b$ and $\log b=\mathcal{O}(\log n_d)$ gives
\begin{equation}\label{eq:leaf-scale}
 \log(1/\lambda)=\frac17\log d+\mathcal{O}(\log n_d).
\end{equation}
Thus we need only $m=\mathcal{O}(n_d)$ qubits to prepare a uniform superposition of $1/g$ basis states.

Having fixed all the targets and changes of basis, we round the real and imaginary parts of every entry independently, choosing the rounding probabilities so that the expectation of the rounded matrix is the target matrix. That is, for an integer $\xi$ and $0\le\nu<1$, we take
\begin{equation}\label{eq:unbiased}
 (\xi+\nu)g\longmapsto
 \begin{cases}
 (\xi+1)g & \text{with probability }\nu,\\
 \xi g & \text{with probability }1-\nu .
 \end{cases}
\end{equation}
Each of the resulting real errors has mean zero and lies in an interval of length $g$.

For the moment we can disregard the probabilities in Eq.~\eqref{eq:unbiased}. As we show in the following lemma, we can use the same number of bits and the same circuit layout for every possible outcome of the rounding.

\begin{lemma}[Block encoding a rounded leaf matrix]\label{lem:rounded-leaf}
Let $d\ge d_0$ be a power of two, let $b$ and $\lambda=\lambda_{k+1}$ be as above and let $A$ be a $b$-by-$b$ matrix with $\fr A\le2\sqrt b\,\lambda$. Fix $g=2^{-m}$ as in Eq.~\eqref{eq:grid}. Every matrix $C$ obtained by rounding $A$ as in Eq.~\eqref{eq:unbiased} has a description of $K:=21b^2$ bits, including padding. Given this description in a register, a circuit depending only on $d$ block encodes $C$ exactly using $\poly(n_d)$ elementary gates and qubits. The circuit leaves the description unchanged and returns all temporary qubits to $\ket0$ for arbitrary inputs to the data and persistent work registers.
\end{lemma}

\begin{proof}
We will block encode $C$ as a linear combination of matrix units $\ket i\bra j$, with each term having weight $g$. For example, an entry $\bra i C\ket j=(2-\ii)g$ contributes two copies of $\ket i\bra j$ and one of $-\ii\ket i\bra j$, each with weight $g$. To assign one of the $2^m$ basis states to each term, we need the sum of the weights to be at most one.

By Cauchy--Schwarz applied to the $2b^2$ real and imaginary parts of the entries of $A$, and since each of these changes by at most $g$ on rounding, the total weight satisfies
\begin{equation}\label{eq:mass}
 \begin{aligned}
 \sum_{i,j}\big(|\operatorname{Re}\bra i C\ket j|+|\operatorname{Im}\bra i C\ket j|\big)
 &\le\sqrt2\,b\fr A+2b^2g\\
 &\le(2\sqrt2+2\beta)b^{3/2}\lambda<1 .
 \end{aligned}
\end{equation}
Here we used $\fr A\le2\sqrt b\,\lambda$ and Eq.~\eqref{eq:grid}. For the last inequality, $\lambda\le c(b/d)^{1/7}$ and $b\le2n_d^5$, so the expression is at most
\begin{equation}\label{eq:mass-bound}
 3c(2n_d^5)^{3/2+1/7}2^{-(n_d-1)/7},
\end{equation}
which is less than one at $n_d=4096$ and decreases thereafter.

We can also use Eq.~\eqref{eq:mass} to bound the number of bits needed to specify $C$. Dividing the first bound by $g$ and using the lower bound in Eq.~\eqref{eq:grid}, we see that the sum of the absolute values of the integer coefficients of $C/g$ is at most $(4\sqrt2/\beta+2)b^2$, counting real and imaginary parts separately. Thus, although some of the coefficients may be quite large, we can afford to use more bits for these coefficients if we use fewer for the smaller ones.

For each coefficient we divide its magnitude by $128$, storing one bit for the sign and seven bits for the remainder. We then write the quotient in unary, i.e., as that many ones followed by a zero. Including the terminating zero gives nine fixed bits per coefficient, so the total number of bits is at most
\begin{equation}\label{eq:compactleaf}
 18b^2+\frac{4\sqrt2/\beta+2}{128}b^2\le21b^2 .
\end{equation}
We pad the description with zeros to obtain exactly $K$ bits.

We can now implement the block encoding of $C$ as follows.
\begin{enumerate}
 \item Apply Hadamards to $m$ qubits initially in $\ket0$ to prepare a uniform superposition of $2^m$ indices. Assign consecutive intervals of indices to the real and imaginary parts of the entries of $C/g$, with the length of each interval given by the absolute value of the corresponding integer. By Eq.~\eqref{eq:mass} we have enough indices to do so.
 \item Reversibly scan the $K$ bits, keeping a running sum of the interval lengths. For a given index this allows us to determine whether it is used and, if so, to compute the corresponding row $i$, column $j$ and phase $\zeta\in\{1,-1,\ii,-\ii\}$.
 \item For a used index, apply the phase $\zeta$ and perform the permutation
 \begin{equation}\label{eq:unit}
  \ket{r,f}\longmapsto\ket{r\oplus i\oplus j,\,f\oplus[r\ne j]}
 \end{equation}
 on the data register and a signal qubit $f$. Since only $r=j$ leaves $f$ unchanged, the clean block is $\zeta\ket i\bra j$. For an unused index we flip $f$ to give a zero clean block.
 \item Reverse the scan and undo the Hadamards.
\end{enumerate}
The index register and the signal qubit form part of the persistent work register. Taking the zero block on these qubits gives each used index weight $2^{-m}=g$, so the clean block is exactly $C$. Moreover, since the scan depends only on the index and the description of $C$, reversing it restores its temporary qubits even if the data, index and signal registers were initially in an arbitrary joint state.

The scan takes $K$ steps with counters of $\mathcal{O}(m+\log b)$ bits each. Since $K=21b^2$, $b\le2n_d^5$ and $m=\mathcal{O}(n_d)$, even retaining all the intermediate results until we reverse the scan requires only $\poly(n_d)$ qubits and gates.
\end{proof}

\subsection{Rounding errors}\label{sec:concentration}

We can now complete the proof of Proposition~\ref{prop:recursive-accuracy}. The difficulty in bounding the effect of rounding is that if we used Eq.~\eqref{eq:relative-transport} at every step, we would lose a factor of $\sqrt{d/b}$ by the time we reached the root. However, in deriving that bound we allowed the errors in all the blocks to be identical. For the part of the error linear in the independent roundings we can do considerably better.

Although we round the entries independently, the changes of basis mix the rounding errors, so that the entries of the resulting error matrix need no longer be independent. What is important here is that a change of basis preserves the Frobenius norm. Thus, if we regard the real and imaginary parts of all the entries as the components of a real vector, changing bases simply applies an orthogonal transformation to this vector. The following lemma, proved in Appendix~\ref{app:rounding-proof}, allows us to bound the operator norm after such a transformation.

\begin{lemma}[Concentration of the rounding errors]\label{lem:rounding-tail}
Let $z$ be a positive integer and let $\zeta,g>0$. Suppose that $\xi\in\mathbb R^{2z^2}$ has independent components, each of mean zero and each lying in an interval of length at most $g$. Let $O$ be a fixed real orthogonal matrix of dimension $2z^2$. If the vector of real and imaginary parts of the entries of a complex $z$-by-$z$ matrix $X$ is $\zeta O\xi$, then
\begin{equation}\label{eq:orthogonal-tail}
 \Pr\!\left\{\op X>8g\zeta\sqrt z\right\}\le e^{-z}.
\end{equation}
\end{lemma}

\begin{proof}[\MakeLinkTarget*{proof.accuracy}Proof of Proposition~\ref{prop:recursive-accuracy}]
We first show that we can choose the bases as required. At the root both bounds hold since $\tau_d(A)\le\op A\le c$. Suppose that we have obtained a target at depth $\ell\le k$ satisfying Eqs.~\eqref{eq:envelopes} and~\eqref{eq:tauEnvelope}. Since $z_\ell\ge\sqrt d$ and $z_{\ell+1}\ge n_d^5$, we can apply Lemma~\ref{lem:flat} to this target. By Eqs.~\eqref{eq:child-op}--\eqref{eq:lambdaStep}, with probability at least $1/2$ the resulting $T_{ij}$ all satisfy the two bounds at depth $\ell+1$. Choosing a suitable pair of bases in turn for each matrix we subdivide therefore gives the desired bounds throughout the tree.

Now fix \emph{any} choice of bases for which all the targets satisfy Eqs.~\eqref{eq:envelopes} and~\eqref{eq:tauEnvelope}. The dimensions and numbers of colours were chosen in Sec.~\ref{sec:schedule} as functions of $d$ alone. By Eq.~\eqref{eq:frob-bound} we have $\fr A\le2\sqrt b\,\lambda$ at each leaf, so Lemma~\ref{lem:rounded-leaf} gives us an exact block encoding of each rounded matrix using a description of $21b^2$ bits. It remains to bound the error at the root when we combine these block encodings.

Consider an internal node $v$ at depth $w$. Recall from Eq.~\eqref{eq:linear-rounding} that $X_v$ is the contribution we obtain by propagating the rounding errors at the leaves below $v$ through the linear maps alone. We first show that with high probability $\op{X_v}\le\lambda_w/8$ simultaneously at all internal nodes.

To apply Lemma~\ref{lem:rounding-tail}, let $\xi_v$ list the real and imaginary parts of the rounding errors at all the leaves below $v$. There are $(z_w/b)^2$ such leaves, each with $b^2$ complex entries, so $\xi_v$ has $2z_w^2$ components. This is precisely the number of components of $\operatorname{vec}_{\mathbb R}(X_v)$, where $\operatorname{vec}_{\mathbb R}$ lists the real and imaginary parts of the matrix entries in a fixed order.

To see how these two vectors are related, recall that arranging the blocks $E_{ij}$ into an array simply permutes their entries and that both changes of basis preserve the Frobenius norm. Hence
\begin{equation}\label{eq:isometry}
 \fr{\mathcal T_v\big((E_{ij})_{ij}\big)}^2
 =\alpha_w^2\sum_{i,j}\fr{E_{ij}}^2 .
\end{equation}
Apart from the factor $\alpha_w$, the map $\mathcal T_v$ is therefore an orthogonal transformation on the real and imaginary parts of the entries. Applying this observation at each subdivision in Eq.~\eqref{eq:linear-rounding} gives
\begin{equation}\label{eq:rounding-vector}
 \operatorname{vec}_{\mathbb R}(X_v)=\zeta_w O_v\xi_v ,
\end{equation}
where $O_v$ is an orthogonal matrix fixed by our choice of bases and
\begin{equation}\label{eq:path}
 \zeta_w:=\prod_{\ell=w}^k\alpha_\ell
 =\frac{\lambda_w}{\lambda}\sqrt{\frac b{z_w}} .
\end{equation}
Here we used $\alpha_\ell\sqrt{D_\ell}\lambda_{\ell+1}=\lambda_\ell$. In particular, when we multiply $\zeta_w$ by the grid spacing in Eq.~\eqref{eq:grid}, the dependence on the leaf dimension cancels, giving
\begin{equation}\label{eq:round-scale}
 g\zeta_w\le\frac{\beta\lambda}{\sqrt b}\,
 \frac{\lambda_w}{\lambda}\sqrt{\frac b{z_w}}
 =\frac{\beta\lambda_w}{\sqrt{z_w}} .
\end{equation}

By Eq.~\eqref{eq:unbiased} the components of $\xi_v$ are independent, each with mean zero and lying in an interval of length $g$. Since we chose the bases before rounding, $O_v$ is fixed when we draw $\xi_v$, so we can apply Lemma~\ref{lem:rounding-tail} to Eq.~\eqref{eq:rounding-vector}. As $\beta=1/64$, we have
\begin{equation}\label{eq:node-tail}
 8g\zeta_w\sqrt{z_w}\le\frac{\lambda_w}{8},
 \qquad
 \Pr\!\left\{\op{X_v}>\frac{\lambda_w}{8}\right\}\le e^{-z_w}.
\end{equation}
There are at most $d^2$ nodes at each depth and every internal node has dimension at least $\sqrt d$. Taking a union bound therefore gives
\begin{equation}\label{eq:simultaneous}
 \Pr\!\left\{
 \op{X_v}\le\frac{\lambda_{\operatorname{depth}(v)}}8
 \text{ for every internal node }v
 \right\}
 \ge 1-(k+1)d^2e^{-\sqrt d}\ge\frac12 ,
\end{equation}
since $k+1\le n_d$ and $\sqrt d\ge4n_d>\ln(2n_d d^2)$ for $d\ge d_0$. Although the $X_v$ at different nodes can depend on the same rounding errors, the union bound does not require them to be independent.

It remains to check that on this same event we were justified in assuming $\op{\widehat A}\le5a_w/4$ when we bounded the fifth-order errors. We do so by induction, starting at depth $k$ and working back up to the root.

Consider a node $v$ at depth $w$ and suppose that at each internal node $u$ strictly below $v$ we have $\op{\Delta_u}\le\delta_{\operatorname{depth}(u)}$. The first term in Eq.~\eqref{eq:exacterror} is $Q_{\rm L}^\dagger(\widehat A-\widetilde A)Q_{\rm R}$. Expanding this term as in Eq.~\eqref{eq:two-subdivisions} gives $X_v$ together with the contributions from the $\Delta_u$ below $v$. In particular, we do not yet need a bound on $\Delta_v$ itself. Since the changes of basis preserve the operator norm, Eqs.~\eqref{eq:relative-transport} and~\eqref{eq:sum} give
\begin{equation}\label{eq:inductive-input}
 \op{\widehat A-\widetilde A}
 \le\op{X_v}+\lambda_w\sum_{\ell=w+1}^k
 \sqrt{\frac{z_w}{z_\ell}}\,t_\ell
 \le\frac{\lambda_w}{4}.
\end{equation}
At depth $k$ the sum is empty, so this estimate holds without any induction hypothesis. Since $\op{\widetilde A}=\op A\le a_w$ and $\lambda_w\le a_w$, we now have
\begin{equation}\label{eq:inductive-norm}
 \op{\widehat A}\le a_w+\frac{\lambda_w}{4}\le\frac54a_w .
\end{equation}
It follows from Lemma~\ref{lem:accumulation} that $4r_w\op{\widehat A}\le5r_wa_w\le1/2$, so we can apply Lemma~\ref{lem:remainder} at the node itself. We therefore have $\op{\Delta_v}\le\delta_w$, completing the induction.

Including this contribution amounts to starting the sum in Eq.~\eqref{eq:inductive-input} at $\ell=w$. By Lemma~\ref{lem:accumulation} we therefore obtain
\begin{equation}\label{eq:inductive-output}
 \op{E_v}=\op{C_v-A_v}\le\lambda_w\left(\frac18+
 \sum_{\ell=w}^k\sqrt{\frac{z_w}{z_\ell}}\,t_\ell\right)
 \le\frac{\lambda_w}{4}.
\end{equation}
At the root $v$ we have $C_v=B$, $A_v=A$ and $\lambda_0=c$, which gives the desired bound $\op{B-A}\le c/4$.
\end{proof}

As we show in Sec.~\ref{sec:compiler}, for a dyadic input we can calculate $B$ exactly and test whether $\op{B-A}\le c/4$. If the test fails, we keep all the targets and changes of basis fixed and independently round all the entries at the leaves again. By Proposition~\ref{prop:recursive-accuracy} each new trial succeeds with probability at least $1/2$, so on average we need to calculate $B$ at most twice.

This establishes part~(i) of Proposition~\ref{prop:fixed}. We next turn to the cost of coherently selecting among the smaller programs, taking advantage of the fact that for each colour we select from the same set of programs three times.

\section{Data lookup in the recursive construction}\label{sec:batch}

In Sec.~\ref{sec:round} we showed how to specify the matrices at the leaves of the recursion using an average of only $21$ bits per complex entry. Since there are $d^2$ entries altogether, we need only $21d^2$ bits to specify all these matrices. By the argument in Sec.~\ref{sec:mainresults}, we can look up a bit in a table of this size using $\mathcal{O}(d)$ $T$ gates. The difficulty in achieving the $T$ count in Proposition~\ref{prop:fixed} is that we need to access the same data many times in the course of the computation.

To see how we organise these data, consider the last subdivision of one of the matrices in the recursion. Recall from Sec.~\ref{sec:cell-colours} that we divide the matrix into $D^2$ blocks and assign each of them one of $s$ colours. For each colour $t$ we construct a table with $D^2/s$ entries, where each entry is the string of $K=21b^2$ bits specifying one of the rounded matrices of dimension $b$, as in Lemma~\ref{lem:rounded-leaf}. For example, for the colouring in Fig.~\ref{fig:cell-colours} we would have four tables with sixteen entries each.

For a given colour $t$, we can specify a cell by the three indices $\xi=(g,u,v)$ in Eq.~\eqref{eq:cell}. Let $f_t(\xi)$ denote the string for this cell. The lookup we need is then
\begin{equation}\label{eq:colour-lookup}
 \ket{\xi}\ket{y}\longmapsto\ket{\xi}\ket{y\oplus f_t(\xi)}.
\end{equation}
To see how often we need to perform this lookup, let $V_\xi$ be the unitary specified by $f_t(\xi)$ and let $\ket{\psi}$ be an arbitrary state of its data and persistent work registers. A single forward call to the selected circuit takes the form
\begin{equation}\label{eq:leaf-call}
 \begin{aligned}
 &\ket{\xi}\ket{0^K}\ket{\psi}\\
 &\quad\xrightarrow{\text{lookup}}\ket{\xi}\ket{f_t(\xi)}\ket{\psi}\\
 &\quad\xrightarrow{\text{apply selected circuit}}\ket{\xi}\ket{f_t(\xi)}V_\xi\ket{\psi}\\
 &\quad\xrightarrow{\text{lookup}}\ket{\xi}\ket{0^K}V_\xi\ket{\psi}.
 \end{aligned}
\end{equation}
Since the circuit of Lemma~\ref{lem:rounded-leaf} leaves the description unchanged, we can erase it simply by repeating the lookup. The same holds when we apply $V_\xi^\dagger$.

Recall from Sec.~\ref{sec:product-encodings} that we make three calls for each colour. By Eq.~\eqref{eq:leaf-call} we therefore need three lookups in $f_t$ to load the strings and three more to erase them. Although the cell index $\xi$ in the second call may depend on the result of the first, all six lookups use the same table. We can therefore arrange the strings of $f_t$ in a binary matrix $F_t$ and prepare six copies of the phase state $\ket{\phi_{F_t}}$ in Eq.~\eqref{eq:outline-phase} before the first call. As we show in Sec.~\ref{sec:phase-teleportation}, we can then consume one copy at a time to perform the successive lookups by gate teleportation.

For a fixed table we could simply repeat the same preparation circuit. One level up in the recursion, however, we select in superposition among programs with different tables $f_t$. Consider just the three copies needed to load the strings. If we combined the matrices $F_t$ for all the programs into a single larger matrix and used a separate copy of this matrix for each preparation, we would triple the number of binary coefficients at every level. In Sec.~\ref{sec:parity} we show how to avoid this increase by storing row and column parities.

\subsection{Quantum read-only memory}\label{sec:qrom}

To explain how we implement the above lookup, let us first consider the simpler case where each entry of the table consists of a single bit. We arrange these bits in a $w$-by-$w$ binary matrix $F$ and use two registers to specify the row $i$ and column $r$ of the desired entry. The quantum read-only memory (QROM)~\cite{babbush} operation we would like to implement is then
\begin{equation}\label{eq:lookup-bit}
 \ket{i,r}\ket z\longmapsto\ket{i,r}\ket{z\oplus(F)_{ir}} .
\end{equation}
We will see in Sec.~\ref{sec:phase-recursion} that we can use essentially the same construction to look up an entire string of $K$ bits.

Since conjugating a Pauli $\mathsf{Z}$ by a Hadamard gives a Pauli $\mathsf{X}$, it suffices to apply the phase $(-1)^{z(F)_{ir}}$ between two Hadamards on the target qubit. Letting $e_i$ denote the $w$-bit string with a single one in position $i$, we can write the exponent as
\begin{equation}\label{eq:bilinear-entry}
 z(F)_{ir}=(ze_i)^{\mathsf T}Fe_r .
\end{equation}
It will be useful to consider the more general operation in which we replace $ze_i$ and $e_r$ by arbitrary $w$-bit strings $a$ and $b$, respectively. That is, we would like to implement
\begin{equation}\label{eq:phase}
 D_F\ket{a,b}:=(-1)^{a^{\mathsf T}Fb}\ket{a,b},
\end{equation}
where we evaluate the exponent over $\FF_2$. We refer to $w$ as the width of this phase operation. Thus $D_F$ acts on $2w$ qubits and is specified by $w^2$ binary coefficients, counting also the zero entries of $F$.

For a fixed $F$ we can implement $D_F$ entirely with Clifford gates. Indeed, since each nonzero entry $(F)_{\alpha\beta}$ contributes a factor of $(-1)^{a_\alpha b_\beta}$, we have
\begin{equation}\label{eq:cz-table}
 D_F=\prod_{\alpha,\beta\,:\,(F)_{\alpha\beta}=1}\mathrm{CZ}_{\alpha,\beta},
\end{equation}
where $\mathrm{CZ}_{\alpha,\beta}$ acts on qubit $\alpha$ of the first register and qubit $\beta$ of the second. The circuit between the two Hadamards is therefore
\begin{equation}\label{eq:onehot}
 \begin{aligned}
 \ket{i,r,z}\ket{0,0}
 &\longmapsto\ket{i,r,z}\ket{ze_i,e_r}\\
 &\xrightarrow{D_F}(-1)^{z(F)_{ir}}\ket{i,r,z}\ket{ze_i,e_r}\\
 &\longmapsto(-1)^{z(F)_{ir}}\ket{i,r,z}\ket{0,0}.
 \end{aligned}
\end{equation}
Since $D_F$ is a Clifford operation, the only contribution to the $T$ count in Eq.~\eqref{eq:onehot} comes from computing and uncomputing the two strings. Consider, for example, $e_i$, whose $j$th bit is the \emph{indicator} $[i=j]$, i.e., it is one if $i=j$ and zero otherwise.

One way to compute $e_i$ would therefore be to compare $i$ with each of the $w$ possible indices in turn. However, in comparing $i$ with $100$ and $101$, for example, we would check twice whether its first two bits are $10$. We could instead perform this comparison once and use the result in computing both indicators.

\begin{figure}[htbp]
\centering
\begin{tikzpicture}[x=1.36cm,y=0.87cm,
 item/.style={draw=black!45,fill=white,rounded corners=1.2pt,minimum width=9mm,minimum height=5.1mm,inner sep=1pt,font=\small},
 hit/.style={item,fill=inkblue,draw=inkblue,text=white},
 pathline/.style={draw=black!40,line width=.55pt},active/.style={draw=inkblue,line width=1.15pt}]
\foreach \x/\y/\k in {3.5/0/2,1.5/-1/1,5.5/-1/1,.5/-2/.5,2.5/-2/.5,4.5/-2/.5,6.5/-2/.5}{
  \draw[pathline] (\x-\k,\y-1) -- (\x,\y) -- (\x+\k,\y-1);
}
\draw[active] (3.5,0)--(5.5,-1)--(4.5,-2)--(5,-3);
\node[hit] at (3.5,0) {$\emptyset$};
\node[item] at (1.5,-1) {$0$};\node[hit] at (5.5,-1) {$1$};
\foreach \x/\v in {.5/00,2.5/01,6.5/11}{\node[item] at (\x,-2) {$\v$};}
\node[hit] at (4.5,-2) {$10$};
\foreach \x/\v in {0/000,1/001,2/010,3/011,4/100,6/110,7/111}{\node[item] at (\x,-3) {$\v$};}
\node[hit] at (5,-3) {$101$};
\foreach \x in {0,1,2,3,4,6,7}{\node at (\x,-3.65) {$0$};}
\node[inkblue] at (5,-3.65) {$\mathbf{1}$};
\node[anchor=east,font=\small] at (-.55,-3.65) {$e_i$};
\node[anchor=east,font=\small] at (-.55,-3) {prefix};
\end{tikzpicture}
\caption{\label{fig:prefix}Computing the indicators $[i=j]$ for a three-qubit index $i$. Each vertex corresponds to a qubit indicating whether the first bits of $i$ agree with the binary string shown at that vertex. For example, the qubit labelled $10$ is one if the first two bits of $i$ are $10$. The filled vertices show the qubits in state $\ket{1}$ for $i=101$. At the last level of the tree the qubits form the string $e_i$.}
\end{figure}
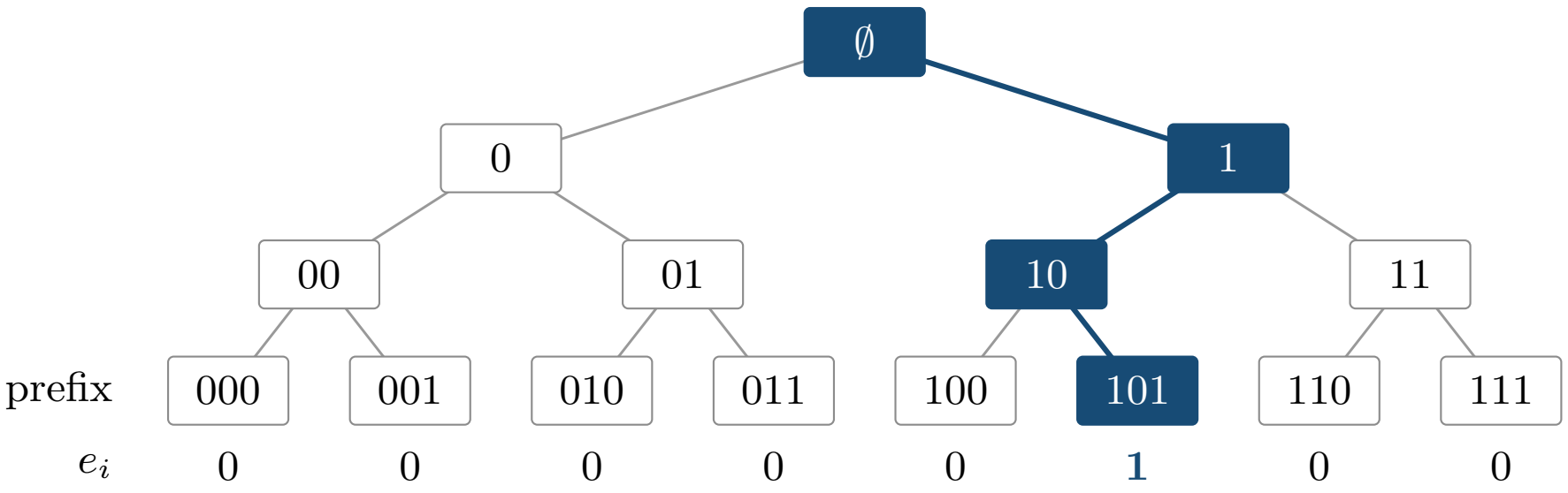

More generally, we refer to a string consisting of the first few bits of a binary string as a \emph{prefix}. For example, $1$, $10$ and $101$ are the nonempty prefixes of $101$. As illustrated in Fig.~\ref{fig:prefix}, we can compute the indicators for all possible prefixes of $i$ by considering one bit of $i$ at a time.

Suppose we have already computed a bit $f$ indicating whether the first $k$ bits of $i$ agree with a particular prefix, and let $\beta$ be the next bit of $i$. The indicators for the two longer prefixes obtained by appending a zero or a one are then
\begin{equation}\label{eq:prefix-split}
 f(1-\beta)=f\oplus f\beta,\qquad f\beta,
\end{equation}
respectively. Thus, having computed $f\beta$ with one Toffoli gate, we need only two CNOTs to obtain the other indicator. Starting with a one at the root of the tree gives us $e_i$, whereas starting with $z$ gives us $ze_i$. Even if we pad $w$ to the next power of two, the tree has only $\mathcal{O}(w)$ vertices, so the lookup requires only $\mathcal{O}(w)$ $T$ gates and $\mathcal{O}(w)$ auxiliary qubits. We return to the cost of the Clifford gates in Sec.~\ref{sec:clifford}.

\subsection{Phase states and gate teleportation}\label{sec:phase-teleportation}

For a fixed matrix $F$ there would be little advantage in using gate teleportation~\cite{gc} simply to apply $D_F$, since we can already do so using only Clifford gates. The advantage in our case is that we can prepare the phase states for several successive calls together, before we know the inputs to those calls.

In particular, instead of waiting until we have computed $ze_i$ and $e_r$ in Eq.~\eqref{eq:onehot}, we apply $D_F$ to two registers in uniform superposition to prepare the phase state
\begin{equation}\label{eq:phase-state}
 \ket{\phi_F}=D_F\ket{+}^{\otimes 2w}
 =2^{-w}\sum_{a,b\in\FF_2^w}(-1)^{a^{\mathsf T}Fb}\ket{a,b}.
\end{equation}
Once the inputs become available, we can consume this state to apply $D_F$ to the two input registers.

In our application we may be selecting the matrix $F$ itself in superposition. For example, each of the $m$ programs in Proposition~\ref{prop:fixed} may specify a different table of strings for the same colour $t$, and hence a different matrix $F_t$. Even within a single program, the table we need in a smaller circuit depends on the cell selected in calling that circuit. In either case we must be able to perform the measurements required for gate teleportation without revealing which matrix we have selected.

Let $x$ denote the label specifying the matrix $F_x$. For a lookup in a table of strings, $x$ determines which table we use, whereas $\xi$ in Eq.~\eqref{eq:colour-lookup} specifies an entry within that table. We refer to $x$ as a \emph{preserved label} if we leave its computational basis value unchanged until we have finished using it and uncomputed the corresponding temporary registers.

We will still need to look up corrections once we know the measurement outcomes. However, as we show below, for a given outcome we need only $2w+1$ correction bits for each possible choice of the matrix $F_x$, even though the matrix itself contains $w^2$ bits. We account for the cost of selecting among these corrections in Sec.~\ref{sec:cost}.

Recall from Sec.~\ref{sec:coherent-programs} that even a global phase in implementing a particular program can give an incorrect result when we select among programs. The following lemma shows that for each measurement outcome we obtain the same positive factor multiplying every selected operation, as required in Eq.~\eqref{eq:record}.

\begin{lemma}[Coherent application of a phase operation]
Let $x$\label{lem:phase-teleportation} be a preserved label selecting a $w$-by-$w$ binary matrix $F_x$. Given the coherent preparation
\begin{equation}\label{eq:phase-append}
 \ket x\longmapsto\ket x\ket{\phi_{F_x}},
\end{equation}
we can consume the phase state to apply $D_{F_x}$ controlled by a qubit $e$. For each outcome $(u,v)\in\FF_2^w\times\FF_2^w$ the unnormalised map after correction is
\begin{equation}\label{eq:feed}
 2^{-w}\sum_{x,e}\ket{x,e}\bra{x,e}\otimes D_{F_x}^{\,e}.
\end{equation}
The procedure uses $\mathcal{O}(w)$ elementary operations apart from reading and erasing the $2w+1$ correction bits indexed by $x$,
\begin{equation}\label{eq:phase-corrections}
 F_xv,\qquad F_x^{\mathsf T}u,\qquad u^{\mathsf T}F_xv .
\end{equation}
If we have a product of phase states for each fixed $x$, we can consume any one of them while preserving the others.
\end{lemma}

\begin{proof}
Consider first the case where we always apply $D_F$ for a fixed $F$. When the input becomes available, we XOR the two input registers into the corresponding registers of the phase state. For a computational basis input $\ket{a,b}$ we then have
\begin{equation}\label{eq:phase-xor}
 \ket{a,b}\ket{\phi_F}
 \longmapsto
 2^{-w}\sum_{s,t\in\FF_2^w}(-1)^{s^{\mathsf T}Ft}
 \ket{a,b}\ket{s+a,t+b}.
\end{equation}
Measuring the last two registers in the computational basis and obtaining $(u,v)$ selects the term with $s=a+u$ and $t=b+v$. The factor multiplying $\ket{a,b}$ is therefore
\begin{equation}\label{eq:opening}
 \begin{aligned}
 2^{-w}(-1)^{(a+u)^{\mathsf T}F(b+v)}
 &=2^{-w}(-1)^{a^{\mathsf T}Fb}\\
 &\quad{}\times(-1)^{a^{\mathsf T}Fv+u^{\mathsf T}Fb+u^{\mathsf T}Fv}.
 \end{aligned}
\end{equation}
The first sign gives precisely the operation we wanted. To cancel the terms involving $a$ and $b$ in the second sign, we simply apply Pauli $\mathsf{Z}$ gates to the qubits indicated by the bit strings $Fv$ and $F^{\mathsf T}u$, respectively.

For a fixed $F$ we could ignore the remaining sign $(-1)^{u^{\mathsf T}Fv}$. To see why we need to correct it when selecting among matrices, consider just one qubit in each register and take $F_0=(0)$ and $F_1=(1)$. For the outcome $u=v=1$ this sign is positive for $x=0$ and negative for $x=1$, so omitting the correction would have the effect of applying an additional Pauli $\mathsf{Z}$ to the selection qubit.

To see which corrections we need when we control the operation by $e$, we compute $ea$ in a temporary register and XOR it in place of $a$ into the first register of the phase state in Eq.~\eqref{eq:phase-xor}. For the selected matrix $F_x$ and measurement outcome $(u,v)$, the exponent of the sign in Eq.~\eqref{eq:opening} is now
\begin{equation}\label{eq:phase-disabled}
 (ea+u)^{\mathsf T}F_x(b+v)
 =
 \underbrace{e a^{\mathsf T}F_x b}_{\text{desired phase}}
 +\underbrace{(ea)^{\mathsf T}F_xv
 +b^{\mathsf T}F_x^{\mathsf T}u
 +u^{\mathsf T}F_xv}_{\text{terms to be corrected}},
\end{equation}
where the arithmetic is over $\FF_2$. In particular, even when $e=0$ and we wish to apply the identity, we still need to cancel the last two terms.

Once we know $(u,v)$, we can construct a table of corrections on a classical computer by evaluating Eq.~\eqref{eq:phase-corrections} for each possible $x$. We then use $x$ to look up the two strings and the bit in the corresponding entry. The two strings serve as \emph{correction masks}, i.e., as controls for Pauli $\mathsf{Z}$ gates on the registers containing $ea$ and $b$, respectively. Applying $\mathsf{Z}$ directly to the last bit cancels the remaining sign. Since we have preserved $x$, we can erase all the correction bits by repeating the lookup.

Uncomputing $ea$ then leaves us with the factor $2^{-w}(-1)^{e a^{\mathsf T}F_xb}$, giving Eq.~\eqref{eq:feed} by linearity. Computing and uncomputing $ea$ requires $2w$ Toffoli gates, and the remaining operations, apart from the lookups of the correction bits, require only $\mathcal{O}(w)$ Clifford gates, measurements and resets.

To see why the other phase states remain available, let $\mathcal I$ index the states we have yet to use, and include in $x$ all the preserved labels on which their matrices depend. The joint state can then be written as
\begin{equation}\label{eq:unused-phases}
 \sum_x\ket x\otimes\psi_x\otimes
 \bigotimes_{\lambda\in\mathcal I}\ket{\phi_{F_{x,\lambda}}},
\end{equation}
where the vectors $\psi_x$ need not be normalised and can include an arbitrary reference system. Suppose we use state $\lambda$ of width $w$, and let $D_{x,\lambda}^{(e)}$ denote the operation $D_{F_{x,\lambda}}$ controlled by $e$ on the appropriate registers in $\psi_x$. Applying Eq.~\eqref{eq:feed} to each term in Eq.~\eqref{eq:unused-phases} gives, for any one corrected outcome,
\begin{equation}\label{eq:remaining-phases}
 2^{-w}\sum_x\ket x\otimes D_{x,\lambda}^{(e)}\psi_x\otimes
 \bigotimes_{\lambda'\in\mathcal I\setminus\{\lambda\}}\ket{\phi_{F_{x,\lambda'}}}.
\end{equation}
Thus, although the phase states may be entangled with the label register, for each fixed $x$ the remaining states are precisely the ones we prepared.
\end{proof}

It follows from Eq.~\eqref{eq:feed} that each outcome has probability $2^{-2w}$, irrespective of the input, the choice of matrix or whether we apply the phase. In particular, we can measure and reset the same qubits in all cases without revealing any of these choices.

We can also change the input between successive uses of the phase states in Eq.~\eqref{eq:unused-phases} and even permute states of equal width controlled on $x$, provided we use the corrections for the matrix at the new position. We retain each label until we have consumed all the states that depend on it.

An additional advantage of preserving $x$ is that we can reuse the indicators for $x$ in all the lookups of Eq.~\eqref{eq:phase-corrections}, even though the corrections depend on the measurement outcomes. If $x$ has $M_x$ possible values after padding to a power of two, the tree in Fig.~\ref{fig:prefix} has $M_x-1$ branching points, so we can compute all the indicators $[x=x_0]$ using $\mathcal{O}(M_x)$ gates and qubits. To read a bit we use CNOTs to XOR into a clean qubit the indicators for those $x_0$ for which the bit is one. We can therefore use the same indicators until we are ready to change $x$, at which point we uncompute them. We account for the CNOTs used in these lookups in Sec.~\ref{sec:clifford}.

\subsection{Joint preparation of phase states}\label{sec:parity}

We will refer to three applications of $D_F$ with the same $F$ as a \emph{triple}. For example, consider the three calls for a given colour $t$ at the last subdivision. As we show in Sec.~\ref{sec:phase-recursion}, by concatenating several strings of $f_t$ in each row of $F_t$ we can load an entire string with one application of $D_{F_t}$. We therefore need two triples for this colour, one to load the strings and one to erase them, both using the same matrix $F_t$.

Let us now go up one level in the recursion and consider the first of the three calls for a given colour. The cell we select in this call determines which of several programs we are to implement at the last level. Each of these programs requires two triples for each of its colours. For the moment let us consider just the triple used to load the strings for the first colour in each program.

Suppose, for example, that we have a choice of four programs. We arrange the four matrices for this triple in a $2$-by-$2$ array, with $F_{ij}$ denoting the entire binary matrix for program $(i,j)$. If we were to specify a separate array for each of the three applications, we would need twelve matrices.

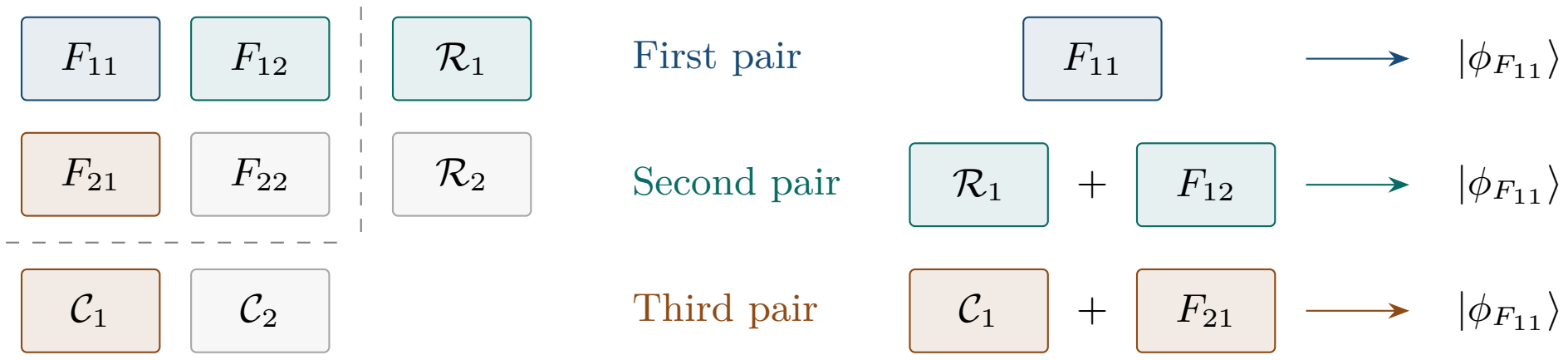
\begin{figure}[htbp]
\centering
\begin{tikzpicture}[x=1.35cm,y=0.92cm,>=Stealth,
  term/.style={rounded corners=1.2pt,draw=black!34,minimum width=11mm,minimum height=6.6mm,fill=black!3,inner sep=1pt},
  d/.style={term,draw=inkblue,fill=inkblue!10},
  r/.style={term,draw=tealgreen,fill=tealgreen!10},
  c/.style={term,draw=amberbrown,fill=amberbrown!11},
  lab/.style={anchor=west,font=\small}]
\node[d] at (0,0) {$F_{11}$};
\node[r] at (1,0) {$F_{12}$};
\node[r] at (2.19,0) {$\mathcal R_1$};
\node[c] at (0,-1) {$F_{21}$};
\node[term] at (1,-1) {$F_{22}$};
\node[term] at (2.19,-1) {$\mathcal R_2$};
\node[c] at (0,-2.18) {$\mathcal C_1$};
\node[term] at (1,-2.18) {$\mathcal C_2$};
\draw[black!50,dashed] (1.595,.45)--(1.595,-1.5);
\draw[black!50,dashed] (-.5,-1.59)--(1.5,-1.59);
\node[lab,inkblue] at (3.11,0) {First pair};
\node[lab,tealgreen] at (3.11,-1.09) {Second pair};
\node[lab,amberbrown] at (3.11,-2.18) {Third pair};
\node[d] at (5.91,0) {$F_{11}$};
\node[r] at (5.24,-1.09) {$\mathcal R_1$};
\node at (5.91,-1.09) {$+$};
\node[r] at (6.58,-1.09) {$F_{12}$};
\node[c] at (5.24,-2.18) {$\mathcal C_1$};
\node at (5.91,-2.18) {$+$};
\node[c] at (6.58,-2.18) {$F_{21}$};
\foreach \y/\co in {0/inkblue,-1.09/tealgreen,-2.18/amberbrown}{
 \draw[->,\co] (7.17,\y)--(7.78,\y);
 \node at (8.37,\y) {$\ket{\phi_{F_{11}}}$};
}
\end{tikzpicture}
\caption{\label{fig:parity}Preparing three phase states for the choice $(1,1)$. The array on the left includes the parity of each row and column. Each line on the right shows the matrices whose phases act on one pair of uniform registers. All three sums over $\mathbb F_2$ give $F_{11}$, and each position in the array is used at most once. Unused positions receive zero inputs.}
\end{figure}

We can reduce this number to eight by including the row parities $\mathcal R_1,\mathcal R_2$ and column parities $\mathcal C_1,\mathcal C_2$, as shown in Fig.~\ref{fig:parity}. As we saw in Eq.~\eqref{eq:outline-parity}, the three expressions for $F_{11}$ use disjoint sets of positions in the array. We can therefore assign a different pair of registers to each expression and use the phase operation for each stored matrix at most once. Indeed, since
\begin{equation}\label{eq:phase-sum}
 D_FD_{F'}\ket{a,b}
 =(-1)^{a^{\mathsf T}(F+F')b}\ket{a,b}
 =D_{F+F'}\ket{a,b},
\end{equation}
starting with each pair in uniform superposition gives us three copies of $\ket{\phi_{F_{11}}}$.

More generally, suppose we select among $q^2$ programs, with corresponding matrices $F_{ij}$ of width $w$ for $1\le i,j\le q$. We include the $2q$ additional matrices
\begin{align}
 \mathcal R_i&:=\sum_{k=1}^q F_{ik},\label{eq:row-parity}\\
 \mathcal C_j&:=\sum_{k=1}^q F_{kj}.\label{eq:col-parity}
\end{align}
Adding all the other matrices in row $i$ to $\mathcal R_i$ cancels each of them, leaving only $F_{ij}$. Doing the same for column $j$, we obtain
\begin{equation}\label{eq:recover}
 F_{ij}=\mathcal R_i+\sum_{k\ne j}F_{ik}
       =\mathcal C_j+\sum_{k\ne i}F_{kj}.
\end{equation}
Since row $i$ and column $j$ intersect only at $(i,j)$, which we have reserved for the first expression, the three sets of positions are again disjoint. This holds irrespective of whether some of the matrices at different positions happen to be equal.

To implement this construction in superposition over $(i,j)$, we start with three pairs of $w$-qubit registers in uniform superposition, one pair for each of the three phase states we wish to prepare. We also allocate a pair of $w$-qubit registers initially in state $\ket{0,0}$ for each of the $q^2+2q$ stored matrices. We then proceed as follows.
\begin{enumerate}
 \item For each position in the array, including the row and column parities, use $(i,j)$ to compute three bits indicating which of the expressions in Eq.~\eqref{eq:recover} use this position.
 \item Controlled by these bits, XOR the corresponding uniform registers into the pair at this position. Since at most one of the bits is one, the pair receives the basis indices of just one of the three uniform pairs, or remains in state $\ket{0,0}$.
 \item Apply $D_{F_*}$ to the pair at each position, where $F_*$ is the matrix stored there. A position we have not used contributes no phase, since $D_{F_*}\ket{0,0}=\ket{0,0}$.
 \item Undo the controlled XORs and uncompute the indicator bits. We can do so because the phase operations leave all the computational basis indices unchanged.
\end{enumerate}
By Eqs.~\eqref{eq:phase-sum} and~\eqref{eq:recover}, the net effect on each of the three uniform pairs is to apply $D_{F_{ij}}$. We have therefore implemented
\begin{equation}\label{eq:threecopies}
 \ket{i,j}\ket{+}^{\otimes 6w}\ket0
 \longmapsto
 \ket{i,j}\ket{\phi_{F_{ij}}}^{\otimes3}\ket0 ,
\end{equation}
where the last register contains all the temporary qubits. None of the three output pairs is measured in this preparation. When we use gate teleportation to implement the phases in step~3, it is a separate phase state that we measure.

Apart from reading the indicator bits and applying the phases, the circuit uses $\mathcal{O}((q^2+2q)w)$ elementary gates and qubits. The number of binary coefficients we need to specify for the phases is
\begin{equation}\label{eq:parity-storage}
 (q^2+2q)w^2=\left(1+\frac2q\right)q^2w^2 .
\end{equation}
Thus, by taking $q$ sufficiently large we can make the number of coefficients needed for three applications arbitrarily close to that for a single application.

\subsection{Induced matchings for parallel lookups}\label{sec:graph}

The saving in Eq.~\eqref{eq:parity-storage} suggests taking $q$ as large as possible. However, the $q^2$ original matrices contain $q^2w^2$ bits between them, so we would like to use only $\mathcal{O}(qw)$ qubits. In step~2 of Sec.~\ref{sec:parity} alone we used $2(q^2+2q)w$ qubits to supply the inputs to the phase operations.

We therefore divide the programs into $M$ groups of $q^2$ and apply the construction of Sec.~\ref{sec:parity} within the selected group. Suppose that for each program we need $L$ triples, all of width $w$. To prepare the states for all these triples together, step~3 then requires
\begin{equation}\label{eq:group-size}
 h:=(q^2+2q)L
\end{equation}
phase operations on separate pairs of registers. The advantage of dividing the programs into groups is that we can use the same $h$ pairs of registers whichever group we select.

There are $Mhw^2$ bits in the matrices for all the groups, so we would like to combine them into a single square matrix $\widehat F$ of width close to $w\sqrt{Mh}$. We can then accommodate the $2hw$ qubits needed for the input pairs provided $h\le\sqrt{Mh}$, or equivalently $M\ge h$.

We can now see why in Sec.~\ref{sec:schedule} we wanted many more cells of a given colour than colours at the next level. The number of cells determines how many groups we can form for a given $q$, whereas the number of colours at the next level determines how many triples we need for each program. As we show in Sec.~\ref{sec:coefficients}, for sufficiently large $D_\ell$ we can choose $q$ large enough to make the overhead for the parities in Eq.~\eqref{eq:parity-storage} small and still have many more groups than matrices in each group.

The difficulty is to arrange the matrices in $\widehat F$ so that we can apply just the $h$ phases for the selected group. If we can do so, we can prepare $\ket{\phi_{\widehat F}}$ before we know which group will be selected.

To see how to do so, let us first set aside the parity construction and consider the simpler problem of selecting among three groups of two phase operations each. Denoting the three pairs of matrices by $(A_1,A_2)$, $(B_1,B_2)$ and $(E_1,E_2)$, we can take
\begin{equation}\label{eq:matching-example}
 \widehat F=
 \begin{pmatrix}
 0&A_1&B_1\\
 A_2&0&E_1\\
 B_2&E_2&0
 \end{pmatrix}.
\end{equation}
For example, to apply $D_{B_1}$ and $D_{B_2}$ to pairs of registers with basis indices $(a_1,b_1)$ and $(a_2,b_2)$, respectively, we use
\begin{equation}\label{eq:matching-inputs}
 \begin{pmatrix}a_1\\0\\a_2\end{pmatrix}^{\mathsf T}
 \widehat F
 \begin{pmatrix}b_2\\0\\b_1\end{pmatrix}
 =a_1^{\mathsf T}B_1b_1+a_2^{\mathsf T}B_2b_2 .
\end{equation}
Notice that setting the middle register on each side to zero eliminates the contributions from the other two groups. It is also important that the top left and bottom right blocks of $\widehat F$ are zero. If, for example, we were to put a matrix $F_*$ in the top left block, we would obtain an unwanted term $a_1^{\mathsf T}F_*b_2$ coupling the two inputs.

More generally, divide $\widehat F$ into an $R$-by-$R$ array of $w$-by-$w$ blocks. We can describe the positions at which we store matrices by a bipartite graph, with one vertex for each block row on the left, one for each block column on the right and an edge for each occupied position. To apply the $h$ phase operations for one group, we require their blocks to lie in distinct rows and columns, so that we can supply a different input to each of them. In graph terminology the corresponding edges form a matching. Furthermore, to avoid the cross terms illustrated above, there must be no other edges between the endpoints of this matching. Such a matching is called an \emph{induced matching}.

Since we have $Mh$ matrices to accommodate, we clearly need $R\ge\sqrt{Mh}$. The following lemma shows that, provided we have sufficiently many groups compared with the number of matrices in each group, we can come arbitrarily close to this lower bound while routing the inputs to the selected positions at a cost linear in the width $Rw$ of the phase operation.

\begin{lemma}[Packing and routing]\label{lem:graph}
Fix a rational $0<\theta<1$. Let $M,h$ be positive integers with $Q:=\sqrt{Mh}$ sufficiently large and $h\le Q^{1-\theta}$. There is a bipartite graph with $R$ vertices on each side and $M$ edge-disjoint induced matchings of size $h$, where for a constant $\gamma>0$ depending only on $\theta$,
\begin{equation}\label{eq:pack}
 Q\le R\le(1+\mathcal{O}(Q^{-\gamma}))Q .
\end{equation}
Given the matching label, we can copy $h$ ordered pairs of $w$-qubit registers into zero registers at the corresponding endpoints and erase the copies after a diagonal phase, using $\mathcal{O}(wR)$ elementary operations and qubits plus reads of $\mathcal{O}(R)$ control bits. The graph, orderings and control settings can be found deterministically in time polynomial in $Mh$.
\end{lemma}

Here copying a register means XORing its computational basis index into a register initially in state $\ket0$. Since the intervening phase is diagonal, we can erase the copy by repeating the XOR.

We prove Lemma~\ref{lem:graph} in Appendix~\ref{app:graph-construction} using the construction of Alon, Moitra and Sudakov~\cite{ams}. An important consideration here is that if we used a general permutation network to route the $R$ registers on either side, we would incur an additional logarithmic factor. We avoid this by dividing the positions on each side into bins and subdividing the matchings so that no two endpoints of a matching on the same side lie in the same bin. We then need only permute the inputs among the bins and use one control bit per position to copy the input for its bin to that position. There are sufficiently few bins for the number of switches in this smaller permutation network to be $\mathcal{O}(R)$.

The following proposition gives the result we need to repeat the construction recursively. By consuming a single phase state prepared before we know which program will be selected, we can prepare all the phase states for one invocation of that program. For this purpose it suffices to be able to route the inputs to the endpoints of the induced matchings. The bound on $R$ in Eq.~\eqref{eq:pack} will only be needed when we count the gates and qubits.

\begin{proposition}[Preparation of the phase states for a selected program]\label{prop:joint-preparation}
Suppose we have $M$ groups of $q^2$ programs, each requiring $L$ triples of width $w$. Let a bipartite graph with $R$ vertices on each side have $M$ edge-disjoint induced matchings of size $h=(q^2+2q)L$, one per group. Assume that we can coherently copy and erase the registers for the selected matching as in Lemma~\ref{lem:graph} at the cost stated there.

For a preserved label $\xi$ selecting one of the $Mq^2$ programs, let $F_{\xi,\tau}$ denote the matrix for its $\tau$th triple. There is a single binary matrix $\widehat F$ of width $Rw$ such that we can implement the coherent preparation
\begin{equation}\label{eq:joint-preparation}
 \ket{\xi}\ket{\phi_{\widehat F}}\ket{0}^{\otimes 6wL}
 \longmapsto
 \ket{\xi}\ket{0}^{\otimes 2Rw}
 \bigotimes_{\tau=1}^L\ket{\phi_{F_{\xi,\tau}}}^{\otimes3}.
\end{equation}
For each measurement outcome the unnormalised map is $2^{-Rw}$ times the map in Eq.~\eqref{eq:joint-preparation}. Apart from reading and erasing $\mathcal{O}(Rw)$ instruction bits, the preparation uses $\mathcal{O}(Rw)$ elementary operations and auxiliary qubits.
\end{proposition}

The instruction bits specify which registers to use in the parity construction, how to route them for the selected group and which corrections to apply for the measurement outcome.

\begin{proof}
Assign an induced matching to each group and place its $h$ matrices, including the row and column parities for each triple, in the corresponding blocks of $\widehat F$. Since the matchings are edge-disjoint, no two matrices are assigned to the same block. We set all remaining blocks to zero.

The label $\xi$ specifies both a group and a position $(i,j)$ in its $q$-by-$q$ array. The group determines which $h$ matrices we use. For each triple, the position $(i,j)$ determines which of the three pairs of registers, if any, we supply to each of its $q^2+2q$ matrices.

For each of the $L$ triples we apply Hadamards to $6w$ qubits to prepare three uniform pairs and use $(i,j)$ to perform steps~1 and~2 of Sec.~\ref{sec:parity}. This gives us the $h$ input pairs for step~3. To implement that step, let $F'_1,\ldots,F'_h$ be the matrices for the selected group and denote the basis indices of the input pairs by $(a_l,b_l)$. Using the group label, we copy these indices to the corresponding endpoints of its matching, leaving all other positions zero. Denoting the resulting strings by $\widehat a$ and $\widehat b$, we have
\begin{equation}\label{eq:packed-joint-phase}
 \widehat a^{\mathsf T}\widehat F\widehat b
 =\sum_{l=1}^h a_l^{\mathsf T}F'_l b_l ,
\end{equation}
since the matching is induced. Hence a single application of $D_{\widehat F}$ gives us all $h$ phases.

We use $\ket{\phi_{\widehat F}}$ to apply this operation by Lemma~\ref{lem:phase-teleportation}, which gives the factor $2^{-Rw}$ for each measurement outcome. We then undo the routing and perform step~4 of Sec.~\ref{sec:parity}. By Eq.~\eqref{eq:threecopies} this gives the three desired states for each triple. The measurement and reset act only on the pair of registers initially containing $\ket{\phi_{\widehat F}}$.

The controlled XORs for the $L$ triples and their inverses require $\mathcal{O}(hw)$ gates and qubits, which is $\mathcal{O}(Rw)$ since a matching has at most $R$ edges. By the routing assumption and Lemma~\ref{lem:phase-teleportation}, the routing and gate teleportation also use $\mathcal{O}(Rw)$ elementary operations and qubits, apart from the instruction reads. We need $\mathcal{O}(h)$ bits to control the XORs, $\mathcal{O}(R)$ bits for routing and $2Rw+1$ bits for the corrections.
\end{proof}

In applying Proposition~\ref{prop:joint-preparation} recursively, it is important to distinguish two choices we make in superposition. Let the preserved label $x$ specify the current program and whether we wish to apply it, its adjoint or the identity. For a given call within this program, $x$ already determines the matrix $\widehat F_x$ whose phase state we have prepared. The cell index $\xi$ determines which of the smaller programs represented in $\widehat F_x$ we wish to apply.

For example, changing $\xi$ can change both the group and the position $(i,j)$ within it. We would then route the inputs differently in Eq.~\eqref{eq:packed-joint-phase}, but we would still apply $D_{\widehat F_x}$. Thus, to look up the corrections in Eq.~\eqref{eq:phase-corrections} we need only $x$ and the measurement outcome. We will use this observation in Sec.~\ref{sec:one-program} to bound the number of indicators we need to compute.

To see how much we have gained by preparing the states together, recall that there are $Mq^2$ programs, each requiring $L$ triples. If we specified the matrix for each triple just once for each program, we would have $Mq^2Lw^2$ binary coefficients. Writing $Q=\sqrt{Mh}$, we see that the number of coefficients of $\widehat F$ is
\begin{equation}\label{eq:joint-coefficients}
 (Rw)^2=\frac{R^2}{Q^2}\left(1+\frac2q\right)Mq^2Lw^2 .
\end{equation}
Thus we pay a factor of $1+2/q$ for the row and column parities and a factor of $R^2/Q^2$ for the unused positions in $\widehat F$. For sufficiently large $q$ the first factor is close to one, and by Lemma~\ref{lem:graph} the same is true of the second factor when $Q$ is sufficiently large and $h\le Q^{1-\theta}$.

Let us now return to the three calls for a given colour one level higher in the recursion, as in Sec.~\ref{sec:parity}. In the first call we use Eq.~\eqref{eq:joint-preparation} to prepare all the phase states needed within the program for the selected cell. In the second call we may select a different cell, so that we need to prepare an entirely different set of phase states. However, since $\widehat F$ contains the matrices for \emph{all} the cells of this colour, we simply use a fresh copy of $\ket{\phi_{\widehat F}}$ with the new cell label, and similarly for the third call. Thus, although we need $L$ triples for each of the selected programs, we require only one triple for this colour at the preceding level. In Sec.~\ref{sec:cost} we show how to choose the group sizes so that the extra factors in Eq.~\eqref{eq:joint-coefficients} have bounded product over all levels of the recursion.

\section{Gate and qubit counts}\label{sec:cost}

We are now in a position to prove the bounds on the number of gates and qubits in part~(ii) of Proposition~\ref{prop:fixed}. Recall that for a given dimension $d$ we use the same circuit layout for all the matrices we wish to block encode. The program specifies the random bits used to choose the two changes of basis at each subdivision and the bit strings for the rounded matrices at the leaves.

Consider first a single program. By Proposition~\ref{prop:joint-preparation}, we can use one phase state to prepare all the phase states needed for a call to a smaller program. We can therefore start with a fixed number of phase states for the entire matrix and use them to prepare the states we need as we proceed down the recursion.

There are two costs to consider here. First, in combining the matrices for the smaller programs we have added row and column parities and left some blocks of the combined matrix unused. We need to show that even after repeating this procedure at every level, the matrices specifying the initial phase states have only $\mathcal{O}(d^2)$ binary coefficients between them. Second, even if we can prepare these states with $\mathcal{O}(d)$ qubits, we need to account for all the gates and qubits we use in converting them into the states needed at successive levels.

Once we have bounded these costs for one program, we will show how to select coherently among $m$ such programs using $\mathcal{O}(d\sqrt m)$ $T$ gates and $\mathcal{O}(d\sqrt m)$ qubits. Finally, to obtain the logarithmic saving in the total gate count in Eq.~\eqref{eq:select-total}, we will use the same partial sums of the input bits to compute several output bits, as outlined in Sec.~\ref{sec:outline}.

\subsection{Recursive preparation of the phase states}\label{sec:phase-recursion}

To determine which phase states to prepare at the start of the computation, it is convenient to work backwards from the lookups at the leaves. Recall from Sec.~\ref{sec:schedule} that at depth $\ell$ we divide a matrix of dimension $z_\ell$ into $D_\ell^2$ blocks of dimension $z_{\ell+1}$, where $D_\ell=z_\ell/z_{\ell+1}$, and assign each block one of $s_\ell$ colours. By Eq.~\eqref{eq:cell}, the number of cells of each colour is
\begin{equation}\label{eq:cell-count}
 M_\ell:=\frac{D_\ell^2}{s_\ell}.
\end{equation}
We start with $z_0=d$ and make the last subdivision at depth $k$, so that $z_{k+1}=b$ is the dimension of the matrices at the leaves.

Consider the table of strings $f_t$ for one colour $t$ at depth $k$. We would like to perform a QROM lookup~\cite{lowqrom,babbush}, XORing any one of its $M_k$ strings of $K=21b^2$ bits into an arbitrary target register, as in Eq.~\eqref{eq:colour-lookup}. We will do so using a single application of the phase operation in Eq.~\eqref{eq:phase}. As for the single-bit lookup in Sec.~\ref{sec:qrom}, we apply Hadamards to the target register before and after the phase operation~\cite{rosenthal2026}. Thus, if the cell index is $\xi$ and the target register has value $y$ between the two layers of Hadamards, the phase we require is
\begin{equation}\label{eq:string-phase}
 (-1)^{y\cdot f_t(\xi)} .
\end{equation}

One way to obtain this phase would be to write one string in each row of a binary matrix and use the indicators for $\xi$ to select a row. However, this would require $M_k$ qubits just to specify the row, even though we need only $K$ qubits for $y$. We could halve the number of rows by writing two strings in each row, at the expense of doubling the length of the second input to the phase operation.

More generally, suppose we put $\mu$ strings in each row, where $\mu\le M_k$ is a power of two. Write $\xi=(i,r)$, where the last $\log\mu$ bits $r$ specify the position of the desired string within row $i$. Thus row $i'$ of our matrix is
\begin{equation}\label{eq:row-strings}
 \big(f_t(i',0),f_t(i',1),\ldots,f_t(i',\mu-1)\big).
\end{equation}
This gives us $M_k/\mu$ rows and $\mu K$ columns. We denote by $F_t$ the square binary matrix obtained by padding the shorter dimension with zeros.

To select the $r$th string in row $i$ we supply $e_i$ as the first input to the phase operation and put $y$ in position $r$ of the second input, with zeros elsewhere. Thus, before padding, the two inputs are
\begin{equation}\label{eq:string-inputs}
 \underbrace{e_i}_{M_k/\mu\text{ bits}}
 \qquad\text{and}\qquad
 \underbrace{e_r\otimes y}_{\mu K\text{ bits}} .
\end{equation}
For example, if $\mu=2$, the last bit of $\xi$ determines which half of the second input contains $y$,
\begin{equation}\label{eq:two-strings}
 e_r\otimes y=
 \begin{cases}
 (y,0^K),&r=0,\\
 (0^K,y),&r=1 .
 \end{cases}
\end{equation}
Padding the shorter input with zeros and applying $D_{F_t}$ gives us the desired phase in Eq.~\eqref{eq:string-phase}, since
\begin{equation}\label{eq:leaf-phase}
 e_i^{\mathsf T}F_t(e_r\otimes y)=y\cdot f_t(i,r).
\end{equation}
We then uncompute both inputs before applying the final Hadamards to the target register.

The product of the two lengths in Eq.~\eqref{eq:string-inputs} is $M_kK$, independent of $\mu$. To minimise the larger of the two we would therefore like to choose
\begin{equation}\label{eq:balance-string-inputs}
 \frac{M_k}{\mu}\approx\mu K,
 \qquad\text{i.e.,}\qquad
 \mu\approx\sqrt{\frac{M_k}{K}} .
\end{equation}
We can do so because $K\le M_k$. Indeed, $M_k\ge D_k=z_k/b\ge\sqrt d/b$, and $21b^3\le\sqrt d$ for $n_d=1+\log d\ge4096$. Rounding $\log\sqrt{M_k/K}$ to the nearest integer to obtain $\log\mu$ therefore gives a phase operation of width
\begin{equation}\label{eq:lookup}
 w_k:=\max\{M_k/\mu,\mu K\}\le\sqrt{2M_kK}.
\end{equation}
By Sec.~\ref{sec:qrom} we can compute the indicators for $i$ and $r$ using $\mathcal{O}(M_k/\mu+\mu)$ gates and qubits. Forming the $\mu$ controlled copies of $y$ and erasing them costs $\mathcal{O}(\mu K)$, so apart from applying the phase we need only $\mathcal{O}(w_k)$ gates and qubits.

Let $L_\ell$ denote the number of triples of phase states we need to supply for one application of a program at depth $\ell$. At the last subdivision we need one triple per colour to load the strings and another to erase them, so $L_k=2s_k$.

Now suppose that $\ell<k$ and that we have determined the $L_{\ell+1}$ triples of width $w_{\ell+1}$ needed for each of the smaller programs. For a given colour at depth $\ell$ we have a choice of $M_\ell$ such programs, one for each cell. To apply Proposition~\ref{prop:joint-preparation}, we divide them into groups of $q_\ell^2$ programs each. In the notation of Sec.~\ref{sec:graph}, the number of groups $M$ and the number of matrices $h$ in each group are
\begin{align}
 M&=\frac{M_\ell}{q_\ell^2},\label{eq:num-groups}\\
 h&=(q_\ell^2+2q_\ell)L_{\ell+1}.\label{eq:groups}
\end{align}
Here we have included the $2q_\ell$ row and column parities for each triple. We will choose $q_\ell$ and the number $R$ of block rows and columns of $\widehat F$ in Sec.~\ref{sec:coefficients}.

The cell index determines which induced matching to use and which row and column to select in Eq.~\eqref{eq:recover}. By Eq.~\eqref{eq:joint-preparation} we can then use one copy of $\ket{\phi_{\widehat F}}$ to prepare all $3L_{\ell+1}$ phase states for the selected program, before we know which cells we will select \emph{within} that program. The same $\widehat F$ serves for every cell of this colour, so we need just one triple for the three calls. Since $\widehat F$ has $R$ blocks of width $w_{\ell+1}$ in each row, we obtain, for $0\le\ell<k$,
\begin{align}
 L_\ell&=s_\ell,\label{eq:triple-count}\\
 w_\ell&=R w_{\ell+1}.\label{eq:phase-width}
\end{align}
Continuing in this way, we obtain the matrices for the $L_0$ triples at the root. For a fixed program we know all these matrices classically, so we can prepare the corresponding states using only Clifford gates.

\subsection{Controlled operations and adjoints}\label{sec:modes}

Before counting the gates, let us see why we are free to change the cell index between successive calls for the same colour. Suppose we are applying a program at depth $\ell<k$ with preserved label $x$. For the first of the three calls for a given colour, we have prepared a state $\ket{\phi_{\widehat F_x}}$ before knowing which cell we will select. Once the cell index $\xi$ is available, we extend the label to
\begin{equation}\label{eq:extended-label}
 x':=(x,\xi,\text{control settings}),
\end{equation}
where the control settings specify whether the call is enabled and the value of the sector qubit on entering the call. By Eq.~\eqref{eq:cell-unitary}, an enabled call applies the selected unitary in sector one and its adjoint in sector zero. For a disabled call we apply the identity. We denote the resulting operation on the data and persistent work registers of the smaller program by $V_{x'}^{\rm sel}$.

Let $\ket{\Phi_{\ell+1,x'}}$ be the product of the $3L_{\ell+1}$ phase states needed for this call and let $\ket{\Psi_x}$ contain the states we have set aside for later calls. In particular, $\ket{\Psi_x}$ includes the other two copies of $\ket{\phi_{\widehat F_x}}$ for the same colour. For a given measurement record, the preparation and use of the states for the smaller program can be written schematically as
\begin{equation}\label{eq:phase-call}
 \begin{aligned}
 &\ket{x'}\otimes\psi_{x'}
     \otimes\ket{\phi_{\widehat F_x}}\otimes\ket{\Psi_x}\\
 &\quad\xrightarrow{\text{Proposition~\ref{prop:joint-preparation}}}
   \ket{x'}\otimes\psi_{x'}
     \otimes\ket{\Phi_{\ell+1,x'}}\otimes\ket{\Psi_x}\\
 &\quad\xrightarrow{\text{smaller program}}
   \ket{x'}\otimes V_{x'}^{\rm sel}\psi_{x'}\otimes\ket{\Psi_x}.
 \end{aligned}
\end{equation}
Here we have omitted registers initially or finally in state $\ket0$ and the scalar factors common to all terms in the superposition. The vectors $\psi_{x'}$ need not be normalised and may include a reference system.

Notice that the states $\ket{\Phi_{\ell+1,x'}}$ we prepare in the first step depend on $\xi$, but we have consumed all of them by the end of the second step. The states $\ket{\Psi_x}$ that remain depend only on the earlier label $x$. We can therefore uncompute the indicators and temporary controls for $x'$ and change the cell index without affecting the states we will use in the next two calls.

Recall from Sec.~\ref{sec:coherent-programs} that, in order to use our block encodings in a linear combination of unitaries and subsequently perform oblivious amplitude amplification, we need to be able to apply the adjoint of each program even when the persistent work qubits are no longer in state $\ket{0}$.

At first sight, it might seem difficult to invert our circuit since we have performed intermediate measurements and consumed the phase states in the process. However, both the phase operation $D_F$ and the lookup in Eq.~\eqref{eq:colour-lookup} are their own inverses. We can therefore invert the circuit by performing the logical operations in reverse order, using freshly prepared phase states. In particular, we can use the same construction to prepare these states in either direction, interchanging their order when we wish to apply the adjoint.

There is a distinction here between the order in which we use the states prepared for a particular call and the order in which we perform the measurements throughout the recursion. For example, in either direction we must first consume a state of width $w_\ell$ to prepare the states of width $w_{\ell+1}$ for a call at the next depth. Reversing the order of the colours changes which matrices specify these states, but preserves the order of the widths.

Even when we wish to apply the identity, we carry out the same preparations and measurements. As we show in the following lemma, proved in Appendix~\ref{app:controls}, this allows us to use the same sequence of measurements for every term in a superposition of programs, their adjoints and the identity.

\begin{samepage}
\begin{lemma}[Controlled operations and adjoints]\label{lem:controls}
Let a preserved label $x$ specify a program for $V_x$ at depth $\ell\le k$ and a choice $V_x^{\rm sel}\in\{V_x,V_x^\dagger,I\}$, with $V_x^{\rm sel}=I$ for unused control settings. Given the product $\ket{\Phi_{\ell,x}}$ of the $3L_\ell$ phase states in the order required for the forward circuit, we can implement the corrected map
\begin{equation}\label{eq:controlled-record}
 K_h=\left(\prod_{j=1}^r2^{-w'_j}\right)
 \sum_x\ket{x}\bra{x}\otimes V_x^{\rm sel}
\end{equation}
for every measurement record $h$ and arbitrary inputs to the data and persistent work registers.

The number of calls to the smaller programs and the ordered list $w'_1,\ldots,w'_r$ of widths of the phase states consumed throughout the recursion depend only on $d$ and $\ell$. All temporary qubits are returned to $\ket0$, and phase states set aside for subsequent calls are preserved.

At each depth $\ell\le k$ the additional cost is $\mathcal{O}(L_\ell w_\ell)$ controlled swaps per call and a constant overhead per gate for the local reversible operations and phases.
\end{lemma}
\end{samepage}

\subsection{Number of coefficients in the phase matrices}\label{sec:coefficients}

In Sec.~\ref{sec:phase-recursion} we saw that for $\ell<k$ three phase states for a given colour suffice irrespective of the number of colours at the next level. We now need to determine how large these states are. Recall that a phase operation of width $w$ is specified by $w^2$ binary coefficients. If we increased the number of coefficients per matrix entry by even a small constant factor at every level, we could lose the linear dependence of the qubit count on $d$.

To see how we should choose the group size $q_\ell^2$, recall that we pay a factor of $1+2/q_\ell$ for the row and column parities at depth $\ell<k$. We would like the sum of the fractions $2/q_\ell$ to remain bounded as we increase the number of levels. Since $u_\ell=\log D_\ell$ increases by at least a factor of $1.9$ at each step, it suffices to take $q_\ell$ to be the smallest power of two greater than or equal to $u_\ell^2$. We therefore take
\begin{equation}\label{eq:positions-needed}
 q_\ell:=2^{\lceil2\log u_\ell\rceil},\qquad
 Q^2=Mh=M_\ell\left(1+\frac{2}{q_\ell}\right)L_{\ell+1},
\end{equation}
where we have divided the $M_\ell$ cells of a given colour into $M$ groups of $q_\ell^2$ cells each, with $h$ matrices per group as in Eqs.~\eqref{eq:num-groups} and~\eqref{eq:groups}. Thus $Q^2$ is the number of blocks we need to accommodate in the matrix $\widehat F$ for one colour at depth $\ell$. We suppress the dependence of $M,h,Q$ and $R$ on $\ell$.

The reason for taking $q_\ell$ to grow only polynomially in $u_\ell$ is that we still need sufficiently many groups to apply Lemma~\ref{lem:graph}. In particular, each time we double $q_\ell$, we reduce the number of groups by a factor of four and increase the number of matrices in each group by approximately the same factor. By Eqs.~\eqref{eq:num-groups} and~\eqref{eq:groups},
\begin{equation}\label{eq:size-ratio}
 \frac{M}{h}=\frac{M_\ell}{L_{\ell+1}}\,
 \frac{1}{q_\ell^4(1+2/q_\ell)} .
\end{equation}
Here $L_{\ell+1}=s_{\ell+1}$ except at the last subdivision, where $L_k=2s_k$.

Recall from Sec.~\ref{sec:schedule} that we chose the dimensions and the numbers of colours so that $M_\ell/s_{\ell+1}$ grows as a positive power of $D_\ell$. In particular, since $s_\ell=\Theta(D_\ell^\zeta)$ with $\zeta=9/14$ and $D_{\ell+1}\le D_\ell^{2.09}$, we have
\begin{equation}\label{eq:colour-growth}
 \frac{M_\ell}{s_{\ell+1}}
 =\Omega\!\left(D_\ell^{2-3.09\zeta}\right).
\end{equation}
Thus, although the exponent $2-3.09\zeta$ is quite small, it is positive. Since $q_\ell=\Theta((\log D_\ell)^2)$, it follows from Eq.~\eqref{eq:size-ratio} that $M/h$ also grows at least as a positive power of $D_\ell$.

Since $Q=\sqrt{Mh}$ grows only polynomially in $D_\ell$ and $h/Q=\sqrt{h/M}$, we can apply Lemma~\ref{lem:graph} for sufficiently large $D_\ell$. For smaller $D_\ell$ we can afford to leave a larger fraction of the positions in $\widehat F$ unused. The following lemma, proved in Appendix~\ref{app:graph-parameters}, gives a bound covering both cases.

\begin{lemma}[Packing the matrices for one colour]\label{lem:recursive-packing}
For each $0\le\ell<k$, $q_\ell^2$ divides $M_\ell$. We can choose the $M$ induced matchings and the routing circuit required in Proposition~\ref{prop:joint-preparation} so that, for some constants $C_*,\gamma'>0$ independent of $d$ and $\ell$,
\begin{equation}\label{eq:packing-error}
 1\le\frac{R^2}{Q^2}\le 1+C_*D_\ell^{-\gamma'}.
\end{equation}
The graph, the ordering of the edges in each matching and the routing settings can be found deterministically in time polynomial in $Mh$.
\end{lemma}

We can now bound the total number of coefficients. In doing so we count the coefficients of a matrix each time we use it, including all three uses in a triple.

\begin{lemma}[Number of phase coefficients]\label{lem:phase-count}
With the choices of Lemma~\ref{lem:recursive-packing}, the number of binary coefficients in the $3L_\ell$ phase operations for one program at depth $\ell$ satisfies
\begin{equation}\label{eq:phase-count}
 \mathcal B_\ell:=3L_\ell w_\ell^2=\mathcal{O}(z_\ell^2)
 \qquad (0\le\ell\le k).
\end{equation}
\end{lemma}

\begin{proof}
At the last subdivision we have two triples per colour. Thus, by Eq.~\eqref{eq:lookup},
\begin{equation}\label{eq:last-level-bits}
 \mathcal B_k=6s_kw_k^2
 \le12s_k M_kK=252z_k^2,
\end{equation}
where we have used $s_kM_k=D_k^2$, $K=21b^2$ and $D_kb=z_k$.

To see how this estimate changes when we go up one level, consider the construction of $\widehat F$ for one colour at depth $\ell<k$. We use $R^2$ positions for the $Q^2$ blocks in Eq.~\eqref{eq:positions-needed}, so by Eqs.~\eqref{eq:triple-count} and~\eqref{eq:phase-width} we have
\begin{equation}\label{eq:bits}
 \begin{aligned}
 \mathcal B_\ell
 &=3s_\ell R^2w_{\ell+1}^2\\
 &=\frac{R^2}{Q^2}\left(1+\frac{2}{q_\ell}\right)
    s_\ell M_\ell\,\underbrace{3L_{\ell+1}w_{\ell+1}^2}_{\mathcal B_{\ell+1}}.
 \end{aligned}
\end{equation}
Notice that the factor of three in the first line counts the calls we make for each colour at depth $\ell$. In the second line it accounts for the three uses of each matrix at depth $\ell+1$. Had we included a separate block in $\widehat F$ for each of these uses, we would have acquired an additional factor of three at every level.

Since $s_\ell M_\ell=D_\ell^2=(z_\ell/z_{\ell+1})^2$, we obtain
\begin{equation}\label{eq:per-entry}
 \frac{\mathcal B_\ell}{z_\ell^2}
 =\underbrace{\frac{R^2}{Q^2}}_{\text{unused positions}}\quad
 \underbrace{\left(1+\frac{2}{q_\ell}\right)}_{\text{row and column parities}}\,
 \frac{\mathcal B_{\ell+1}}{z_{\ell+1}^2}.
\end{equation}
It therefore suffices to show that the product of the two factors in Eq.~\eqref{eq:per-entry} over all levels is bounded independently of $d$.

By Lemma~\ref{lem:accumulation} we have $u_\ell\ge36(1.9)^\ell$, so that
\begin{equation}\label{eq:overhead-sums}
 \sum_{\ell=0}^{k-1}\frac{2}{q_\ell}
 \le\frac{2}{36^2}\sum_{\ell=0}^\infty 1.9^{-2\ell},
 \qquad
 \sum_{\ell=0}^{k-1}D_\ell^{-\gamma'}
 \le\sum_{\ell=0}^\infty 2^{-36\gamma'(1.9)^\ell}.
\end{equation}
Both sums are therefore bounded independently of $d$. Using Lemma~\ref{lem:recursive-packing} and $1+x\le e^x$ in Eq.~\eqref{eq:per-entry} and iterating to depth $k$ gives
\begin{equation}\label{eq:total-bits}
 \frac{\mathcal B_\ell}{z_\ell^2}
 \le \exp\!\left[\sum_{j=\ell}^{k-1}
 \left(C_*D_j^{-\gamma'}+\frac{2}{q_j}\right)\right]
 \frac{\mathcal B_k}{z_k^2}=\mathcal{O}(1),
\end{equation}
as required.
\end{proof}

There are $(d/z_\ell)^2$ matrices of dimension $z_\ell$ at depth $\ell$. Thus even if we specify the phase operations for \emph{all} the programs at this depth, as we do in the classical computation of Sec.~\ref{sec:compiler}, the number of binary coefficients at any one depth is only
\begin{equation}\label{eq:coefficients-level}
 (d/z_\ell)^2\mathcal B_\ell=\mathcal{O}(d^2).
\end{equation}

\subsection{\texorpdfstring{$T$}{T} count and qubit count for a single program}\label{sec:one-program}

By Lemma~\ref{lem:phase-count} the coefficient matrices at the root have $\mathcal{O}(d^2)$ entries in total. Since the number of colours at the root is bounded independently of $d$ by Lemma~\ref{lem:accumulation}, we can therefore store all the initial phase states in $\mathcal{O}(d)$ qubits. How many gates and qubits do we need to use these states throughout the recursion?

At depth $\ell$ we have to specify the phase matrices for all $(d/z_\ell)^2$ programs in the classical computation. On the quantum computer, however, we select among these programs in superposition. We therefore need to count how often we make this selection. Moreover, although each phase matrix has $w_\ell^2$ entries, the corresponding state occupies only $2w_\ell$ qubits and we can consume it using $\mathcal{O}(w_\ell)$ elementary operations apart from reading and erasing the classical instructions.

To illustrate how we count the calls, suppose for the moment that we use the colouring of Fig.~\ref{fig:cell-colours} at the first subdivision, so that $D_0=8$ and $s_0=4$. Although there are $64$ smaller programs, we make only three calls for each of the four colours. In each call we select among the $16$ programs of that colour in superposition. If the smaller programs themselves require a further subdivision, the number of phase states we consume at depth one is therefore
\begin{equation}\label{eq:colour-call-count}
 \underbrace{12}_{\text{calls}}\,
 \underbrace{3L_1}_{\text{states per call}}
 =36L_1 .
\end{equation}
More generally, denoting the number of calls at depth $\ell$ in one application of the entire circuit by $E_\ell$, we have
\begin{equation}\label{eq:calls}
 E_0:=1,\qquad E_{\ell+1}=3s_\ell E_\ell .
\end{equation}
Each call at depth $\ell\le k$ consumes $3L_\ell$ states of width $w_\ell$, irrespective of the number of programs we select among.

In addition to the phase states we need to supply classical instructions for each call. For example, to implement the changes of basis for a selected matrix we look up the random bits in Lemma~\ref{lem:flat} using the cell indices that led to this matrix. We can use the same indices to look up the corrections to a phase operation. Although the measurement outcomes determine which corrections we need, we know these outcomes classically, so we need not include them in the quantum register used for the lookup.

Let $\tau$ index the calls at depths $0,\ldots,k$, including the initial application. We refer to the cell indices and control settings retained for call $\tau$ as its \emph{internal label} $x_\tau$. As in Sec.~\ref{sec:phase-teleportation}, we compute the indicators $[x_\tau=a]$ for all possible values $a$ once and reuse them for every lookup that depends on $x_\tau$. We denote the number of these indicators, including padding, by $A_\tau$.

In fact, we may still need the indicators for one call when preparing the phase states for a smaller call. In the first step of Eq.~\eqref{eq:phase-call}, for example, we use the indicators for $x'$ to route the inputs, whereas we use those for $x$ to look up the corrections for $\widehat F_x$.

We therefore count the indicators separately from the bits we read. Let $K_e$ be the number of bits we read in the $e$th instruction lookup, counting a repeated lookup to erase the bits separately. The strings specifying the rounded leaf matrices are supplied by the phase states, so we do not count them again in $K_e$.

The following lemma gives the $T$ count and the qubit count for a single program. For these bounds it would suffice to show that we compute $\mathcal{O}(d)$ indicators. We show that their number is in fact sublinear in $d$. As we will see in Sec.~\ref{sec:clifford}, this stronger bound allows us to obtain the logarithmic saving in the total gate count even when we read only a few bits at a time. We will also use the bound on the number of calls to the leaf circuits in Sec.~\ref{sec:compiler-precision} to determine the precision required in the classical computation.

\begin{lemma}[Cost of a single program]\label{lem:single-program}
For one application of a fixed program of dimension $d$, including the controls of Lemma~\ref{lem:controls}, the sum of the widths of the phase states consumed and the total number of instruction bits read satisfy
\begin{align}
 \sum_{\ell=0}^k 3E_\ell L_\ell w_\ell&=\mathcal{O}(d),\label{eq:sumwidth}\\
 \sum_e K_e&=\mathcal{O}(d).\label{eq:volume2}
\end{align}
The number of indicators and the number of calls to the leaf circuits satisfy
\begin{align}
 \sum_\tau A_\tau&=\mathcal{O}\!\left(d^{98/100}\poly(n_d)\right),\label{eq:volume}\\
 E_{k+1}&\le(3\cdot2^9)^{k+1}(d/b)^{9/14}.\label{eq:leaf-calls}
\end{align}
Both the $T$ count and the width of the circuit are $\mathcal{O}(d)$. Apart from the Clifford gates implementing the phase operations at the root and the binary linear maps for reading and erasing instructions, it uses $\mathcal{O}(d)$ elementary operations in total.
\end{lemma}

\begin{proof}
For $\ell<k$, using one phase state of width $w_\ell$ to prepare the states for the next call costs $\mathcal{O}(w_\ell)$ elementary operations and qubits by Proposition~\ref{prop:joint-preparation}, apart from reading and erasing $\mathcal{O}(w_\ell)$ bits of classical instructions. These bits specify the controlled copies for the parities, the routing and the corrections in Eq.~\eqref{eq:phase-corrections}. At depth $k$ the same bounds follow from Lemma~\ref{lem:phase-teleportation} and the construction of Sec.~\ref{sec:phase-recursion}. By Lemma~\ref{lem:controls}, reversing the order of the states for the adjoint also costs only a number of gates linear in the sum of their widths.

Since each of the $E_\ell$ calls uses $3L_\ell$ states, by Lemma~\ref{lem:phase-count} the sum of the widths at depth $\ell$ is
\begin{equation}\label{eq:widthsum}
 E_\ell\,3L_\ell w_\ell
 =E_\ell\sqrt{3L_\ell\mathcal B_\ell}
 =\mathcal{O}\big(E_\ell z_\ell\sqrt{s_\ell}\big).
\end{equation}
This is where we benefit a second time from having many more cells of a given colour than colours at the next level. When we go from depth $\ell$ to $\ell+1$ for $\ell<k$, we make $3s_\ell$ times as many calls, but the dimension decreases by a factor of $D_\ell$. Thus, writing $\mathcal W_\ell:=E_\ell z_\ell\sqrt{s_\ell}$, we have
\begin{equation}\label{eq:work}
 \frac{\mathcal W_{\ell+1}}{\mathcal W_\ell}
 =\frac{3\sqrt{s_\ell s_{\ell+1}}}{D_\ell}
 =3\sqrt{\frac{s_{\ell+1}}{M_\ell}} .
\end{equation}
Thus our bound on the sum of the widths has precisely the dependence on the numbers of colours suggested by Eq.~\eqref{eq:lookup-estimate-ratio}, even though we select among the smaller programs in superposition.

By Eqs.~\eqref{eq:colourCounts} and~\eqref{eq:ratios} we obtain
\begin{equation}\label{eq:work-decrease}
 \frac{\mathcal W_{\ell+1}}{\mathcal W_\ell}
 \le 3\cdot2^9\,2^{-[19-9(2.09)]u_\ell/28}.
\end{equation}
Since $19-9(2.09)>0$ and $u_\ell\ge36(1.9)^\ell$, the right-hand side of Eq.~\eqref{eq:work-decrease} decreases to zero at least doubly exponentially in $\ell$. Thus, after a constant number of levels, $\mathcal W_\ell$ decreases by at least a factor of two at each step. Moreover, $s_0=\mathcal{O}(1)$ since $36\le u_0<108$ by Lemma~\ref{lem:accumulation}. Summing over the levels therefore gives Eq.~\eqref{eq:sumwidth}, since $\mathcal W_0=d\sqrt{s_0}=\mathcal{O}(d)$.

Since a phase state of width $w_\ell$ occupies $2w_\ell$ qubits, this bounds even the sum of the numbers of qubits occupied by states used at different times. In particular, we have allowed for the states waiting to be used while we apply a smaller program.

To count the indicators, consider a call at depth $\ell\le k$. At each depth $\ell'<\ell$ we selected one of $M_{\ell'}$ cells. We know the colour from the position of the call in the circuit and the direction in which we are applying the program. Thus the direction and the other controls require only a constant number of additional bits per level. For some constant $C_{\rm lab}$, allowing also for padding to a power of two, we have
\begin{equation}\label{eq:labelcount}
 A_\tau=\mathcal{O}\!\left(C_{\rm lab}^{\ell}\prod_{\ell'<\ell}M_{\ell'}\right).
\end{equation}
We compute the indicators for $x_\tau$ just before preparing the phase states for call $\tau$ and uncompute them when we release the label. At the last subdivision we use the separate row and column indicators of Sec.~\ref{sec:phase-recursion} to select a leaf string. Their cost is already included in the $\mathcal{O}(w_k)$ operations for the lookup.

To sum Eq.~\eqref{eq:labelcount} over the $E_\ell$ calls at depth $\ell$, notice that
\begin{equation}\label{eq:label-paths}
 E_\ell\prod_{\ell'<\ell}M_{\ell'}
 =\prod_{\ell'<\ell}\left(3s_{\ell'}\frac{D_{\ell'}^2}{s_{\ell'}}\right)
 =3^\ell\left(\frac{d}{z_\ell}\right)^2 .
\end{equation}
Thus increasing the number of colours increases the number of calls, but reduces the number of possible cell indices by exactly the same factor. Since $k=\mathcal{O}(\log n_d)$, the factors exponential in $\ell$ contribute only a polynomial in $n_d$. Using $z_k=\Theta(d^{51/100})$ from Sec.~\ref{sec:schedule}, we obtain
\begin{equation}\label{eq:indicator-sum}
 \sum_\tau A_\tau
 =\mathcal{O}\!\left((d/z_k)^2\poly(n_d)\right)
 =\mathcal{O}\!\left(d^{98/100}\poly(n_d)\right).
\end{equation}
This is why we stopped the first $k$ subdivisions at a dimension slightly larger than $\sqrt d$. The number of indicators is then sublinear in $d$, even allowing for the polynomial in $n_d$.

By Eq.~\eqref{eq:sumwidth}, the phase corrections, routing and parity controls require only $\mathcal{O}(d)$ instruction bits in total. The random bits specifying the changes of basis and the gates needed to implement them cost only $\poly(n_d)$ per call by Lemma~\ref{lem:flat}. The same gate bound holds for a scan at a leaf by Lemma~\ref{lem:rounded-leaf}. For each colour we also need $\poly(n_d)$ gates for comparisons, reflections and updates of the failure time. We can count these gates together with the three calls for that colour at the next depth.

Since the number of calls at least triples at each step, their total number is at most a constant times the number at the leaves. By Eqs.~\eqref{eq:calls} and~\eqref{eq:colourCounts},
\begin{equation}\label{eq:leaf-product}
 E_{k+1}=\prod_{\ell=0}^k3s_\ell
 \le (3\cdot2^9)^{k+1}\left(\prod_{\ell=0}^kD_\ell\right)^{9/14}
 =(3\cdot2^9)^{k+1}(d/b)^{9/14}.
\end{equation}
As $k=\mathcal{O}(\log n_d)$, these remaining costs are at most $d^{9/14}\poly(n_d)=o(d)$. This proves Eq.~\eqref{eq:volume2} as well as the bound on the number of leaf calls.

By Sec.~\ref{sec:phase-teleportation} we can compute and erase the indicators with $\mathcal{O}(\sum_\tau A_\tau)=o(d)$ gates and qubits. Once we have computed them, we need only Clifford gates to read the instructions for a fixed program. We can also apply the phase operations at the root using only Clifford gates. Since all the remaining operations cost $\mathcal{O}(d)$ in total by the preceding bounds, the $T$ count is $\mathcal{O}(d)$.

The same estimates cover the qubits for the phase states, the indicators, the instructions and the temporary registers. The persistent work registers can be reused for successive calls at the same depth and require only $\poly(n_d)$ qubits along a path in the recursion tree. Thus the width is also $\mathcal{O}(d)$.
\end{proof}

\subsection{Coherent selection among programs}\label{sec:select-programs}

We now return to the $m$ programs in Proposition~\ref{prop:fixed}. Recall from Sec.~\ref{sec:coherent-programs} that for unitary synthesis these programs give the successive corrections to our approximation to $\eta U$. We would like to use a single circuit for all of them, with the selection register determining which classical data the circuit accesses.

There are two places where we need to make this selection. We need to prepare the initial phase states for the selected program and, throughout the computation, read the instructions for the same program. In both cases we arrange the programs in a square array of side $L_{\rm ext}$, where $L_{\rm ext}$ is the least power of two at least $\sqrt m$. We fill any unused positions by repeating a valid program. Writing the program index as
\begin{equation}\label{eq:program-row-column}
 j=\iota L_{\rm ext}+\nu,\qquad 0\le\iota,\nu<L_{\rm ext},
\end{equation}
we can use the first and last $\log L_{\rm ext}$ bits of $j$ to compute the row and column indicators, respectively, padding $j$ with leading zeros if necessary.

Consider first one of the phase states at the root, and let $F_{rt}$ be the binary matrix of width $w$ specifying this state for the program in row $r$ and column $t$. In Sec.~\ref{sec:graph} we needed to apply several phase operations simultaneously. We used induced matchings to prevent the other occupied positions in the array from introducing unwanted cross terms. Here, for any given program index $j$, we need only the matrix $F_{\iota\nu}$. We can therefore use every position in the array, since we supply a nonzero input to at most one block row and one block column.

To apply the phase for $F_{\iota\nu}$ to a pair of registers with basis indices $\alpha,\beta$, we prepare two sets of $L_{\rm ext}$ registers initially in state $\ket0$. We XOR $\alpha$ into register $\iota$ of the first set and $\beta$ into register $\nu$ of the second. Thus, with $\alpha_r:=[\iota=r]\alpha$ and $\beta_t:=[\nu=t]\beta$, the phase operation for the entire array of blocks $F_{rt}$ has exponent
\begin{equation}\label{eq:external}
 \sum_{r,t}\alpha_r^{\mathsf T}F_{rt}\beta_t
 =\alpha^{\mathsf T}F_{\iota\nu}\beta .
\end{equation}
We then undo the controlled XORs. Starting with the two original registers in uniform superposition therefore gives us the desired phase state. Since the matrix for the entire array is fixed, we can apply its phase using Clifford gates. Each controlled XOR of a $w$-bit string uses $w$ Toffoli gates, so preparing this phase state requires $\mathcal{O}(L_{\rm ext}w)$ $T$ gates and $\mathcal{O}(L_{\rm ext}w)$ qubits. Summing over the states at the root gives $\mathcal{O}(L_{\rm ext}d)$ for both counts.

For the instruction lookups we also need to take account of the internal labels. Consider, for example, the corrections to a phase operation. Once we know the measurement outcome, we can calculate the correction bits classically for every program $j$ and every possible value of the internal label $x_\tau$ specifying the phase matrix within that program. If we computed a separate indicator for each pair $(j,x_\tau)$, however, we would multiply the cost in Eq.~\eqref{eq:volume} by $m$.

We can reduce this factor to $L_{\rm ext}$ by combining the indicators for $x_\tau$ with those for just the \emph{row} of the selected program. For a given call $\tau$, let $x_0$ range over the $A_\tau$ possible values of the internal label $x_\tau$. Using one Toffoli gate per pair of indicators we compute the $L_{\rm ext}A_\tau$ bits
\begin{equation}\label{eq:row-indicator}
 g^{(\tau)}_{r,x_0}:=[\iota=r][x_\tau=x_0].
\end{equation}
Suppose that lookup $e$ uses the indicators of call $\tau$. Let $h$ denote the measurement record so far and let $b_e(r,t,x_0,h)$ be the $K_e$ instruction bits for the program in row $r$ and column $t$ when $x_\tau=x_0$. For each computational basis value of $\iota$ and $x_\tau$, exactly one of the bits in Eq.~\eqref{eq:row-indicator} is one. Thus for each column $t$ we have
\begin{equation}\label{eq:instruction}
 \bigoplus_{r,x_0}g^{(\tau)}_{r,x_0}\,b_e(r,t,x_0,h)
 =b_e(\iota,t,x_\tau,h).
\end{equation}
Since the strings $b_e(r,t,x_0,h)$ are known classically for the observed record $h$, we can compute the instructions for the entire selected row with a single binary linear map,
\begin{equation}\label{eq:instruction-row}
 \underbrace{\big(g^{(\tau)}_{r,x_0}\big)_{r,x_0}}_{L_{\rm ext}A_\tau\text{ input bits}}
 \quad\longmapsto\quad
 \underbrace{\begin{pmatrix}
 b_e(\iota,0,x_\tau,h)\\
 b_e(\iota,1,x_\tau,h)\\
 \vdots\\
 b_e(\iota,L_{\rm ext}-1,x_\tau,h)
 \end{pmatrix}}_{L_{\rm ext}K_e\text{ output bits}} .
\end{equation}
We compute these outputs into registers initially in state $\ket0$ using only CNOTs, leaving the indicators unchanged.

Writing $s_t:=b_e(\iota,t,x_\tau,h)$, it remains to select $s_\nu$ from the strings in Eq.~\eqref{eq:instruction-row}. We use the least significant bit of $\nu$ to swap the desired string in each adjacent pair into the first register of that pair~\cite{lowqrom}. We then repeat this procedure on the first registers of the pairs using the next bit of $\nu$, and so on.

For example, if $L_{\rm ext}=4$ and $\nu=11_2$, the contents of the four registers change as follows.
\begin{equation}\label{eq:four-column-selection}
 \begin{aligned}
 &(s_0,s_1,s_2,s_3)\\
 &\quad\xrightarrow{\text{two controlled swaps}}(s_1,s_0,s_3,s_2)\\
 &\quad\xrightarrow{\text{one controlled swap}}(s_3,s_0,s_1,s_2).
 \end{aligned}
\end{equation}

Thus the number of controlled swaps of $K_e$-qubit registers needed to bring $s_\nu$ to the first position is
\begin{equation}\label{eq:column-swap-count}
 \sum_{q=1}^{\log L_{\rm ext}}\frac{L_{\rm ext}}{2^q}
 =L_{\rm ext}-1 .
\end{equation}
We copy out $s_\nu$ and reverse the swaps and the linear map. Since we can swap two qubits conditionally using one Toffoli gate and two CNOTs, the swaps in both directions together require $\mathcal{O}(L_{\rm ext}K_e)$ $T$ gates. Alternatively, in place of the swaps we can use the column indicators to XOR $[\nu=t]s_t$ into the output register for each column $t$, which takes $L_{\rm ext}K_e$ Toffoli gates.

When we repeat the lookup to erase the string after use, we must use the \emph{same} record $h$, even if we have made further measurements in the meantime. We can retain the earlier outcomes classically for this purpose.

We can reuse the bits in Eq.~\eqref{eq:row-indicator} for all the lookups using $x_\tau$ before we erase its indicators.

We also need to determine whether to apply the selected unitary, its adjoint or the identity. Recall from Eq.~\eqref{eq:binary-selection} that this choice may depend on both the program index $j$ and the control setting $a$. Since the control register contains only a constant number of qubits, it has a constant number of possible settings. We can therefore look up the two bits specifying the required operation as in Eq.~\eqref{eq:instruction-row}, with $a$ in place of the internal label. For an unused control setting or a padded program index we specify the identity.

After applying the selected operation, we reverse these steps to erase the bits specifying our choice and uncompute the indicators for $\iota$, $\nu$ and $a$, leaving the selection and control registers unchanged.

Thus we pay for the row selection once per call and for the column selection once per lookup. In either case we use $L_{\rm ext}=\mathcal{O}(\sqrt m)$ rows or columns, even though we are selecting among $m$ programs.

\subsection{Total gate count}\label{sec:clifford}

The two operations for which we have yet to count the Clifford gates are the phase operations at the root and the instruction lookups in Eq.~\eqref{eq:instruction-row}. We can treat both as binary linear maps. Indeed, conjugating $D_F$ by Hadamards on the first register gives
\begin{equation}\label{eq:phase-linear}
 (H^{\otimes w}\otimes I)D_F(H^{\otimes w}\otimes I)
 \ket{u,v}=\ket{u\oplus Fv,v}.
\end{equation}
For a $w$-by-$w$ matrix $F$ we could therefore implement $D_F$ using at most $w^2$ CNOTs and $2w$ Hadamards. To obtain the logarithmic saving in Eq.~\eqref{eq:select-total}, we would like to compute partial sums of the bits of $v$ once and use them for several entries of $Fv$.

For example, suppose several outputs contain the sum of the first two input bits, $v_1\oplus v_2$. We can compute this sum in an auxiliary qubit, use it as the control of a CNOT for each of these outputs and then uncompute it. In fact, in doing so we can also make $v_1$ and $v_2$ individually available as controls by taking the auxiliary qubit through the sequence
\begin{equation}\label{eq:gray-example}
 0\longrightarrow v_1\longrightarrow v_1\oplus v_2
 \longrightarrow v_2\longrightarrow 0 .
\end{equation}
Each output then requires at most one CNOT to account for both input bits. The following lemma gives the corresponding saving for larger groups of inputs, allowing the number of inputs and outputs to differ as required for the instruction lookups. We use the idea of sharing partial sums in the synthesis of linear reversible circuits~\cite{patel}.

\begin{lemma}[Binary linear maps]\label{lem:linear}
Let $F$ be a binary matrix with $a_{\rm in}\ge1$ columns and $a_{\rm out}\ge1$ rows. We can implement the map $\ket{u,v}\mapsto\ket{u\oplus Fv,v}$ with one clean auxiliary qubit and
\begin{equation}\label{eq:gray}
 \mathcal{O}\!\left(\frac{a_{\rm in}a_{\rm out}}{\log(2+a_{\rm out})}
            +a_{\rm out}\right)
\end{equation}
CNOTs.
\end{lemma}

\begin{proof}
We would like to take the groups as large as possible while keeping the cost of computing all the partial sums for one group comparable to the number of outputs. We therefore divide the inputs into groups of $\lceil\log(1+a_{\rm out})\rceil$ bits, shortening the last group if necessary.

For each group we visit all subsets of its bits in cyclic binary Gray code order, i.e., starting and ending with the empty set and adding or removing a single bit at each step. As in Eq.~\eqref{eq:gray-example}, we need only one CNOT per step to update the parity in the auxiliary qubit, which returns to zero at the end. When we reach the subset specified by a given row of $F$ within this group, we XOR the parity into the corresponding output qubit. We can omit this operation for the empty subset.

There are at most $2^{\lceil\log(1+a_{\rm out})\rceil}=\mathcal{O}(a_{\rm out})$ steps per group and at most $a_{\rm out}$ CNOTs to update the outputs. Multiplying by the number of groups and allowing for rounding up gives Eq.~\eqref{eq:gray}.
\end{proof}

We can now use Lemma~\ref{lem:linear} to count the Clifford gates in the two parts of the construction of Sec.~\ref{sec:select-programs}. Recall from Sec.~\ref{sec:coherent-programs} that for a binary program index $j$ and control setting $a$ we wish to implement
\begin{equation}\label{eq:coherent-unitary}
 \mathsf{SEL}_{\rm bin}\ket{j,a}\ket{\psi}
 =\ket{j,a}\otimes V_j^{(a)}\ket{\psi},
\end{equation}
where $V_j^{(a)}$ is the selected unitary, its adjoint or the identity. The following proposition shows that we can do so while achieving all three bounds in part~(ii) of Proposition~\ref{prop:fixed} simultaneously.

\begin{proposition}[Coherent selection among programs]\label{prop:coherent-selection}
Let $d\ge d_0$ be a power of two. For any list of $m\ge1$ programs of dimension $d$ on the common circuit layout of Secs.~\ref{sec:phase-recursion}--\ref{sec:coefficients}, the circuit of Sec.~\ref{sec:select-programs} implements $\mathsf{SEL}_{\rm bin}$ and satisfies Eq.~\eqref{eq:record} on arbitrary inputs. For every measurement record it uses
\begin{equation}\label{eq:coherent-cost}
 G_T,W=\mathcal{O}(d\sqrt m),\qquad
 G=\mathcal{O}\!\left(\frac{d^2m}{\log(2+dm)}\right).
\end{equation}
\end{proposition}

\begin{proof}
For each basis value of the selection register, Eq.~\eqref{eq:external} prepares precisely the phase states for that program, and Eq.~\eqref{eq:instruction} supplies its instructions for the measurement outcomes obtained so far. We undo the controlled copies using the same indices and erase the instructions using the same measurement outcomes as when we read them. These steps restore the temporary registers without introducing any relative phase. Lemma~\ref{lem:controls} therefore applies with the program index included in the preserved label. In particular, if $w'_1,\ldots,w'_r$ are the widths in Eq.~\eqref{eq:controlled-record}, then
\begin{equation}\label{eq:selection-record}
 K_h=\gamma_h\mathsf{SEL}_{\rm bin},\qquad
 \gamma_h=2^{-\sum_{i=1}^r w'_i},\qquad
 \sum_h\gamma_h^2=\prod_{i=1}^r\left(2^{2w'_i}2^{-2w'_i}\right)=1 .
\end{equation}
Here we used the fact that even for a padded index we consume the same phase states as for the program used to fill that position.

By Lemma~\ref{lem:single-program}, the $T$ count and the width for a single program are both $\mathcal{O}(d)$. Computing and erasing the row and column indicators for the program index requires $\mathcal{O}(L_{\rm ext})$ elementary operations and qubits. The controlled copies in Eq.~\eqref{eq:external} require $\mathcal{O}(L_{\rm ext}d)$ elementary operations and qubits since the sum of the widths at the root is $\mathcal{O}(d)$.

For the instructions, recall that we compute the $L_{\rm ext}A_\tau$ products in Eq.~\eqref{eq:row-indicator} only once per call $\tau$, whereas we use controlled swaps to select among $L_{\rm ext}$ strings of $K_e$ bits for each lookup $e$. We can include the initial lookup of the operation by taking $a$ as the internal label, which has a constant number of values, and two output bits. By Lemma~\ref{lem:single-program}, the $T$ count and the number of qubits needed for the products and swaps, including uncomputation, are therefore both bounded by
\begin{equation}\label{eq:instruction-cost}
 \mathcal{O}\!\left(
 \underbrace{L_{\rm ext}\sum_\tau A_\tau}_{\text{products of indicators}}
 +\underbrace{L_{\rm ext}\sum_e K_e}_{\text{controlled swaps}}
 \right)
 =\mathcal{O}(L_{\rm ext}d).
\end{equation}
These estimates cover all the operations apart from the binary linear maps. By Lemma~\ref{lem:linear} we can implement each such map using only CNOTs and one reusable auxiliary qubit. Thus the $T$ count and width are both $\mathcal{O}(L_{\rm ext}d)=\mathcal{O}(d\sqrt m)$.

For the phase states at the root we can pad the matrices in Eq.~\eqref{eq:external} with zeros to a common width of order $L_{\rm ext}d$. Since we need only a constant number of these states, Eqs.~\eqref{eq:phase-linear} and~\eqref{eq:gray} give a total cost of
\begin{equation}\label{eq:root-cnot}
 \mathcal{O}\!\left(\frac{L_{\rm ext}^2d^2}{\log(2+L_{\rm ext}d)}\right)
 =\mathcal{O}\!\left(\frac{d^2m}{\log(2+dm)}\right),
\end{equation}
where we used $m\le L_{\rm ext}^2<4m$ and $\log(2+dm)\le2\log(2+L_{\rm ext}d)$.

For the instructions there is a further consideration. Even when $d$ is very large, we may need only a few bits in a particular lookup, in which case the denominator in Eq.~\eqref{eq:gray} need not give us a factor of $\log d$. This is where we use the stronger bound on the number of indicators in Eq.~\eqref{eq:volume}. Since $n_d=1+\log d$, we have
\begin{equation}\label{eq:label-saving}
 \max_\tau A_\tau
 =\mathcal{O}\!\left(d^{98/100}\poly(n_d)\right)
 =\mathcal{O}\!\left(\frac{d}{\log(2+d)}\right).
\end{equation}
Thus we already have the required saving in $d$. Moreover, even if we need only a single bit, in Eq.~\eqref{eq:instruction-row} we compute it for all $L_{\rm ext}$ columns, so we still obtain a logarithmic saving in $L_{\rm ext}$.

More explicitly, for a lookup of $K_e$ bits using the indicators of call $\tau$, the linear map in Eq.~\eqref{eq:instruction-row} has $L_{\rm ext}A_\tau$ input bits and $L_{\rm ext}K_e$ output bits. Using Eq.~\eqref{eq:gray} and summing over the nonempty lookups, including the cost of uncomputation, gives a CNOT count of
\begin{equation}\label{eq:read-cnot}
 \begin{aligned}
 &\mathcal{O}\!\left(
 \frac{L_{\rm ext}^2\max_\tau A_\tau}{\log(2+L_{\rm ext})}\sum_e K_e
 +L_{\rm ext}\sum_e K_e\right)\\
 &\qquad=\mathcal{O}\!\left(
 \frac{L_{\rm ext}^2d^2}{\log(2+d)\log(2+L_{\rm ext})}
 +L_{\rm ext}d\right),
 \end{aligned}
\end{equation}
where we used Eqs.~\eqref{eq:volume2} and~\eqref{eq:label-saving}. Since
\begin{equation}\label{eq:log-compare}
 \log(2+dm)\le\log(2+d)+2\log(2+L_{\rm ext})
 \le3\log(2+d)\log(2+L_{\rm ext}),
\end{equation}
the instruction lookups also cost $\mathcal{O}(d^2m/\log(2+dm))$ elementary operations.

All the remaining operations, including the measurements and resets, cost $\mathcal{O}(d\sqrt m)$ in total. Since $\log(2+dm)=\mathcal{O}(d\sqrt m)$, this cost is absorbed in the bound on $G$ in Eq.~\eqref{eq:coherent-cost}. The dimensions of the linear maps are independent of the measurement outcomes, so the bounds hold for every record.
\end{proof}

This establishes the gate and qubit counts in part~(ii) of Proposition~\ref{prop:fixed}. It remains to show that we can find the programs and calculate their clean blocks efficiently on a classical computer.

\section{Classical compilation at fixed accuracy}\label{sec:compiler}

Recall from Sec.~\ref{sec:fixed} that for unitary synthesis we start with a complex dyadic approximation $R_0$ to $2\eta U$ satisfying $\op{R_0}\le c$, where $c=2^{-10}$. Our first task is to construct, on a classical computer, a program $\omega_0$ for a unitary $V_0=V_{\omega_0}$ whose clean block $B_0$ satisfies
\begin{equation}\label{eq:compiler-clean-block}
 B_0=(\bra{0}\otimes I)V_0(\ket{0}\otimes I),
 \qquad
 \op{R_0-B_0}\le\frac{c}{4}.
\end{equation}

Suppose we have found such a program. To gain one more bit of precision in our approximation to $R_0$, we would now like to construct a program $\omega_1$ for a second unitary $V_1$ whose clean block $B_1$ approximates
\begin{equation}\label{eq:compiler-first}
 R_1=2(R_0-B_0).
\end{equation}
The bound on $\op{R_0-B_0}$ tells us that $\op{R_1}\le c/2$, so we can indeed apply our fixed-accuracy construction again. To do so, however, we need to supply our classical algorithm with the matrix elements of $R_1$. We therefore need to calculate all $d^2$ matrix elements of $B_0$ from $\omega_0$.

One way of obtaining the $j$th column of $B_0$ would be to simulate the action of $V_0$ on the state $\ket{0}\ket{j}$ and retain the amplitudes for which the work register returns to $\ket{0}$, i.e.,
\begin{equation}\label{eq:compiler-entry}
 (B_0)_{ij}=\bra{0}\bra{i}V_0\ket{0}\ket{j}.
\end{equation}
However, even for a single program we use $\mathcal{O}(d)$ qubits, so storing the state vector could already require space exponential in $d$.

Fortunately, we can calculate the matrix elements of $B_0$ exactly without simulating $V_0$. Recall from Sec.~\ref{sec:outline} that $\omega_0$ specifies the changes of basis at each subdivision and the rounded matrices at the leaves of the recursion. As we now explain, these are precisely the quantities we need to calculate $B_0$ by working our way back from the leaves to the root.

Consider a target matrix $A$ at depth $\ell$. As described in Sec.~\ref{sec:round}, we first choose two changes of basis $Q_{\rm L}$ and $Q_{\rm R}$ and divide $Q_{\rm L}AQ_{\rm R}^\dagger$ into a $D_\ell$-by-$D_\ell$ array of blocks of dimension $z_{\ell+1}$. The targets for the smaller programs are then
\begin{equation}\label{eq:compiler-down}
 T_{ij}=\frac{(Q_{\rm L}AQ_{\rm R}^\dagger)_{ij}}{\alpha_\ell}.
\end{equation}
Suppose for simplicity that these programs are at the leaves. Then by Lemma~\ref{lem:rounded-leaf} their clean blocks $C_{ij}$ are precisely the matrices we obtain by rounding the entries of the $T_{ij}$. By Lemma~\ref{lem:exact-recursive} and Eq.~\eqref{eq:block}, the clean block $C$ of the circuit we construct for $A$ is therefore
\begin{equation}\label{eq:compiler-up}
 C=Q_{\rm L}^\dagger\G\big(2\alpha_\ell[C_{ij}]\big)Q_{\rm R}.
\end{equation}
In particular, if we were to replace $\G$ by its linear term, we would miss the error introduced in combining the smaller block encodings. We therefore evaluate all four terms in Eq.~\eqref{eq:rich}, in each case taking the $01$ block of the ordered product in Eq.~\eqref{eq:odd} and multiplying it by $-\ii$.

More generally, we use Eq.~\eqref{eq:compiler-down} to calculate the targets as we proceed from the root to the leaves and Eq.~\eqref{eq:compiler-up} to calculate the clean blocks on the way back to the root. At the root we have $A=R_0$ and $C=B_0$, so we can now calculate $R_1$ using Eq.~\eqref{eq:compiler-first}. The largest matrices we need in evaluating these products have dimension $2d$, where the factor of two is due to the Hermitian dilation.

Notice that once we have specified $\omega_0$, we no longer need $R_0$ to calculate $B_0$. We simply start with the rounded matrices recorded in $\omega_0$ and use the changes of basis recorded in the same program. Moreover, the identity in Lemma~\ref{lem:exact-recursive} holds irrespective of the size of the error. We can therefore use Eq.~\eqref{eq:compiler-up} to decide whether to accept a particular rounding, even when the resulting block is a poor approximation to $R_0$.

\subsection{Testing the changes of basis and the rounded matrices}\label{sec:compiler-tests}

We make random choices both in selecting the bases in Eq.~\eqref{eq:compiler-down} and in rounding the entries at the leaves. In either case we can check whether our choices were successful, but there is an important difference in how much of the calculation we need to repeat if a test fails.

As before, let $n_d=1+\log d$. Consider first a matrix $A$ at depth $\ell$ for which we have yet to choose the bases. We draw $Q_{\rm L}$ and $Q_{\rm R}$ independently as in Lemma~\ref{lem:flat} and calculate the $D_\ell^2$ targets $T_{ij}$ in Eq.~\eqref{eq:compiler-down}. We use the bounds in Eqs.~\eqref{eq:envelopes} and~\eqref{eq:tauEnvelope} in squared form so that we can carry out both tests exactly using rational arithmetic. At depth $\ell+1$ we therefore require, for every $i,j$,
\begin{align}
 \op{T_{ij}}^2&\le a_{\ell+1}^2,\label{eq:compiler-op}\\
 \fr{T_{ij}}^2&\le z_{\ell+1}(1+1/n_d)^{2(\ell+1)}\lambda_{\ell+1}^2.\label{eq:compiler-frob}
\end{align}
If even one of the $T_{ij}$ fails either test, we choose a new pair of bases for $A$. In particular, we need not repeat any of the choices that led to $A$.

Once we have chosen all the bases, we round the real and imaginary parts of the entries at the leaves independently as in Eq.~\eqref{eq:unbiased}. Denote the resulting program by $\omega$. We then calculate its clean block $B_\omega$ using Eq.~\eqref{eq:compiler-up} and check whether, for the original target $A$ at the root,
\begin{equation}\label{eq:compiler-accept}
 \op{B_\omega-A}^2\le c^2/16.
\end{equation}
Here the error depends on the combined effect of the rounding errors at all the leaves. If the test fails, we therefore repeat the rounding at all the leaves, keeping the bases and hence the targets fixed.

To perform the rounding in Eq.~\eqref{eq:unbiased}, we first determine the grid spacing $g$ by squaring the bounds in Eq.~\eqref{eq:grid}. Since $\sigma_\ell^2=s_\ell^2/D_\ell$ is rational, Eq.~\eqref{eq:lambdaStep} gives a rational value for $\lambda_{k+1}^2$, so we can make these comparisons exactly. As we show below, for a complex dyadic input the targets at the leaves are also complex dyadic. Since $g$ is a power of two, the fractional part $\nu$ in Eq.~\eqref{eq:unbiased} therefore has a finite binary expansion. If it has $r$ fractional bits, we draw a uniform integer from $0$ to $2^r-1$ and round up if this integer is less than $2^r\nu$.

\subsection{Bit lengths of the matrix elements}\label{sec:compiler-precision}

In bounding the running time of our classical algorithm, we need to take some care with the number of bits used to represent the matrix elements. For example, a bound allowing the number of bits per entry to double when we calculate the clean block would be quite satisfactory for a single application of our algorithm. However, using such a bound successively in Eq.~\eqref{eq:residual} would allow the number of bits to grow exponentially in the number of corrections.

The important observation here is that, however accurately we specify the input, we always round the entries at the leaves to multiples of the same $g$ for a given dimension $d$. Thus the precision of the input affects \emph{which} multiples of $g$ we obtain, but has no effect on the number of fractional bits we need to represent them. The following lemma shows that this distinction persists all the way back to the root.

\begin{lemma}[Precision of the classical computation]\label{lem:block-precision}
Let $d$ be as in Proposition~\ref{prop:fixed} and let $n_d=1+\log d$.

\textup{(i) \textbf{Target matrices.}} Suppose $\op A\le c$ at the root and the real and imaginary parts of its entries are integer multiples of $2^{-p_0}$ for a nonnegative integer $p_0$. We can evaluate Eq.~\eqref{eq:compiler-down} using at most $p_0+\mathcal{O}((k+1)n_d^2)$ bits per real and imaginary part throughout the calculation, even for pairs of bases we reject.

\textup{(ii) \textbf{Clean blocks.}} For each $d$ there is a nonnegative integer
\begin{equation}\label{eq:precision-bound}
 b_0\le d^{9/14}\poly(n_d)
\end{equation}
such that for every program $\omega$ specified by the bases of Lemma~\ref{lem:flat} and the rounded matrices of Lemma~\ref{lem:rounded-leaf}, the real and imaginary parts of the entries of $B_\omega$ are integer multiples of $2^{-b_0}$. For every such program, including those we reject, we can evaluate Eq.~\eqref{eq:compiler-up} using at most $b_0+\mathcal{O}(1)$ bits per real and imaginary part throughout the calculation.
\end{lemma}

\begin{proof}
Consider first the calculation of the targets. Although an individual Walsh--Hadamard transform in dimension $z_\ell$ can have irrational entries, each change of basis in Lemma~\ref{lem:flat} contains $16n_d$ such transforms. We can therefore omit the normalisation of each transform and multiply by $z_\ell^{-8n_d}$ at the end. Each unnormalised transform adds at most $\log z_\ell$ bits to the length of a numerator, since we sum at most $z_\ell$ terms with signs. The final normalisation adds at most $8n_d\log z_\ell$ fractional bits.

Thus the two changes of basis in Eq.~\eqref{eq:compiler-down} and the rescaling by $1/\alpha_\ell=4D_\ell/s_\ell$ add only $\mathcal{O}(n_d^2)$ bits at each level. If a pair of bases fails either test, we start again from the same target at that node. This gives the first bound in the lemma, irrespective of the number of trials.

On the way back to the root we can start afresh, since all the rounded entries are multiples of $g$. Let $b_\ell$ be an upper bound on the number of fractional bits we need for the clean blocks at depth $\ell$. At the leaves we can take $b_{k+1}=\log(1/g)=\mathcal{O}(n_d)$ by Sec.~\ref{sec:leaf}. In multiplying two matrices whose entries have a common denominator $2^{b_{\ell+1}}$, we can use $2^{2b_{\ell+1}}$ as the denominator of every entry of the product, irrespective of the dimension of the matrices.

More generally, in evaluating Eq.~\eqref{eq:compiler-up} at depth $\ell$, we can write all the entries of the $C_{ij}$ over the common denominator $2^{b_{\ell+1}}$. Multiplying by $2\alpha_\ell$ requires at most $\mathcal{O}(n_d)$ additional fractional bits. The four scale factors $1,2,1+\ii,1-\ii$ in Eq.~\eqref{eq:rich} have integer real and imaginary parts, so none of them increases the number of fractional bits. For each scale we then multiply $s_\ell$ factors, one for each colour. Since each factor is a polynomial of degree three by Eq.~\eqref{eq:three}, we need at most
\begin{equation}\label{eq:product-precision}
 3s_\ell\big(b_{\ell+1}+\mathcal{O}(n_d)\big)
\end{equation}
fractional bits for each product. Here we have included the factor of $1/2$ in Eq.~\eqref{eq:three}. We can use the same denominator for all four products, so taking their linear combination in Eq.~\eqref{eq:rich} requires only four more fractional bits for the division by $16$.

In bounding the number of bits needed for the numerators we have to take some care with the intermediate products. Each $C_{ij}$ is a clean block of a unitary, so its entries have magnitude at most one even if we subsequently reject the rounding. Its real and imaginary numerators therefore require at most $b_{\ell+1}+\mathcal{O}(1)$ bits. When multiplying two matrices of dimension at most $2d$, we add the bit lengths of the numerators and allow a further $\mathcal{O}(n_d)$ bits for the sum of products in each entry. This also bounds every partial sum. Thus, after multiplying the first $t$ colour factors, we need at most $3t(b_{\ell+1}+\mathcal{O}(n_d))$ bits for the numerators, including the intermediate calculations of the cubic polynomials.

Allowing also for the linear combination and the two changes of basis in Eq.~\eqref{eq:compiler-up}, we can therefore take, for a sufficiently large integer constant $C_0$,
\begin{equation}\label{eq:bitsize}
 b_\ell:=3s_\ell\big(b_{\ell+1}+C_0n_d\big)+C_0n_d^2 .
\end{equation}
The factor $3s_\ell$ here is precisely the number of calls we make to the smaller programs at depth $\ell+1$ in one call at depth $\ell$. Thus, on iterating Eq.~\eqref{eq:bitsize} over the $\mathcal{O}(\log n_d)$ levels, we can use the bound on the number of calls at the leaves in Eq.~\eqref{eq:leaf-calls} to obtain
\begin{equation}\label{eq:root-precision}
 b_0\le\poly(n_d)\prod_{\ell=0}^k 3s_\ell
 \le d^{9/14}\poly(n_d).
\end{equation}
Since $b_\ell\le b_0$ at every depth, this also gives the claimed bound on all the intermediate results on the way back to the root.
\end{proof}

We can now see why the number of fractional bits need not grow as we make successive corrections. Let $2^{p_0}$ be the largest of the denominators of the real and imaginary parts of the entries of $R_0$. Since all the denominators are powers of two, we can write every entry over this same denominator. Now take $q:=\max\{p_0,b_0\}$. By Lemma~\ref{lem:block-precision} we can use the denominator $2^q$ for \emph{every} $B_j$. Since
\begin{equation}\label{eq:scaled-residual}
 2^qR_{j+1}=2\big(2^qR_j-2^qB_j\big),
\end{equation}
we can also use it for every $R_j$. Moreover, since $\op{R_{j+1}}\le c/2$, the numerators require only $q+\mathcal{O}(1)$ bits. Thus, for fixed $d$ and initial precision, this bound is independent of the number of corrections.

\subsection{Classical running time}\label{sec:compiler-time}

With this uniform bound on the bit lengths, we can now show that our classical algorithm finds all $m$ programs in expected polynomial time. The following proposition also bounds the time needed to construct the circuit deterministically from this list.

\begin{proposition}[Classical compilation of successive corrections]\label{prop:successive-compilation}
Let $d\ge d_0$ be a power of two and let $m\ge1$ be an integer.

\textup{(i) \textbf{Successive corrections.}} Given a complex dyadic $d$-by-$d$ matrix $R_0$ with $\op{R_0}\le c$, our classical algorithm returns $m$ programs $\omega_j$, their exact clean blocks $B_j=B_{\omega_j}$ and targets $R_1,\ldots,R_m$ satisfying
\begin{equation}\label{eq:compiled-corrections}
 \op{R_j-B_j}\le c/4,\qquad
 R_{j+1}=2(R_j-B_j),\qquad 0\le j<m .
\end{equation}
All the $B_j$ and $R_j$ are complex dyadic. The expected number of bit operations is polynomial in $d$, $m$ and the maximum bit length of the input numerators and denominators.

\textup{(ii) \textbf{Compilation of a given list.}} For any list of $m$ programs on the common layout of Proposition~\ref{prop:coherent-selection}, we can calculate their clean blocks exactly and construct the selection circuit deterministically in time polynomial in $d$ and $m$. The total classical computation during execution also takes polynomial time in $d$ and $m$ for every measurement record.
\end{proposition}

\begin{proof}
Consider first a single target $A$ at the root. Given a program $\omega$, we know the clean blocks at the leaves exactly by Lemma~\ref{lem:rounded-leaf}. Applying Lemma~\ref{lem:exact-recursive} at each subdivision then gives the exact clean block at the root by Eq.~\eqref{eq:compiler-up}. In particular, we can calculate $B_\omega$ directly from $\omega$ before expanding any of the Toffoli instructions, since the exact decomposition in Sec.~\ref{sec:mainresults} leaves $V_\omega$ unchanged.

There are $(d/b)^2$ leaves and $(d/z_\ell)^2$ matrices at depth $\ell\le k$. At each subdivision we evaluate four products of at most $d$ matrices of dimension at most $2d$, in addition to the two changes of basis. By Lemma~\ref{lem:block-precision} all the intermediate results have polynomial bit length, so we can calculate $B_\omega$ in time polynomial in $d$.

To find a suitable $\omega$ for $A$ we also need to perform the tests in Sec.~\ref{sec:compiler-tests}. For example, if $\op{B_\omega-A}$ is very close to $c/4$, it may be unclear how accurately we would have to calculate the largest singular value to decide whether to accept $\omega$. We can avoid approximating the singular values altogether.

Indeed, the right-hand sides of Eqs.~\eqref{eq:compiler-op} and~\eqref{eq:compiler-frob} are rational since $\sigma_\ell^2=s_\ell^2/D_\ell$. By Eqs.~\eqref{eq:scales} and~\eqref{eq:lambdaStep} their numerators and denominators have polynomial bit length. For the Frobenius norm we simply sum the squared magnitudes of the entries. For the operator norm tests in Eqs.~\eqref{eq:compiler-op} and~\eqref{eq:compiler-accept} we take $(Y,a)=(T_{ij},a_{\ell+1}^2)$ and $(Y,a)=(B_\omega-A,c^2/16)$, respectively. In either case we set $S:=aI-Y^\dagger Y$ and use
\begin{equation}\label{eq:compiler-psd}
 \op Y^2\le a\quad\Longleftrightarrow\quad S\succeq0 .
\end{equation}
If $\mu_1,\ldots,\mu_z$ are the eigenvalues of $S$, then
\begin{equation}\label{eq:compiler-det}
 \det(tI+S)=\prod_{i=1}^z(t+\mu_i).
\end{equation}
Thus, if $S$ is positive semidefinite, all the coefficients of this polynomial are nonnegative. Conversely, a negative eigenvalue would give a positive root, which is impossible for a monic polynomial with nonnegative coefficients. It therefore suffices to calculate the coefficients exactly, even in the case of equality in Eq.~\eqref{eq:compiler-psd}.

To do so, we evaluate the determinant at $t=0,1,\ldots,z$ and interpolate. For each $t$ we first clear the denominators in $tI+S$ by multiplying by a common positive integer of polynomial bit length. If the resulting real and imaginary parts have at most $r$ bits each, the determinant expansion bounds the number of bits in each part of every minor by $\mathcal{O}(z(r+\log z))$. Since the entries of the remaining submatrix at each step of Gaussian elimination are ratios of minors, their numerators and denominators have polynomial bit length when we reduce the fractions to lowest terms~\cite{edmonds1967}. After undoing the scaling, we thus obtain all $z+1$ determinants in polynomial time. For the interpolation we can use the Lagrange polynomials for these integer points, whose denominators divide $z!$ and whose numerators are products of $z$ linear factors with coefficients of magnitude at most $z$.

It follows from Lemma~\ref{lem:block-precision} that each trial in Sec.~\ref{sec:compiler-tests}, including the generation of the random bits for the rounding, takes time polynomial in $d$ and the bit length of the target. We can also sample the changes of basis in polynomial time. As described in Appendix~\ref{sec:bases}, we generate the random signs in dimension $z$ by evaluating polynomials over the field of $z$ elements. To define this field we need an irreducible binary polynomial of degree $\log z$, which we can find once for each dimension by testing the $z$ monic polynomials of this degree by trial division.

For each matrix we subdivide, Lemma~\ref{lem:flat} gives a probability of at least $1/2$ of passing both tests simultaneously for all its blocks, conditional on the choices that led to this matrix. Since we need only repeat the choice of bases for that matrix, the expected number of pairs we sample for one program is at most
\begin{equation}\label{eq:compiler-pairs}
 2\sum_{\ell=0}^k\left(\frac{d}{z_\ell}\right)^2
 \le 2(k+1)\left(\frac{d}{z_k}\right)^2.
\end{equation}
For every fixed choice of bases passing these tests, Proposition~\ref{prop:recursive-accuracy} gives a probability of at least $1/2$ of passing Eq.~\eqref{eq:compiler-accept}. We therefore need at most two independent trials on average to round all the leaves and calculate $B_\omega$. We return $\omega$ only after verifying Eq.~\eqref{eq:compiler-accept}.

For $j=0,\ldots,m-1$ we apply this procedure to $R_j$ to obtain $\omega_j$ and $B_j$ and then set $R_{j+1}=2(R_j-B_j)$ as in Eq.~\eqref{eq:compiled-corrections}. In particular, $\op{R_{j+1}}\le c/2$, so each new target satisfies the required norm bound. By Eq.~\eqref{eq:scaled-residual} we can use the same denominator $2^q$ throughout, with $q$ bounded by a polynomial in $d$ and the bit length of $R_0$. Thus, even conditional on all the preceding programs, we have the same polynomial bound on the expected cost of finding the next one. Summing over the $m$ programs gives the claimed expected running time.

It remains to construct the circuit of Proposition~\ref{prop:coherent-selection} from a given list of programs. We can determine the dimensions and numbers of colours in Sec.~\ref{sec:schedule} by integer arithmetic. By Lemma~\ref{lem:recursive-packing} we can also construct the graphs and determine the routing settings in time polynomial in $d$. For each program we then calculate the row and column parities and form the binary matrices specifying the phase states as in Sec.~\ref{sec:phase-recursion}. By Eq.~\eqref{eq:coefficients-level} these matrices contain only $\mathcal{O}(d^2)$ bits per level. All these calculations are deterministic once we have the programs.

For the phase corrections, however, we need to take account of the measurement outcomes. To see how we construct the correction table used in Sec.~\ref{sec:select-programs}, consider a phase operation of width $w$ for which we use the indicators of call $\tau$. For the program in row $r$ and column $t$ and internal label $x_\tau=x_0$, let $F_{rt,x_0}$ be the binary matrix specifying the phase state we consume at this point in the circuit. In particular, if we are applying an adjoint we take account of the change in the order of the states described in Sec.~\ref{sec:modes}.

Suppose we obtain the outcome $(u,v)$ and include it in the measurement record $h$. If we read all the corrections for this operation in a single lookup $e$, Eq.~\eqref{eq:phase-corrections} gives the instruction string in Eq.~\eqref{eq:instruction} as
\begin{equation}\label{eq:compiler-feed}
 b_e(r,t,x_0,h)=
 \left(
 \underbrace{F_{rt,x_0}v}_{w\text{ bits}},
 \underbrace{F_{rt,x_0}^{\mathsf T}u}_{w\text{ bits}},
 \underbrace{u^{\mathsf T}F_{rt,x_0}v}_{1\text{ bit}}
 \right).
\end{equation}
Although there are $2^{2w}$ possible outcomes, we need only calculate the table for the outcome we actually obtain. Allowing for padding, the number of bits we calculate classically is at most
\begin{equation}\label{eq:correction-table-size}
 \underbrace{L_{\rm ext}^2}_{\text{programs}}\,
 \underbrace{A_\tau}_{\text{internal labels}}\,
 \underbrace{(2w+1)}_{\text{bits per entry}} .
\end{equation}
Since $L_{\rm ext}^2<4m$ and both $A_\tau$ and $w$ are polynomially bounded in $d$ by Lemma~\ref{lem:single-program}, we can calculate all these entries in time polynomial in $d$ and $m$. We then use Lemma~\ref{lem:linear} to generate the CNOT circuit in Eq.~\eqref{eq:instruction-row}. Only the $L_{\rm ext}(2w+1)$ bits for the selected row are computed in the quantum registers. We retain $(u,v)$ classically so that we can use the same table when erasing the corrections.

By Eq.~\eqref{eq:volume2} of Lemma~\ref{lem:single-program} there are only $\mathcal{O}(d)$ nonempty instruction lookups, since each reads at least one bit. The selection among programs in Sec.~\ref{sec:select-programs} adds only a constant number of lookups to determine the operation for each control setting. We can therefore specify the order of the lookups and the rules for calculating the tables in polynomial time. The total classical computation during execution takes time polynomial in $d$ and $m$ for every measurement record.
\end{proof}

We can now return to Proposition~\ref{prop:fixed}. Although we have to find the programs for the successive corrections one at a time, they all have the same circuit layout. We can therefore apply the construction of Sec.~\ref{sec:cost} to the entire list once we have found the last program.

\begin{proof}[\MakeLinkTarget*{proof.fixed}Proof of Proposition~\ref{prop:fixed}]
\bookmark[level=3,dest=proof.fixed]{Proof of Proposition \ref*{prop:fixed}}
For a given $d$, take the programs specified by the changes of basis and rounded leaf matrices of Sec.~\ref{sec:round}. The dimensions, numbers of colours and grid spacing depend only on $d$. By Lemmas~\ref{lem:flat} and~\ref{lem:rounded-leaf}, changing the bases or the rounded entries changes only the classical data supplied to the corresponding circuits. Combining these circuits as in Lemma~\ref{lem:exact-recursive} therefore gives the same persistent work registers for every program, and hence a common isometry $J_0$.

For any complex matrix $A$ with $\op A\le c$, Proposition~\ref{prop:recursive-accuracy} gives a choice of bases for which the probability of obtaining a clean block within $c/4$ of $A$ is at least $1/2$. In particular, at least one choice of the rounded matrices gives the approximation in part~(i). Proposition~\ref{prop:coherent-selection} applies to any list of programs on this layout, irrespective of how they were obtained, and gives part~(ii).

For part~(iii), suppose first that we are given a complex dyadic $A$. Taking $R_0=A$ and $m=1$ in Proposition~\ref{prop:successive-compilation}(i) gives us a suitable program and its exact complex dyadic clean block in expected polynomial time. The bounds on the classical computation for a given list of programs follow from Proposition~\ref{prop:successive-compilation}(ii).
\end{proof}

\section{From fixed accuracy to arbitrary precision}\label{sec:uniform}

We are now in a position to prove Theorem~\ref{thm:compile}. Recall that in Sec.~\ref{sec:fixed} we took $R_0=2\eta U$, in which case each additional program gave us one more bit of precision in our approximation to $\eta U$. In Theorem~\ref{thm:compile}, however, our classical algorithm is given only a complex dyadic matrix $\widetilde U$ satisfying
\begin{equation}\label{eq:precision-input}
 \op{\widetilde U-U}\le\epsilon_{\rm in},\qquad \epsilon_{\rm in} =2^{-p-6}.
\end{equation}
Moreover, even if we were given $U$ exactly, the entries of $2\eta U$ need not be dyadic.

As in Sec.~\ref{sec:fixed}, we pad $U$ and $\widetilde U$ by the identity to the smallest power of two $d\ge\max\{N,d_0\}$, where $d_0$ is given in Proposition~\ref{prop:fixed}. This leaves the error in Eq.~\eqref{eq:precision-input} unchanged, and we continue to use $U$ and $\widetilde U$ to denote the extended matrices.

As we saw in Sec.~\ref{sec:coherent-programs}, it is convenient to take the number $m$ of programs to be a power of two. We denote this power of two by $P$ and will determine how large it needs to be in Sec.~\ref{sec:initial-matrix}.

To see how accurately we need to specify $R_0$, suppose for the moment that we have chosen some complex dyadic approximation $R_0$ to $2\eta U$ satisfying $\op{R_0}\le c$, where $c=2^{-10}$. By Proposition~\ref{prop:successive-compilation} we can construct the $P$ programs $\omega_0,\ldots,\omega_{P-1}$ in succession and calculate their clean blocks $B_j=B_{\omega_j}$ exactly. As in Sec.~\ref{sec:coherent-programs}, we write $V_j=V_{\omega_j}$ for the corresponding unitaries. Thus, for $j=0,\ldots,P-1$ we have
\begin{equation}\label{eq:residual-expansion}
 R_{j+1}=2(R_j-B_j),\qquad \op{R_{j+1}}\le c/2.
\end{equation}
By Eq.~\eqref{eq:successive-blocks} the matrix we block encode is then
\begin{equation}\label{eq:precision-sum}
 F_P=\sum_{j=0}^{P-1}2^{-j-1}B_j
 =\frac{R_0}{2}-\frac{R_P}{2^{P+1}},
\end{equation}
so that the error in our approximation to $\eta U$ is
\begin{equation}\label{eq:telescope}
 F_P-\eta U
 =\underbrace{\frac{R_0-2\eta U}{2}}_{\text{error in the initial approximation}}
 -\underbrace{\frac{R_P}{2^{P+1}}}_{\text{remaining correction}} .
\end{equation}

Thus, by increasing the number of programs we can approximate $R_0/2$ as accurately as we like. How well $R_0/2$ approximates $\eta U$, however, is determined before we construct even the first program. We will show how to choose $R_0$ so that this contribution to the error is only $\mathcal{O}(\eta\epsilon_{\rm in})$. We then use the linear combination of unitaries described in Sec.~\ref{sec:coherent-programs} to block encode $F_P$ and apply oblivious amplitude amplification to implement $U$ to diamond-norm error at most $2^{-p}$, including the error in returning the work qubits to $\ket{0}$.

\subsection{Rescaling the input matrix}\label{sec:initial-matrix}

We would like to choose $\eta$ sufficiently small that $2\eta U$ satisfies the norm bound in Proposition~\ref{prop:fixed}. On the other hand, the smaller we take $\eta$, the more steps of oblivious amplitude amplification we will need to implement $U$. Recall from Sec.~\ref{sec:outline} that for $\eta=\sin(\pi/(2r))$ with $r$ odd, we would need a total of $r$ calls to an exact block encoding of $\eta U$ and its adjoint.

Since $2\sin(\pi/(2r))\le\pi/r$, it suffices to take $r$ to be the smallest odd integer at least $\pi/c$. We therefore choose
\begin{equation}\label{eq:ampchoice}
 r_*:=3217,\qquad \eta=\sin\!\left(\frac{\pi}{2r_*}\right).
\end{equation}
It will also be useful to have a lower bound on $\eta$ when comparing the size of the remaining correction in Eq.~\eqref{eq:telescope} with that of $\eta U$. Using $2x/\pi\le\sin x\le x$ for $0\le x\le\pi/2$ gives
\begin{equation}\label{eq:amp-range}
 \frac c2<\frac{2}{r_*}\le 2\eta\le\frac{\pi}{r_*}\le c .
\end{equation}

We would now like to take $R_0=2\eta \widetilde U$. Apart from the difficulty of representing $2\eta$ exactly, we need to allow for the fact that $\op{\widetilde U}$ can be as large as $1+\epsilon_{\rm in}$. We can accommodate both of these effects by approximating $2\eta$ from below by a dyadic rational $\widetilde c$ and multiplying $\widetilde U$ by a further factor of $1-\epsilon_{\rm in}$. More precisely, we choose
\begin{equation}\label{eq:initial}
 (1-\epsilon_{\rm in})2\eta\le\widetilde c\le 2\eta,\qquad
 R_0=\widetilde c(1-\epsilon_{\rm in})\widetilde U .
\end{equation}
Then $\op{R_0}\le 2\eta(1-\epsilon_{\rm in})(1+\epsilon_{\rm in})\le c$, as required.

To bound the error introduced by this rescaling, write $R_0=2\eta a\widetilde U$, where $a:=\widetilde c(1-\epsilon_{\rm in})/(2\eta)$ lies between $(1-\epsilon_{\rm in})^2$ and one. For any unitary $U$ satisfying Eq.~\eqref{eq:precision-input} we have
\begin{equation}\label{eq:initial-error}
 \frac{\op{R_0-2\eta U}}{2\eta}
 =\op{a\widetilde U-U}
 \le a\op{\widetilde U-U}+(1-a)\op U
 \le \epsilon_{\rm in}+2\epsilon_{\rm in}=3\epsilon_{\rm in} .
\end{equation}
Since $\op{R_P}\le c/2<2\eta$, we obtain from Eq.~\eqref{eq:telescope}
\begin{equation}\label{eq:relative}
 \op{F_P-\eta U}\le\eta\big(3\epsilon_{\rm in}+2^{-P}\big).
\end{equation}
As we show in Sec.~\ref{sec:amp}, the diamond-norm error after amplitude amplification is at most $4(3\epsilon_{\rm in}+2^{-P})$. Since $3\epsilon_{\rm in}<2^{-p}/8$, it suffices to take $P\ge p+3$ to achieve an error of at most $2^{-p}$. We choose the smallest power of two satisfying this inequality.

\subsection{Preparing the geometric superposition}\label{sec:coins}

To block encode $F_P$ using the method of Sec.~\ref{sec:coherent-programs}, we need to prepare a superposition in which the squared amplitude for selecting $V_j$ is $2^{-j-1}$. A simple way of obtaining these weights would be to apply Hadamards to $P$ qubits initially in state $\ket{0}$ and use the position of the first one, counting from zero, to select the program. Indeed, the fraction of strings in which the first $j$ bits are zero and the next bit is one is precisely $2^{-j-1}$.

For very high precision, however, we may have $P\gg d^2$, in which case the $P$ qubits used just to prepare this superposition would exceed the $\mathcal{O}(d\sqrt P)$ qubits we allow for the entire computation. Fortunately, as soon as we encounter a one, the values of all subsequent bits are irrelevant to the selection. We can therefore generate the bits in pairs, reusing the same two qubits whenever both bits are zero. Generating two bits at a time is particularly convenient because we can implement a controlled pair of Hadamards exactly with our gate set using two Hadamards and two controlled swaps, as we show in Appendix~\ref{app:coins}.

For example, suppose we wish to block encode
\begin{equation}\label{eq:four-programs}
 F_4=\frac12 B_0+\frac14 B_1+\frac18 B_2+\frac1{16}B_3 .
\end{equation}
We can prepare the required superposition using just three qubits. Let us denote their computational basis states by $\ket{x,z}$, where $x$ is a single bit specifying which of the two pairs we are considering and $z$ consists of the two bits of that pair. Applying Hadamards to the last two qubits gives
\begin{equation}\label{eq:four-programs-first-pair}
 \frac12\big(
 \underbrace{\ket{0,10}+\ket{0,11}}_{\text{select }V_0}
 +\underbrace{\ket{0,01}}_{\text{select }V_1}
 +\underbrace{\ket{0,00}}_{\substack{\text{generate}\\\text{second pair}}}
 \big).
\end{equation}

Only in the last term do we need to generate another pair of bits. Since the two qubits storing $z$ are in state $\ket{00}$ in this term, we can simply use them again. To do so, we flip $x$ if $z=00$, apply Hadamards to the two qubits storing $z$ controlled on $x=1$, and flip $x$ again if $z=00$. The resulting state is
\begin{equation}\label{eq:four-programs-both-pairs}
 \begin{aligned}
 &\frac12\big(
 \underbrace{\ket{0,10}+\ket{0,11}}_{\text{select }V_0}
 +\underbrace{\ket{0,01}}_{\text{select }V_1}
 \big)\\[6pt]
 &\quad+\frac14\big(
 \underbrace{\ket{1,10}+\ket{1,11}}_{\text{select }V_2}
 +\underbrace{\ket{1,01}}_{\text{select }V_3}
 +\underbrace{\ket{0,00}}_{\text{flip flag}}
 \big).
 \end{aligned}
\end{equation}

We can now read off the coefficients in Eq.~\eqref{eq:four-programs} by summing the squared amplitudes of the basis states selecting each program. For example, the coefficient of $B_2$ is $2(1/4)^2=1/8$. As in Sec.~\ref{sec:coherent-programs}, we flip a separate flag qubit for the remaining basis state $\ket{0,00}$, so that it makes no contribution to the clean block.

More generally, let $x$ be the index of the first pair different from $00$, counting from zero, and let $z=z_1z_2$ be the value of that pair. We refer to the two qubits storing $z$ as the \emph{coins}. Each of the $x$ preceding pairs contributes an amplitude of $1/2$ for $00$, and the next pair contributes a further factor of $1/2$ for each of the three nonzero values of $z$.

In the four-program example we used the bit $x$ to decide whether to apply the second pair of Hadamards. With more programs we could similarly test the entire index register each time we wish to apply another pair of Hadamards, but this would cost $\mathcal{O}(P\log P)$ gates. The following lemma, proved in Appendix~\ref{app:coins}, shows that we can avoid this logarithmic factor. The idea is to divide the range of $x$ in half and use its most significant bit to decide whether we need to consider the second half. We can then repeat the same procedure within each half.

\begin{lemma}[Preparation of the geometric superposition]\label{lem:geometric-prep}
Let $P\ge4$ be a power of two. On a register of $\log(P/2)$ qubits and two coin qubits we can implement a unitary $\mathsf{PREP}$ satisfying
\begin{equation}\label{eq:prep}
 \mathsf{PREP}\ket{0,00}
 =\sum_{x=0}^{P/2-1}2^{-x-1}
    \big(\ket{x,10}+\ket{x,11}+\ket{x,01}\big)
   +2^{-P/2}\ket{0,00}.
\end{equation}
We can implement both $\mathsf{PREP}$ and $\mathsf{PREP}^\dagger$ exactly, without measurements, using $\mathcal{O}(P)$ elementary operations and $\mathcal{O}(\log P)$ qubits. In either direction all temporary qubits initially in state $\ket0$ are returned to $\ket0$ for arbitrary inputs to the index and coin registers.
\end{lemma}

The last term in Eq.~\eqref{eq:prep} corresponds to all $P$ bits being zero. For each $x$ the two terms with $z_1=1$ select the same program, just as in the four-program example. Thus, in the notation of Eq.~\eqref{eq:fixed-prep}, we have chosen the orthonormal states
\begin{equation}\label{eq:pair-labels}
 \ket{2x}_{\rm sel}:=\frac{\ket{x,10}+\ket{x,11}}{\sqrt2},
 \qquad \ket{2x+1}_{\rm sel}:=\ket{x,01},
 \qquad \ket{\perp}_{\rm sel}:=\ket{0,00}.
\end{equation}
For $z\ne00$, the first coin alone therefore determines which of the two programs to select. We can compute the binary index $j=2x+1-z_1$ by copying $x$ and appending the complement of $z_1$, and uncompute it after the selection. Thus, denoting the value of the flag by $f$, we can use Proposition~\ref{prop:fixed} to implement
\begin{equation}\label{eq:coin-selection}
 \mathsf{SEL}\ket{x,z}\ket{\psi}\ket f=
 \begin{cases}
 \ket{x,z}\otimes V_{2x+1-z_1}\ket{\psi}\otimes\ket f,&z\ne00,\\
 \ket{x,00}\ket{\psi}\ket{1-f},&z=00 .
 \end{cases}
\end{equation}
Here $\ket{\psi}$ is an arbitrary state of the data and the persistent work qubits of the programs. Although only $\ket{0,00}$ occurs with $z=00$ in Eq.~\eqref{eq:prep}, we specify the action for every $x$ since we will also need to apply $\mathsf{SEL}^\dagger$ during amplitude amplification.

Let $J$ be the isometry that appends the selection register, the flag and the persistent work qubits of the programs to the $d$-dimensional data register, with all the appended qubits in state $\ket{0}$. For the unitary
\begin{equation}\label{eq:prec-lcu}
 V:=\mathsf{PREP}^\dagger\,\mathsf{SEL}\,\mathsf{PREP},
\end{equation}
we then obtain, as in Eq.~\eqref{eq:fixed-lcu},
\begin{equation}\label{eq:pair-lcu}
 J^\dagger VJ
 =\sum_{x=0}^{P/2-1}4^{-x-1}\big(2B_{2x}+B_{2x+1}\big)
 =F_P .
\end{equation}

\subsection{Oblivious amplitude amplification}\label{sec:amp}

Suppose first that $F_P=\eta U$. For any input state $\ket{\psi}$, the amplitude of $JU\ket{\psi}$ in $VJ\ket{\psi}$ would then be $\eta$. After $k$ iterations of oblivious amplitude amplification~\cite{bccks,berry2015} this amplitude would be
\begin{equation}\label{eq:amp-ideal}
 \sin\!\big((2k+1)\arcsin\eta\big)
 =\sin\!\left(\frac{(2k+1)\pi}{2r_*}\right).
\end{equation}
Taking $k=(r_*-1)/2$ would therefore give us $JU\ket{\psi}$ exactly.

In our case $F_P$ only approximates $\eta U$. To see why it is important to account for the error in returning the work qubits to zero, suppose that after amplification the clean block were $(1-\xi)U$ for some small $\xi>0$. For a normalised input $\ket{\psi}$, the output would then have the form
\begin{equation}\label{eq:amplified-state-example}
 \ket{\widetilde\psi}
 =(1-\xi)JU\ket{\psi}
 +\sqrt{2\xi-\xi^2}\ket{\psi_\perp},
\end{equation}
where $\ket{\psi_\perp}$ is a normalised state satisfying $J^\dagger\ket{\psi_\perp}=0$. Thus, although the error in the clean block is only $\xi$, the error in the output state is
\begin{equation}\label{eq:amplified-state-distance}
 \big\|\ket{\widetilde\psi}-JU\ket{\psi}\big\|_2
 =\sqrt{\xi^2+2\xi-\xi^2}
 =\sqrt{2\xi}.
\end{equation}

We can avoid this loss of precision by comparing the action of each step of the amplification with the corresponding step for an exact block encoding of $\eta U$. The following lemma, proved in Appendix~\ref{app:amp}, gives the resulting bound on the diamond-norm error, including all the persistent work qubits in the output.

\begin{lemma}[Error in oblivious amplitude amplification]\label{lem:amp}
Let $U$ be a unitary on the data register and let $J$ be the isometry that appends the work qubits in state $\ket{0}$. Let $V$ be a unitary on the data and work qubits. For an odd integer $r\ge9$, let $s:=\sin(\pi/(2r))$ and suppose that
\begin{equation}\label{eq:amp-hypothesis}
 \op{J^\dagger VJ-sU}\le s\delta,\qquad 0\le\delta\le1.
\end{equation}
Then oblivious amplitude amplification using a total of $r$ calls to $V$ and $V^\dagger$ and $r-1$ reflections about the range of $J$ implements a channel $\mathcal E_r$ satisfying
\begin{equation}\label{eq:amp-conclusion}
 \op{\mathcal E_r-\mathcal U_J}_{\diamond}\le4\delta,
 \qquad \mathcal U_J(\sigma):=JU\sigma U^\dagger J^\dagger .
\end{equation}
\end{lemma}

How can we compare the entire isometry $VJ$ with an ideal one when we have only bounded the error in its clean block $F:=J^\dagger VJ$? For a given input state, $F$ determines the norm of the component with nonzero work qubits, but does not specify its direction. Fortunately, in the ideal block encoding we can choose how to embed this component in the subspace orthogonal to the range of $J$.

More precisely, since $\op F\le2s<1$, the polar decomposition of $(I-JJ^\dagger)VJ$ gives an isometry $D$ with $J^\dagger D=0$. We can then use the same $D$ for both isometries, giving
\begin{equation}\label{eq:amp-comparison}
 \begin{aligned}
 VJ&=JF+D\sqrt{I-F^\dagger F},\\
 Y&:=JsU+D\sqrt{1-s^2}.
 \end{aligned}
\end{equation}
The advantage of this choice is that $\op{F^\dagger F-s^2I}\le 3s^2\delta$, so the second terms in Eq.~\eqref{eq:amp-comparison} differ by only $\mathcal{O}(s^2\delta)$ in operator norm. Thus $\op{VJ-Y}=\mathcal{O}(s\delta)$. In Appendix~\ref{app:amp} we show that the error after amplification is at most $r\op{VJ-Y}$ in operator norm, which is only $\mathcal{O}(\delta)$ since $rs\le\pi/2$.

We can now prove Theorem~\ref{thm:compile}. Recall that we are given only $\widetilde U$ and the desired precision $p$. In particular, if several unitaries are consistent with $\widetilde U$, we have to approximate all of them with the same circuit.

\begin{proof}[\MakeLinkTarget*{proof.compile}Proof of Theorem~\ref{thm:compile}]
\bookmark[level=3,dest=proof.compile]{Proof of Theorem \ref*{thm:compile}}
Let $d$ be the smallest power of two at least $\max\{N,d_0\}$ and $P$ the smallest power of two at least $p+3$. To distinguish the padded matrices from the original ones, write $\widetilde U_d:=\widetilde U\oplus I_{d-N}$ and similarly for $U_d$. We take $r_*$ and $\eta$ as in Eq.~\eqref{eq:ampchoice} and construct $R_0=\widetilde c(1-\epsilon_{\rm in})\widetilde U_d$ as in Eq.~\eqref{eq:initial}.

To calculate $\widetilde c$, recall that $2\eta$ is a fixed algebraic number. We can therefore fix an interval with dyadic endpoints containing $2\eta$ and no other root of its minimal polynomial. We bisect this interval, evaluating the polynomial exactly at each midpoint, until the length is at most $\epsilon_{\rm in} c/2$ and take the lower endpoint as $\widetilde c$. Since $2\eta>c/2$, this gives $(1-\epsilon_{\rm in})2\eta\le\widetilde c\le2\eta$. The bisection takes time polynomial in $p$, and forming $R_0$ increases the bit length of each real and imaginary part by at most $\mathcal{O}(p)$.

By Eq.~\eqref{eq:promise} we have $\op{\widetilde U_d}\le1+\epsilon_{\rm in}$, so $\op{R_0}\le2\eta(1-\epsilon_{\rm in})(1+\epsilon_{\rm in})\le c$. We can therefore apply Proposition~\ref{prop:successive-compilation} with $m=P$. Fix any list of programs returned by our algorithm. By Lemma~\ref{lem:geometric-prep} and Proposition~\ref{prop:fixed} we can implement the unitary $V$ of Eq.~\eqref{eq:prec-lcu}, whose clean block is $F_P$ by Eq.~\eqref{eq:pair-lcu}.

Now let $U$ be \emph{any} unitary satisfying Eq.~\eqref{eq:promise}. Since $\op{\widetilde U_d-U_d}\le\epsilon_{\rm in}$, Eq.~\eqref{eq:initial-error} gives $\op{R_0-2\eta U_d}\le6\eta\epsilon_{\rm in}$. Moreover, Eq.~\eqref{eq:compiled-corrections} gives $\op{R_P}\le c/2<2\eta$. Thus by Eq.~\eqref{eq:telescope},
\begin{equation}\label{eq:uniform-block-error}
 \frac{\op{J^\dagger VJ-\eta U_d}}{\eta}
 \le \frac{\op{R_0-2\eta U_d}}{2\eta}
      +\frac{\op{R_P}}{2^{P+1}\eta}
 \le 3\epsilon_{\rm in}+2^{-P}.
\end{equation}
We can therefore apply Lemma~\ref{lem:amp} with $r=r_*$, $s=\eta$ and $\delta=3\epsilon_{\rm in}+2^{-P}<1$. Using $\epsilon_{\rm in}=2^{-p-6}$ and $P\ge p+3$, we obtain
\begin{equation}\label{eq:amp-error}
 \op{\mathcal E_{r_*}-\mathcal U_J}_{\diamond}
 \le 4\big(3\epsilon_{\rm in}+2^{-P}\big)
 \le \left(\frac{3}{16}+\frac12\right)2^{-p}
 <2^{-p}.
\end{equation}

Here $\mathcal U_J$ denotes the channel for the padded unitary $U_d$. If $\iota_N$ embeds the input in the first $N$ computational basis states of the $d$-dimensional register, then
\begin{equation}\label{eq:restrict-padding}
 JU_d\iota_N=J\iota_N U=J_N U .
\end{equation}
Restricting the input in this way cannot increase the diamond-norm error, so Eq.~\eqref{eq:amp-error} gives the required bound in Eq.~\eqref{eq:diamond}. Neither the choice of the programs nor any of the subsequent circuit operations depended on which compatible $U$ we used in this argument.

Each call to $V$ requires a single selection among $P$ programs, together with $\mathsf{PREP}$ and its inverse. To apply $V^\dagger$ we simply replace $\mathsf{SEL}$ by $\mathsf{SEL}^\dagger$ in Eq.~\eqref{eq:prec-lcu}. By Lemma~\ref{lem:geometric-prep} and Proposition~\ref{prop:fixed} both circuits act correctly even when the work qubits appended by $J$ are no longer in state $\ket0$.

It remains to check that the intermediate measurements in our implementation of $\mathsf{SEL}$ do not affect the bound in Eq.~\eqref{eq:amp-error}. Let $V_{\rm amp}$ be the isometry obtained by appending the work qubits with $J$ and applying the amplification circuit of Lemma~\ref{lem:amp}. For each of the $r_*$ calls to $V$ or $V^\dagger$, Eq.~\eqref{eq:record} gives us the desired operation multiplied by a scalar. For a complete measurement record $h$, let $\Gamma_h$ be the product of these scalars. The corrected map $K_h$ for the entire circuit then satisfies
\begin{equation}\label{eq:amp-record}
 K_h=\Gamma_h V_{\rm amp},\qquad \sum_h|\Gamma_h|^2=1.
\end{equation}
Averaging over the measurement outcomes therefore gives precisely the channel we analysed in Lemma~\ref{lem:amp}, since for any input state $\sigma$ we have
\begin{equation}\label{eq:amp-average}
 \sum_h K_h\sigma K_h^\dagger
 =\left(\sum_h|\Gamma_h|^2\right)V_{\rm amp}\sigma V_{\rm amp}^\dagger
 =\mathcal E_{r_*}(\sigma).
\end{equation}

We now apply Eqs.~\eqref{eq:select} and~\eqref{eq:select-total} with $m=P$ to bound the cost of selecting among the $P$ programs. By Lemma~\ref{lem:geometric-prep}, preparing and unpreparing the superposition adds only $\mathcal{O}(P)$ elementary operations and $\mathcal{O}(\log P)$ qubits. These bounds also cover computing and uncomputing the binary index $j$ and flipping the flag for $z=00$. Thus each call to $V$ or $V^\dagger$ uses
\begin{align}
 G_T&=\mathcal{O}(d\sqrt P+P),\label{eq:precision-toffoli}\\
 W&=\mathcal{O}(d\sqrt P+\log P),\label{eq:precision-width}\\
 G&=\mathcal{O}\!\left(\frac{d^2P}{\log(2+dP)}+P\right).\label{eq:precision-gates}
\end{align}
Since we amplify on the entire $d$-dimensional data register, each reflection need only test whether the selection register, the flag and the persistent work qubits of the programs are all zero. We compute the result of this test, apply a conditional phase flip and uncompute the result using $\mathcal{O}(W)$ elementary operations and auxiliary qubits. As $\log P=\mathcal{O}(\sqrt P)$ and $\log(2+dP)=\mathcal{O}(d\sqrt P)$, this cost is absorbed in Eqs.~\eqref{eq:precision-toffoli}--\eqref{eq:precision-gates}. We use a constant number $r_*$ of calls and $r_*-1$ reflections. Substituting $d=\Theta(N)$ and $P=\Theta(p)$ therefore gives the simultaneous upper bounds in Eqs.~\eqref{eq:main}--\eqref{eq:main-width} for $\epsilon=2^{-p}$.

Finally, we use the same list of $P$ programs in all $r_*$ calls. By Proposition~\ref{prop:successive-compilation} the expected number of bit operations to find these programs and construct the selection circuit is polynomial in $N$, $p$ and the maximum bit length of the input numerators and denominators. We can generate the circuits for state preparation and the reflections within the same time bound. Proposition~\ref{prop:successive-compilation} also ensures that the classical computation during execution takes polynomial time for every sequence of measurement outcomes. Since the decomposition in Sec.~\ref{sec:mainresults} is fixed, we can expand each Toffoli instruction as we encounter it, even when earlier measurement outcomes determine which gates to apply.
\end{proof}

\section{Lower bounds on the gate and qubit counts}\label{sec:lower}

To complete the proof of Theorem~\ref{thm:main} we need to show that the gate counts obtained in Sec.~\ref{sec:uniform} are asymptotically optimal. We would also like to know whether we could achieve the same $T$ count with fewer qubits. For example, at fixed accuracy we use $\mathcal{O}(N)$ qubits, even though we need only $\lceil\log N\rceil$ qubits to store the state to which we wish to apply $U$.

Taking $x_j=1/\sqrt N$ in Eq.~\eqref{eq:columns} gives us a uniform superposition of the columns of $U$. As we saw in the introduction, it is unclear how we could use this state to apply $U$ efficiently. For a lower bound, however, we can make use of the converse observation. Following Gosset, Kothari and Wu~\cite{gkw}, we apply $U$ to one half of a maximally entangled state to obtain
\begin{equation}\label{eq:lower-choi}
 \ket{\Phi}:=\frac1{\sqrt N}\sum_{j=0}^{N-1}\ket{j}\ket{j}
 \ \xrightarrow{\ U\otimes I\ }\
 \ket{\Phi_U}=\frac1{\sqrt N}\sum_{i,j=0}^{N-1}U_{ij}\ket{i}\ket{j}.
\end{equation}
Up to the order of the registers, this is precisely the state we considered in the introduction. In particular, the amplitudes of this one state specify every matrix element of $U$.

How many different output states do we need if we are to approximate $\ket{\Phi_U}$ for every $U$? We will show that even allowing for an error of $\epsilon$, we need $\Omega(N^2\log(1/\epsilon))$ bits to specify one of these outputs in the worst case. By listing the gates used to prepare the state and the outcomes of the measurements, we can therefore obtain a lower bound on the total gate count. To obtain a lower bound on the $T$ count, we will show how to specify the same state without having to list any of the Clifford gates. By applying this argument to successive portions of the circuit we will also obtain a tradeoff between the $T$ count and the number of qubits.

For fixed $N$, however, the counting argument gives only a square-root dependence of the $T$ count on the number of bits of precision. To see why a linear dependence is necessary, we will consider how small one nonzero amplitude of the output state can be compared with another when we allow only a given number of $T$ or $T^\dagger$ gates.

\subsection{Counting the possible output states}\label{sec:lower-states}

Consider a family of circuits approximating every $U\in U(N)$ to diamond-norm error at most $\epsilon$, where $0<\epsilon\le1/2$. In this section we take $G_T$, $G$ and $W$ to be the maxima over all $U$ and all possible sequences of measurement outcomes. These maxima need not be attained for the same $U$ or on the same branch. If one of these quantities is unbounded over $U(N)$ we take its maximum to be infinite, so that any lower bound on it holds trivially. We can discard all the work qubits, including the persistent qubits, since this cannot increase the error in Eq.~\eqref{eq:diamond}. The reference register in Eq.~\eqref{eq:lower-choi} is left untouched and does not contribute to $W$.

We first consider $N=2^n$. At the end of Sec.~\ref{sec:lower-width} we extend the lower bounds to arbitrary $N$ by restricting the input to a subspace of dimension $2^{\lfloor\log N\rfloor}$.

In our implementation of $\mathsf{SEL}$ the corrected operation is proportional to $\mathsf{SEL}$ for every measurement record, as in Eq.~\eqref{eq:record}. For an arbitrary adaptive circuit approximating $U$, however, we can only assume that the output is close to the desired state after averaging over the outcomes. Fortunately, for each fixed input our counting argument requires only \emph{one} sequence of outcomes giving a good approximation.

To see this, fix a unitary $U$ and a circuit approximating it. Suppose that just before resetting or discarding a qubit we measure it in the computational basis. We include these measurements only in the analysis and ignore their outcomes when choosing which gates to apply. Averaging over the outcomes therefore leaves the output of the circuit unchanged. We refer to the computation for a given sequence $h$ of measurement outcomes as a branch of the circuit. Once we specify $h$, all the operations performed on this branch are determined and, for a pure input, the output is pure.

For a given branch we can describe the action of the circuit by a linear map $K_h$ if we leave the output unnormalised. For example, if we reset a qubit and the measurement immediately preceding the reset gives $\beta$, we use the map $\ket0\bra{\beta}$ on that qubit. Let $\ket{\varphi}$ be the input state, possibly entangled with a reference register $R$. If branch $h$ occurs with probability $q_h>0$ and has normalised output $\ket{\chi_h}$, then
\begin{equation}\label{eq:lower-branch}
 (K_h\otimes I_R)\ket{\varphi}=\sqrt{q_h}\ket{\chi_h}.
\end{equation}
Let $\sigma$ denote the output state averaged over the measurement outcomes and $\ket{\psi}:=(U\otimes I_R)\ket{\varphi}$ the ideal output. By Eq.~\eqref{eq:diamond} we have
\begin{equation}\label{eq:lower-mixture}
 \sigma=\sum_h q_h\ket{\chi_h}\bra{\chi_h},
 \qquad
 \op{\sigma-\ket{\psi}\bra{\psi}}_1\le\epsilon ,
\end{equation}
where $\op{\cdot}_1$ denotes the trace norm. In particular, the probability of obtaining the outcome corresponding to the projector $\ket{\psi}\bra{\psi}$ can differ from one by at most $\epsilon/2$. Thus
\begin{equation}\label{eq:lower-overlap}
 \sum_h q_h|\langle\psi|\chi_h\rangle|^2
 =\bra{\psi}\sigma\ket{\psi}\ge 1-\frac{\epsilon}{2}
 \quad\Longrightarrow\quad
 |\langle\psi|\chi_h\rangle|^2\ge 1-\frac{\epsilon}{2}
 \quad\text{for some }h\text{ with }q_h>0.
\end{equation}
Since we are interested in the worst case over the measurement outcomes, we do not need a lower bound on the probability of this branch. We may also choose a different branch for each input state, a freedom we will use in Sec.~\ref{sec:lower-precision}.

Taking $\ket{\varphi}=\ket{\Phi}$ and hence $\ket{\psi}=\ket{\Phi_U}$, we can therefore choose one pure output state for each $U$. The following lemma shows that even if we use the same state for as many unitaries as possible, we still need exponentially many different states.

\begin{lemma}[Number of output states]\label{lem:volume}
Let $N=2^n$ with $n\ge1$ and $0<\epsilon\le1/2$. Suppose that for every $U\in U(N)$ there is a state $\ket{\chi}$ in a finite set $\mathcal S$ such that $|\langle\Phi_U|\chi\rangle|^2\ge1-\epsilon/2$. Counting states up to a global phase, we have
\begin{equation}\label{eq:lower-bits}
 \log|\mathcal S|\ge\frac{N^2}{4}\log(1/\epsilon)-N
 =\Omega\!\left(N^2\log(1/\epsilon)\right)
\end{equation}
as $N^2\log(1/\epsilon)\to\infty$.
\end{lemma}

\begin{proof}
For a fixed $\ket{\chi}$ we would like to bound the probability that a Haar-random unitary $U$ satisfies the overlap condition. To compare the two states column by column, we write
\begin{equation}\label{eq:lower-columns}
 \ket{\Phi_U}=\frac1{\sqrt N}\sum_j\ket{u_j}\ket{j},
 \qquad
 \ket{\chi}=\sum_j\sqrt{q_j}\ket{v_j}\ket{j},
\end{equation}
where $\ket{u_j}:=U\ket{j}$ and $q_j$ is the probability of obtaining $j$ on measuring the second register of $\ket{\chi}$. Here $\ket{v_j}$ is the state of the first register conditioned on obtaining $j$, which we can choose arbitrarily if $q_j=0$. If $U$ satisfies the overlap condition, then by the Cauchy--Schwarz inequality and $\sum_jq_j=1$ we have
\begin{equation}\label{eq:lower-cauchy}
 1-\frac{\epsilon}{2}
 \le\frac1N\left|\sum_j\sqrt{q_j}\langle u_j|v_j\rangle\right|^2
 \le\frac1N\sum_j|\langle u_j|v_j\rangle|^2 .
\end{equation}
Thus the average of $1-|\langle u_j|v_j\rangle|^2$ over the columns is at most $\epsilon/2$. In particular, for at least half of the columns we must have $|\langle u_j|v_j\rangle|^2\ge1-\epsilon$.

The advantage of considering just $N/2$ columns is that we can impose the overlap condition on a number of columns proportional to $N$ while still choosing each successive column from a subspace of dimension at least $N/2$. For any fixed choice of columns $j_1,\ldots,j_{N/2}$, we would therefore like to bound the probability of the intersection of the events
\begin{equation}\label{eq:lower-column-event}
 E_r:=\big\{|\langle u_{j_r}|v_{j_r}\rangle|^2\ge1-\epsilon\big\},
 \qquad 1\le r\le N/2.
\end{equation}
To do so, we generate these columns first, one at a time. Given the first $r-1$ columns, $\ket{u_{j_r}}$ is uniformly distributed on the unit sphere in their orthogonal complement, which has dimension $N-r+1$.

In a complex space of dimension $a$, the probability that a uniformly random unit vector has squared overlap at least $1-\epsilon$ with a fixed unit vector is $\epsilon^{a-1}$. To see this, take the fixed vector to be the first basis vector and normalise a vector of independent standard complex Gaussians. If $X$ is the squared magnitude of the first entry before normalisation and $S$ is the sum of the remaining squared magnitudes, then
\begin{equation}\label{eq:lower-sphere}
 \Pr\!\left(\frac{X}{X+S}\ge1-\epsilon\right)
 =\E\!\left[\exp\!\left(-\frac{1-\epsilon}{\epsilon}S\right)\right]
 =\epsilon^{a-1},
\end{equation}
since $X$ and the $a-1$ summands in $S$ are independent exponential random variables of mean one.

Since projecting $\ket{v_{j_r}}$ onto this orthogonal complement can only reduce its norm, Eq.~\eqref{eq:lower-sphere} gives
\begin{equation}\label{eq:lower-column-conditional}
 \Pr\!\left(E_r\mid u_{j_1},\ldots,u_{j_{r-1}}\right)
 \le\epsilon^{N-r}\le\epsilon^{N/2}.
\end{equation}
This bound holds for every choice of the preceding columns, so we can apply it successively to obtain
\begin{equation}\label{eq:lower-column-product}
 \Pr\!\left(\bigcap_{r=1}^{N/2}E_r\right)
 \le\prod_{r=1}^{N/2}\epsilon^{N-r}
 \le\epsilon^{N^2/4}.
\end{equation}
Summing over the possible choices of columns therefore gives
\begin{equation}\label{eq:lower-haar}
 \Pr_U\!\left(|\langle\Phi_U|\chi\rangle|^2\ge1-\frac{\epsilon}{2}\right)
 \le\binom{N}{N/2}\left(\epsilon^{N/2}\right)^{N/2}
 \le 2^N\epsilon^{N^2/4}.
\end{equation}
Since every $U$ must satisfy the overlap condition for at least one $\ket{\chi}\in\mathcal S$, we have $|\mathcal S|\,2^N\epsilon^{N^2/4}\ge1$, which gives Eq.~\eqref{eq:lower-bits}.
\end{proof}

\subsection{Total gate count}\label{sec:lower-total}

Suppose we wish to specify the state $\ket{\chi_h}$ obtained on input $\ket{\Phi}$ for a particular sequence $h$ of measurement outcomes. We need only list the operations performed on this branch and the outcomes of the measurements. In particular, we need no information about which gates the classical computer would have chosen had any of the outcomes been different.

Since we count each preparation as an elementary operation, we need at most $n+G$ labels if we number the auxiliary qubits in order of first use. There are at most $G$ resets and $n+G$ discards, so including the measurements we introduced in Sec.~\ref{sec:lower-states} gives a list of length $\mathcal{O}(n+G)$. Each operation acts on at most two qubits and is chosen from a finite set up to a global phase. We can therefore specify the operation, the qubits on which it acts and the measurement outcome, if any, using $\mathcal{O}(\log(2+n+G))$ bits. We also give the labels of the $n$ output qubits in order.

Padding the lists to the same length, we can thus specify each normalised output up to a global phase using $\mathcal{O}((n+G)\log(2+n+G))$ bits. By Lemma~\ref{lem:volume} we therefore have
\begin{equation}\label{eq:lower-list}
 (n+G)\log(2+n+G)=\Omega\!\left(N^2\log(1/\epsilon)\right).
\end{equation}
If $G\le N^2\log(1/\epsilon)$, the logarithm on the left-hand side is $\mathcal{O}(\log(2+N\log(1/\epsilon)))$. Since $n=\log N$, it follows that
\begin{equation}\label{eq:lower-gates}
 G=\Omega\!\left(\frac{N^2\log(1/\epsilon)}{\log(2+N\log(1/\epsilon))}\right),
\end{equation}
which also holds trivially for larger $G$. We will obtain the second term in Eq.~\eqref{eq:main-total} from the lower bound on the $T$ count.

\subsection{\texorpdfstring{$T$}{T} count}\label{sec:stabs}

If we are interested only in the $T$ count, the difficulty with listing the gates is that the circuit may contain arbitrarily many Clifford gates. Consider first a branch of nonzero probability on which we use no $T$ or $T^\dagger$ gates. Since $\ket{\Phi}$ consists of $n$ Bell pairs, the output on this branch is a stabiliser state on $2n$ qubits~\cite{ag}. To specify this state we need only give $2n$ independent generators of its stabiliser group. Each generator is a signed Pauli operator on $2n$ qubits, so $\mathcal{O}(n^2)$ bits suffice, irrespective of how many Clifford gates and auxiliary qubits we have used.

To see how to extend this argument to a branch with $T$ count $t$, suppose we supply the phase for each $T$ or $T^\dagger$ gate in a separate qubit, as in the gate teleportation procedure of Sec.~\ref{sec:phase-teleportation}. For $s\in\{+1,-1\}$ we use the magic state
\begin{equation}\label{eq:lower-phase}
 \ket{\tau_s}:=T^s\ket{+}=\frac{\ket0+e^{s\ii\pi/4}\ket1}{\sqrt2}.
\end{equation}
Applying a CNOT with the data qubit as the control and projecting the second qubit onto $\ket0$ gives
\begin{equation}\label{eq:lower-inject}
 (I\otimes\bra0)\,\mathrm{CNOT}\,(\ket{\psi}\otimes\ket{\tau_s})
 =\frac1{\sqrt2}\,T^s\ket{\psi}.
\end{equation}
For the lower bound we need only describe the output on a given branch up to an overall factor. We can therefore use just this one measurement outcome in our description, since the factor of $1/\sqrt2$ cancels when we normalise the state. Our synthesis algorithm does not require postselection.

If we now regard the $t$ qubits in the magic states as additional inputs, the remaining circuit consists entirely of Clifford gates, preparations of $\ket0$ and computational basis projections. As we show in the following lemma, a single stabiliser state suffices to specify the resulting linear map up to an overall factor. We state the lemma for a portion of a branch since we will also need to describe successive portions separately in Sec.~\ref{sec:lower-width}.

\begin{lemma}[Stabiliser description of a branch]\label{lem:lower-map}
Let $K$ be the nonzero, unnormalised linear map for a portion of a branch with $a$ input qubits and $b$ output qubits. Write its non-Clifford gates in order as $T^{s_1},\ldots,T^{s_t}$, where $s_j\in\{+1,-1\}$. There is a linear map $L$ from $q:=a+t$ qubits to $b$ qubits such that for every input $\ket{\varphi}$,
\begin{equation}\label{eq:lower-map}
 L\left(\ket{\varphi}\otimes\bigotimes_{j=1}^t\ket{\tau_{s_j}}\right)
 =2^{-t/2}K\ket{\varphi}.
\end{equation}
Moreover, the vector
\begin{equation}\label{eq:lower-map-choi}
 C_L:=\frac1{\sqrt{2^q}}\sum_{y\in\{0,1\}^q}L\ket{y}\otimes\ket{y}
 =\frac1{\sqrt{2^q}}\sum_{z,y}L_{zy}\ket{z}\ket{y}
\end{equation}
is proportional to a stabiliser state on $b+q$ qubits. Consequently, we can specify $K$ up to a nonzero scalar using $\mathcal{O}((a+b+t)^2)$ bits.
\end{lemma}

\begin{proof}
To obtain $L$, we replace the $j$th non-Clifford gate by the CNOT and projection in Eq.~\eqref{eq:lower-inject}, using the $j$th additional input as the target of the CNOT. By linearity, Eq.~\eqref{eq:lower-inject} also holds when the data qubit is entangled with the rest of the computation. Supplying the $t$ magic states therefore gives Eq.~\eqref{eq:lower-map}.

To obtain $C_L$ we apply $L$ to one half of each of $q$ Bell pairs, as in Eq.~\eqref{eq:lower-choi}. Since we have fixed all the measurement outcomes, each measurement amounts to a computational basis projection. Such a projection on a stabiliser state either gives zero or leaves a stabiliser state up to normalisation~\cite{ag}. The same holds if we remove the measured qubit or reset it to $\ket0$. All the other operations in $L$ are Clifford gates and preparations of $\ket0$, so $C_L$ is proportional to a stabiliser state. We know that $C_L$ is nonzero since otherwise $L$ and hence $K$ would be zero.

To specify this stabiliser state we give $b+q$ independent generators, each requiring $2(b+q)+1$ bits. By Eq.~\eqref{eq:lower-map-choi} this determines all the matrix elements of $L$ up to a common factor. In addition to $a$, $b$ and $t$, we then need just $t$ bits to specify the signs $s_j$, since Eq.~\eqref{eq:lower-map} determines $K$ up to the same factor.
\end{proof}

Returning to the input $\ket{\Phi}$, recall that we measure and discard all the work qubits, so the map $K_h$ for the entire branch has just $n$ input and $n$ output qubits. By Eq.~\eqref{eq:lower-branch} the normalised output is
\begin{equation}\label{eq:lower-normalise}
 \ket{\chi_h}=\frac{(K_h\otimes I)\ket{\Phi}}
 {\big\|(K_h\otimes I)\ket{\Phi}\big\|_2}.
\end{equation}
Thus the unknown scalar in $K_h$ affects only the global phase of $\ket{\chi_h}$. By Lemma~\ref{lem:lower-map} we can therefore specify $\ket{\chi_h}$ up to a global phase using $\mathcal{O}((2n+G_T)^2)$ bits. Comparing with Lemma~\ref{lem:volume} gives
\begin{equation}\label{eq:lower-t-count}
 (2n+G_T)^2=\Omega\!\left(N^2\log(1/\epsilon)\right)
 \quad\Longrightarrow\quad
 G_T=\Omega\!\left(N\sqrt{\log(1/\epsilon)}\right).
\end{equation}

\subsection{Lower bound for a single-qubit rotation}\label{sec:lower-precision}

The bound in Eq.~\eqref{eq:lower-t-count} accounts for the first term in the $T$ count in Eq.~\eqref{eq:main}. To obtain the second term, it suffices to consider a rotation of the last qubit~\cite{beverland2020,gkw} that maps $\ket{0^n}$ to
\begin{equation}\label{eq:lower-small}
 \ket{\psi_\epsilon}:=\sqrt{1-4\epsilon}\,\ket{0^n}
                      +2\sqrt\epsilon\,\ket{0^{n-1}1},
 \qquad 0<\epsilon\le1/16 .
\end{equation}
We have chosen the second amplitude to be small, but large enough that we cannot simply replace it by zero.

We now apply Eq.~\eqref{eq:lower-overlap} to the input $\ket{0^n}$ with no reference register. There is a branch whose normalised output $\ket{\chi}$ has squared overlap at least $1-\epsilon/2$ with $\ket{\psi_\epsilon}$. Choosing the global phase of $\ket{\chi}$ so that the overlap is real and nonnegative gives
\begin{equation}\label{eq:lower-distance}
 \big\|\ket{\chi}-\ket{\psi_\epsilon}\big\|_2^2
 \le 2-2\sqrt{1-\epsilon/2}\le\epsilon .
\end{equation}
Thus each amplitude differs from the desired amplitude by at most $\sqrt\epsilon$. In particular,
\begin{equation}\label{eq:lower-amps}
 \sqrt\epsilon\le|\langle 0^{n-1}1|\chi\rangle|\le3\sqrt\epsilon,
 \qquad
 |\langle 0^n|\chi\rangle|\ge\sqrt{1-4\epsilon}-\sqrt\epsilon\ge\frac12 .
\end{equation}

How many $T$ gates do we need to make one nonzero amplitude this much smaller than another? With no $T$ or $T^\dagger$ gates the output on each branch is a stabiliser state, so all its nonzero amplitudes have the same magnitude. The following lemma bounds how much these magnitudes can differ when the $T$ count is $t$.

\begin{lemma}[Ratio of output amplitudes]\label{lem:lower-ratio}
Suppose that on input $\ket{0^n}$ a branch of nonzero probability has $T$ count $t$ and normalised output $\ket{\chi}$. For any two nonzero computational basis amplitudes we have
\begin{equation}\label{eq:lower-ratio-general}
 4^{-t}\le\frac{|\langle z|\chi\rangle|}{|\langle z'|\chi\rangle|}\le 4^t .
\end{equation}
\end{lemma}

\begin{proof}
Let $L$ be the map given by Lemma~\ref{lem:lower-map} for this branch. Expanding the $t$ magic states in Eq.~\eqref{eq:lower-map} in the computational basis gives
\begin{equation}\label{eq:lower-sum}
 \ket{\chi}\ \propto\
 \sum_{y\in\{0,1\}^t}\exp\!\left(\frac{\ii\pi}{4}\sum_{j=1}^t s_jy_j\right)\,L\ket{0^n,y}.
\end{equation}
The important point here is that all the matrix elements of $L$ occur, up to a common factor, as amplitudes of the \emph{same} stabiliser state in Eq.~\eqref{eq:lower-map-choi}. Its nonzero amplitudes differ only by factors of $\pm1$ or $\pm\ii$. Indeed, the projector onto a stabiliser state is the average of the Pauli operators in its stabiliser group. If two amplitudes are nonzero, the corresponding matrix element of the projector is nonzero, so some Pauli operator in the group maps one basis state to the other up to one of these phases. Since this operator fixes the stabiliser state, the two amplitudes differ by the same phase.

It follows that for some $\lambda$ independent of $z$ we can write
\begin{equation}\label{eq:lower-eighth}
 \langle z|\chi\rangle=\lambda A_z,
 \qquad
 A_z:=\sum_{y\in\{0,1\}^t}b_{zy}\,\exp\!\left(\frac{\ii\pi}{4}\sum_{j=1}^t s_jy_j\right),
 \qquad b_{zy}\in\{0,\pm1,\pm\ii\}.
\end{equation}
Thus $A_z$ is a sum of at most $2^t$ eighth roots of unity, which immediately gives $|A_z|\le2^t$. To obtain a lower bound we need to know how nearly these terms can cancel. For example, even with just two terms we can have $0<|1-e^{\ii\pi/4}|<1$.

Suppose $A_z\ne0$. Since $e^{\ii\pi/2}=\ii$, we can collect the even and odd powers of $e^{\ii\pi/4}$ to write $A_z=u+e^{\ii\pi/4} v$ with $u,v\in\mathbb Z[\ii]$. Changing the sign of every odd power gives a second sum $u-e^{\ii\pi/4}v$ of magnitude at most $2^t$. The advantage of considering both sums is that their product
\begin{equation}\label{eq:lower-gaussian}
 (u+e^{\ii\pi/4}v)(u-e^{\ii\pi/4}v)=u^2-\ii v^2
\end{equation}
is a Gaussian integer. Moreover, $u-e^{\ii\pi/4}v$ cannot vanish since $e^{\ii\pi/4}\notin\mathbb Q(\ii)$ and $u$ and $v$ are not both zero. The product therefore has magnitude at least one, giving
\begin{equation}\label{eq:lower-eighth-bound}
 2^{-t}\le\frac{1}{|u-e^{\ii\pi/4}v|}\le |A_z|\le 2^t .
\end{equation}
Taking the ratio of two nonzero amplitudes in Eq.~\eqref{eq:lower-eighth} eliminates $\lambda$ and gives Eq.~\eqref{eq:lower-ratio-general}.
\end{proof}

Applying Lemma~\ref{lem:lower-ratio} to the two amplitudes in Eq.~\eqref{eq:lower-amps} gives
\begin{equation}\label{eq:lower-ratio}
 4^{-t}
 \le\frac{|\langle 0^{n-1}1|\chi\rangle|}{|\langle 0^n|\chi\rangle|}
 \le 6\sqrt\epsilon
 \quad\Longrightarrow\quad
 t\ge\frac14\log(1/\epsilon)-\frac12\log 6 .
\end{equation}
Since $G\ge G_T\ge t$, this gives the additional term of order $\log(1/\epsilon)$ in both gate counts for sufficiently small $\epsilon$.

\subsection{Tradeoff between the \texorpdfstring{$T$}{T} count and the number of qubits}\label{sec:lower-width}

In applying Lemma~\ref{lem:lower-map} to an entire branch we introduced one input qubit for every $T$ or $T^\dagger$ gate, even if the circuit acted on only a few qubits at a time. If the circuit has width $W$, we can take advantage of this restriction by dividing the branch into parts, each with $T$ count at most $W$. By Lemma~\ref{lem:lower-map}, to specify the map for any one part we then need a stabiliser state on at most
\begin{equation}\label{eq:lower-segment}
 \underbrace{W}_{\text{inputs}}
 +\underbrace{W}_{\text{outputs}}
 +\underbrace{W}_{\text{magic state inputs}}
 =3W
\end{equation}
qubits. Thus $\mathcal{O}(W^2)$ bits suffice to describe each part, including the signs of the phases in the magic states.

For $N=2^n$ and fixed accuracy, Tan~\cite{tan} previously stated the lower bound $WG_T=\Omega(N^2)$. Proposition~\ref{prop:lower} gives the dependence on $\epsilon$ for arbitrary $N$. For example, with only $\mathcal{O}(n)$ auxiliary qubits, synthesising an arbitrary $n$-qubit unitary to fixed accuracy requires $\Omega(4^n/n)$ $T$ gates in the worst case.

\begin{proposition}[Lower bounds for unitary synthesis]\label{prop:lower}
Let $N\ge2$ and $0<\epsilon\le1/2$. Suppose that for every $U\in U(N)$ we have an adaptive Clifford+$T$ circuit approximating $U$ to diamond-norm error at most $\epsilon$ after discarding all the work qubits. Let $G_T$, $G$ and $W$ be the respective maxima of the $T$ count, total gate count and width over all $U$ and all possible sequences of measurement outcomes. Then
\begin{align}
 G_T&=\Omega\!\left(N\sqrt{\log(1/\epsilon)}+\log(1/\epsilon)\right),\label{eq:lower-t-full}\\
 G&=\Omega\!\left(\frac{N^2\log(1/\epsilon)}{\log(2+N\log(1/\epsilon))}+\log(1/\epsilon)\right),\label{eq:lower-gates-full}\\
 WG_T&=\Omega\!\left(N^2\log(1/\epsilon)\right),\label{eq:lower-product}
\end{align}
where the implied constants are independent of $N$ and $\epsilon$.
\end{proposition}

\begin{proof}
Suppose first that $N=2^n$ and that $N^2\log(1/\epsilon)$ is larger than a suitable constant. Equations~\eqref{eq:lower-t-count} and~\eqref{eq:lower-gates} give the first terms in Eqs.~\eqref{eq:lower-t-full} and~\eqref{eq:lower-gates-full}, respectively. For sufficiently small $\epsilon$, Eq.~\eqref{eq:lower-ratio} gives the additional term of order $\log(1/\epsilon)$ in the $T$ count and hence also in the total gate count, since $G\ge G_T$. For bounded $\log(1/\epsilon)$ the first terms suffice.

To obtain the bound involving $W$, we return to the input $\ket{\Phi}$. For each $U$, Eq.~\eqref{eq:lower-overlap} gives a branch $h$ of nonzero probability whose output has squared overlap at least $1-\epsilon/2$ with $\ket{\Phi_U}$. By Eq.~\eqref{eq:lower-normalise} it suffices to specify $K_h$ up to a nonzero scalar to determine this output up to a global phase.

We divide the chosen branch into at most $1+G_T/W$ parts, each with $T$ count at most $W$. We order the qubits in use at the end of each part and use the same order for the inputs to the next part. We can then compose the maps for the individual parts simply by identifying the corresponding qubits. The unknown scalar factors in these maps multiply to give a single overall factor in $K_h$.

Since $K_h$ is nonzero, the map for each part is nonzero as well. Each part has at most $W$ input and $W$ output qubits, so by Lemma~\ref{lem:lower-map} we can specify $\ket{\chi_h}$ up to a global phase using
\begin{equation}\label{eq:lower-width-bits}
 \underbrace{\left(1+\frac{G_T}{W}\right)}_{\text{bound on the number of parts}}
 \underbrace{\mathcal{O}(W^2)}_{\text{bits per part}}
 =\mathcal{O}(W^2+WG_T)
\end{equation}
bits. Comparing with Lemma~\ref{lem:volume} gives
\begin{equation}\label{eq:widthlower}
 W^2+WG_T=\Omega\!\left(N^2\log(1/\epsilon)\right).
\end{equation}
If $W\le G_T$, then $W^2\le WG_T$ and Eq.~\eqref{eq:widthlower} gives Eq.~\eqref{eq:lower-product}. If $W>G_T$, the same bound follows from $WG_T>G_T^2$ and Eq.~\eqref{eq:lower-t-count}.

For arbitrary $N$ we extend each unitary of dimension $N'=2^{\lfloor\log N\rfloor}$ by the identity to dimension $N$. Initialising and discarding the extra data qubit, if needed, adds at most one preparation without increasing the error, $T$ count or width. Since $N/2<N'\le N$, all three bounds follow.

It remains to consider bounded $N^2\log(1/\epsilon)$. In this case the right-hand sides are bounded as well. Since $W\ge1$ and $G\ge G_T$, it suffices to find a unitary for which $G_T\ge1$. Writing $\mathsf{Y}$ and $\mathsf{Z}$ for the Pauli matrices, let $U$ act as $U_1:=[7I-4\ii(\mathsf{Y}+\mathsf{Z})]/9$ on the span of the first two basis states and as the identity on the others. We take the input to be a maximally entangled state of these two basis states and a reference qubit. Without $T$ or $T^\dagger$ gates the output on every branch is a stabiliser state. Projecting the remaining data qubits onto $\ket0$, we see that its squared overlap with the ideal output is at most the largest squared overlap of a two-qubit stabiliser state with $\ket{\Phi_{U_1}}$. This is at most $1/2$ for a product state. Every other two-qubit stabiliser state is $\ket{\Phi_C}$ for a single-qubit Clifford gate $C$, up to a global phase, and gives $|\operatorname{Tr}(C^\dagger U_1)|^2/4\le121/162<3/4\le1-\epsilon/2$. This contradicts Eq.~\eqref{eq:lower-overlap}, so at least one $T$ or $T^\dagger$ gate is required.
\end{proof}

For circuits over Clifford and Toffoli gates, the same lower bounds hold for the Toffoli count and its product with the width, since the decomposition in Sec.~\ref{sec:mainresults} uses seven $T$ or $T^\dagger$ gates per Toffoli gate and no additional qubits.

We can now combine Theorem~\ref{thm:compile} with Proposition~\ref{prop:lower} to prove Theorem~\ref{thm:main}. In particular, the bound on $WG_T$ will allow us to deduce the optimality of the qubit count when $\log(1/\epsilon)\le N^2$.

\begin{proof}[\MakeLinkTarget*{proof.main}Proof of Theorem~\ref{thm:main}]
\bookmark[level=3,dest=proof.main]{Proof of Theorem \ref*{thm:main}}
Given $U\in U(N)$ and $0<\epsilon\le1/2$, take $p=\lceil\log(1/\epsilon)\rceil$ and $\epsilon_{\rm in}=2^{-p-6}$. Rounding the real and imaginary parts of the entries of $U$ to dyadic rationals within $\epsilon_{\rm in}/(2N)$ gives a matrix $\widetilde U$ satisfying $\op{\widetilde U-U}\le\epsilon_{\rm in}$ by the rounding argument following Theorem~\ref{thm:compile}. Theorem~\ref{thm:compile} therefore gives a circuit with diamond-norm error at most $2^{-p}\le\epsilon$. Since $\log(1/\epsilon)\le p\le2\log(1/\epsilon)$, the same circuit achieves all three upper bounds in Eqs.~\eqref{eq:main}--\eqref{eq:main-width}.

Discarding the work qubits cannot increase the diamond-norm error in Eq.~\eqref{eq:diamond}, so Proposition~\ref{prop:lower} gives the matching lower bounds on both gate counts. Moreover, for any family of circuits achieving the $T$ count in Eq.~\eqref{eq:main}, Eq.~\eqref{eq:lower-product} gives
\begin{equation}\label{eq:lower-opt-width}
 W=\Omega\!\left(\frac{N^2\log(1/\epsilon)}
                         {N\sqrt{\log(1/\epsilon)}+\log(1/\epsilon)}\right)
  =\Omega\!\left(\min\!\left\{N\sqrt{\log(1/\epsilon)},N^2\right\}\right).
\end{equation}
For $\log(1/\epsilon)\le N^2$ the minimum is $N\sqrt{\log(1/\epsilon)}$, which agrees with the upper bound in Eq.~\eqref{eq:main-width}. In particular, achieving a $T$ count of $\mathcal{O}(N)$ at fixed accuracy requires $\Omega(N)$ qubits in the worst case.
\end{proof}

For $\log(1/\epsilon)>N^2$, Eq.~\eqref{eq:lower-opt-width} gives a lower bound of $\Omega(N^2)$ qubits for circuits achieving the optimal $T$ count. Proposition~\ref{prop:precision-width} in Appendix~\ref{app:trade} shows how to retain the optimal $T$ count using $\mathcal{O}(N^2+\log(2+p))$ qubits, where $p=\lceil\log(1/\epsilon)\rceil$. The additional logarithmic term in Eq.~\eqref{eq:trade} accounts for the qubits used to select among the $\mathcal{O}(p)$ programs. This reduction in width can, however, increase the total gate count.

\section{Conclusion}\label{sec:conclusion}

We have provided a method for unitary synthesis that simultaneously achieves the asymptotically optimal $T$ count and total gate count. In particular, at fixed accuracy we can implement an arbitrary unitary of dimension $N=2^n$ using only $\mathcal{O}(N)$ $T$ gates and $\mathcal{O}(N^2/\log N)$ elementary operations in total. More generally, we prove matching upper and lower bounds on both gate counts as functions of $N$ and the allowable error $\epsilon$. For $\log(1/\epsilon)\le N^2$, our construction also achieves the asymptotically optimal qubit count among circuits achieving the optimal $T$ count.

We also show that achieving a $T$ count of $\mathcal{O}(N)$ at fixed accuracy requires \(\Omega(N)\) qubits in the worst case. If we allow only $\mathcal{O}(n)$ auxiliary qubits, our lower bound on the product of the $T$ count and the width implies that we need $\Omega(4^n/n)$ $T$ gates in the worst case. This lower bound on the $T$ count alone is of the same order as the total gate count of our construction with \(\mathcal{O}(2^n)\) qubits. An interesting question for future work is whether we can achieve the lower bound on the product of the $T$ count and the width more generally. For any $n\le w\le N$, can we implement an arbitrary unitary to fixed accuracy using $\mathcal{O}(w)$ qubits and $\mathcal{O}(N^2/w)$ $T$ gates?

A related question arises at very high precision. Suppose we require a diamond-norm error of at most $2^{-p}$, where $p>N^2$. In this regime the optimal $T$ count is $\Theta(p)$, and we show that achieving it requires $\Omega(N^2)$ qubits in the worst case. We can achieve this $T$ count using $\mathcal{O}(N^2+\log p)$ qubits, although this reduction in width may increase the total gate count. It would be interesting to determine whether $\mathcal{O}(N^2)$ qubits suffice to achieve the optimal $T$ count for arbitrarily large $p$.

Finally, the large constant factors in our construction make a direct implementation rather impractical. It remains an open question whether the same asymptotic scaling can be achieved with constant factors sufficiently small to be competitive with existing methods for unitaries of practical interest.

\section*{Acknowledgments}
DWB worked on this project under a sponsored research agreement with Google Quantum AI.
This project is supported by Australian Research Council Discovery Project DP260102543.
ASR is supported by Sydney Quantum Academy (SQA).

\begin{samepage}
We used GPT-6, GPT-6.2 and GPT-6.3 Astra to develop the proofs and Claude Opus 5.5 and 5.6 to write and check the Lean code.
The principal results of this work, including the upper and lower resource bounds and the classical compilation guarantees, have been formally verified in Lean~\cite{moura2021}. The GitHub repository~\cite{berryrawat2026lean} describes the scope of the formalisation and the alternative proofs used for some intermediate results.
\par\end{samepage}

\appendix

\section{Random changes of basis for the matrix blocks}\label{sec:bases}

Suppose we could distribute the squared Frobenius norm of a matrix $A$ equally among its $D^2$ blocks, as in Eq.~\eqref{eq:equal-frobenius}. Would this also give us the factor of $1/\sqrt D$ we would like in the operator norm? Consider, for example, the operation that swaps two registers of dimension $D$. Writing the block indices first, we have
\begin{equation}
 A=\mathsf{SWAP}=\sum_{i,j=0}^{D-1}\ket i\bra j\otimes\ket j\bra i,
 \qquad A_{ij}=\ket j\bra i .
\end{equation}
Each block contains exactly one nonzero entry, so the squared Frobenius norm is distributed uniformly. However, every block has operator norm one, the same as $A$ itself.

We will show that by changing the input and output bases independently we can satisfy both bounds in Lemma~\ref{lem:flat}. To see what we need of either change of basis, let $Q$ be a random real orthogonal matrix of dimension $z$ and let $\Pi$ project onto one of the $D$ groups of coordinates. Throughout this appendix we write $m:=z/D$ for the dimension of a block and $\mu:=m/z=1/D$. For the two norm bounds we will need $Q$ to satisfy the following inequalities with high probability,
\begin{align}
 \|\Pi Qx\|_2^2&\le(1+1/n_d)\mu
 &&\text{for a fixed real unit vector $x$,}\label{eq:walsh-tests}\\
 \op{\Pi Q\Pi'}&\le16\sqrt\mu
 &&\text{for a fixed real orthogonal projection $\Pi'$ of rank at most $2m$.}\label{eq:walsh-op}
\end{align}
As in Sec.~\ref{sec:balance-choice}, $d$ is the dimension at the root of the recursion and $n_d=1+\log d$. Recall that $n_d\ge4096$, $\sqrt d\le z\le d$ and $m\ge n_d^5$.

For the Frobenius norm we can apply Eq.~\eqref{eq:walsh-tests} first to the rows of $A$ and then to the columns of the resulting matrix, treating the real and imaginary parts separately. For the operator norm we need to consider all linear combinations of the columns in a given block of $m$ columns. The real and imaginary parts of these $m$ columns span a real subspace of dimension at most $2m$, which is why we consider projections of this rank in Eq.~\eqref{eq:walsh-op}.

If we were free to choose $Q$ uniformly at random from the orthogonal group, we could prove both estimates using the rotational invariance of this distribution. The difficulty is that we also need to implement $Q$ with a number of gates polynomial in $n_d$. We will see that it suffices to reproduce certain moments of the uniform distribution to high accuracy, and that we can do so by alternating Walsh--Hadamard transforms with diagonal matrices of random signs.

\subsection{Walsh--Hadamard transforms and random signs}\label{app:basis-circuit}

Let $q:=\log z$ and let $H$ be the Walsh--Hadamard transform on $q$ qubits, with entries $H_{\xi\zeta}=z^{-1/2}(-1)^{\xi\cdot\zeta}$, where $\xi\cdot\zeta$ is the binary inner product. We take $t:=2n_d$ and choose $Q_{\rm L}$ and $Q_{\rm R}$ independently from the distribution
\begin{equation}\label{eq:walsh-circuit}
 Q:=S_{8t}H S_{8t-1}H\cdots H S_0 .
\end{equation}
Here the $S_i$ are independent diagonal matrices of signs. As in the construction of unitary designs by Nakata et al.~\cite{nakataXZ}, we alternate between two bases. Since we are interested in moments of the orthogonal group~\cite{opsOrth}, we can use real signs.

Choosing all the signs independently would require $z$ random bits for each layer. However, when we expand a product of $2t$ entries of $Q$, each term contains at most $2t$ distinct signs from any one layer. Thus, as in the binary phase construction of Brakerski and Shmueli~\cite{bsBinary}, it suffices to use $2t$-wise independent signs, i.e., any collection of at most $2t$ distinct positions in a layer has independent uniform signs. The following lemma gives the cost of implementing the resulting change of basis.

\begin{lemma}[Implementation of the change of basis]\label{lem:basis-circuit}
For fixed $d$ and $z$ as in Lemma~\ref{lem:flat}, we can choose the $2t$-wise independent signs and implement $Q$ in Eq.~\eqref{eq:walsh-circuit} on a common circuit layout using $\mathcal{O}(n_d^3)$ random bits, $\mathcal{O}(n_d^4)$ elementary gates and $\poly(n_d)$ clean temporary qubits. The circuit uses $16n_d$ Walsh--Hadamard transforms and all entries of $Q$ are integer multiples of $z^{-8n_d}$.
\end{lemma}

\begin{proof}
Identify the $q$-bit strings with the elements of $\mathbb F_{2^q}$. For each layer we choose $2t$ coefficients independently and uniformly in this field and form the polynomial~\cite{alon1986}
\begin{equation}
 f(\xi):=\sum_{j=0}^{2t-1}c_j\xi^j .
\end{equation}
We use one fixed bit of $f(\xi)$ as the sign bit at position $\xi$. By interpolation, the values of $f$ at any $2t$ distinct points determine the coefficients uniquely. Thus these values are independent and uniform, as are the corresponding sign bits.

To implement a layer, we evaluate $f$ reversibly by Horner's rule, apply a Pauli $\mathsf{Z}$ gate to the chosen bit and undo the evaluation. We can retain each intermediate result in a separate register until we undo the computation. Multiplication in the field uses $\mathcal{O}(q^2)$ elementary gates for binary polynomial multiplication and reduction modulo an irreducible polynomial of degree $q$. We can find such a polynomial once for each $z$ by exhaustive search and trial division in time polynomial in $z$.

Each of the $8t+1$ layers requires $2tq$ random bits and $\mathcal{O}(tq^2)$ gates. The same gate bound holds when we supply the coefficients in a register, so the layout is independent of their values. Since $q<n_d$ and $t=2n_d$, this gives the stated costs. Finally, the $8t=16n_d$ Walsh--Hadamard transforms contribute a common factor of $(z^{-1/2})^{16n_d}=z^{-8n_d}$ to every term in each matrix entry.
\end{proof}

\subsection{Moments of the random circuit}

To compare the moments of $Q$ with those of a uniformly random orthogonal matrix $O$, we use the fact that every product of $2t$ entries of $Q$ is an entry of $Q^{\otimes 2t}$. The following lemma bounds the difference of the two averages in operator norm. This will allow us to estimate the error in a sum of many such products without bounding the error in each term separately.

\begin{lemma}[Moments of the basis circuit]\label{lem:walsh}
Let $Q$ be given by Eq.~\eqref{eq:walsh-circuit} under the hypotheses of Lemma~\ref{lem:flat}, and let $O$ be a Haar-random real orthogonal matrix of dimension $z$. Then
\begin{equation}\label{eq:walsh-moment}
 \op{\E Q^{\otimes 2t}-\E O^{\otimes 2t}}\le z^{-3t}.
\end{equation}
\end{lemma}

\begin{proof}
Consider a basis vector labelled by a tuple of $2t$ strings. Applying $S_i^{\otimes 2t}$ multiplies it by the product of the corresponding signs. The expectation of this product is one if each string occurs an even number of times and zero otherwise. Thus $\E S_i^{\otimes 2t}$ is the projection $\Pi_{\rm even}$ onto the span of the tuples in which every string occurs an even number of times. Since the layers are independent and $\Pi_{\rm even}^2=\Pi_{\rm even}$, we have
\begin{equation}
 \E Q^{\otimes 2t}=K^{8t},\qquad K:=\Pi_{\rm even} H^{\otimes 2t}\Pi_{\rm even} .
\end{equation}

By invariance of the Haar measure, averaging $O^{\otimes 2t}$ projects onto the subspace fixed by every $O^{\otimes 2t}$. This projection is orthogonal since $O$ and $O^{\mathsf T}$ have the same distribution. We will identify this subspace and show that on its orthogonal complement a single application of $K$ reduces the norm by a factor of at least $z^{3/8}$.

\paragraph{Pairings of the tensor factors.}
A tuple survives the projection $\Pi_{\rm even}$ precisely when we can pair its positions so that the strings in each pair agree. For example, with four tensor factors the three possible pairings give the sets
\begin{equation}
 \begin{aligned}
 E_{(12)(34)}&=\{(a,a,b,b):a,b\in\{0,1\}^q\},\\
 E_{(13)(24)}&=\{(a,b,a,b):a,b\in\{0,1\}^q\},\\
 E_{(14)(23)}&=\{(a,b,b,a):a,b\in\{0,1\}^q\}.
 \end{aligned}
\end{equation}
Notice that $(a,a,a,a)$ belongs to all three sets. We will need to take account of this overlap when bounding the norm of $K$.

More generally, let $E_\tau$ be the set of tuples consistent with a pairing $\tau$ of the $2t$ positions. There are $z^t$ such tuples, and the normalised uniform vector on this set is
\begin{equation}
 u_\tau:=z^{-t/2}\ind_{E_\tau}.
\end{equation}
On each pair of positions this vector has the maximally entangled factor $z^{-1/2}\sum_\xi\ket{\xi,\xi}$. Applying $O\otimes O$ preserves this factor since $OO^{\mathsf T}=I$. Thus every $u_\tau$ is invariant under $O^{\otimes 2t}$ and in particular is fixed by $K$.

\paragraph{Matrix elements between pairings.}
Let $M_{\tau\sigma}$ be the submatrix of $H^{\otimes 2t}$ with rows in $E_\tau$ and columns in $E_\sigma$. If $\tau=\sigma$, the two signs on each pair cancel and every entry is $z^{-t}$. Thus $M_{\tau\tau}$ is the restriction of $u_\tau u_\tau^{\mathsf T}$ to $E_\tau$.

If the sets $E_\tau$ were disjoint, these diagonal blocks would make no contribution to $\psi^\dagger K\psi$ for any $\psi$ orthogonal to all the $u_\tau$. As we saw in the four-factor example, however, a tuple can belong to several sets. We will see that the same estimate on the overlap of two sets allows us to bound both the contribution from the diagonal blocks and the norm of $M_{\tau\sigma}$ for $\tau\ne\sigma$.

To calculate the overlap, superimpose the edges of $\tau$ and $\sigma$ on the $2t$ positions. Each position belongs to one edge of each pairing, so we obtain a disjoint union of alternating cycles, counting a common edge as a cycle of length two. For a tuple to belong to both sets its strings must agree all the way around each cycle. Hence, if there are $r$ cycles,
\begin{equation}
 |E_\tau\cap E_\sigma|=z^r,\qquad
 \frac{|E_\tau\cap E_\sigma|}{|E_\tau|}=z^{-\Delta},
 \qquad \Delta:=t-r .
\end{equation}
For example, superimposing the first two pairings in our four-factor example gives one cycle, in agreement with the $z$ choices of $(a,a,a,a)$.

We claim that $\op{M_{\tau\sigma}}\le z^{-\Delta/2}$. Indeed, writing $M:=M_{\tau\sigma}$ and adding strings bitwise modulo two, for $\boldsymbol a,\boldsymbol a'\in E_\tau$ we have
\begin{equation}
 (MM^{\mathsf T})_{\boldsymbol a,\boldsymbol a'}
 =z^{-2t}\sum_{\boldsymbol v\in E_\sigma}
 (-1)^{(\boldsymbol a+\boldsymbol a')\cdot\boldsymbol v}
 =z^{-t}\ind_{\boldsymbol a+\boldsymbol a'\in E_\sigma}.
\end{equation}
For each pair of $\sigma$, summing over its common string gives zero unless the two corresponding strings in $\boldsymbol a+\boldsymbol a'$ agree, in which case it gives $z$. As $\boldsymbol a'$ runs over $E_\tau$, so does $\boldsymbol a+\boldsymbol a'$. Each row of $MM^{\mathsf T}$ therefore sums to $z^{r-t}=z^{-\Delta}$, proving the claim.

For fixed $\tau$, how many pairings $\sigma$ give a particular $\Delta$? Choose an edge of $\tau$ on a cycle of length at least four. Remove the two edges of $\sigma$ incident to its endpoints, pair these endpoints with each other and join the two remaining endpoints. This splits off a common edge and increases the number of cycles by one. After $\Delta$ steps we obtain $\tau$. In reverse, each step requires only a choice of two edges and a way of reconnecting their endpoints, giving at most $2t^2$ choices.

Let $\Lambda$ be the symmetric matrix with entries $\Lambda_{\tau\sigma}:=z^{-\Delta/2}$ for distinct pairings and zero diagonal. By the preceding count, each row sum is at most
\begin{equation}
 \kappa:=\sum_{\Delta\ge1}\left(\frac{2t^2}{\sqrt z}\right)^\Delta ,
 \qquad\text{so that}\qquad \op\Lambda\le\kappa .
\end{equation}

\paragraph{Contraction on the orthogonal complement.}
Let $\psi$ be in the range of $\Pi_{\rm even}$ and orthogonal to every $u_\tau$. To avoid counting a tuple more than once, assign it to any one of its compatible pairings. Write $\psi_\tau$ for the restriction of $\psi$ to the tuples assigned to $\tau$, extended by zero elsewhere, and let $v_\tau:=\|\psi_\tau\|_2$. Since these restrictions have disjoint supports,
\begin{equation}
 \psi=\sum_\tau\psi_\tau,\qquad
 \|v\|_2^2=\sum_\tau\|\psi_\tau\|_2^2=\|\psi\|_2^2 .
\end{equation}
The terms in $\psi^\dagger K\psi$ involving distinct pairings are therefore bounded by
\begin{equation}
 \sum_{\tau\ne\sigma}|\psi_\tau^\dagger K\psi_\sigma|
 \le v^{\mathsf T}\Lambda v\le\kappa\|\psi\|_2^2 .
\end{equation}

For the remaining terms we have $\psi_\tau^\dagger K\psi_\tau=|u_\tau^\dagger\psi_\tau|^2$. Although $u_\tau$ is orthogonal to $\psi$, it need not be orthogonal to $\psi_\tau$. However, the restriction of $u_\tau$ to $E_\sigma$ for $\sigma\ne\tau$ has norm $z^{-\Delta/2}$, so
\begin{equation}
 |u_\tau^\dagger\psi_\tau|
 =\left|\sum_{\sigma\ne\tau}u_\tau^\dagger\psi_\sigma\right|
 \le\sum_{\sigma\ne\tau}\Lambda_{\tau\sigma}v_\sigma
 =(\Lambda v)_\tau .
\end{equation}
Summing the squares gives at most $\|\Lambda v\|_2^2\le\kappa^2\|\psi\|_2^2$.

Since $K$ is symmetric and vanishes on the kernel of $\Pi_{\rm even}$, its norm on the orthogonal complement of the span of the $u_\tau$ is at most $\kappa+\kappa^2$. For $t=2n_d$, $n_d\ge4096$ and $z\ge2^{(n_d-1)/2}$ we have $2t^2/\sqrt z\le1/4$, so
\begin{equation}
 \kappa+\kappa^2
 =\frac{2t^2/\sqrt z}{(1-2t^2/\sqrt z)^2}
 \le\frac{4t^2}{\sqrt z}\le z^{-3/8}.
\end{equation}
Any vector invariant under every $O^{\otimes 2t}$ is fixed by both $\Pi_{\rm even}$ and $H^{\otimes 2t}$, and hence by $K$. The strict contraction just proved shows that all such vectors lie in the span of the $u_\tau$. On this span $K^{8t}$ and the Haar average agree, while on its orthogonal complement their difference has norm at most $(z^{-3/8})^{8t}=z^{-3t}$.
\end{proof}

\subsection{Concentration of the projected norms}

We now return to Eqs.~\eqref{eq:walsh-tests} and~\eqref{eq:walsh-op}. In applying the first inequality we will consider the rows of $A$ and the columns of $AQ_{\rm R}^\dagger$ for each of the $D$ projections, whereas for the second we need only consider the $D^2$ blocks. The following lemma gives failure probabilities small enough to take a union bound in each case.

\begin{lemma}[Concentration of the projected norms]\label{lem:basis-projections}
Let $d,z,D$ be as in Lemma~\ref{lem:flat}, let $Q$ be given by Eq.~\eqref{eq:walsh-circuit} and let $\Pi$ project onto $m=z/D$ coordinates. For any fixed real unit vector $x$ and any fixed real orthogonal projection $\Pi'$ of rank at most $2m$,
\begin{align}
 \Pr\!\left\{\|\Pi Qx\|_2^2>(1+1/n_d)\mu\right\}&\le\frac1{16d^2},\\
 \Pr\!\left\{\op{\Pi Q\Pi'}>16\sqrt\mu\right\}&\le\frac1{16D^2},
\end{align}
where $\mu=m/z$.
\end{lemma}

\begin{proof}
If $m=z$ both bounds are immediate, so suppose $m<z$. We first derive the moment estimates we need for a Haar-random orthogonal matrix $O$ and then use Lemma~\ref{lem:walsh} to obtain the corresponding estimates for $Q$.

\paragraph{Projection of a single vector.}
Let $y:=Ox$ and $S:=\|\Pi y\|_2^2$. Since $y$ is uniformly distributed on the real unit sphere, $\E S=m/z=\mu$. We would like to bound the probability that $S$ exceeds its mean by as little as $\mu/n_d$, so we will estimate a high moment of $S-\mu$.

For convenience take $\Pi$ to project onto the first $m$ coordinates. For $i\le m<j$, rotate $y$ in the $i,j$ plane so that the derivatives of $y_i$ and $y_j$ at angle zero are $-y_j$ and $y_i$, respectively. The derivative of $S$ is then $-2y_i y_j$. By rotational invariance, the expectation of $y_i y_j f(S)$ is unchanged for any polynomial $f$. Differentiating at zero gives
\begin{equation}
 0=\E\!\left[(y_i^2-y_j^2)f(S)-2y_i^2y_j^2 f'(S)\right].
\end{equation}
Summing over the pairs $i\le m<j$ gives $(z-m)S-m(1-S)=z(S-\mu)$ as the coefficient of $f(S)$. Similarly, the sum of the $y_i^2y_j^2$ is $S(1-S)$. Hence
\begin{equation}\label{eq:rotationMoment}
 \E[(S-\mu)f(S)]=\frac2z\E[S(1-S)f'(S)] .
\end{equation}
Taking $f(S)=S^{j-1}$ for integers $j\ge1$ gives
\begin{align}
 (z+2j-2)\E S^j&=(m+2j-2)\E S^{j-1},\\
 \E S^j&=\prod_{a=0}^{j-1}\frac{m+2a}{z+2a}.\label{eq:rawMoment}
\end{align}

For the centred moment $M_{2n_d}:=\E(S-\mu)^{2n_d}$, take $f(S)=(S-\mu)^{2n_d-1}$ in Eq.~\eqref{eq:rotationMoment}. Bounding $1-S$ by one and applying H\"older's inequality gives
\begin{equation}
 M_{2n_d}\le\frac{4n_d}{z}\E[S|S-\mu|^{2n_d-2}]
 \le\frac{4n_d}{z}(\E S^{n_d})^{1/n_d}M_{2n_d}^{1-1/n_d}.
\end{equation}
By Eq.~\eqref{eq:rawMoment}, $(\E S^{n_d})^{1/n_d}\le(m+2n_d)/z\le3m/z$ since $m\ge n_d^5$. It follows that
\begin{equation}
 \E(S-\mu)^{2n_d}\le(12n_d m/z^2)^{n_d} .
\end{equation}

\paragraph{Projection of a subspace.}
To bound $\op{\Pi O\Pi'}$ we need to control $\|\Pi Ox\|_2$ simultaneously for all unit vectors $x$ in the range of $\Pi'$. We can afford a much larger constant here, so we need only approximate these vectors to within a distance of $1/2$.

Suppose $\Pi'\ne0$ and take a maximal $1/2$-separated subset $\mathcal N$ of the real unit sphere in its range. The balls of radius $1/4$ about these points have disjoint interiors and lie in a ball of radius $5/4$ in dimension at most $2m$. Thus $|\mathcal N|\le5^{2m}$. By maximality, a unit vector attaining the norm of $\Pi O\Pi'$ lies within distance $1/2$ of some $x\in\mathcal N$, so
\begin{equation}
 \op{\Pi O\Pi'}\le2\max_{x\in\mathcal N}\|\Pi Ox\|_2 .
\end{equation}
To compensate for the exponentially many points in $\mathcal N$, we take a moment of order proportional to $m$. By Eq.~\eqref{eq:rawMoment} with $j=4m$,
\begin{equation}
 \E\op{\Pi O\Pi'}^{8m}
 \le2^{8m}\sum_{x\in\mathcal N}\E\|\Pi Ox\|_2^{8m}
 \le2^{8m}5^{2m}(9\mu)^{4m}
 \le(81\mu)^{4m}.
\end{equation}

At first sight this would seem to require a circuit reproducing moments of order $8m$, whereas Lemma~\ref{lem:walsh} gives us only the moment of order $2t=4n_d$. We can avoid this difficulty by using the high moment only for the Haar distribution. To see how, note that $\Pi O\Pi' O^{\mathsf T}\Pi=(\Pi O\Pi')(\Pi O\Pi')^{\mathsf T}$ has rank at most $m$ and largest eigenvalue $\op{\Pi O\Pi'}^2$. Since $2t\le8m$, we obtain
\begin{equation}\label{eq:basis-trace-moment}
 \begin{aligned}
 \E\op{\Pi O\Pi'}^{2t}
 &\le\E\Tr[(\Pi O\Pi' O^{\mathsf T}\Pi)^t]\\
 &\le m\,\E\op{\Pi O\Pi'}^{2t}\\
 &\le m\left(\E\op{\Pi O\Pi'}^{8m}\right)^{t/(4m)}
 \le m(81\mu)^t .
 \end{aligned}
\end{equation}
This bound also holds for $\Pi'=0$. Thus the trace in Eq.~\eqref{eq:basis-trace-moment} gives us an upper bound on $\op{\Pi O\Pi'}^{2t}$ which is a polynomial of degree $2t$ in the entries of $O$.

\paragraph{Comparison with Haar moments.}
For a real orthogonal matrix $V$, consider the quantity
\begin{equation}
 \Tr\!\left[Y V^{\otimes t}X(V^{\mathsf T})^{\otimes t}\right].
\end{equation}
On vectorising the matrix $X$, conjugation by $V^{\otimes t}$ acts by $V^{\otimes 2t}$. Hence by Lemma~\ref{lem:walsh}, replacing $O$ by $Q$ changes the expectation of this trace by at most $z^{-3t}\fr X\fr Y$.

For the centred moment we take
\begin{equation}
 X=(xx^{\mathsf T})^{\otimes t},\qquad Y=(\Pi-\mu I)^{\otimes t}.
\end{equation}
Each copy contributes a factor of $\|\Pi Vx\|_2^2-\mu$, giving the desired power since $t=2n_d$. For the subspace estimate we take
\begin{equation}
 X=(\Pi')^{\otimes t},\qquad Y=R \Pi^{\otimes t},
\end{equation}
where $R$ cyclically permutes the $t$ copies. Indeed, writing $Z:=V\Pi' V^{\mathsf T}$, the permutation joins the output index of each copy to the input index of the next, giving
\begin{equation}
 \Tr[R \Pi^{\otimes t}Z^{\otimes t}]
 =\Tr[(\Pi Z)^t]=\Tr[(\Pi Z\Pi)^t].
\end{equation}
In both cases $X$ and $Y$ have operator norm at most one in dimension $z^t$, so each has Frobenius norm at most $z^{t/2}$. The error in either expectation is therefore at most $z^{-2t}$.

\paragraph{Bounds on the failure probabilities.}
If Eq.~\eqref{eq:walsh-tests} fails, the deviation from $\mu$ exceeds $\mu/n_d$. If Eq.~\eqref{eq:walsh-op} fails, the trace in Eq.~\eqref{eq:basis-trace-moment} with $Q$ in place of $O$ exceeds $(256\mu)^t$. Applying Markov's inequality to the two moments gives
\begin{align}
 \Pr\!\left\{\|\Pi Qx\|_2^2>(1+1/n_d)\mu\right\}
 &\le\left(\frac{12n_d^3}{m}\right)^{n_d}+z^{-2t}(n_d/\mu)^t,\\
 \Pr\!\left\{\op{\Pi Q\Pi'}>16\sqrt\mu\right\}
 &\le m(81/256)^t+z^{-2t}(256\mu)^{-t}.
\end{align}
Since $m\ge n_d^5$ and $\mu\ge1/z$, the first bound is at most
\begin{equation}
 (12/n_d^2)^{n_d}+(n_d/z)^{2n_d}\le\frac1{16d^2}.
\end{equation}
For the second bound, multiplying by $D^2$ and using $D^2m\le z^2\le d^2$ gives
\begin{equation}
 D^2\left[m(81/256)^t+z^{-2t}(256\mu)^{-t}\right]
 \le d^2\left[(81/256)^{2n_d}+z^{-2n_d}\right]\le\frac1{16}.
\end{equation}
In both estimates we used $d=2^{n_d-1}$, $z\ge\sqrt d$ and $n_d\ge4096$.
\end{proof}

\subsection{Proof of Lemma~\ref{lem:flat}}\label{app:flat-proof}

\begin{proof}
Let $\Pi_i$ project onto the $i$th group of $m$ coordinates. We first choose $Q_{\rm R}$ and consider the $j$th block of columns of $AQ_{\rm R}^\dagger$, keeping zeros in the other columns. Write
\begin{equation}
 A_j:=AQ_{\rm R}^\dagger \Pi_j .
\end{equation}
For each row of $A$, apply Eq.~\eqref{eq:walsh-tests} with $Q=Q_{\rm R}$ and $\Pi=\Pi_j$ to the transposes of its real and imaginary parts, normalising each nonzero vector first. Since $Q_{\rm R}$ is real, we can add the squared lengths of these two parts. Restoring their original lengths and summing over the rows gives
\begin{equation}
 \fr{A_j}^2\le(1+1/n_d)\mu\fr A^2 .
\end{equation}

Now condition on $Q_{\rm R}$. The columns of each $A_j$ are fixed and $Q_{\rm L}$ is still independent of them. Applying the same estimate to the real and imaginary parts of these columns gives
\begin{equation}
 \fr{\widetilde A_{ij}}^2
 =\fr{\Pi_iQ_{\rm L}A_j}^2
 \le(1+1/n_d)\mu\fr{A_j}^2
 \le(1+1/n_d)^2\mu^2\fr A^2 .
\end{equation}
Taking the square root and dividing by $\sqrt m$ gives Eq.~\eqref{eq:flatF}, since $\mu=m/z=1/D$.

For the operator norm, let $\Pi'_j$ project onto the real span of the real and imaginary parts of the $m$ columns in block $j$ of $A_j$. Then $\Pi'_j$ has rank at most $2m$ and $\Pi'_jA_j=A_j$. We can therefore apply Eq.~\eqref{eq:walsh-op} to obtain
\begin{equation}
 \op{\widetilde A_{ij}}
 =\op{\Pi_iQ_{\rm L}\Pi'_jA_j}
 \le\op{\Pi_iQ_{\rm L}\Pi'_j}\op{A_j}
 \le16\sqrt\mu\,\op A ,
\end{equation}
as required in Eq.~\eqref{eq:flat}. Here we used the fact that a real matrix has the same operator norm on real and complex vectors, since the squared norms of the real and imaginary parts add.

It remains to check that these estimates hold simultaneously. We used Eq.~\eqref{eq:walsh-tests} at most $2zD$ times for the rows and $2mD^2=2zD$ times for the columns, and Eq.~\eqref{eq:walsh-op} once for each of the $D^2$ blocks. The bounds of Lemma~\ref{lem:basis-projections} for the second change of basis hold conditionally for every choice of the first. Thus the probability that any of the estimates fails is at most
\begin{equation}
 \frac{4zD}{16d^2}+\frac{D^2}{16D^2}\le\frac14+\frac1{16}=\frac5{16}.
\end{equation}
Both norm bounds therefore hold with probability at least $11/16>1/2$. The remaining claims concerning the circuit follow from Lemma~\ref{lem:basis-circuit}.
\end{proof}

\section{Error bounds for the recursion}\label{app:parameters}

\subsection{Accumulation of the fifth-order errors}\label{app:parameters-proof}

\begin{proof}[Proof of Lemma~\ref{lem:accumulation}]
Fix a depth $w$ and write the summands in Eq.~\eqref{eq:sum} as
\begin{equation}
 S_\ell:=\sqrt{\frac{z_w}{z_\ell}}\,t_\ell
 \qquad(w\le\ell\le k).
\end{equation}
The square root accounts for the increase in the relative error as we combine blocks from depth $\ell$ back up to depth $w$. To show that $S_{\ell+1}\le S_\ell/2$, we first need to check how much the ratio $u_{\ell+1}/u_\ell$ can differ from two when we round the dimensions as in Sec.~\ref{sec:schedule}.

Writing $\chi:=L/(2^k-1)$, we have $36\le\chi<108$ by Eq.~\eqref{eq:depth}. In particular, $u_0=\lfloor\chi\rfloor$ satisfies $36\le u_0<108$. For $\ell<k$, $u_\ell$ is the difference of two floors in Eq.~\eqref{eq:dimensions}, so $|u_\ell-2^\ell\chi|<1$. Thus $u_\ell\ge36$ and, for $\ell<k-1$,
\begin{equation}
 \left|\frac{u_{\ell+1}}{u_\ell}-2\right|<\frac3{u_\ell}\le\frac3{36}<0.09 .
\end{equation}
This proves Eq.~\eqref{eq:ratios} up to the last step.

For the last step, let $q:=\log d\ge4095$. We have $u_{k-1}=\lceil(L+\chi)/2\rceil$ and $u_k=q-L-\lceil5\log(q+1)\rceil$, so that
\begin{align}
 0.245q-2&\le u_{k-1}\le0.245q+55,\label{eq:penultimate-split}\\
 0.51q-5\log(q+1)-1&\le u_k\le0.51q+1 .\label{eq:final-split}
\end{align}
At $q=4095$ these bounds give $1.915<u_k/u_{k-1}<2.087$. Dividing through by $q$, we see that the bounds on the ratio improve as $q$ increases, since both $1/q$ and $\log(q+1)/q$ decrease.

Since $u_\ell\ge36$, the exponent in Eq.~\eqref{eq:colourCounts} is at most $u_\ell$, so $s_\ell$ divides $D_\ell$. To bound the effect of rounding up this exponent, recall that $r_\ell=9+\lceil(9/14)u_\ell\rceil$. Hence
\begin{equation}
 r_{\ell+1}\le10+\frac9{14}u_{\ell+1}
 \le10+2.09\,\frac9{14}u_\ell
 \le2.09\,r_\ell .
\end{equation}
Substituting this bound and the lower bound on $\sigma_\ell$ in Eq.~\eqref{eq:sigma-lower} into Eq.~\eqref{eq:transport} gives
\begin{equation}\label{eq:ratio}
 \frac{S_{\ell+1}}{S_\ell}
 =\sqrt{D_\ell}\frac{t_{\ell+1}}{t_\ell}
 \le\frac{64^5}{4}\,(2.09)^4\,
 \frac{\sqrt{D_\ell}}{(2^8D_\ell^{1/7})^4}
 =\frac{2.09^4}{16}D_\ell^{-1/14}
 \le\frac12 ,
\end{equation}
for $w\le\ell<k$, where we used $D_\ell\ge2^{36}$. In particular, taking $w=0$ shows that $t_\ell$ itself decreases with $\ell$. Thus, for any $w$,
\begin{equation}
 \sum_{\ell=w}^k S_\ell\le2S_w=2t_w\le2t_0 .
\end{equation}
Similarly, by Eq.~\eqref{eq:scales}, the ratio of successive values of $r_\ell a_\ell$ is at most $2.09\cdot64/\sigma_\ell<1$. It therefore suffices to check both bounds at the root. Since $u_0\le107$, we have $r_0\le79$. Substituting $a_0=\lambda_0=c=2^{-10}$ gives $5r_0c\le1/2$ and, by Eq.~\eqref{eq:delta}, $2t_0\le1/8$, as required.
\end{proof}

\subsection{Concentration of the rounding errors}\label{app:rounding-proof}

In applying Lemma~\ref{lem:rounding-tail} at a node $v$ of depth $w$, we have, by Eq.~\eqref{eq:rounding-vector},
\begin{equation}
 \operatorname{vec}_{\mathbb R}(X_v)=\zeta_w O_v\xi_v .
\end{equation}
Once we have chosen the bases, $O_v$ is fixed. Although the entries of $X_v$ may be correlated, for any fixed unit vectors $x$ and $y$ we can express the real and imaginary parts of $x^\dagger X_vy$ as linear combinations of the independent components of $\xi_v$. This allows us to apply Hoeffding's inequality.

\begin{proof}[Proof of Lemma~\ref{lem:rounding-tail}]
Let $x,y\in\mathbb C^z$ be unit vectors. With respect to the inner product $\langle X,Y\rangle_{\mathbb R}:=\operatorname{Re}\Tr(X^\dagger Y)$, we have
\begin{equation}\label{eq:real-test}
 \operatorname{Re}(x^\dagger Xy)=\langle xy^\dagger,X\rangle_{\mathbb R},
 \qquad
 \operatorname{Im}(x^\dagger Xy)=\langle\ii xy^\dagger,X\rangle_{\mathbb R}.
\end{equation}
Since $xy^\dagger$ and $\ii xy^\dagger$ both have Frobenius norm one, the vector $a$ of real and imaginary parts of the entries of either matrix is a real unit vector. The corresponding real or imaginary part of $x^\dagger Xy$ is then
\begin{equation}\label{eq:real-coefficients}
 Z:=a^{\mathsf T}\zeta O\xi=(\zeta O^{\mathsf T}a)^{\mathsf T}\xi,
 \qquad \lVert \zeta O^{\mathsf T}a\rVert_2^2=\zeta^2 .
\end{equation}
Since the components of $\xi$ are independent, have mean zero and lie in intervals of length at most $g$, Hoeffding's inequality~\cite{hoeffding} gives
\begin{equation}\label{eq:scalar-tail}
 \Pr\{|Z|>u\}\le2\exp\!\left(-\frac{2u^2}{g^2\zeta^2}\right)
 \qquad (u>0).
\end{equation}

To pass from a single matrix element to the operator norm, we take a $1/4$-net $\mathcal N$ of the unit sphere in $\mathbb C^z$, i.e., a set of points on the sphere such that every unit vector is within Euclidean distance $1/4$ of some point in the set. For this purpose we can take a maximal set of points separated by at least $1/4$. Balls of radius $1/8$ about these points have disjoint interiors and lie in a ball of radius $9/8$ in real dimension $2z$, so there are at most $9^{2z}$ points.

Let $x,y$ be unit vectors attaining $\op X$ and let $x_0,y_0$ be nearest points in $\mathcal N$. Then
\begin{equation}
 \begin{aligned}
 |x^\dagger Xy-x_0^\dagger Xy_0|
 &\le |(x-x_0)^\dagger Xy|+|x_0^\dagger X(y-y_0)|\\
 &\le\left(\|x-x_0\|_2+\|y-y_0\|_2\right)\op X
 \le\tfrac12\op X .
 \end{aligned}
\end{equation}
It follows that
\begin{equation}
 \op X\le2\max_{x_0,y_0\in\mathcal N}|x_0^\dagger Xy_0|.
\end{equation}
Hence if $\op X>8g\zeta\sqrt z$, some pair of points in the net gives a matrix element of magnitude greater than $4g\zeta\sqrt z$. Either its real or its imaginary part must then have magnitude greater than $2g\zeta\sqrt{2z}$. Taking the union bound in Eq.~\eqref{eq:scalar-tail} over all pairs of points and both parts gives
\begin{equation}\label{eq:net}
 \Pr\!\left\{\op X>8g\zeta\sqrt z\right\}
 \le4\cdot9^{4z}e^{-16z}
 \le e^{-z}.
\end{equation}
\end{proof}

\section{Induced matchings and routing}\label{app:graph}

Recall from Sec.~\ref{sec:graph} that we would like to store $M$ groups of $h$ matrices in an $R$-by-$R$ array of blocks. Each group should occupy the edges of an induced matching, so that we can apply the $h$ phase operations for that group without introducing cross terms. Since we need $Mh$ positions, the smallest we could hope to make $R$ is $Q=\sqrt{Mh}$.

There is a further consideration in choosing the matchings. Once we know which group to use, we need to supply the $h$ pairs of input registers to the corresponding block rows and columns. A general permutation network on $R$ registers of $w$ qubits would cost $\mathcal{O}(wR\log R)$ gates on each side. We would like to avoid this logarithmic factor, since we have to perform the routing at each level of the recursion.

We can do so by dividing the $R$ positions on each side into $B$ bins and arranging that no two endpoints of a matching on the same side lie in the same bin. For example, suppose we have four bins of two positions each and wish to copy the basis indices $x_1,x_2,x_3$ to positions $6,1,7$, respectively, numbering the positions from one. We first permute the inputs among the bins and then copy each input to the appropriate position within its bin,
\begin{equation}\label{eq:bin-example}
 (x_1,x_2,x_3,0)
 \longmapsto (x_2,0,x_1,x_3)
 \longmapsto
 \big(\underbrace{x_2,0}_{1},\,
      \underbrace{0,0}_{2},\,
      \underbrace{0,x_1}_{3},\,
      \underbrace{x_3,0}_{4}\big).
\end{equation}
The numbers under the braces label the bins. We have shown only the destination registers at each step. As in Sec.~\ref{sec:graph}, we copy basis indices by XORs and retain the original inputs.

If we take $B=\Theta(R^{1-\xi})$ for a fixed $\xi>0$, the cost on either side is
\begin{equation}\label{eq:bin-cost}
 \underbrace{\mathcal{O}(wB\log B)}_{\text{permutation among bins}}
 +\underbrace{\mathcal{O}(wR)}_{\text{copies within bins}}
 =\mathcal{O}(wR).
\end{equation}
The question is whether we can impose this additional restriction on the matchings and still take $R$ close to $Q$.

\subsection{Construction of the induced matchings}\label{app:graph-construction}

To prove Lemma~\ref{lem:graph} we give an algorithm that either constructs the matchings and the routing instructions or reports failure. In the latter case we use the simpler construction of Appendix~\ref{app:graph-parameters}. We therefore need not determine how large $Q$ must be to guarantee success when $h\le Q^{1-\theta}$.

We allow slightly more than $Mh$ positions in the array for two reasons. Some positions will be unoccupied, and when we subdivide each matching into sets of $h$ edges we may have to discard an incomplete set.

For a fixed rational $0<\theta<1$, let
\begin{equation}\label{eq:graph-constants}
 \xi:=\frac{\theta}{4},\qquad
 C:=2^{\lceil24/\theta\rceil},\qquad
 \gamma:=C^{-5}.
\end{equation}
With this choice, $C>2/\theta$. We will use $C^\xi\ge64$ to bound the number of matchings and $\gamma<\theta/2$ to bound the number of positions we can afford to leave unused. We take
\begin{equation}\label{eq:choice-R}
 R:=\big\lceil Q(1+Q^{-\gamma})\big\rceil .
\end{equation}

\begin{lemma}[Construction and routing of induced matchings]\label{lem:construct-matchings}
Given positive integers $M,h$, a deterministic algorithm running in time polynomial in $Mh$ either reports failure or returns a bipartite graph with $R$ vertices on each side, $M$ edge-disjoint induced matchings of size $h$, an ordering of each matching and the corresponding routing instructions. It succeeds whenever $Q=\sqrt{Mh}$ is sufficiently large and $h\le Q^{1-\theta}$.

On success, given the matching label, we can coherently copy $h$ ordered pairs of $w$-qubit registers to the corresponding endpoints and erase the copies after a diagonal phase using $\mathcal{O}(wR)$ elementary operations and qubits, apart from reading and erasing $\mathcal{O}(R)$ control bits.
\end{lemma}

\begin{proof}
If $Q<C$ or $h>Q^{1-\theta}$ we report failure. Otherwise we start with a graph containing almost all possible edges, using the construction of Alon, Moitra and Sudakov~\cite{ams}. We first partition the edges into induced matchings. We will then subdivide these matchings to separate the endpoints into distinct bins and obtain exactly $h$ edges in each matching we keep.

\paragraph{Construction of the graph.}
Let $S=C^a$ be the smallest power of $C$ at least $R$. On each side of the graph we take a copy of the grid $\{1,\ldots,C\}^a$. For two independent uniform points $x,y$ of this grid the mean squared distance is $\mu=a(C^2-1)/6$. We join $x$ on the left to $y$ on the right if
\begin{equation}
 \mu-a\le\|x-y\|_2^2\le\mu+a .
\end{equation}
The squared distance is a sum of $a$ independent variables taking values in $[0,(C-1)^2]$. By Hoeffding's inequality~\cite{hoeffding}, the fraction of missing edges is at most
\begin{equation}
 2\exp\!\left(-\frac{2a}{(C-1)^4}\right)
 \le2S^{-2\gamma},
\end{equation}
where we used $(C-1)^4\ln C<C^5$. We now retain any $R$ vertices on each side. Since $S<CR$, even counting all the missing edges of the original graph gives only $\mathcal{O}(R^{2-2\gamma})$ missing edges.

\paragraph{Partition into induced matchings.}
The edges with a common sum $x+y$ form a matching, since either endpoint determines the other. For the matching to be induced we also need the cross edges $(x,y')$ and $(x',y)$ to be absent for any two distinct edges $(x,y)$ and $(x',y')$ in it.

The advantage of fixing the sum is that the two edges have the same midpoint. In particular, $x-y'=x'-y$ is the average of $x-y$ and $x'-y'$. By the parallelogram identity,
\begin{equation}\label{eq:matching-cross}
 \|x-y'\|_2^2=\|x'-y\|_2^2
 =\tfrac12\big(\|x-y\|_2^2+\|x'-y'\|_2^2\big)-\|x-x'\|_2^2 .
\end{equation}
The average on the right is at most $\mu+a$. Thus if $\|x-x'\|_2^2>2a$, both cross distances squared are less than $\mu-a$ and neither cross edge is present.

We therefore colour the left vertices so that any two distinct points at squared distance at most $2a$ have different colours. Greedily assigning colours requires at most the number of lattice points in a ball of squared radius $2a$, including its centre. To bound this number, observe that $2^{2a-\|v\|_2^2}\ge1$ in the ball. Thus
\begin{equation}
 \sum_{v\in\mathbb Z^a}\ind_{\|v\|_2^2\le2a}
 \le 4^a\left(\sum_{j\in\mathbb Z}2^{-j^2}\right)^a
 \le12^a ,
\end{equation}
where the last inequality follows from $j^2\ge|j|$.

Grouping the edges by their sum and the colour of their left endpoint now gives induced matchings. There are fewer than $(2C)^a$ possible sums, so the number of matchings is at most
\begin{equation}
 (24C)^a\le S^{1+\xi}=\mathcal{O}(R^{1+\xi}).
\end{equation}

\paragraph{Subdivision of the matchings.}
We take $B$ to be the smallest power of two at least $R^{1-\xi}$ and divide the vertices on each side as evenly as possible among the $B$ bins. Since $R\ge C$ and $C^\xi\ge64$, we have $B\le R$.

Consider one of the induced matchings. Each edge shares a bin on the left with at most $\lceil R/B\rceil-1$ other edges, and similarly on the right. We can therefore give different colours to any two edges sharing a bin by greedily colouring the edges of this matching with $\mathcal{O}(R/B)=\mathcal{O}(R^\xi)$ colours. Each colour gives a smaller induced matching with distinct bins on each side. In total we now have $\mathcal{O}(R^{1+2\xi})$ matchings.

We split each of these matchings into sets of $h$ edges and discard the last set if it is incomplete. Since we discard fewer than $h$ edges per matching, the number of edges we retain is at least
\begin{equation}\label{eq:retained-edges}
 R^2
 -\underbrace{\mathcal{O}(R^{2-2\gamma})}_{\text{missing edges}}
 -\underbrace{\mathcal{O}(hR^{1+2\xi})}_{\text{incomplete matchings}} .
\end{equation}
To check that the excess in Eq.~\eqref{eq:choice-R} suffices, recall that $h\le Q^{1-\theta}$ and $2\xi=\theta/2$. Since $R=\mathcal{O}(Q)$, the two losses together are
\begin{equation}
 \mathcal{O}(Q^{2-2\gamma})+\mathcal{O}(Q^{2-\theta/2})
 =o(Q^{2-\gamma}),
 \qquad R^2-Q^2\ge2Q^{2-\gamma}.
\end{equation}
Thus for sufficiently large $Q$ we retain at least $Q^2=Mh$ edges, as required.

If fewer than $M$ complete matchings remain, we report failure. Otherwise we keep $M$ of them and order the edges in each. We check that the matchings are edge-disjoint and induced, that each has size $h$ and that its endpoints occupy distinct bins on each side. We report failure if any check fails. All choices in the construction can be made deterministically, for example by using lexicographic order.

\paragraph{Routing the inputs.}
On each side we copy the basis indices of the $h$ inputs into the first $h$ of $B$ zero registers, one register per bin. For the selected matching the destination bins are distinct, so we can complete the assignment of inputs to bins to a permutation by assigning the unused registers to the remaining bins.

A Bene\v{s} network~\cite{benes1964} implements this permutation using $\mathcal{O}(B\log B)$ switches. To see how to set them, pair the inputs and pair the outputs. Draw an edge for each input from its input pair to the pair containing its destination. This gives a bipartite multigraph in which every vertex has degree two. We can colour the edges alternately around each cycle, including a cycle of two parallel edges, since each cycle has even length. Each pair then has one edge of each colour. One switch per input pair separates the two colours, leaving two permutations of half the size, and one switch per output pair restores the required order. Recursing gives the stated switch count and determines the settings in polynomial time.

Each switch uses $w$ controlled swaps. For each of the $R$ positions we now XOR the contents of its bin register into that position, controlled by one bit indicating whether the position is an endpoint. Reversing the permutation and erasing the initial copies leaves just the copies at the selected endpoints. Since the intervening phase is diagonal, reversing the entire routing circuit afterwards erases these copies as well.

Since $B\log B=\mathcal{O}(R^{1-\xi}\log R)=\mathcal{O}(R)$, we obtain the cost in Eq.~\eqref{eq:bin-cost}, i.e., $\mathcal{O}(wR)$ elementary operations and qubits. The switch settings and endpoint flags require $\mathcal{O}(B\log B+R)=\mathcal{O}(R)$ control bits. Supplying these bits coherently for the selected matching gives the same circuit for a superposition of matching labels.

\paragraph{Classical computation.}
Since $C$ is fixed and $S<CR$, enumerating the grid, colouring the vertices and edges, checking the matchings and finding all the switch settings take time polynomial in $Mh$. The integer parameters can also be determined exactly. For example, to test whether an integer $v\ge Q$ satisfies $v-Q\ge Q^{1-\gamma}$, raise both sides to the power $2C^5$. The right-hand side becomes $(Mh)^{C^5-1}$ and the left-hand side belongs to $\mathbb Q(\sqrt{Mh})$. We can compare them by rational arithmetic and squaring after checking signs. The exponent is independent of $M$ and $h$.
\end{proof}

\begin{proof}[Proof of Lemma~\ref{lem:graph}]
For sufficiently large $Q$ and $h\le Q^{1-\theta}$, Lemma~\ref{lem:construct-matchings} gives the required graph and routing circuit. Since $0<\gamma<1$, rounding up in Eq.~\eqref{eq:choice-R} gives $Q\le R\le Q(1+2Q^{-\gamma})$ for $Q\ge1$, proving Eq.~\eqref{eq:pack}.
\end{proof}

\subsection{Packing the matrices for one colour}\label{app:graph-parameters}

We now apply the construction to the matrices for one colour at depth $\ell<k$. For large $D_\ell$ we would like the fraction of unused positions in the phase matrix to decrease as a power of $D_\ell$. For bounded $D_\ell$ we can afford a constant factor in the number of positions. The important point for the classical algorithm is that we can decide which construction to use simply by checking whether the procedure of Lemma~\ref{lem:construct-matchings} succeeds.

\begin{proof}[Proof of Lemma~\ref{lem:recursive-packing}]
Recall that we have $M_\ell=D_\ell^2/s_\ell$ cells of the given colour and wish to divide them into groups of $q_\ell^2$ cells. By Lemma~\ref{lem:accumulation}, $u_\ell\ge36$ and $s_\ell$ divides $D_\ell$. Hence
\begin{equation}\label{eq:square-size}
 q_\ell^2\le4u_\ell^4\le2^{u_\ell}=D_\ell\le M_\ell ,
\end{equation}
where we used Eq.~\eqref{eq:positions-needed} and the fact that $2^u/u^4$ is increasing for $u\ge36$. Since $q_\ell$ and $M_\ell$ are powers of two, $q_\ell^2$ divides $M_\ell$.

By Eqs.~\eqref{eq:num-groups} and~\eqref{eq:groups}, the number of groups $M$ and the number of matrices $h$ in each group are
\begin{equation}
 M=\frac{M_\ell}{q_\ell^2},\qquad
 h=(q_\ell^2+2q_\ell)L_{\ell+1},\qquad
 Q^2=Mh .
\end{equation}
We first show that for sufficiently large $u_\ell$ there are enough groups to apply Lemma~\ref{lem:construct-matchings} with $\theta=1/1000$.

\paragraph{Packing for large $u_\ell$.}
Since $s_{\ell+1}\le L_{\ell+1}\le2s_{\ell+1}$, Eq.~\eqref{eq:colourCounts} gives
\begin{align}
 \log M_\ell&=\frac{19}{14}u_\ell+\mathcal{O}(1),\label{eq:logcells}\\
 \log L_{\ell+1}&=\frac9{14}u_{\ell+1}+\mathcal{O}(1).\label{eq:logtriples}
\end{align}
Substituting these estimates into Eqs.~\eqref{eq:size-ratio} and~\eqref{eq:positions-needed}, using $q_\ell=\Theta(u_\ell^2)$ and $u_{\ell+1}\le2.09u_\ell$ from Eq.~\eqref{eq:ratios}, gives
\begin{align}
 \log(M/h)&\ge\frac{19-9(2.09)}{14}u_\ell-\mathcal{O}(\log u_\ell),\label{eq:gap}\\
 \log(Mh)&\le\frac{19+9(2.09)}{14}u_\ell+\mathcal{O}(1).\label{eq:mh-bound}
\end{align}
The ratio of the leading coefficients is $0.19/37.81>1/1000$. Thus for sufficiently large $u_\ell$,
\begin{equation}\label{eq:theta-test}
 \log(M/h)\ge\frac1{1000}\log(Mh),
 \qquad\text{or equivalently}\qquad h\le Q^{1-1/1000}.
\end{equation}
Moreover, $Q^2=M_\ell(1+2/q_\ell)L_{\ell+1}\ge M_\ell\ge D_\ell$. Hence the procedure of Lemma~\ref{lem:construct-matchings} succeeds for all sufficiently large $u_\ell$. With $\theta=1/1000$ we have $C=2^{24000}$ and $\gamma=C^{-5}$. Whenever the procedure succeeds, Eq.~\eqref{eq:choice-R} gives
\begin{equation}\label{eq:large-packing}
 \frac{R^2}{Q^2}=1+\mathcal{O}(Q^{-\gamma})
 =1+\mathcal{O}(D_\ell^{-\gamma/2}) .
\end{equation}

\paragraph{Packing with disjoint bins.}
If the algorithm of Lemma~\ref{lem:construct-matchings} reports failure, we take $a:=\lceil\sqrt M\rceil$ and divide each side into $a$ bins of $h$ positions each, so that $R=ah$. We assign each group a different pair of bins $(i,j)$ and use the matching
\begin{equation}\label{eq:bin-matching}
 \big((i,r),(j,r)\big),\qquad 1\le r\le h .
\end{equation}
These are the only edges between the two bins, so the matching is induced. On each side we simply copy the $r$th input to position $r$ of the selected bin. Using one control bit per position, we can route the inputs and erase the copies using $\mathcal{O}(Rw_{\ell+1})$ gates and qubits apart from reading and erasing $\mathcal{O}(R)$ control bits. The graph and the settings are again obtained deterministically in time polynomial in $Mh$.

This construction uses more positions, but
\begin{equation}\label{eq:small-packing}
 1\le\frac{R^2}{Q^2}=\frac{a^2h}{M}\le4h .
\end{equation}
We have shown that failure is possible only for bounded $u_\ell$. Since $u_{\ell+1}\le2.09u_\ell$, both $q_\ell$ and $L_{\ell+1}$, and hence $h$, are then bounded independently of $d$ and $\ell$. Increasing the constant in Eq.~\eqref{eq:large-packing} to cover these cases proves Eq.~\eqref{eq:packing-error} with $\gamma'=\gamma/2$.
\end{proof}

\section{Controlled implementation of the recursive circuit}\label{app:controls}

\begin{proof}[Proof of Lemma~\ref{lem:controls}]
In Eq.~\eqref{eq:phase-call} we showed schematically how we prepare and consume the phase states for one smaller call. To prove Eq.~\eqref{eq:controlled-record} we now keep track of the scalar multiplying each term in the superposition for a given measurement record. We also need to show that the phase states reserved for subsequent calls are preserved, since these states may be entangled with the label of the current program.

For a call at depth $\ell$, let $\ket{\Phi_{\ell,x}}$ denote the product of its $3L_\ell$ phase states in the order in which we would use them in the forward circuit. Let $\ket{\Psi_x}$ denote the product of the states set aside for later calls. We will show by induction, starting at depth $k$, that for each measurement record $h$ the unnormalised map, including the corrections, is
\begin{equation}\label{eq:call-invariant}
 \begin{aligned}
 &\sum_x\ket{x}\otimes\psi_x\otimes\ket{\Phi_{\ell,x}}\otimes\ket{\Psi_x}\\
 &\qquad\longmapsto
 \gamma_{\ell,h}\sum_x\ket{x}\otimes V_x^{\rm sel}\psi_x
 \otimes\ket0^{\otimes 6L_\ell w_\ell}\otimes\ket{\Psi_x}.
 \end{aligned}
\end{equation}
Here $\psi_x$ may include a reference system and need not be normalised. In particular, we make no assumption about the initial state of the persistent work registers. The factor $\gamma_{\ell,h}$ will depend only on the widths of the states we consume.

\paragraph{Reversing the order of the calls.}
To use the states in $\ket{\Phi_{\ell,x}}$ for the adjoint, we interchange the first and last states, the second and second last, and so on, controlled by the choice of direction in $x$. Since each state occupies $2w_\ell$ qubits, this uses $\mathcal{O}(L_\ell w_\ell)$ controlled swaps. For the identity we keep the forward order. In all cases we use the corrections for the matrix now at the position being consumed.

Recall from Eq.~\eqref{eq:amplified-colour} that for colour $t$ we apply $M_t=-\mathsf{LCU}_t S \mathsf{LCU}_t^\dagger S \mathsf{LCU}_t$. Let $S_t^{\rm fail}$ denote the operation in Eq.~\eqref{eq:failure-switch} that interchanges $\ket0$ and $\ket{t+1}$ in the failure time register if the signal qubits are not all zero. Since $S_t^{\rm fail}$ is its own inverse, the three operations we need for this colour are
\begin{equation}\label{eq:colour-direction}
 \begin{array}{ll}
 \text{Forward operation} & S_t^{\rm fail} M_t,\\[2pt]
 \text{Adjoint operation} & M_t^\dagger S_t^{\rm fail},\\[2pt]
 \text{Disabled operation} & I.
 \end{array}
\end{equation}
We visit the colours in increasing order of $t$ for the forward operation and in decreasing order for the adjoint. By placing a controlled interchange on either side of the amplification step and enabling at most one of them, we can use the same circuit layout in all three cases.

As $S$ is self-adjoint, we have
\begin{equation}\label{eq:reverse-amplify}
 (-\mathsf{LCU}\,S\,\mathsf{LCU}^\dagger S\,\mathsf{LCU})^\dagger=-\mathsf{LCU}^\dagger S\,\mathsf{LCU}\,S\,\mathsf{LCU}^\dagger .
\end{equation}
In $\mathsf{LCU}^\dagger$ we take the adjoint of each selected operation in Eq.~\eqref{eq:four}. For example, $\mathsf{Z}_{\rm sec}Q_t$ becomes $Q_t \mathsf{Z}_{\rm sec}$, since $Q_t$ is its own inverse. We can therefore use one call to $Q_t$ at each of the three positions, applying $\mathsf{Z}_{\rm sec}$ before or after it as appropriate.

To implement $Q_t$ we apply Eq.~\eqref{eq:cell-unitary} between the preparation in Eq.~\eqref{eq:cell-prep} and its inverse. Let $b_{\rm sec}$ denote the value of the sector qubit just after this preparation. Whereas the control setting $a$ in Eq.~\eqref{eq:binary-selection} specifies which operation to perform for the current program, the choice for the smaller program also depends on $b_{\rm sec}$. In cell $(i,j)$ we apply
\begin{equation}\label{eq:call-mode}
 \begin{cases}
 V_{ij},&\text{if the call is enabled and }b_{\rm sec}=1,\\
 V_{ij}^\dagger,&\text{if the call is enabled and }b_{\rm sec}=0,\\
 I,&\text{if the call is disabled}.
 \end{cases}
\end{equation}
This choice is the same in $\mathsf{LCU}$ and $\mathsf{LCU}^\dagger$. We retain the cell indices and the sector while applying the smaller program. Once we have erased the temporary controls for this call, we flip the sector if the call was enabled and undo the preparation. In particular, for a disabled call the preparation and its inverse cancel on every input, including those for which the appended position register was initially nonzero.

\paragraph{The last level of the recursion.}
At depth $k$ we use a phase state of width $w_k$ to load the description of the selected leaf matrix, as in Sec.~\ref{sec:phase-recursion}. We then implement Eq.~\eqref{eq:call-mode} by the circuit of Lemma~\ref{lem:rounded-leaf}. For an index assigned to entry $(i,j)$ of the leaf matrix, the forward circuit applies the phase $\zeta$ and the permutation in Eq.~\eqref{eq:unit}. To invert this permutation we first recover the input value $r$ of the data register, since it is $r$ that we need to compare with the column index $j$. Thus, given the output $(r',f')$, we compute
\begin{equation}\label{eq:leaf-inverse}
 r=r'\oplus i\oplus j,\qquad f=f'\oplus[r\ne j]
\end{equation}
and apply the phase $\overline\zeta$. The flag flip for an unused index is its own inverse.

When the call is disabled we omit the permutation, the phase and the flag flip. The scan and its inverse then cancel, as do the two layers of Hadamards on the index register. In all three cases the description is unchanged, so we use a second state of width $w_k$ to erase it. By Lemma~\ref{lem:phase-teleportation}, for every pair of outcomes the two lookups together contribute the factor $2^{-2w_k}$ and leave the other phase states available. Thus each of the $3s_k$ calls to a leaf consumes two states of width $w_k$, including when the call is disabled.

\paragraph{The induction step.}
Suppose that Eq.~\eqref{eq:call-invariant} holds at depth $\ell+1$. For each of the $3s_\ell$ calls, the colour $t$ and the cell label $\xi=(g,u,v)$ specify the cell $(i,j)=((g,u),(g\oplus t,v))$ by Eq.~\eqref{eq:cell}. As in Eq.~\eqref{eq:extended-label}, the preserved label for the smaller program is
\begin{equation}
 x'=(x,\xi,\text{control settings}),
\end{equation}
where the control settings specify whether the call is enabled and the value of $b_{\rm sec}$ in Eq.~\eqref{eq:call-mode}.

We use $x'$ to select the group and the position within that group in Proposition~\ref{prop:joint-preparation}. On the other hand, at a given position in the circuit the earlier label $x$ already determines the phase matrix $\widehat F_x$ for the entire colour. Thus, once we know the measurement outcome, we need only $x$ to look up the corrections in Eq.~\eqref{eq:phase-corrections} for this matrix.

By Proposition~\ref{prop:joint-preparation} and Lemma~\ref{lem:phase-teleportation} we consume one state of width $w_\ell$ and obtain $\ket{\Phi_{\ell+1,x'}}$, with a factor of $2^{-w_\ell}$ for each outcome. We do this even if the smaller program is to apply the identity. For each fixed $x'$ the states we have yet to use at the current depth and those in $\ket{\Psi_x}$ are in a product state with $\ket{\Phi_{\ell+1,x'}}$. By Lemma~\ref{lem:phase-teleportation} the preparation preserves the states set aside for later calls, so we can include all of them among the reserved states in the induction hypothesis.

For a record $h'$ within the smaller call we obtain the operation in Eq.~\eqref{eq:call-mode} with the additional factor $\gamma_{\ell+1,h'}$. All the states depending on the new cell index have now been consumed. The states we have set aside still depend only on $x$, so we can erase the indicators and temporary controls for $x'$ before changing the cell index or the sector. Whenever we erase instructions that depended on earlier measurement outcomes we use the same record as when we read them.

\paragraph{Cost and measurement probabilities.}
It remains to account for the operations surrounding these calls. For the adjoint we interchange the two changes of basis and invert each of them. Thus the pair $Q_{\rm R},Q_{\rm L}^\dagger$ in order of application in Eq.~\eqref{eq:block} becomes $Q_{\rm L},Q_{\rm R}^\dagger$. In Eq.~\eqref{eq:walsh-circuit}, reversing the order of the diagonal sign matrices gives the inverse, whereas omitting the signs leaves an even number of Walsh--Hadamard transforms, which cancel. We can thus implement all three choices without controlled Hadamards.

For the identity we disable all the smaller calls and sector flips, as well as the phases and flag flip in Eq.~\eqref{eq:four}. The Hadamards in each $\mathsf{LCU}$ then cancel in pairs. The two reflections $S$ also cancel, and we omit the overall minus sign in Eq.~\eqref{eq:reverse-amplify} and both interchanges of failure times. We similarly control the sector flip and phase $-\ii$, the signs and the separate flag flip in Sec.~\ref{sec:implement-product}. For the adjoint we reverse their order and conjugate the phases. We can implement both orders by placing the appropriate controlled operations before and after the product over colours. The Hadamards on the four qubits selecting the scale cancel when these operations are disabled. Each additional control on a reversible gate or phase costs only a constant number of gates, since we can combine the incoming control with the local one and erase the result before changing either of them.

It is important here that we never need to control the individual CNOTs implementing the large binary linear maps of Sec.~\ref{sec:select-programs}. We instead control which inputs we supply to these maps and how we use their outputs. Controlling the CNOTs themselves would turn them into Toffoli gates and could cost us the saving we obtained by using phase states.

These operations act on the full registers, including the sector qubits, flags, qubits selecting the scales and failure time registers. In particular, we never project onto a clean block during the computation. The sector qubit of the current program is part of the data during the product over colours, whereas the sector qubit of a smaller program is among the signal qubits tested by $S$.

To verify that the factors multiplying the different terms in Eq.~\eqref{eq:call-invariant} agree, let $\mathcal L_\ell$ denote the ordered list of widths consumed by one call at depth $\ell$, including all its smaller calls. Writing $(\ldots)^{\times a}$ for $a$ consecutive copies of a list, we have
\begin{align}
 \mathcal L_k&=(w_k,w_k)^{\times 3s_k},\label{eq:last-width-list}\\
 \mathcal L_\ell&=(w_\ell,\mathcal L_{\ell+1})^{\times 3s_\ell}
 \qquad(0\le\ell<k).\label{eq:width-list}
\end{align}
The first entry in each copy of $(w_\ell,\mathcal L_{\ell+1})$ accounts for the preparation of the states for the smaller call. This preparation precedes the call in both directions, so reversing the order of the colours leaves the list unchanged. For a disabled phase operation we still perform the measurements and apply the corrections of Lemma~\ref{lem:phase-teleportation}. In particular, setting $e=0$ in Eq.~\eqref{eq:feed} gives $2^{-w}I$ for each outcome, with precisely the same factor as for $e=1$. Hence for $\mathcal L_\ell=(w'_1,\ldots,w'_r)$ we obtain
\begin{equation}\label{eq:call-amplitude}
 \gamma_{\ell,h}=\prod_{j=1}^r2^{-w'_j},
 \qquad
 \sum_h\gamma_{\ell,h}^2
 =\prod_{j=1}^r 2^{2w'_j}2^{-2w'_j}=1 .
\end{equation}
This proves Eq.~\eqref{eq:call-invariant} for the entire superposition and completes the induction.
\end{proof}

\section{Unitary synthesis at arbitrary precision}\label{app:precision}

In Sec.~\ref{sec:coins} we used two coin qubits to select among $P$ programs with geometrically decreasing probabilities. We first give the circuit for preparing this superposition and prove the error bound for the subsequent amplitude amplification. We then show how to reduce the number of qubits when the number of bits of precision is large compared with $N^2$.

\subsection{State preparation with two coin qubits}\label{app:coins}

\begin{proof}[Proof of Lemma~\ref{lem:geometric-prep}]
Recall that in the four-program example of Sec.~\ref{sec:coins} we applied the second pair of Hadamards only if the first pair of bits was $00$. More generally, for $P$ programs we consider $L=P/2$ pairs of consecutive bits. If all the pairs in the first half are $00$, we can reuse both the index register and the two coins to consider the second half.

For $L$ a power of two, let $T_L(e)$ act on an index register of $\log L$ qubits and the two coins, with a control qubit $e$ that we leave unchanged. We require $T_L(0)=I$ and, on the all-zero input,
\begin{equation}\label{eq:coin-subtree}
 T_L(1)\ket{0,00}
 =\sum_{x=0}^{L-1}2^{-x-1}\sum_{z\ne00}\ket{x,z}
  +2^{-L}\ket{0,00}.
\end{equation}
The last term is the component for which all $L$ pairs are $00$. In particular, both registers are again in their initial state on this component.

We will prove Eq.~\eqref{eq:coin-subtree} by induction on $\log L$. Since we will also need to apply $\mathsf{PREP}^\dagger$, we show in the same induction that $T_L(e)$ returns all its temporary qubits to $\ket0$ for \emph{arbitrary} inputs to the index and coin registers.

For $L=1$ there is no index register and we need only apply $H\otimes H$ to the coins if $e=1$. To do so, let $S_e$ interchange the two coins if $e=1$. Applying a Hadamard twice to the first qubit, with a controlled swap before each Hadamard, gives
\begin{equation}\label{eq:controlled-pair}
 (H\otimes I)S_e(H\otimes I)S_e
 =\begin{cases}
 I\otimes I,&e=0,\\
 H\otimes H,&e=1 .
 \end{cases}
\end{equation}
Each controlled swap uses one Toffoli gate and two CNOTs.

Suppose now that we can implement $T_L(e)$. To implement $T_{2L}(e)$ we add a most significant bit $b$ to the index, so that $\ket{b,x}$ represents the integer $bL+x$. We proceed as follows.
\begin{enumerate}
 \item Apply $T_L(e)$ to $x$ and the coins $z$.
 \item Flip $b$ if $e=1$ and $z=00$.
 \item Compute $eb$ in a temporary qubit, apply $T_L(eb)$ to $x$ and $z$, and uncompute $eb$.
 \item Flip $b$ if $e=1$ and the \emph{new} value of $z$ is $00$.
\end{enumerate}
If $e=0$, neither flip acts and both calls apply the identity. For either value of $e$, the second call leaves $e$ and $b$ unchanged, so we can erase $eb$ even for an arbitrary superposition of inputs. By the induction hypothesis each call also returns its own temporary qubits to $\ket0$.

To verify Eq.~\eqref{eq:coin-subtree} for $2L$, take $e=1$ and start with $\ket{0,0,00}$. The terms with $z\ne00$ after step~1 retain $b=0$, so the remaining steps leave them unchanged. On the remaining component, step~2 sets $b=1$. Steps~3 and~4 then give
\begin{equation}\label{eq:coin-right}
 2^{-L}\ket{1,0,00}
 \longmapsto
 \sum_{x=0}^{L-1}2^{-(L+x)-1}\sum_{z\ne00}\ket{1,x,z}
 +2^{-2L}\ket{0,0,00}.
\end{equation}
These are precisely the terms for the second half of the index range and the term for which all $2L$ pairs were $00$. This completes the induction.

Taking $\mathsf{PREP}=T_{P/2}(1)$ gives Eq.~\eqref{eq:prep}. Since the circuit returns all temporary qubits to $\ket0$ on arbitrary inputs, it maps the subspace in which these qubits are zero onto itself. Reversing the gates therefore implements $\mathsf{PREP}^\dagger$ with the same guarantee.

There are $P/2$ calls with $L=1$ and $P/2-1$ calls combining two smaller circuits. Each uses only a constant number of gates in addition to the smaller calls. We need to retain the control qubit computed in step~3 only until the corresponding call returns, so we need only a constant number of temporary qubits per level. This gives $\mathcal{O}(P)$ elementary operations and $\mathcal{O}(\log P)$ qubits in either direction.
\end{proof}

\subsection{Error in oblivious amplitude amplification}\label{app:amp}

\begin{proof}[Proof of Lemma~\ref{lem:amp}]
Let $X:=VJ$ be the isometry before amplification and let $F=J^\dagger X$ be its clean block. We will compare $X$ with an isometry $Y$ for which amplitude amplification gives $JU$ exactly. Since we use the isometry both to prepare the initial state and to implement one of the reflections in each amplification step, we need to bound the effect of replacing $Y$ by $X$ in both places.

Write $\alpha:=\pi/(2r)$, so that $s=\sin\alpha$, and let $k:=(r-1)/2$. After $k$ iterations of oblivious amplitude amplification~\cite{bccks,berry2015}, the isometry and the corresponding channel are given by
\begin{equation}\label{eq:grover}
 \begin{aligned}
 Q_X&:=(2XX^\dagger-I)(I-2JJ^\dagger),\\
 V_{\rm amp}&=Q_X^kX,\\
 \mathcal E_r(\sigma)&=V_{\rm amp}\sigma V_{\rm amp}^\dagger .
 \end{aligned}
\end{equation}
Since $2XX^\dagger-I=V(2JJ^\dagger-I)V^\dagger$, each iteration uses one call each to $V$ and $V^\dagger$ and two reflections about the range of $J$. Including the initial application of $V$ gives $2k+1=r$ calls and $2k=r-1$ reflections.

\paragraph{Choice of the ideal isometry.}
To obtain the desired clean block we simply replace $F$ by $sU$. How should we choose the component of $Y$ orthogonal to the range of $J$? As in Eq.~\eqref{eq:amp-comparison}, we use the same isometric factor in the polar decomposition of this component for $X$ and $Y$. Indeed, by Eq.~\eqref{eq:amp-hypothesis} we have $\op F\le s(1+\delta)\le2s<1$, so we can define
\begin{equation}
 D=(I-JJ^\dagger)X(I-F^\dagger F)^{-1/2}.
\end{equation}
Since $X^\dagger(I-JJ^\dagger)X=I-F^\dagger F$, we have $D^\dagger D=I$ and $J^\dagger D=0$. Thus we can write the two isometries as
\begin{equation}
 \begin{aligned}
 X&=JF+D\sqrt{I-F^\dagger F},\\
 Y&=JsU+D\sqrt{1-s^2}.
 \end{aligned}
\end{equation}

To see how amplification acts on $Y$, let $v$ be any unit vector in the data register. In the orthonormal basis $(Dv,JUv)$ of the plane spanned by these vectors, $Yv$ has coordinates $(\cos\alpha,\sin\alpha)$. The two projections $YY^\dagger$ and $JJ^\dagger$ restricted to this plane project onto $Yv$ and $JUv$, respectively, since $Y^\dagger D=\cos\alpha\,I$ and $Y^\dagger JU=\sin\alpha\,I$. Hence on this plane
\begin{equation}
 Q_Y:=(2YY^\dagger-I)(I-2JJ^\dagger)
 =\begin{pmatrix}
 \cos(2\alpha)&-\sin(2\alpha)\\
 \sin(2\alpha)&\cos(2\alpha)
 \end{pmatrix}.
\end{equation}
After $k$ iterations the angle measured from $Dv$ is therefore $(2k+1)\alpha=\pi/2$, giving $Q_Y^kY=JU$.

\paragraph{Error before amplification.}
We already know that $\op{F-sU}\le s\delta$. To bound the difference between the other two terms in $X$ and $Y$, we first use the unitarity of $U$ to obtain
\begin{equation}
 \op{F^\dagger F-s^2I}
 \le(\op F+s)\op{F-sU}\le3s^2\delta .
\end{equation}
Since one of the square roots is a scalar multiple of the identity, we can multiply their difference by their sum and use the fact that the smallest eigenvalue of the sum is at least $\sqrt{1-s^2}$. This gives
\begin{equation}
 \op{\sqrt{I-F^\dagger F}-\sqrt{1-s^2}\,I}
 \le\frac{\op{F^\dagger F-s^2I}}{\sqrt{1-s^2}}
 \le\frac{3s^2\delta}{\sqrt{1-s^2}} .
\end{equation}
The two contributions to $X-Y$ have orthogonal ranges, so we can add the squares of these bounds. Using $s\le1/5$ for $r\ge9$, we obtain
\begin{equation}
 \op{X-Y}^2\le s^2\delta^2
 \left(1+\frac{9s^2}{1-s^2}\right)
 \le\frac{11}{8}s^2\delta^2 .
\end{equation}

\paragraph{Error after amplification.}
It remains to bound the change in the reflection about the range of the isometry. For $\Pi_X:=XX^\dagger$ and $\Pi_Y:=YY^\dagger$, we have
\begin{equation}
 \Pi_X-\Pi_Y=\Pi_X(I-\Pi_Y)-(I-\Pi_X)\Pi_Y .
\end{equation}
The two terms act on orthogonal input subspaces and have orthogonal ranges, so the norm of the difference is the larger of their norms. Each is at most $\op{X-Y}$, since $(I-\Pi_Y)X=(I-\Pi_Y)(X-Y)$ and similarly with $X$ and $Y$ interchanged. Hence $\op{Q_X-Q_Y}\le2\op{X-Y}$.

Replacing the initial isometry and then one amplification step at a time, we obtain
\begin{equation}\label{eq:amp-telescope}
 \begin{aligned}
 \op{V_{\rm amp}-JU}
 &=\op{Q_X^kX-Q_Y^kY}\\
 &\le\underbrace{\op{X-Y}}_{\text{initial isometry}}
 +\underbrace{k\op{Q_X-Q_Y}}_{\text{amplification steps}}\\
 &\le(1+2k)\op{X-Y}=r\op{X-Y}\\
 &\le\frac{\pi}{2}\sqrt{\frac{11}{8}}\,\delta\le2\delta ,
 \end{aligned}
\end{equation}
where we used $rs\le\pi/2$ in the last line.

Finally, let $A:=V_{\rm amp}\otimes I_{\mathcal R}$ and $B:=JU\otimes I_{\mathcal R}$ for an arbitrary reference system $\mathcal R$. For any operator $Z$ on the data and reference registers with $\op Z_1=1$, we have
\begin{equation}
 \begin{aligned}
 \op{AZA^\dagger-BZB^\dagger}_1
 &=\op{(A-B)ZA^\dagger+BZ(A-B)^\dagger}_1\\
 &\le2\op{A-B}=2\op{V_{\rm amp}-JU}.
 \end{aligned}
\end{equation}
Taking the supremum over $Z$ and $\mathcal R$ and using Eq.~\eqref{eq:amp-telescope} therefore gives
\begin{equation}
 \op{\mathcal E_r-\mathcal U_J}_\diamond
 \le2\op{V_{\rm amp}-JU}\le4\delta .
\end{equation}
\end{proof}

\subsection{Width at high precision}\label{app:trade}

Recall from Eq.~\eqref{eq:precision-toffoli} that we use $\mathcal{O}(d\sqrt P)$ $T$ gates to select among the $P$ programs and $\mathcal{O}(P)$ elementary operations to prepare and unprepare the superposition. When $P>d^2$, we have $d\sqrt P<P$, so we can afford to use $\mathcal{O}(P)$ $T$ gates for the selection without increasing the asymptotic $T$ count. This allows us to divide the programs into smaller groups and perform the selections for the different groups in succession. As we show in the following proposition, we can then reduce the width since we need only accommodate one group at a time.

\begin{proposition}[Width at high precision]\label{prop:precision-width}
Under the assumptions of Theorem~\ref{thm:compile}, we can construct a single circuit satisfying Eq.~\eqref{eq:diamond} with $\epsilon=2^{-p}$ for every unitary $U$ satisfying Eq.~\eqref{eq:promise}, using
\begin{align}
 G_T&=\mathcal{O}(N\sqrt p+p),\label{eq:tradeT}\\
 W&=\mathcal{O}\!\left(\min\{N\sqrt p,N^2\}+\log(2+p)\right),\label{eq:trade}\\
 G&=\mathcal{O}\!\left(\frac{N^2p}{\log(2+N)}+p\right).\label{eq:tradeG}
\end{align}
The expected compilation time and the classical computation for every measurement record are polynomial in $N$, $p$ and the maximum bit length of the input numerators and denominators.
\end{proposition}

\begin{proof}
We use the same $P$ programs, state preparation and amplitude amplification as in the proof of Theorem~\ref{thm:compile}. We change only the implementation of $\mathsf{SEL}$ in Eq.~\eqref{eq:coin-selection}.

Let $m\le P$ be a power of two and divide the programs into $P/m$ groups of $m$ consecutive programs. We compute $j=2x+1-z_1$ once and write
\begin{equation}\label{eq:trade-index}
 j=am+t,\qquad 0\le a<P/m,\qquad 0\le t<m .
\end{equation}
Thus the first $\log(P/m)$ bits of $j$ specify the group $a$ and the last $\log m$ bits specify the program within that group.

For group $q$ we use $t$ as the index and $e_q:=[a=q][z\ne00]$ as the control in Eq.~\eqref{eq:binary-selection}. Proposition~\ref{prop:fixed} then gives
\begin{equation}\label{eq:trade-binary-selection}
 \mathsf{SEL}_{\rm bin}^{(q)}\ket{t,e_q}\ket{\psi}
 =\ket{t,e_q}\otimes V_{qm+t}^{\,e_q}\ket{\psi},
\end{equation}
where $\ket{\psi}$ is an arbitrary state of the data and persistent work registers. For each basis state $\ket{x,z}$ at most one group is enabled. Hence the product of the selections acts on these registers as
\begin{equation}\label{eq:trade-product}
 \prod_{q=0}^{P/m-1} V_{qm+t}^{\,e_q}
 =\begin{cases}
 V_j,&z\ne00,\\
 I,&z=00 .
 \end{cases}
\end{equation}
For $z=00$ we flip the flag once, outside the product, for every $x$. Uncomputing $j$ then gives precisely the operation $\mathsf{SEL}$ of Eq.~\eqref{eq:coin-selection}.

We implement every selection, even for a component of the superposition on which it is disabled. By Eq.~\eqref{eq:record}, for a record $h_q$ in the selection for group $q$ the same scalar $\gamma_{q,h_q}$ multiplies the operation on every component. Thus the corrected map for the entire sequence, including the flag flip, is
\begin{equation}\label{eq:trade-record}
 \left(\prod_{q=0}^{P/m-1}\gamma_{q,h_q}\right)\mathsf{SEL}.
\end{equation}
In particular, a disabled selection leaves the persistent registers unchanged even if an earlier selection has acted on them. We can therefore use the same persistent registers throughout and reuse the temporary qubits as soon as each selection has finished. For the adjoint we visit the groups in reverse order and apply the corresponding adjoints using fresh phase states.

Comparing $a$ separately with each $q$ could introduce a logarithmic factor in the gate count. As in Fig.~\ref{fig:prefix}, we therefore compute the indicators for the possible values of $a$ one bit at a time~\cite{babbush}, starting with $[z\ne00]$ at the root. We visit the two subtrees in succession, erasing each new indicator as we return from its subtree. At the leaf for $q$ we have precisely $e_q$ and perform the selection for this group. There are $\mathcal{O}(P/m)$ vertices, and we retain indicators only along the current path. Thus we use $\mathcal{O}(P/m)$ gates and $\mathcal{O}(\log P)$ qubits for the traversal.

By Proposition~\ref{prop:fixed}, selecting among the $m$ programs in a single group requires $\mathcal{O}(d\sqrt m)$ $T$ gates and $\mathcal{O}(d\sqrt m)$ qubits. We add the gate counts for all $P/m$ groups, whereas we need space for only one selection at a time. Including the cost of state preparation from Lemma~\ref{lem:geometric-prep}, the index and flag operations and the constant number of amplification steps, we obtain
\begin{align}
 G_T&=\mathcal{O}\!\left(P+
 \underbrace{\frac{P}{m}}_{\text{number of groups}}\,
 \underbrace{d\sqrt m}_{\text{$T$ count per group}}\right)
 =\mathcal{O}\!\left(P+\frac{dP}{\sqrt m}\right),\label{eq:batch-toffoli}\\
 W&=\mathcal{O}\!\left(d\sqrt m+\log P\right),\label{eq:batch-width}\\
 G&=\mathcal{O}\!\left(P+\frac{P}{m}\,\frac{d^2m}{\log(2+dm)}\right)=\mathcal{O}\!\left(P+\frac{d^2P}{\log(2+dm)}\right).\label{eq:batch-gates}
\end{align}
Here the reflections cost $\mathcal{O}(d\sqrt m+\log P)$ elementary operations each, which is absorbed in the gate counts since $m\le P$.

To retain a $T$ count of $\mathcal{O}(P)$ when $P>d^2$, it suffices to have $dP/\sqrt m\le P$, i.e., $m\ge d^2$. We therefore take $m=\min\{P,d^2\}$, which divides $P$ since both $P$ and $d$ are powers of two. For $P\le d^2$ we have just one group and recover the original bounds. For $P>d^2$ we have $dP/\sqrt m=P$, whereas the selection for each group requires only $\mathcal{O}(d^2)$ qubits. In this case the denominator in Eq.~\eqref{eq:batch-gates} becomes
\begin{equation}
 \log(2+dm)=\log(2+d^3)=\Theta\big(\log(2+d)\big).
\end{equation}
Substituting $d=\Theta(N)$ and $P=\Theta(p)$ gives Eqs.~\eqref{eq:tradeT}--\eqref{eq:tradeG}.

Finally, we find the $P$ programs only once, with the same expected cost as in Theorem~\ref{thm:compile}. By Proposition~\ref{prop:successive-compilation} we can construct the selection circuit for each group and compute the corrections as the measurement outcomes become available in time polynomial in $d$ and $m$. Since there are at most $P$ groups, the stated bounds on the classical computation follow.
\end{proof}

For $p$ growing faster than any polynomial in $N$, the logarithmic saving in Eq.~\eqref{eq:tradeG} can be smaller than that in Eq.~\eqref{eq:main-total}. Thus the reduction in width can come at the expense of an increase in the total gate count.

\end{document}